\documentclass[11pt,a4paper]{article}
\pdfoutput=1
\usepackage{amssymb,amsmath,amsfonts, mathtools, mathrsfs,yhmath}
\usepackage{comment}
\usepackage[utf8]{inputenc} % per usare le lettere accentate come à,è etc...
\usepackage{xcolor}
\usepackage{float}
\usepackage[normalem]{ulem} % provides \sout
\usepackage{cancel}         % provides \cancel

\newif\ifnatbibsort\natbibsorttrue

\relax

\ifnatbibsort\RequirePackage[numbers,sort&compress]{natbib}\else\RequirePackage[numbers,compress]{natbib}\fi
\RequirePackage[colorlinks=true
,urlcolor=blue
,anchorcolor=blue
,citecolor=blue
,filecolor=blue
,linkcolor=blue
,menucolor=blue
,pagecolor=blue
,linktocpage=true
,pdfproducer=medialab
,pdfa=true
]{hyperref}

\usepackage{graphicx,subcaption,lipsum}
\usepackage{caption}
\usepackage{tensor}
\usepackage{enumerate}
\usepackage{dsfont}
\usepackage{verbatim}
\usepackage{amsfonts,euscript,amssymb,stmaryrd,braket}
\usepackage{tikz}
\usetikzlibrary{arrows,decorations.markings,patterns}
\usepackage{comment}
\usepackage{slashed}
\usepackage{physics}
\usepackage{mathtools}

\def\clock{{\count0=\time
		\divide\count0 60
		\ifnum\count0<10 0\fi\the\count0
		\multiply\count0 -60 \advance\count0 \time
		:\ifnum\count0<10 0\fi \the\count0
}}
\newcommand{\timestamp}{{\small\vbox{\hbox{\tt\jobname.tex}
			\hbox{\the\day/\the\month/\the\year, \clock}}}}

\newcommand{\be}{\begin{equation}}
	\newcommand{\ee}{\end{equation}}
\newcommand{\bea}{\begin{eqnarray}}
	\newcommand{\eea}{\end{eqnarray}}
\newcommand{\nn}{\nonumber}

\makeatletter
\let\old@startsection=\@startsection
\let\oldl@section=\l@section
\renewcommand{\@startsection}[6]{\old@startsection{#1}{#2}{#3}{#4}{#5}{#6\mathversion{bold}}}
\renewcommand{\l@section}[2]{\oldl@section{\mathversion{bold}#1}{#2}}
\makeatother

\numberwithin{equation}{section}
\def \RR {{\mathbb R}}

\def\ri {{\rm i}}
\def\rd {{\rm d}}

\renewcommand{\thefootnote}{\arabic{footnote}}
\begin{document}

	\overfullrule=0pt
	\parskip=2pt
	\parindent=12pt
	\headheight=0in \headsep=0in \topmargin=0in \oddsidemargin=0in

	\vspace{ -3cm} \thispagestyle{empty} \vspace{-1cm}
	\begin{flushright} 
		\footnotesize
		\textcolor{red}{\phantom{print-report}}
	\end{flushright}

	\begin{center}
	\vspace{.0cm}

	{\Large\bf \mathversion{bold}
	Symmetry resolved entanglement entropies and spectrum
	}
	\\
	\vspace{.25cm}
	\noindent
	{\Large\bf \mathversion{bold}
	in the free Schr\"odinger field theory at finite density
    }

	\vspace{0.8cm}
        Isai Davila-Cuba$^{\,a,b,c}$,
        Francesco Gentile$^{\,a,b,}$%
{\renewcommand{\thefootnote}{\fnsymbol{footnote}}%
\hypersetup{linkcolor=black}%
\footnote[1]{Present address: 
Dipartimento di Fisica, Universit\`a di Bari,
Via Amendola 173, I-70126 Bari, Italy
}
}
		Diego Pontello$^{\,a,b}$
		and 
        Erik Tonni$^{\,a,b}$	
	\vskip  0.7cm
	
	\small
	{\em

    \vskip 0.05in

        $^{a}\,$SISSA, 
        Via Bonomea 265, 34136, Trieste, Italy 
        \vskip 0.09cm
		$^{b}\,$INFN, 
        Sezione di Trieste, Via Valerio 2, I-34127 Trieste, Italy
        \vskip 0.09cm
        $^{c}\,$The Abdus Salam International Centre 
        for Theoretical Physics,\\
		Strada Costiera 11, Trieste 34151, Italy
      
	} 
    \end{center}
	\normalsize

\vspace{0.3cm}
\begin{abstract} 

We study the symmetry resolved entanglement entropies 
and the symmetry resolved entanglement spectrum 
of an interval on the infinite line 
in the Schr\"odinger field theory of a spinless fermion
at finite density and zero temperature. 
These quantities are finite functions of a single dimensionless parameter proportional to 
the area of a rectangular region of phase space, 
determined by the Fermi momentum and the length of the interval. 
We observe numerically that the configurational entropy and the number entropy are monotonically increasing functions of this parameter.
Using the asymptotic properties 
of the prolate spheroidal wave functions of order zero
and of the tau function of the sine kernel,
we derive asymptotic expansions 
of the symmetry resolved entanglement entropies 
in the regimes of small and large 
area of the rectangular region of phase space.

\end{abstract}

    \newpage
	%%%%%%%%%%%%%%%%%%%%%%%%%%%%%%%%%%%%%
	\tableofcontents
	%%%%%%%%%%%%%%%%%%%%%%%%%%%%%%%%%%%%%

    \newpage
	%%%%%%%%%%%%%%%%%%%%%%%%%%%%%%%%%%%%%%%%%%%
	\section{Introduction}
	\label{sec_intro}
	%%%%%%%%%%%%%%%%%%%%%%%%%%%%%%%%%%%%%%%%%%%

The bipartite entanglement 
associated with a spatial bipartition 
of a quantum system in a given state
has been intensively investigated 
in quantum field theories, quantum many-body systems and quantum gravity 
(see e.g. the reviews 
\cite{Eisler:2009vye,Calabrese:2009qy,Nishioka:2009un,Casini:2009sr,Hollands:2017dov}).
The central object is the reduced density matrix,
whose spectrum, 
also known as the entanglement spectrum, 
determines the entanglement entropies,
i.e. the R\'enyi entropies
and the entanglement entropy,
where the latter quantity can be obtained from the former ones through the replica limit.
When the quantum system is in a pure state, 
the entanglement entropy measures the entanglement 
between two complementary subsystems. 
It is important to investigate the relation between 
the features of the bipartite entanglement 
and the symmetries of the underlying model.

Quantum field theories can possess both spacetime and internal symmetries.
As for the spacetime symmetries, 
many properties of the bipartite entanglement 
have been explored for 
relativistic quantum field theories 
(see e.g. \cite{Callan:1994py,Holzhey:1994we,Calabrese:2004eu}
for conformal field theories in two spacetime dimensions 
and the references in the lectures  \cite{Headrick:2019eth,Casini:2022rlv}).
In these quantum field theories, 
the entanglement entropy is ultraviolet divergent 
and some specific coefficients of its expansion 
as the ultraviolet cutoff vanishes 
provide quantities exhibiting monotonic behavior
along renormalization group flows
\cite{Casini:2004bw, Klebanov:2011gs,Liu:2012eea,Casini:2012ei, Casini:2017vbe}.
To gain insights into the relation between the features of the bipartite entanglement and the spacetime symmetries of a quantum field theory, 
it is useful to consider 
non-relativistic quantum field theories, 
which have important applications 
in the theory of quantum many-body systems. 
Among the non-relativistic quantum field theories, 
the simplest models are based on the Schr\"odinger algebra
%whose Lifshitz exponent is $z=2$ 
\cite{Niederer-72,Hagen-72,Henkel:1993sg,Nishida:2007pj,Hartong:2014pma,Hartong-15}.

Our analysis focuses on the bipartite entanglement in 
the non-relativistic quantum field theory given by 
the free Schr\"odinger field theory 
of a spinless fermion on the line 
at finite density, 
which describes the dilute spinless Fermi gas \cite{sachdev_book}.
For this model at zero temperature
and for the bipartition of the line 
given by a generic interval $A = [-R,R]$, 
which can be centered at the origin because of the translation invariance of the model, 
the entanglement entropies 
have been studied in \cite{Mintchev:2022xqh},
finding that they are well defined functions of the 
dimensionless parameter $\eta \equiv R\, k_{\textrm{\tiny F}}$,
where $p_{\textrm{\tiny F}} \equiv \hbar\, k_{\textrm{\tiny F}} $ is the Fermi momentum. 
In particular, these entanglement entropies 
are not ultraviolet divergent. 
The results of \cite{Mintchev:2022xqh} 
have been obtained by using  
the properties of the prolate spheroidal wave functions 
\cite{EislerPeschelProlate,Slepian-part-1,Slepian-part-2,Slepian-part-3,Slepian-part-4,Rokhlin-book,Moore2004}
and the expansions of the sine kernel tau function
\cite{Gamayun:2013auu,Lisovyy:2018mnj,Bonelli:2016qwg,
Jimbo-82,McCoy:1985,forrester_book}.
When the model is defined on the half line, at zero temperature and in its ground state,
this analysis has also been carried out for
the entanglement entropies of an interval 
adjacent to the boundary
\cite{Mintchev:2022yuo}.

The fermionic free Schr\"odinger field theory 
on the line at finite density and zero temperature also possesses an internal global $U(1)$ symmetry.
In the same setup as \cite{Mintchev:2022xqh},
in this work we study the resolution of the bipartite entanglement 
through this $U(1)$ symmetry, 
by adapting to this case the approach
developed in \cite{Goldstein:2017bua,Xavier:2018kqb}
(see \cite{Wiseman:2003qje,Belin:2013uta,Laflorencie:2014cem,Belin:2014mva}
for previous studies)
for one-dimensional lattice models 
and conformal field theories in two spacetime dimensions.
This approach,
which has been applied to various situations
(see the recent review \cite{Castro-Alvaredo:2024azg} 
for an exhaustive list of references),
is based on the symmetry resolved entanglement entropies
and 
it has been employed to highlight 
the equipartition of the entanglement among the charge sectors 
\cite{Xavier:2018kqb},
its breaking \cite{Bonsignori:2019naz,Murciano:2020vgh},
and also the resolution of the entanglement spectrum 
\cite{Laflorencie:2014cem,Goldstein:2017bua,Cornfeld:2018wtp,Kusuki:2023bsp}.
We remark that the symmetry resolution also plays 
an important role 
in some experimental setups based on entanglement
\cite{Islam:2015cem,Lukin2019,Azses2020}.

The outline of the paper is as follows. 
In Sec.\,\ref{sec-model}, we introduce 
the fermionic free Schr\"odinger field theory on the line 
at finite density and zero temperature, 
while in Sec.\,\ref{subsec-entropies-interval}
we report the main results of \cite{Mintchev:2022xqh} 
about the entanglement entropies of an interval.
In Sec.\,\ref{sec_schro_theory},
we define the quantities associated with the symmetry resolved entanglement entropies and provide the corresponding plots. 
The resolution of the entanglement spectrum is discussed 
in Sec.\,\ref{sec_spectra}.
The analytic results about the asymptotic expansions 
in the regimes of small and large values of $\eta$ are discussed in 
Sec.\,\ref{sec_small_eta} and Sec.\,\ref{sec-large-eta-expansions} 
respectively. 
Some conclusions are drawn in Sec.\,\ref{sec-conclusions}.
In Appendices\;\ref{app_finiteness},
\ref{app-monotonicity},
\ref{app-diego-PSWF},
\ref{app_large_eta_large_q},
\ref{app_large_eta_fixed_q},
\ref{app_xxchain}
and \ref{app:central-sector-maximum}
we report 
the derivations of some expressions of the main text,
the discussion of some important technical details
or further auxiliary results.

	%%%%%%%%%%%%%%%%%%%%%%%%%%%%%%%%%%%%%%%%%%%
	\section{Free fermionic 
    Schr\"odinger field theory at finite density}
    \label{sec-model}
	%%%%%%%%%%%%%%%%%%%%%%%%%%%%%%%%%%%%%%%%%%%

We consider the non-relativistic free field theory 
defined by the spinless fermion $\psi(t,x)$ with mass $m$ 
on the line, 
whose evolution is determined by the 
Schr\"odinger Hamiltonian \cite{sachdev_book}
        \begin{equation}
        \label{hamiltonian-def}
	H = 
    \int_{-\infty}^\infty\, \mathcal{E}(t,x)\, \textrm{d}x
    \;\;\;\qquad\;\;\; 
    \mathcal{E}(t,x) = 
    \frac{\hbar^2}{2m} \,
    \partial_x \psi^*(t,x)\,\partial_x\psi(t,x)
        \end{equation}
where $\psi^*$ denotes the Hermitian conjugate field of $\psi$.
The field $\psi(t,x)$ satisfies the 
canonical equal time anticommutation relations 
\begin{equation}
\label{anti-commutation-relation}
        \big\{\psi(t,x_1)\, , \, \psi(t,x_2) \big\}
    = 
    \big\{ \psi^*(t,x_1)\, , \, \psi^*(t,x_2) \big\}
    \, =\, 0
    \;\;\qquad\;\;
    \big\{\psi(t,x_1)\, ,\, \psi^*(t,x_2)\big\}
= 
\delta(x_1-x_2)\,.
\end{equation}
The equation of motion associated with 
(\ref{hamiltonian-def}) reads
\begin{equation}
\label{schrod-eq}
    \left(
\textrm{i} \hbar \, \partial_t + \frac{\hbar^2}{2m}\, \partial_x^2
    \right) 
    \psi(t,x)
    =0
\end{equation}
whose solution satisfying (\ref{anti-commutation-relation}) is \cite{sachdev_book,Landau_book_3,Dick_book}
\begin{equation}
    \psi(t,x) =
    \int_{-\infty}^{\infty}
    a(k)\, \textrm{e}^{-\textrm{i}\omega(k)t}\,
    \textrm{e}^{\textrm{i}k x} \, \frac{\textrm{d}k}{2\pi} 
    \;\;\;\qquad\;\;\;\;
    \omega(k) = \frac{\hbar}{2m}\, k^2
\end{equation}
which is expressed in terms of the operators 
$\{ a(k) \,, a^\ast(k) ; k \in \mathbb{R}\}$,
which generate the algebra $\mathcal{A}$ and 
obey the canonical anticommutation relations 
\begin{equation}
    \big\{ a(k) \, , \,a(p) \big\} 
    = 
    \big\{ a^*(k) \, , \,a^*(p) \big\} 
    = 0
    \;\;\;\qquad\;\;\;
    \big\{ a(k) \, , \,a^*(p) \big\} 
    = 
    2\pi \, \delta(k-p)\,.
\end{equation}

This model displays an internal $U(1)$ symmetry acting on the field as
$\psi(t,x) \mapsto  \textrm{e}^{\textrm{i}\alpha} \psi(t,x)$
with $\alpha \in [-\pi, \pi)$.
Noether's theorem gives the current conservation 
        \begin{equation}
	   \partial_t\varrho(t,x)+\partial_x j(t,x) = 0
        \end{equation}
where the particle density $\varrho(t,x)$
and the current $j(t,x)$ are respectively 
        \begin{equation}
        \label{rho-from-psi}
            \varrho(t,x) = 
            \psi^*(t,x)\,\psi(t,x)
            \;\qquad\;
            j(t,x) =
            \frac{\textrm{i} \hbar}{2m}
            \Big[\,
            (\partial_x\psi^*)(t,x)\,\psi(t,x)
            -
            \psi^*(t,x)\,(\partial_x\psi)(t,x)
            \,\Big]\,.
        \end{equation}

Different representations of $\mathcal{A}$ can be explored,
such as the Fock representation 
and the Gibbs representation \cite{Brattelli2}.
We are interested in the Gibbs representation, 
which describes thermal equilibrium 
at inverse temperature $\beta>0$ 
and chemical potential $\mu \in \mathbb{R}$.
In our analysis, we focus on the 
zero temperature limit $\beta \to +\infty$,
while the chemical potential is kept finite and positive. 
In this setup, 
the two-point functions of the field $\psi(t,x)$ 
at equal time $t_1 = t_2 \equiv t$ are
\cite{EislerPeschelProlate}       
        \begin{eqnarray}
            \label{2ptfunctionEqualTime1}
            \langle\psi^*(t,x_1)\,\psi(t,x_2)\rangle_{\mu}
            & = &
            \frac{\sin\!\big(k_{\textrm{\tiny F}}(x_1 - x_2)\big)}{
            \pi (x_1 - x_2)}
            \\
            \label{2ptfunctionEqualTime2}
            \rule{0pt}{.8cm}
            \langle\psi(t,x_1)\,\psi^*(t,x_2)\rangle_{\mu}
            & = &
            \delta(x_1 - x_2)- \frac{\sin\!\big(k_{\textrm{\tiny F}}(x_1 - x_2)\big)}{
            \pi (x_1 - x_2)}
        \end{eqnarray}
where $k_{\textrm{\tiny F}}$ is the Fermi wave number, 
which is related to the Fermi momentum $p_{\textrm{\tiny F}}$ 
as follows
\begin{equation}
\label{FermiMomentum}
k_{\textrm{\tiny F}}\equiv \frac{p_{\textrm{\tiny F}}}{\hbar}
\;\;\;\;\qquad\;\;\; 
p_{\textrm{\tiny F}}\equiv\sqrt{2m\mu}
\end{equation}
hence the Fermi velocity is 
$v_{\textrm{\tiny F}}=p_{\textrm{\tiny F}}/m = \sqrt{2\mu/m}$.
The correlators in (\ref{2ptfunctionEqualTime1}) and (\ref{2ptfunctionEqualTime2})
are consistent with the second anticommutation relation 
in (\ref{anti-commutation-relation}), as expected. 
As for the energy density in (\ref{hamiltonian-def}) 
and the particle density in (\ref{rho-from-psi}), 
their mean values read respectively
\begin{equation}
\label{E-rho-mean-values}
\langle\mathcal{E}(t,x)\rangle_{\mu}
= \frac{\hbar^2 k_{\textrm{\tiny F}}^3}{6\pi\, m}
\;\;\;\;\;\qquad\;\;\;\;\;
\langle\varrho(t,x)\rangle_{\mu}
= \frac{k_{\textrm{\tiny F}}}{\pi}\,.
\end{equation}
The correlator (\ref{2ptfunctionEqualTime1}) 
provides the kernel of the integral operator 
whose spectrum determines the entanglement entropies
for the pure state at zero temperature and finite density,
as discussed in the next section.

%%%%%%%%%%%%%%%%%%%%%%%%%%%%%%%%%%%%%%%%%%%
%\newpage
\section{Entanglement entropies of an interval on the line}
\label{subsec-entropies-interval}	
%%%%%%%%%%%%%%%%%%%%%%%%%%%%%%%%%%%%%%%%%%%

In the free fermionic Schr\"odinger field theory model on the line
at zero temperature and finite density 
introduced in Sec.\,\ref{sec-model},
we study the bipartite entanglement associated with 
the bipartition of the line given by an interval $A$
and its complement. 
Translation invariance allows us to set
$A =[-R\,, R]$ without loss of generality. 
In the following, we review some results 
about the entanglement entropies of this setup, 
obtained in \cite{Mintchev:2022xqh}.

The particle density in (\ref{rho-from-psi}) provides 
the particle number operator and its mean value,
which are given respectively by
        \begin{equation}
        \label{number-op-mean}
            N_A \equiv \int_A \varrho(t,x)\, \textrm{d}x
            \;\;\;\qquad\;\;\;
            \langle N_A \rangle_{\mu}
            =\int_A \langle \varrho(t,x)\rangle_{\mu}
            \, \textrm{d}x
            \,=\, 
            \frac{2}{\pi} \, \eta
        \end{equation}
where $\langle N_A \rangle_{\mu}$ has been obtained by employing the second expression in (\ref{E-rho-mean-values}) 
and we have introduced 
the following dimensionless parameter
        \begin{equation}
        \label{eta-def}
            \eta\equiv R\, k_{\textrm{\tiny F}}
        \end{equation}
which plays a crucial role throughout our analysis
(for similar studies in lattice models, 
see e.g. \cite{Klich-Levitov-09,Klich-Laflorencie-12,Ivanov-2013}). 
It is worth noting that 
$\langle N_A \rangle_{\mu} = \mathrm{a}/(2\pi)=
\tilde{\mathrm{a}}/(2\pi\hbar)$, 
where $\mathrm{a} \equiv 4\eta $ and $\tilde{\mathrm{a}} \equiv 4R p_{\textrm{\tiny F}}$ with $p_{\textrm{\tiny F}}\equiv \hbar \, k_{\textrm{\tiny F}}$
and that the quantity $\tilde{\mathrm{a}}$ is the area of 
the rectangular domain in the phase space given by 
$\big\{(x,p)\,\big| \;  x\in A\, ,\, 
-p_{\textrm{\tiny F}}\leqslant p\leqslant p_{\textrm{\tiny F}}\big\}$.
The space-momentum limiting process providing this rectangular domain is the phase-space analogue of the time-frequency limiting process for signals employed in the 
seminal papers 
\cite{Slepian-part-1,Slepian-part-2,Slepian-part-3,Slepian-part-4}.
In our computations,
we always keep $\eta$ finite and nonzero.
The limits $\eta \to 0$ and $\eta \to \infty$ 
are considered only for the final results.

        The entanglement entropies of the interval $A$
        can be explored \cite{EislerPeschelProlate}
        by considering the spectral problem
        associated with the correlator 
        (\ref{2ptfunctionEqualTime1}) restricted to $A$,
        which is equivalent to the spectral problem 
        of the sine kernel in the interval $[-1\,, \,1]$, 
        namely
\begin{equation}
\label{spectral-problem-sine}
    \int_{-1}^1 
    K(\eta; x-y)\, f_j(\eta;y)\, \textrm{d}y
            \,=\,
            \gamma_j(\eta)\, f_j(\eta;x)
\end{equation}
where $x\in [-1\,, \,1]$, the index $j \in \mathbb{N}_0$,
the eigenfunctions $f_j(\eta;x)$ satisfy the normalization condition 
$\int_{-1}^{1} f_j(\eta;x)^2 \textrm{d}x = 1$
and $K(\eta; x-y)$ is the sine kernel
\begin{equation}
\label{sine-kernel def}
K(\eta; x-y)
\equiv    
\frac{\sin\!\big(\eta(x-y)\big)}{\pi (x-y)}
\end{equation}
that is real and symmetric.
Importantly, the sine kernel operator in the interval $[-1\,, \,1]$
is a positive, trace-class operator;
hence its spectrum $\{0\}\cup\{\gamma_j(\eta) \, ; j \in \mathbb{N}_0 \}$ is compact, countable and such that its trace 
$\sum_{j =0}^{+\infty} \gamma_j(\eta)$ is finite 
\cite{ReedSimon-book,Courant-book}.
The spectral problem of the sine kernel in (\ref{spectral-problem-sine}) has been extensively investigated
\cite{Morse-Feshbach-book,Flammer-book,abramowitz}: 
its eigenvalues $\gamma_j(\eta)$ and 
eigenfunctions $f_j(\eta;x)$, with $j \in \mathbb{N}_0$,
are written through 
the prolate spheroidal wave functions (PSWF).

In our analysis we only need the eigenvalues, 
which can be written as follows
\cite{Slepian-part-1,Rokhlin-book,Moore2004}
\begin{equation}
\label{gamma-from-PSWF}
    \gamma_j(\eta) = \frac{2\eta}{\pi}\, 
    \mathcal{R}_{0 j}(\eta, 1)^2
\end{equation}
where $\mathcal{R}_{0j}$ is the radial PSWF of order zero.
The eigenvalues (\ref{gamma-from-PSWF}) 
satisfy $0 < \gamma_j(\eta) < 1$
and for their sum,
which gives the trace of the 
sine kernel in the interval $[-1\,, \,1]$,
we have \cite{Rokhlin-book,Moore2004}
\begin{equation}
\label{trace-sin-kernel}
    \sum_{j =0}^{+\infty} \gamma_j(\eta)
    \,=\, 
    \frac{2}{\pi} \, \eta
    \,=\, 
    \langle N_A \rangle_{\mu}
\end{equation}
where (\ref{number-op-mean}) has been employed in the last step. 

        Considering the density matrix $\rho$ that characterizes 
        the pure state of the system introduced in 
        Sec.\,\ref{sec-model}
        and assuming that the Hilbert space 
        can be factorised as $\mathcal{H}=\mathcal{H}_A \otimes \mathcal{H}_B$
        according to the spatial bipartition of the line,
        the reduced density matrix is defined as 
        $\rho_A \equiv \textrm{Tr}_B \rho $,
        normalised through the condition 
        $\textrm{Tr}_A \rho_A = 1$.
        The corresponding entanglement entropies are 
        \begin{equation}
        \label{entropies-definitions-sec2}
            S_A \equiv - \, \textrm{Tr}(\rho_A \log \rho_A)
            = \lim_{n \,\to\, 1} S_A^{(n)}
            \;\;\;\;\qquad\;\;\;\;
            S_A^{(n)} \equiv \frac{1}{1-n}\, 
            \log\! \big[ \textrm{Tr}(\rho_A^n)\big]
        \end{equation}
        where $n \neq 1$ is a real and positive parameter
        and the notation $S_A^{(1)} \equiv S_A$ is adopted.

        By exploiting 
        the fermionic nature of the free Schr\"odinger field theory and the Gaussian nature of the state that we are investigating (see Sec.\,\ref{sec-model}),
        the entanglement entropies (\ref{entropies-definitions-sec2}) can be obtained through the 
        eigenvalues (\ref{gamma-from-PSWF}) 
        of the spectral problem 
        (\ref{spectral-problem-sine}) as follows \cite{Eisler:2009vye,Peschel:2003rdm,EislerPeschelProlate,Mintchev:2022xqh}
        \begin{equation}
        \label{entropies-series-gamma}
            S_A = \sum_{j=0}^{+\infty} s(\gamma_j)
            \;\;\;\;\;\;\;\qquad\;\;\;\;\;\;\;
            S_A^{(n)} = \sum_{j=0}^{+\infty} s_n(\gamma_j)     
        \end{equation} 
where the functions $s(x)$ and $s_n(x)$, 
with finite $n>0$ and $n \neq 1$, are defined respectively as 
\begin{equation}
\label{entropies_func}
    s(x) \equiv -\, x \log(x) - (1-x) \log(1-x)
    \;\;\;\;\qquad\;\;\;\;
    s_n(x) \equiv \frac{1}{1-n}\, \log\!\big[x^n +(1-x)^n  \big]\,.
\end{equation}
A crucial feature of our setup is that, 
because of the super-exponential decay rate of
$\gamma_j$ as $j \to +\infty$
\cite{Rokhlin-book, Bonami2021,Widom1994},
the entanglement entropies (\ref{entropies-definitions-sec2})
are well defined functions of $\eta \geqslant 0$  \cite{Mintchev:2022xqh}.
Furthermore, it has been shown \cite{Mintchev:2022xqh} that 
$S_A$ is a monotonic function of $\eta$.

        The entanglement entropies (\ref{entropies-series-gamma}), regarded as functions of $\eta \geqslant 0$,
        were studied in \cite{Mintchev:2022xqh},
        by exploiting two different methods. 
        One approach is based on the relation 
        (\ref{gamma-from-PSWF}) 
        and therefore on the properties of the PSWF.
        The other approach exploits the fact that 
        the series in (\ref{entropies-series-gamma})
        can be expressed in terms of
        the sine kernel tau function 
        as follows
        \cite{Jin:2004zzi,Keating2004:erm}
\begin{equation}
\label{renyi-det-tau}
S_A^{(n)} 
    = 
  \lim_{\epsilon, \delta \to 0}\,
   \frac{1}{2\pi \textrm{i}} 
  \oint_{\mathfrak{C}}
 s_n(z) \;
 \partial_z  \log( \tau )\, \textrm{d}z
\end{equation}
which is a contour integral in the complex plane parameterised by $z\in \mathbb{C}$, 
whose integrand contains the functions $s_n(x)$  in \eqref{entropies_func} 
and the sine kernel tau function
\be
\label{tau-function-sine}
\tau\,\equiv\,  \textrm{det}\big( I - z^{-1} K \big) 
\ee
i.e. the 
Fredholm determinant of the sine kernel $K$ in 
\eqref{sine-kernel def}, 
where $I$ is the identity operator.
Since $0<\gamma_j <1$ in our case,
the closed path $\mathfrak{C}$ in (\ref{renyi-det-tau}) 
must encircle the interval $[0,1]$ on the real axis;
hence it is convenient to introduce 
$\mathfrak{C} = \mathfrak{C}_0 \cup \mathfrak{C}_- \cup \mathfrak{C}_1 \cup \mathfrak{C}_+ $
consisting of the segments $\mathfrak{C}_\pm$,
determined by the intersection between the horizontal infinite lines at $ x \pm \textrm{i} \delta$ with the circles of radius $\epsilon/2$ centered at $0$ and $1$,
and by the two arcs $\mathfrak{C}_0$ and $\mathfrak{C}_1$ on these circles identified by $\mathfrak{C}_\pm$ and that do not intersect 
the interval $[0,1]$ on the real axis
(see e.g. Fig.\,1 of \cite{Jin:2004zzi}).
Notice that the r.h.s. of (\ref{renyi-det-tau}) is obtained by using also that $s_n(0)=0$.

In the regime of small values of $\eta$, 
the approach based on (\ref{gamma-from-PSWF}) 
and on the properties of the PSWF has yielded
the following expansions \cite{Mintchev:2022xqh}
for the entanglement entropy 
\bea
    \label{small_eta_vN}
S_A
&=&
 -\frac{2}{\pi}\, \eta\log(\eta)
 +\frac{2}{\pi}\left[1-\log\left(2/\pi\right)\right]\eta
 -\frac{2}{\pi^{2}}\,\eta^{2}
 -\frac{4}{9\pi}\,\eta^{3}\log(\eta)
 \nn
 \\
 \rule{0pt}{.7cm}
& & 
 + \, \frac{2}{3\pi}  \left(\frac{1}{3}+\frac{2}{3}\log(3)-\frac{2}{\pi^{2}}\right)\eta^{3}
 + \frac{4}{3\pi^2} \left(\frac{1}{3}-\frac{1}{\pi^{2}}\right)\eta^{4}
 +O\big(\eta^{5}\log(\eta)\big) 
 \eea
and for the R\'enyi entropies with finite values of $n \neq 1$ 
\bea
\label{renyi_small}
S_{A}^{(n)}
&=&
\frac{n}{n-1}  \;
\Bigg\{
\bigg[\,
\frac{2}{\pi}\eta+\frac{2}{\pi^{2}}\,\eta^{2}+\frac{8}{3\pi^{3}}\,\eta^{3}+\left(\frac{4}{\pi^{4}}-\frac{4}{9\pi^{2}}\right)\eta^{4}
\, \bigg]
\nonumber
\\
\rule{0pt}{.7cm}
& & 
-\; \eta^{n}\left(\frac{2}{\pi}\right)^{n}
\bigg[\,
\frac{1}{n}+\frac{2}{\pi}\,\eta
+\left(\frac{2(n+1)}{\pi^{2}}-\frac{1}{9}\right)\eta^{2}
+\left(\frac{4(n+1)(n+2)}{3\pi^{3}}-\frac{2(n+1)}{9\pi}\right)\eta^{3}
\, \bigg]
\nn 
\\
\rule{0pt}{.7cm}
& &
+\;\eta^{2n}\left(\frac{2}{\pi}\right)^{2n}
\bigg[\,
\frac{1}{2n}+\frac{2}{\pi}\eta+\left(\frac{2(2n+1)}{\pi^{2}}-\frac{1}{9}\right)\eta^{2}
\, \bigg]
\nn
\\
\rule{0pt}{.7cm}
& &
-\;\eta^{3n}\left(\frac{2}{\pi}\right)^{3n}
\bigg[\,
\frac{1+3 \,(\pi / 6)^{2n}}{3n}+\frac{2}{\pi}\,\eta
\, \bigg]
+
\eta^{4n}\left(\frac{2}{\pi}\right)^{4n} \frac{1}{4n}
\Bigg\} 
+O\big(\eta^{\min\{5n,5\}}\big)\,.
\eea

In the regime of large values of $\eta$, the approach based on (\ref{renyi-det-tau}) combined with the asymptotic expansion of the sine kernel tau function (\ref{tau-function-sine}) 
has led to the following expansion \cite{Mintchev:2022xqh}
\begin{equation}
    \label{large_eta_entropy}
    S_{A}^{(n)}=\frac{1}{6}\left(1+\frac{1}{n}\right)\log(4\eta)
    +
    E_n
    +  \widetilde{S}_{A,\infty,0}^{(n)}
    +\frac{\widetilde{S}_{A,\infty,1}^{(n)}}{\eta}+\frac{\widetilde{S}_{A,\infty,2}^{(n)}}{\eta^2}+\frac{\widetilde{S}_{A,\infty,3}^{(n)}}{\eta^3}+O\left(1/\eta^4\right)
\end{equation}
where the constant $E_n$ is defined as 
\cite{Jin:2004zzi,Calabrese-Essler-10}
\begin{equation}
\label{En-def}
    E_n
    \equiv
    \left(1+\frac{1}{n}\right)
    \int_0^\infty
    \! \left(\,
    \frac{n\operatorname{csch}(t)}{n^2-1}
    \big(\operatorname{csch}(t/n)-n\operatorname{csch}(t)\big)
    -\frac{\textrm{e}^{-2t}}{6}
    \,\right)
    \frac{\textrm{d}t}{t}
\end{equation}
and $\widetilde{S}_{A,\infty,N}^{(n)}$ 
with $N \in \{0,1,2,3\}$ 
contain oscillatory terms in $\eta$ when $n \neq 1$,
whose explicit expressions have been reported in \cite{Mintchev:2022xqh}.

%%%%%%%%%%%%%%%%%%%%%%%%%%%%%%%%%%%%%%%%%%%%%%%%%%%%%%%%%%%%%%%%%
	%\newpage
    \section{Symmetry resolved entanglement entropies}
	\label{sec_schro_theory}
%%%%%%%%%%%%%%%%%%%%%%%%%%%%%%%%%%%%%%%%%%%%%%%%%%%%%%%%%%%%%%%%%

In this section 
we introduce the symmetry resolved entanglement entropies, 
describe the methods employed to compute them
and discuss our main results about these quantities.

    The free Schr\"odinger quantum field theory defined by 
    (\ref{hamiltonian-def}) and (\ref{anti-commutation-relation})
    has an internal $U(1)$ symmetry; 
    hence the analysis of \cite{Goldstein:2017bua,Xavier:2018kqb} 
    can be applied.
    In particular, by denoting by $Q$ the operator generating this $U(1)$ symmetry, 
    we have that $Q$ commutes with the density matrix $\rho$ characterising 
    the state of the system.
    The spatial bipartition introduced in Sec.\,\ref{subsec-entropies-interval} leads us to assume that $Q$ can be written as
    $Q = Q_A \otimes I_B + I_A \otimes Q_B$.
    Then, $\big[\rho\, , Q\big]=0$ implies $\big[\rho_A \, , Q_A\big]=0$
    and therefore $\rho_A$ can be decomposed as follows
    \begin{equation}
    \label{RDM-block-structure}
        \rho_A 
        = 
        \bigoplus_q \big( 
        \mathsf{P}_q\, \rho_A\, \mathsf{P}_q
        \big)
        = 
        \bigoplus_q \big[ p(q)\, \rho_A(q)\big]
    \end{equation}
    where $\mathsf{P}_q$ is the 
    projector on the eigenspace associated with the
    eigenvalue $q$ in the spectrum of $Q_A$
    and $p(q)$ is the probability of obtaining $q$ 
    in a measurement of $Q_A$;
    hence $\sum_q p(q)=1$.
    The normalization condition $\textrm{Tr} \,\rho_A(q) = 1$ is imposed for all values of $q$.
    This constraint and the property $\sum_q p(q)=1$ imply 
    the proper normalization condition for $\rho_A$, i.e.
    $\textrm{Tr} \,\rho_A = 1$.

    Considering the entanglement entropy $S_A$ 
    in (\ref{entropies-definitions-sec2}), 
    from (\ref{RDM-block-structure}) and 
    the normalization condition $\textrm{Tr} \,\rho_A(q) = 1$ for any $q$,
       it is straightforward to find that it can be written as
    \begin{equation}
    \label{EE-conf-num-decomposition}
        S_A = 
        S_{\textrm{\tiny conf}} + S_{\textrm{\tiny num}}
    \end{equation}
where the configurational entropy 
$S_{\textrm{\tiny conf}}$ and 
the number entropy $S_{\textrm{\tiny num}}$ 
are defined as \cite{Klich:2008wct,Lukin2019,Goldstein:2017bua}
\begin{equation}
    \label{Sconf-Snum-definition}
    S_{\textrm{\tiny conf}} \,\equiv 
    \sum_q  p(q)\, S(q)
    \;\;\;\;\;\qquad\;\;\;\;\;
    S_{\textrm{\tiny num}} \,\equiv\, 
    - \sum_q p(q) \log\!\big( p(q) \big)
\end{equation}
in terms of the probability $p(q)$ and of the symmetry resolved entanglement entropy 
\begin{equation}
\label{sym-res-EE-def}
    S(q) \equiv \,
    - \,\textrm{Tr} \big[\,\rho_A(q)\, \log \rho_A(q)\,\big]
\end{equation}
which is the von Neumann entropy associated with $\rho_A(q)$.
The configurational entropy $S_{\textrm{\tiny conf}}$
measures the total entropy associated with all the charge sectors 
weighted by the corresponding probability,
while the number entropy $S_{\textrm{\tiny num}}$ 
describes the entropy associated with 
the fluctuations of the value of the charge in $A$.
From (\ref{EE-conf-num-decomposition}) 
and (\ref{Sconf-Snum-definition}), one finds
\begin{equation}
\label{dec-SA-as-sum-q}
    S_A = \sum_q 
    \mathcal{S}(q)
\end{equation}
where 
\begin{equation}
\label{tilde-Sq-def}
    \mathcal{S}(q) 
    \,\equiv\,
    p(q)\,S(q) - p(q)\,\log\!\big( p(q) \big)\,.
\end{equation}

As for the moments of the reduced density matrix, 
by using (\ref{RDM-block-structure}) they can be written as
   \begin{equation}
   \label{moments-RDM-sum-q}
       \textrm{Tr} \, \rho_A^n 
       \,=
       \sum_q \mathcal{Z}_n(q)
   \end{equation}   
where $\mathcal{Z}_n(q)$ is 
the unnormalised partition function 
defined as follows
\begin{equation}
\label{sym-res-partition-function}
    \mathcal{Z}_n(q) \equiv 
    \textrm{Tr} \big( \mathsf{P}_q\, \rho_A^n \big)
    \,=\, p(q)^n\;
    \textrm{Tr} \big[\rho_A(q)^n \big]\,.
\end{equation}
When $n=1$, the normalization condition $\textrm{Tr} \,\rho_A(q) = 1$ 
introduced in  (\ref{RDM-block-structure})
leads to  
\begin{equation}
\label{p(q)-as-Z1}
    \mathcal{Z}_1(q) = 
 \textrm{Tr} \big( p(q)\,\rho_A(q) \big)
 = p(q)\,.
\end{equation} 
It is worth introducing 
the symmetry resolved R\'enyi entropies as follows
\begin{equation}
\label{sym-res-renyi-def}
    S_n(q) \equiv \,
    \frac{1}{1-n} \, \log\!
    \big[\textrm{Tr} \,\rho_A(q)^n\big]
\end{equation}
that yield the symmetry resolved entanglement entropy 
(\ref{sym-res-EE-def}) 
through the usual replica limit, namely
$S_n(q) \to S(q)$ as $n \to 1$.
From (\ref{entropies-definitions-sec2})
and (\ref{moments-RDM-sum-q})-(\ref{sym-res-partition-function}), 
one finds that 
\be
\label{renyi-num-conf-dec}
S_A^{(n)}
=
%\underbrace{
\frac{1}{1-n}
\log\!\left[
\sum_q
\frac{p(q)^n}{\sum_{\tilde{q}}p(\tilde{q})^n}\;
\textrm{e}^{(1-n)S_n(q)}
\right]
%}_{S_{\rm conf}^{(n)}}
+
%\underbrace{
\frac{1}{1-n}
\log\!\left(\sum_q p(q)^n\right) .
%}_{S_{\rm num}^{(n)}}
\ee
The last term of the r.h.s. of this expression 
can be naturally identified as $S_{\textrm{\tiny num}}^{(n)}$,
i.e. the R\'enyi entropies associated with the probabilities $p(q)$,
while the first term in the r.h.s. 
cannot be written as a sum over $q$,
like $S_{\textrm{\tiny conf}}$
in (\ref{Sconf-Snum-definition}).
However, in the replica limit $n\to 1$,
these two terms provide 
$S_{\textrm{\tiny conf}}$ and $S_{\textrm{\tiny num}}$
respectively (see (\ref{Sconf-Snum-definition})), 
as expected.

By using (\ref{sym-res-partition-function}) and (\ref{p(q)-as-Z1}), 
the moments of $\rho_A(q)$ can be written as follows
 \begin{equation}
 \label{moments-rhoAq-Zn}
\textrm{Tr} \big[\rho_A(q)^n \big] = 
\frac{\mathcal{Z}_n(q)}{\mathcal{Z}_1(q)^n}
 \end{equation}
which leads us to express 
the symmetry resolved R\'enyi entropies (\ref{sym-res-renyi-def}) and the symmetry resolved entanglement entropy
(\ref{sym-res-EE-def}) 
respectively as 
 \begin{equation}
 \label{sym-res-renyi-Zn}
 S_n(q) = 
 \frac{1}{1-n} \, \log\!
    \left(
    \frac{\mathcal{Z}_n(q)}{\mathcal{Z}_1(q)^n}
    \right)
\;\;\;\;\qquad\;\;\;\;
S(q) = \log\!\big[\mathcal{Z}_1(q)\big]
-
\frac{1}{\mathcal{Z}_1(q)}\,
\big( \partial_n \mathcal{Z}_n(q)\big)\big|_{n=1}
 \end{equation}
where the second expression has been obtained by 
expanding the first one as $n \to 1$.

A crucial role in our analysis is played by the charged moments
\cite{Belin:2013uta,Goldstein:2017bua, Xavier:2018kqb}
\begin{equation}
	\label{charged-moments-def}
    Z_n(\alpha) \equiv 
    \textrm{Tr} \big( 
    \rho_A^n \, \textrm{e}^{\textrm{i} \alpha Q_A} 
    \big)
    \;\;\;\;\;\;\qquad \;\;\;\;\;\;
    -\pi < \alpha \leqslant \pi
\end{equation}
which are parameterised by $\alpha$ and 
provide the moments of $\rho_A$ 
in (\ref{moments-RDM-sum-q}) 
when $\alpha=0$.
An important observation \cite{Goldstein:2017bua, Xavier:2018kqb} is that (\ref{sym-res-partition-function}) and (\ref{charged-moments-def}) are related through the Fourier transform
\begin{equation}
	\label{charged-moments-fouries-transf}
    \mathcal{Z}_n(q) 
    =
    \frac{1}{2\pi} \int_{-\pi}^\pi Z_n(\alpha) \, 
    \textrm{e}^{- \textrm{i}q\alpha}\, \textrm{d}\alpha \,.
\end{equation}

In the tight binding model, that is a one-dimensional lattice model of free fermions, the charged moments (\ref{charged-moments-def}) have been expressed in terms of the eigenvalues of the correlation matrix restricted to the subsystem \cite{Goldstein:2017bua}. 
In the free fermionic field theory model that we are investigating,
we employ a slightly extended version of this result.
In particular, 
for the setup described in Sec.\,\ref{sec-model} and Sec.\,\ref{subsec-entropies-interval}, 
we compute the charged moments (\ref{charged-moments-def}) 
through the eigenvalues $\gamma_j$ of the sine kernel 
in (\ref{gamma-from-PSWF}) as follows 
\be
	\label{Zn-alpha-fermions}
	Z_{n}(\alpha)    = \prod_{j=0}^{+\infty}
    \big[\,
    \gamma_{j}^{n}\, \textrm{e}^{\mathrm{i}\alpha}
    +(1-\gamma_{j})^{n}\,
    \big]\,.
\ee
It is worth considering the logarithm of these charged moments, 
namely
\be 
\label{log-Zn-alpha}
        G_{n}(\alpha) 
        \equiv
        \log Z_{n}(\alpha)  = 
        \sum_{j=0}^{\infty}
        g_{n}( \alpha;\gamma_j)
\ee
where $-\pi<\alpha<\pi$ and we have introduced
        \be
        \label{gn-alpha-gamma-def}
                g_{n} ( \alpha; x)  = 
        \log \!
        \big[x^{n}\,\mathrm{e}^{\mathrm{i}\alpha}+(1-x)^{n}\big]\,.
        \ee
The branch of $G_n(\alpha)$ is fixed by continuous continuation from $\alpha=0$, equivalently by the series in
\eqref{log-Zn-alpha}; it need not coincide with the principal logarithm of $Z_n(\alpha)$. 

From (\ref{log-Zn-alpha}),
combined with (\ref{entropies-definitions-sec2}), 
(\ref{moments-RDM-sum-q}) and (\ref{charged-moments-def}),
one observes that $G_1(0)=0$ and 
\be
\label{SA-n-from-G(0)}
S_A^{(n)} 
= \frac{1}{1-n}\,
\log \! \Bigg( \sum_q \mathcal{Z}_n(q) \Bigg)
= \,
\frac{G_n(0)}{1-n} \;.
\ee

By employing the asymptotic behaviour of the eigenvalues $\gamma_j$ as $j \to +\infty$, which vanish with a super-exponential decay rate 
\cite{Bonami2021,Widom1994,Rokhlin-book},
in Appendix\;\ref{app_finiteness} we prove that 
the series in (\ref{log-Zn-alpha}) is convergent.
Hence, $G_{n}(\alpha)$ in (\ref{log-Zn-alpha}) is a well defined 
function of $\eta$.

In \cite{Mintchev:2022xqh}, 
the steps relating (\ref{entropies-series-gamma}) and (\ref{renyi-det-tau}) have been adapted to study the Schatten norm of the sine kernel.
By applying this procedure to 
$G_{n}(\alpha)$ in (\ref{log-Zn-alpha}), we find that
\bea
\label{Gn-det-tau}
G_n (\alpha) 
&=&
\lim_{\epsilon, \delta \to 0}\,
\sum_{j=0}^{+\infty} 
\,\frac{1}{2\pi \textrm{i}} 
\oint_{\mathfrak{C}}
\frac{ g_{n} ( \alpha; z) }{z - \gamma_j}\, \textrm{d}z
\\
\rule{0pt}{.7cm}
&=&
\lim_{\epsilon, \delta \to 0}\,
\sum_{j=0}^{+\infty} 
\, \frac{1}{2\pi \textrm{i}} 
\oint_{\mathfrak{C}}
g_{n} ( \alpha; z)
\left\{ \,
\frac{1}{z} + \partial_z  \log(1 - \gamma_j / z) 
\right\}
\textrm{d}z
\\
\rule{0pt}{.7cm}
\label{complex-integral-sum}
&=&
\lim_{\epsilon, \delta \to 0}\,
\sum_{j=0}^{+\infty} 
\,\frac{1}{2\pi \textrm{i}} 
\oint_{\mathfrak{C}}
g_{n} ( \alpha; z) \; \partial_z \log(1 - \gamma_j / z) \, \textrm{d}z
\eea
where $\mathfrak{C}$ is the closed path in the complex plane 
described in the text below (\ref{tau-function-sine}),
and $g_{n} ( \alpha; 0) =0 $ has been used to obtain
(\ref{complex-integral-sum}).
From \eqref{complex-integral-sum},
we conclude that (\ref{log-Zn-alpha}) can be written through 
the sine kernel tau function in (\ref{tau-function-sine}) as follows
\be
\label{Gn-tau}
G_{n}(\alpha)
= 
\lim_{\epsilon, \delta \to 0}\,
\frac{1}{2\pi \textrm{i}} 
\oint_{\mathfrak{C}}
g_{n} (\alpha;z) \;
\partial_z  \log( \tau )\, \textrm{d}z \,.
\ee
In the tight binding lattice model, 
the charged moments have been studied 
in this way \cite{Bonsignori:2019naz}.

In our numerical procedure 
the infinite sums and products are  truncated. 
Thus, at a given $\eta \geqslant 0$,
for (\ref{Zn-alpha-fermions}) and (\ref{Z-alpha-as-sum})
we evaluate the following approximate expression 
	\be
	\label{Z-alpha-num}
	\widetilde{Z}_n(\alpha) 
	\equiv 
	\prod_{j = 0}^{j_{\textrm{\tiny max}}} 
    \big[\,\gamma_j^n \, \textrm{e}^{\ri \alpha}  + (1- \gamma_j )^n\,\big]
    \,\equiv
\sum_{k=0}^{k_{\textrm{\tiny max}}} 
b_{n,k}(\boldsymbol{\gamma})\, \textrm{e}^{\textrm{i} \alpha k}
	\ee
where $k_{\textrm{\tiny max}} = j_{\textrm{\tiny max}} + 1$
and the coefficients $b_{n,k}(\boldsymbol{\gamma})$
contain the eigenvalues $\gamma_j$
with $0 \leqslant j \leqslant j_{\textrm{\tiny max}}$.
These coefficients are discussed in Sec.\,\ref{sec_spectra}
(see (\ref{b-n-k-def}) and (\ref{R_def})).
The numerical evaluation of the eigenvalues (\ref{gamma-from-PSWF}) has been performed as in \cite{Mintchev:2022xqh}, 
by employing a code provided to us 
by Vladimir Rokhlin.
Plugging (\ref{Z-alpha-num}) into 
(\ref{charged-moments-fouries-transf})
and using the fact that $q$ is an integer, 
for (\ref{sym-res-partition-function})
we obtain the following approximate expression 
\begin{equation}
\label{Fourier-numerical}
\widetilde{\mathcal{Z}}_n(q) 
\equiv 
\frac{1}{2\pi} \int_{-\pi}^\pi 
    \widetilde{Z}_n(\alpha) \, 
    \textrm{e}^{- \textrm{i}q\alpha}\, \textrm{d}\alpha
    \,=\,
    b_{n,q}(\boldsymbol{\gamma})
    =
    \frac{1}{q!}\;
    \partial_y^q \big[ \widetilde{Z}_n(-\textrm{i} \log y) \big] \Big|_{y=0}
    \;\;\qquad\;\;
    y \equiv \textrm{e}^{\textrm{i}\alpha}
\end{equation}
where in the last step we used the fact that (\ref{Z-alpha-num}) 
is a polynomial in $y$ of degree $k_{\textrm{\tiny max}}$.
The approximate expression (\ref{Fourier-numerical}) 
for $\mathcal{Z}_n(q)$ leads to the corresponding 
approximate expressions for $p(q)$, $S_n(q)$ and $S(q)$
(see (\ref{p(q)-as-Z1}) and (\ref{sym-res-renyi-Zn})).
 These approximate results are very close to the exact ones if the value of $j_{\textrm{\tiny max}}$ in (\ref{Z-alpha-num}) is large enough.  
The numerical data points reported in the figures of this manuscript have been obtained for large enough values of  $j_{\textrm{\tiny max}}$,
such that the corresponding functions of $\eta$ 
found numerically remain stable under an increase
of $j_{\textrm{\tiny max}}$;
hence they can be considered as exact results 
in the domain of $\eta$ where they have been shown. 

        In the remaining part of this section,  we
        report the main results of our numerical analysis. 
        They are also compared with analytic expressions 
        discussed in Sec.\,\ref{sec_small_eta} 
        and Sec.\,\ref{sec-large-eta-expansions},
        that are obtained by truncating the series expansions 
        corresponding to some relevant limiting regimes.

\begin{figure}[t!]
\vspace{-.3cm}
    \begin{minipage}{0.99\textwidth}
		\vspace{-.5cm}
        \hspace{-1.33cm}
		\includegraphics[width=1.0832\textwidth,clip, trim=20pt 0pt 20pt 0pt]{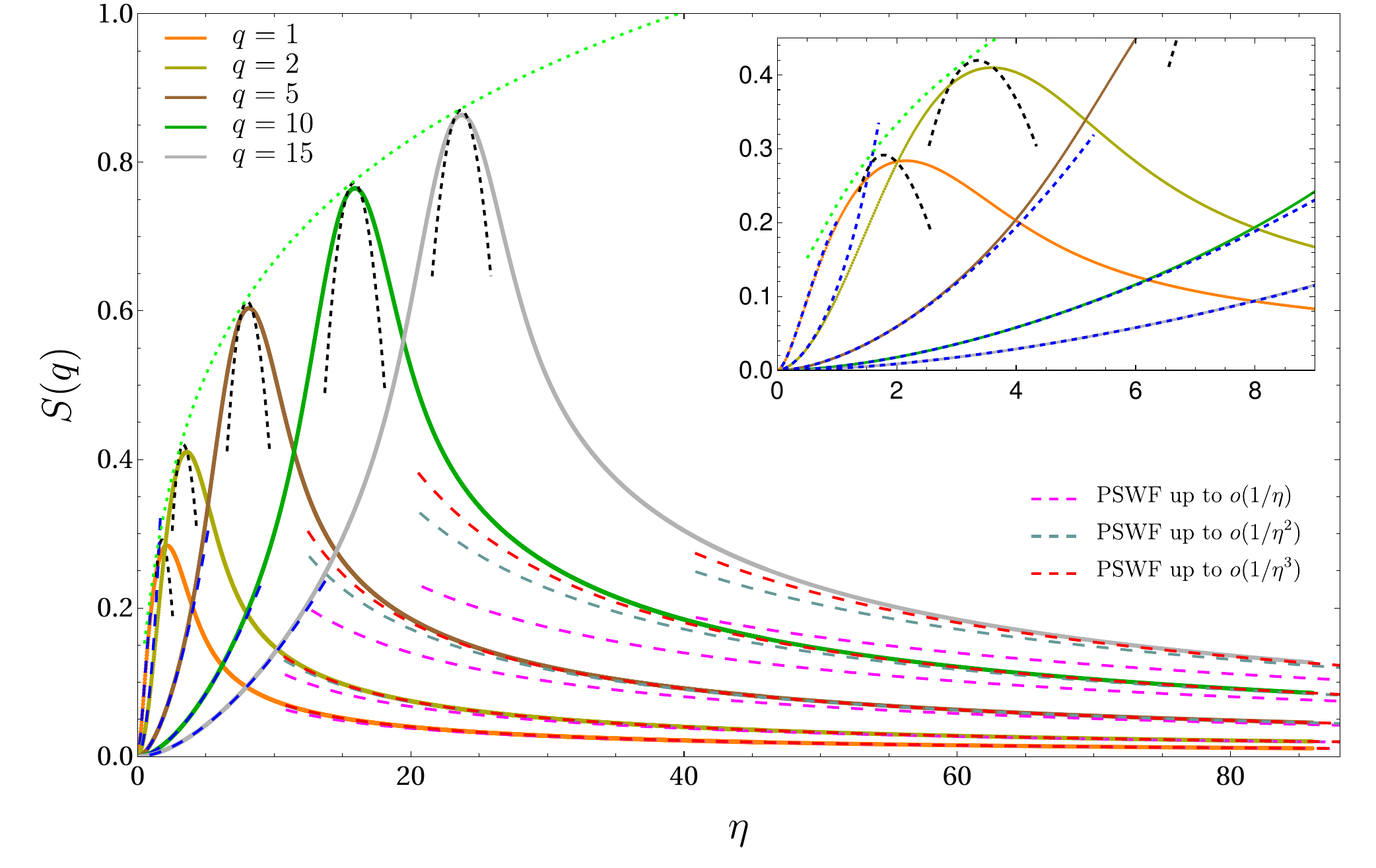}
	\end{minipage}
	\vspace{.8cm}\\ 
	\begin{minipage}{0.99\textwidth}
		\vspace{-.6cm}
        \hspace{-1.2cm}
		\includegraphics[width=1.08\linewidth]{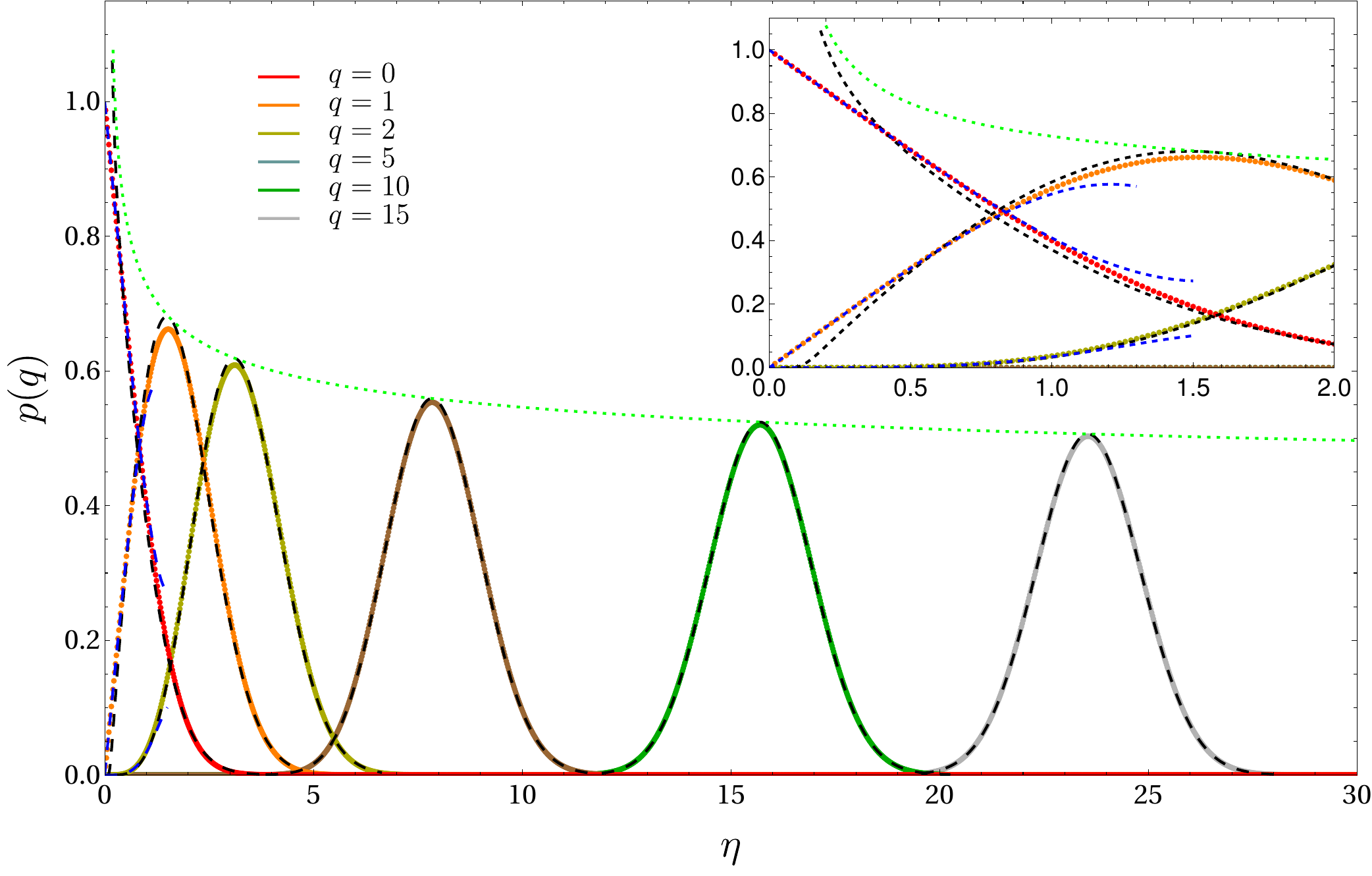}
	\end{minipage}
    \caption{
    Symmetry resolved entanglement entropy $S(q)$ 
    %from (\ref{sym-res-EE-def}), (\ref{sym-res-renyi-Zn}) 
    % and (\ref{charged-moments-fouries-transf}) 
    (top)
    and probability $p(q)$
    %from (\ref{p(q)-as-Z1}) 
    %and (\ref{charged-moments-fouries-transf}) 
    (bottom)
    as functions of $\eta$, for some values of $q$.
    The dashed curves correspond to analytic expressions obtained in different regimes (see Sec.\,\ref{sec_small_eta} and Sec.\,\ref{sec-large-eta-expansions}). 
    The insets zoom in on the small $\eta$ regime.
    } 
    \label{fig:SqAndPqMerged}
\end{figure}

In the top and bottom panels of Fig.\,\ref{fig:SqAndPqMerged}, 
we show respectively
the symmetry resolved entanglement entropies $S(q)$
(from (\ref{sym-res-EE-def}), (\ref{sym-res-renyi-Zn}) 
    and (\ref{charged-moments-fouries-transf}))
and the probabilities $p(q)$ 
(from (\ref{p(q)-as-Z1}) 
and (\ref{charged-moments-fouries-transf}))
as functions of $\eta$, and for various values of $q$.
The insets zoom in on the domain where $\eta$ takes small values. 
The solid curves correspond to the exact result, 
obtained through the numerical procedure outlined above,
while the dashed curves have been found through the analytic expressions in the regimes of small and large values of $\eta$,
as discussed in Sec.\,\ref{sec_small_eta} and Sec.\,\ref{sec-large-eta-expansions}
respectively. 
We find numerically that 
both $S(q)$ and $p(q)$ at a fixed value of $q>0$
exhibit a single maximum and vanish as $\eta \to \infty$.
For small values of $\eta$, 
the dashed blue lines for  $S(q)$ and $p(q)$
have been found by using 
\eqref{eq:PSWFSq-main} and
\eqref{eq:PSWFprobs1}-\eqref{eq:PSWFprobs3}
respectively. 
As for the analytic approximations obtained 
in the regime of large $\eta$ 
and discussed in Sec.\,\ref{sec-large-eta-expansions}, 
we considered the cases given by 
either fixed or large values of $q$,
in Sec.\,\ref{sec_large_eta_fixed_q} 
and Sec.\,\ref{sec_large_eta_large_q} respectively.

\begin{figure}[t!]
\vspace{-.3cm}
    \begin{minipage}{0.99\textwidth}
		\vspace{-.8cm}
        \hspace{-1.2cm}
		\includegraphics[width=1.08\textwidth]{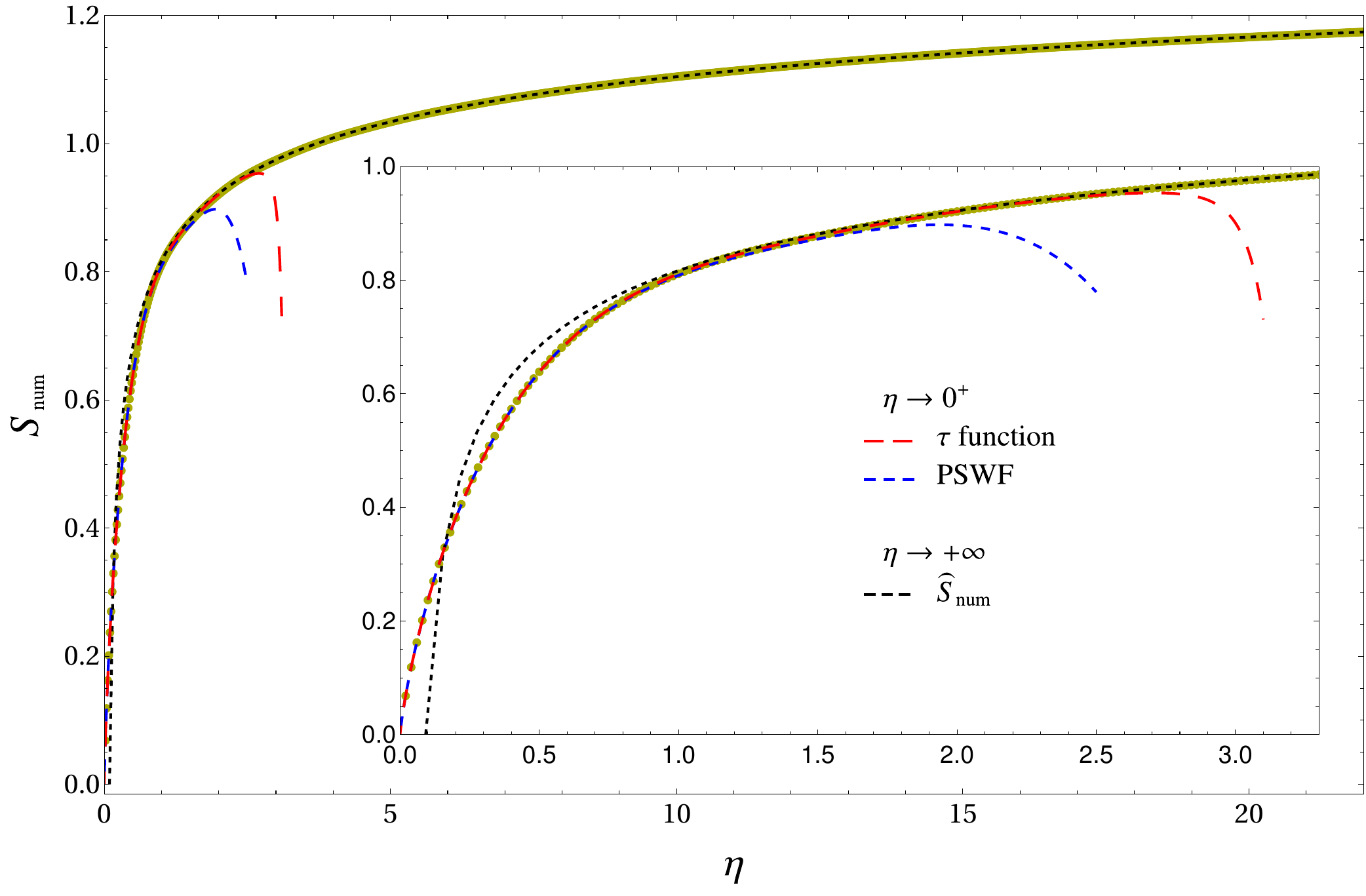}
	\end{minipage}
	\vspace{1cm}\\
	\begin{minipage}{0.99\textwidth}
		\vspace{-.5cm}
        \hspace{-1.2cm}
		\includegraphics[width=1.08\linewidth]{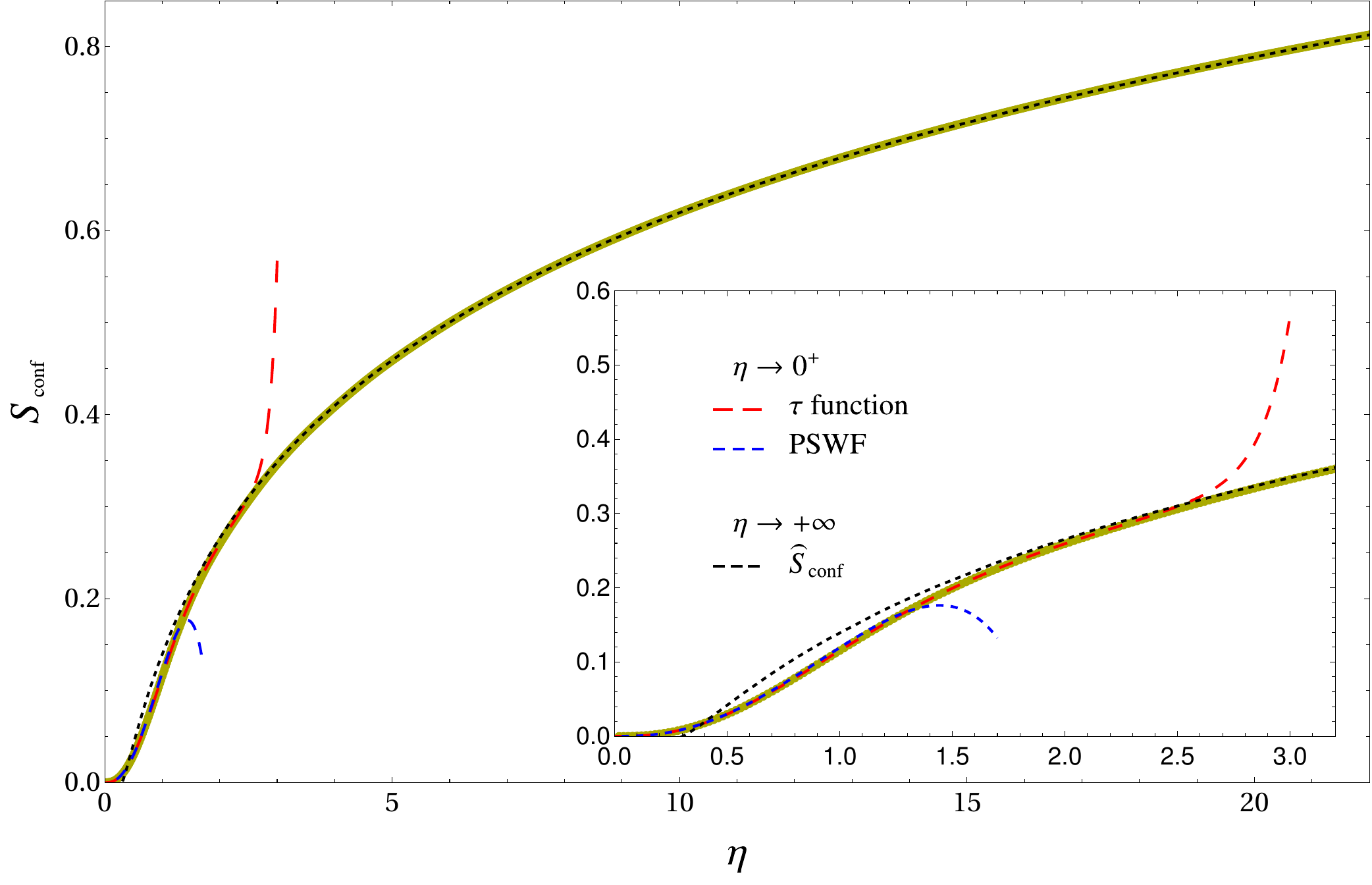}
	\end{minipage}
    \caption{Number entropy (top) and configurational entropy (bottom),
    defined in (\ref{Sconf-Snum-definition}),
    as functions of $\eta$.
    The insets zoom in on the small $\eta$ regime. 
    } 
    \label{fig:NumAndConfEntropiesvsEta}
\end{figure}

\clearpage

For fixed $q$, the red, green and magenta dashed curves in the top panel of Fig.\,\ref{fig:SqAndPqMerged}
are obtained through \eqref{eq:Sq_largeEta}, 
by discarding the $o(1/\eta)$, $o(1/\eta^2)$ and $o(1/\eta^3)$ terms 
respectively.
The black dashed curves in Fig.\,\ref{fig:SqAndPqMerged}
(see Sec.\,\ref{sec_large_eta_large_q}),
correspond to the regime where both $\eta$ and $q$ 
take large values.
They are provided by \eqref{eq:svn-v1} for $S(q)$ 
and by \eqref{prob-parent-app} for $p(q)$,
which have been derived for $\eta \simeq \pi q/2$, 
that give a very good approximation of the position of the peak 
of $S(q)$ and $p(q)$ in this regime. 
In the regime of small $\eta$, 
the approach based on the $\tau$ function 
(discussed in Sec.\,\ref{sec_small_eta})
provides better approximations, 
as shown in Fig.\,\ref{fig:SmallEtaSqAndPqMerged}.
However, these curves are not displayed in 
Fig.\,\ref{fig:SqAndPqMerged} because they are available 
only for $q\leqslant 4$.

In the top and bottom panels 
of Fig.\,\ref{fig:NumAndConfEntropiesvsEta}, 
we report our results for 
the number entropy $S_{\textrm{\tiny num}} $
and the configurational entropy $S_{\textrm{\tiny conf}}$
respectively (see (\ref{Sconf-Snum-definition})),
as functions of $\eta$.
Our results suggest that both these quantities 
are monotonically increasing functions of $\eta$.
In particular, 
let us conjecture that, for any $\eta > 0$,
we have 
\be
\label{monotonicity-conj-S-num}
S'_{\textrm{\tiny num}} > 0
\;\;\;\;\qquad\;\;\;\;
S''_{\textrm{\tiny num}} < 0
\ee
and also 
\be
\label{monotonicity-conj-S-conf}
S'_{\textrm{\tiny conf}} \geqslant 0
%\;\;\;\;\qquad\;\;\;\;
% S''_{\textrm{\tiny conf}} \leqslant 0
\ee
where the equality occurs only for $\eta = 0$,
as suggested by the top and bottom panels of 
Fig.\,\ref{fig:NumAndConfEntropiesvsEta}, respectively. 
Also the entanglement entropy $S_A$ displays this
monotonicity, that has been proved 
in \cite{Mintchev:2022xqh}
by employing its concavity.
Recall that the dimensionless parameter $\eta$ 
is proportional to the area of a 
specific rectangular domain in the phase space 
parameterised by the position and the momentum,
as discussed in the text below (\ref{eta-def}).
This rectangular region 
has been called limited phase space \cite{Mintchev:2022xqh},
in analogy with the terminology adopted 
for the time-frequency limiting processes
explored in the seminal papers 
\cite{Slepian-part-1,Slepian-part-2,Slepian-part-3,Slepian-part-4,Slepian-83}, 
and its area quantifies the number of degrees of freedom in the subsystem. 
Further comments about the monotonicity of $S_{\textrm{\tiny num}}$ 
are reported in Appendix\;\ref{app-monotonicity}.
In Fig.\,\ref{fig:NumAndConfEntropiesvsEta}, 
the dashed lines correspond to the analytic expressions 
found in the asymptotic regimes of small and large values of $\eta$.
In the regime of small $\eta$, 
the dashed red and dashed blue lines 
are obtained  through the tau function approach (see the discussion about \eqref{eq:SmallEtaTau})
and the PSWF approach (see \eqref{eq:smallEta_Snum}-\eqref{eq:smallEta_Sconf})
respectively.
In the regime of large values of $\eta$, 
the asymptotic behaviour of 
$S_{\text{\tiny num}}$ and $S_{\text{\tiny conf}}$
is nicely described by 
\eqref{large_eta_large_q_Snum} 
and \eqref{large_era_large_q_Sconf} respectively,
that provide the dashed black lines.
The solid curves in Fig.\,\ref{fig:NumAndConfEntropiesvsEta},
which correspond to the exact results, 
are based on $q \leqslant 19$.
Higher values of $q$ are needed to plot these curves beyond the range of $\eta$ displayed in the figure. 

Notice  that
$S_{\text{\tiny num}} > S_{\text{\tiny conf}}$ for small $\eta$, 
while $S_{\text{\tiny num}} < S_{\text{\tiny conf}}$ 
in the large $\eta$ regime.
Hence, assuming the conjectures in 
(\ref{monotonicity-conj-S-num}) 
and (\ref{monotonicity-conj-S-conf}), 
these two curves intersect at least once. 
A very good approximation of the value of $\eta$ 
where this intersection occurs 
is obtained in Sec.\,\ref{sec_large_eta_large_q}
(see (\ref{eta-critical-symm})), by employing the approximations provided by the 
dashed black lines in Fig.\,\ref{fig:NumAndConfEntropiesvsEta}.

\begin{figure}[t!]
\vspace{-.5cm}
    \begin{minipage}{0.99\textwidth}
		\vspace{-.5cm}
        \hspace{-1.5cm}
		\includegraphics[width=1.13\textwidth]{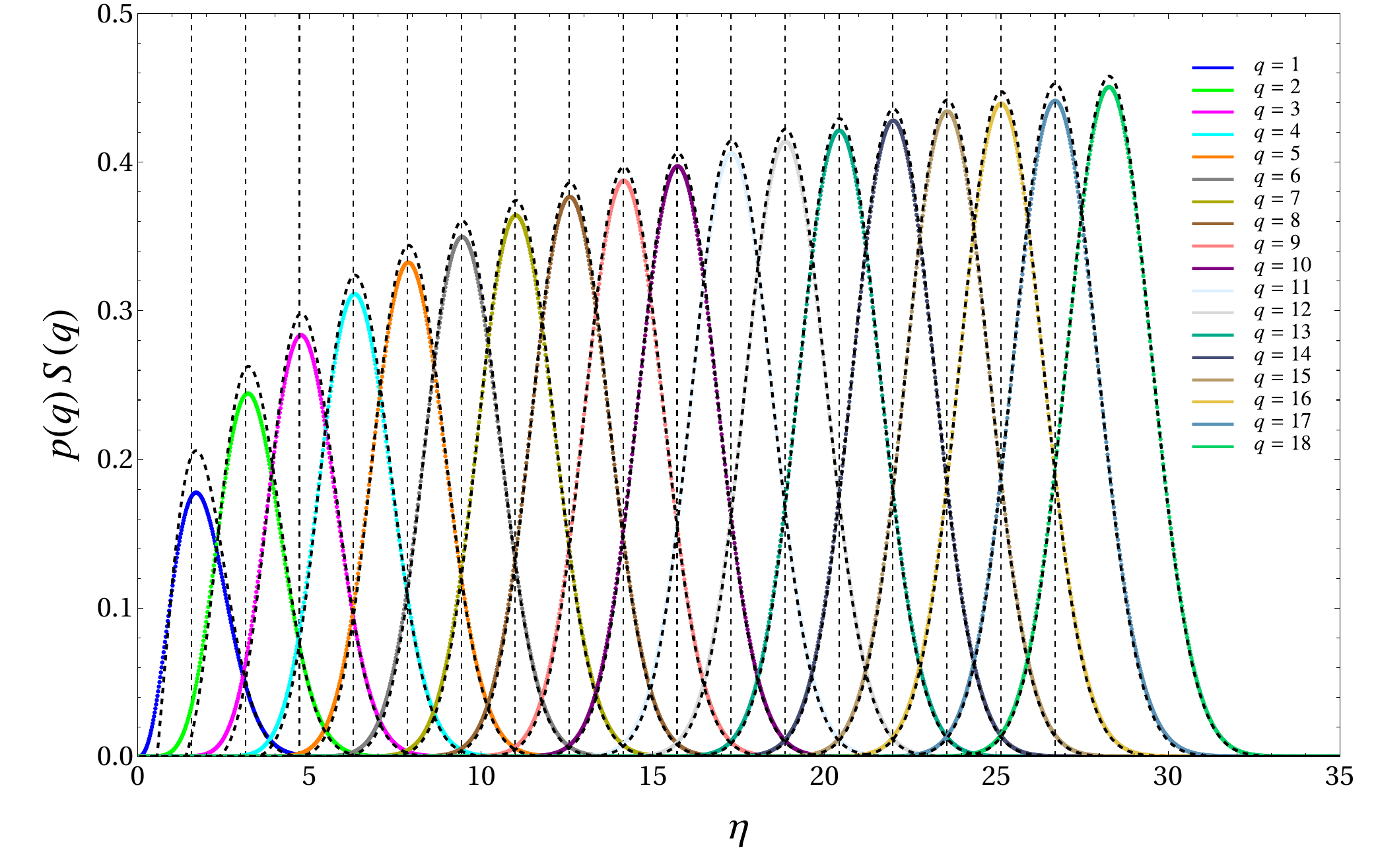}
	\end{minipage}
	\vspace{.8cm}\\ 
	\begin{minipage}{0.99\textwidth}
		\vspace{-.5cm}
        \hspace{-1.5cm}
		\includegraphics[width=1.13\linewidth]{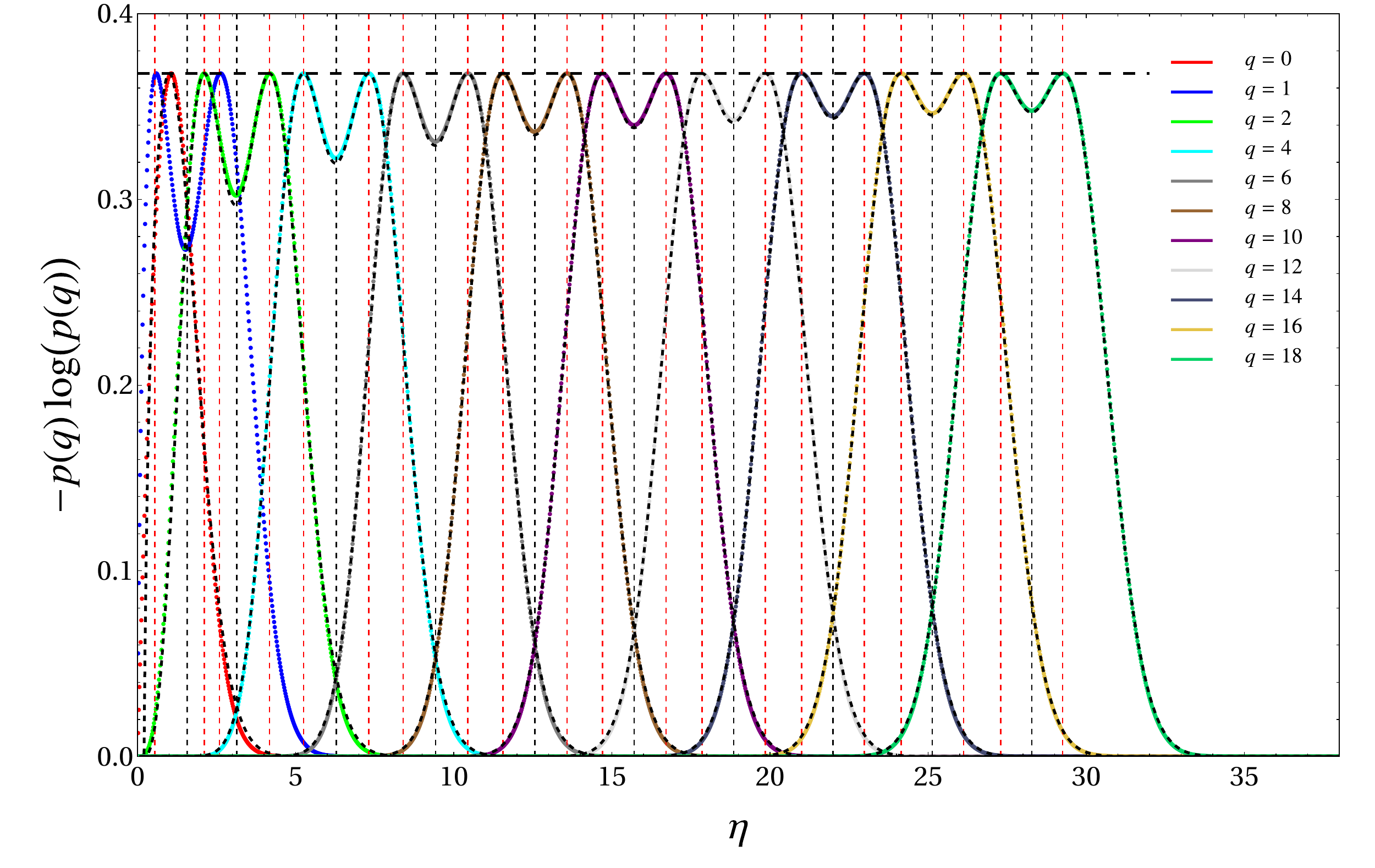}
	\end{minipage}
    \vspace{-.1cm}
    \caption{
    The two terms in the decomposition of the entanglement entropy
    given by \eqref{dec-SA-as-sum-q} and \eqref{tilde-Sq-def},
    as functions of $\eta$.
    In the bottom panel, the horizontal dashed line corresponds to $1/\textrm{e}$.
    }
    \label{fig:SqpqAndpqLogpqvsEta}
\end{figure}

In the top and bottom panels 
of Fig.\,\ref{fig:SqpqAndpqLogpqvsEta} we show 
respectively
the quantities $p(q)\,S(q)$ and $-\,p(q)\log \!\big(p(q) \big)$
as functions of $\eta$. 
These quantities occur 
in the decomposition of the entanglement entropy
given by \eqref{dec-SA-as-sum-q} and \eqref{tilde-Sq-def}.
    The dashed black lines have been found by employing 
    the analytic expressions
    \eqref{eq:svn-v1} and \eqref{prob-parent-app},
    obtained in the regime of large $\eta$ and large $q$, 
    as discussed in Sec.\,\ref{sec_large_eta_large_q}.

\clearpage

\begin{figure}[t!]
    \vspace{-.5cm}
    \hspace{-1.6cm}
    \includegraphics[width=1.13\textwidth]{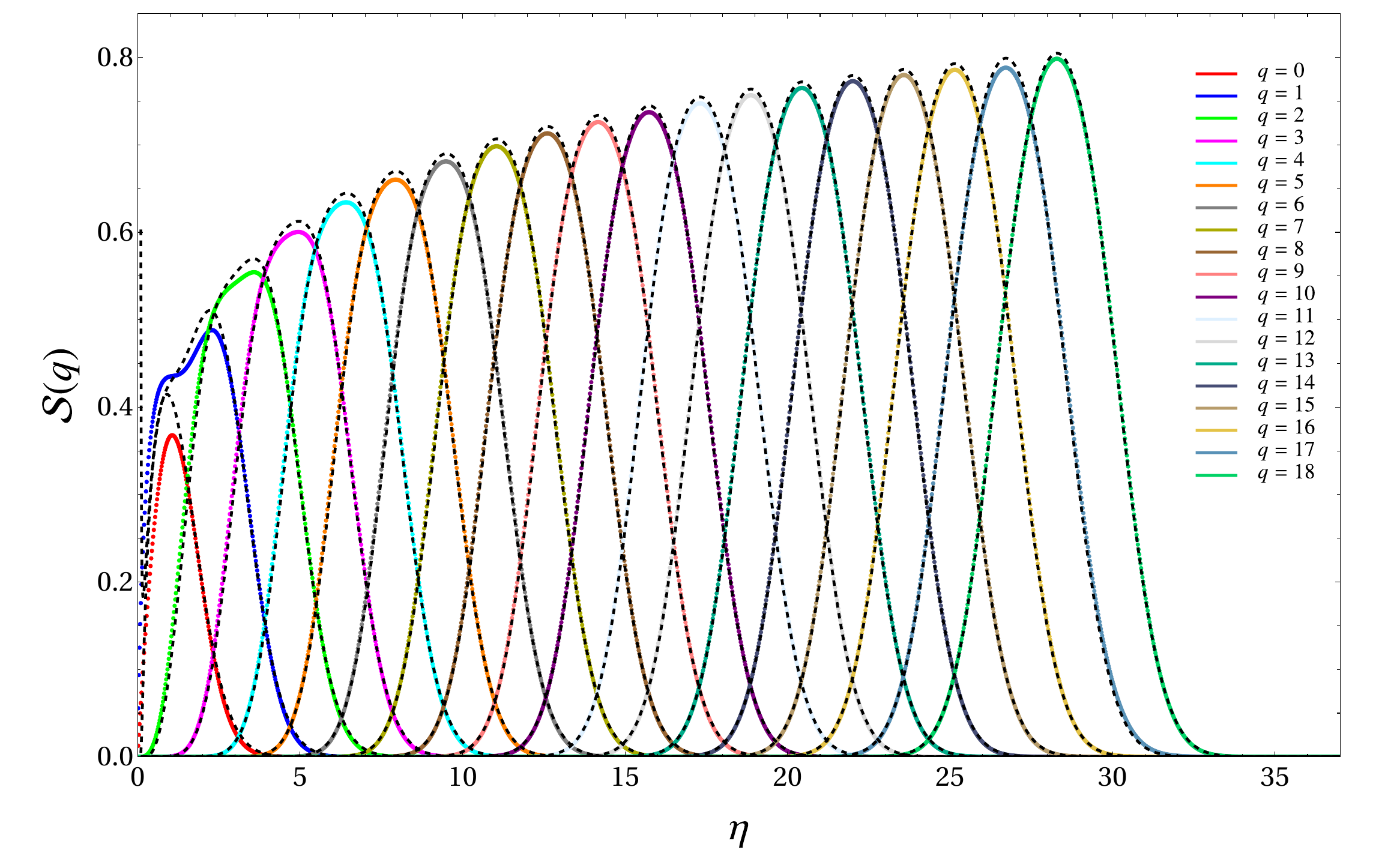}
    \vspace{-.8cm}
    \caption{
    The quantity $\mathcal{S}(q)$ in (\ref{tilde-Sq-def})
    as a function of $\eta$, 
    for various values of $q$, obtained by summing the corresponding curves in the two panels of Fig.\,\ref{fig:SqpqAndpqLogpqvsEta}.
    }
    \label{fig:StildevsEta}
\end{figure}

    The dashed black vertical lines in both panels 
    correspond to $\eta = \pi q/2$,
    that provides a good approximation 
    for the position of the maximum of $S(q)\,p(q)$
    and for the local minimum of $-\,p(q)\log \!\big(p(q) \big)$.
    In the bottom panel, 
    the dashed red vertical lines denote the approximation 
    $\eta = \eta_{\textrm{\tiny max},\pm}$
    for the positions of the maxima,
    given in (\ref{eq:peaks_localmaxima_plogp}),
    while the dashed black horizontal line 
    corresponds to $1/\textrm{e}$, which is 
    the maximum value 
    taken by $-\,p(q)\log \!\big(p(q) \big)$.
    In Fig.\,\ref{fig:StildevsEta} the quantity $\mathcal{S}(q)$, 
    defined in \eqref{tilde-Sq-def}, is shown as a function of $\eta$,
    for various values of $q$. 
    These curves have been obtained by summing the corresponding ones
    in Fig.\,\ref{fig:SqpqAndpqLogpqvsEta} and, consistently, 
    the dashed black curves have been obtained through 
    \eqref{eq:svn-v1}, \eqref{prob-parent-app} and \eqref{tilde-Sq-def}.
    Notice that 
    the tooth-shape for $-\,p(q)\log \!\big(p(q) \big)$
    in the bottom panel of Fig.\,\ref{fig:SqpqAndpqLogpqvsEta}
    is absent for $\mathcal{S}(q)$
    in Fig.\,\ref{fig:StildevsEta}.

\begin{figure}[t!]
 \vspace{-.5cm}
\hspace{-.65cm}
  \begin{subfigure}{.52\textwidth}
  \centering
    \includegraphics[width=\linewidth]{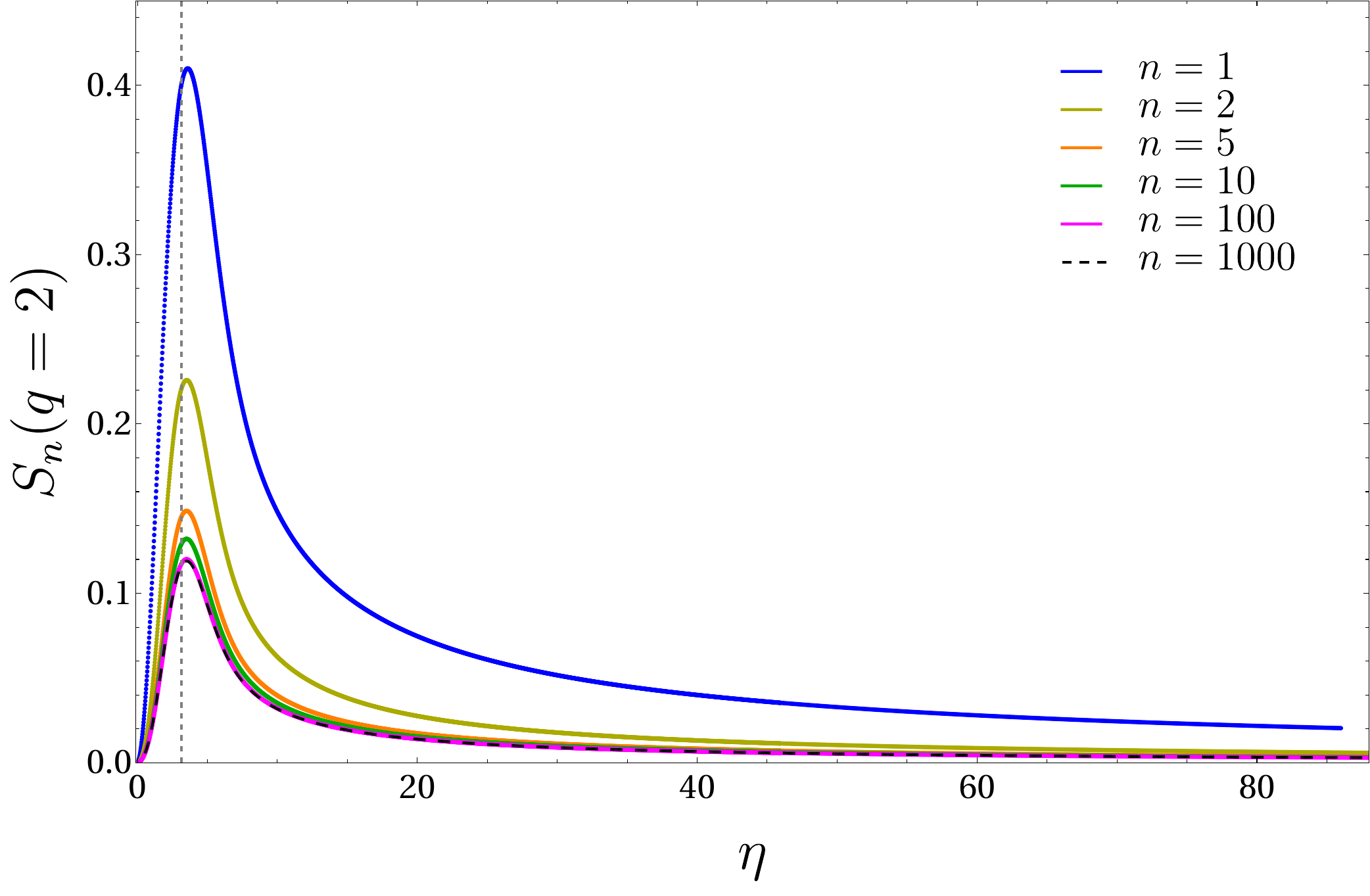}
  \end{subfigure}%
  \hspace{1.6mm}
  \begin{subfigure}{.52\textwidth}
  \centering
    \includegraphics[width=\linewidth]{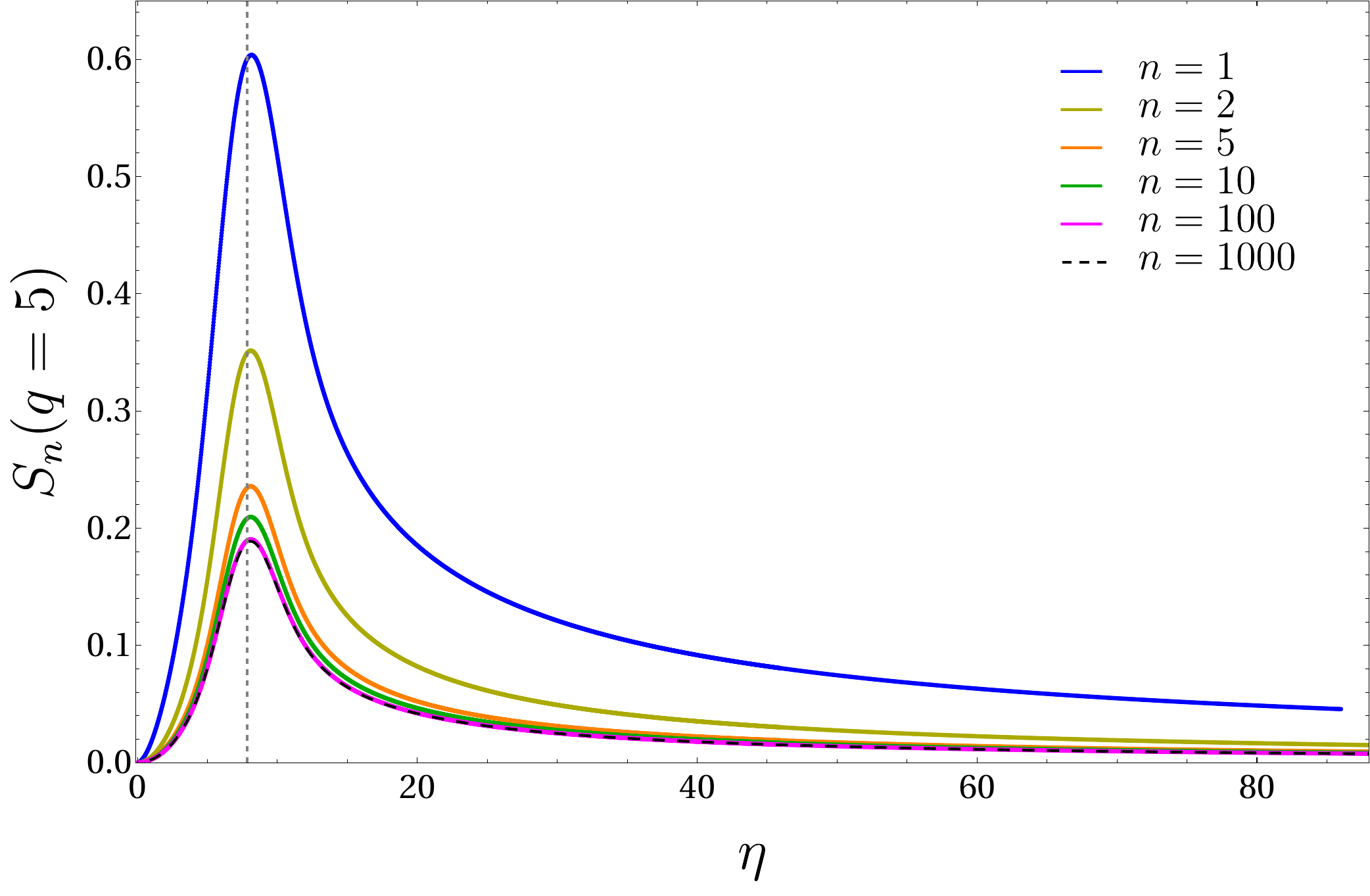}
  \end{subfigure}
  \\
\vspace{-.1cm}
\hspace{-.75cm}
  \begin{subfigure}{.52\textwidth}
  \centering
    \includegraphics[width=\linewidth]{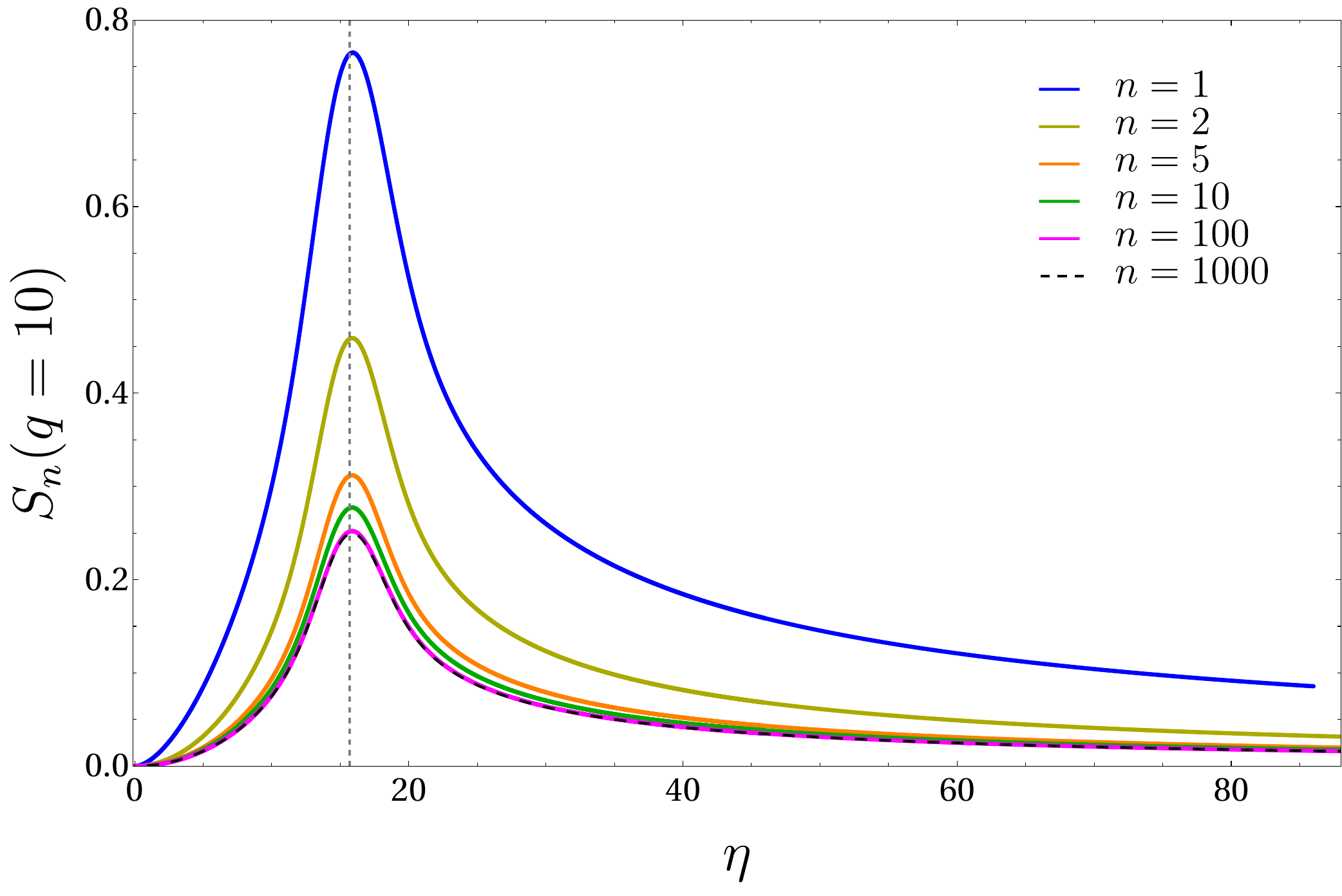}
  \end{subfigure}
  \hspace{1mm}
  \begin{subfigure}{.52\textwidth}
  \centering
    \includegraphics[width=\linewidth]{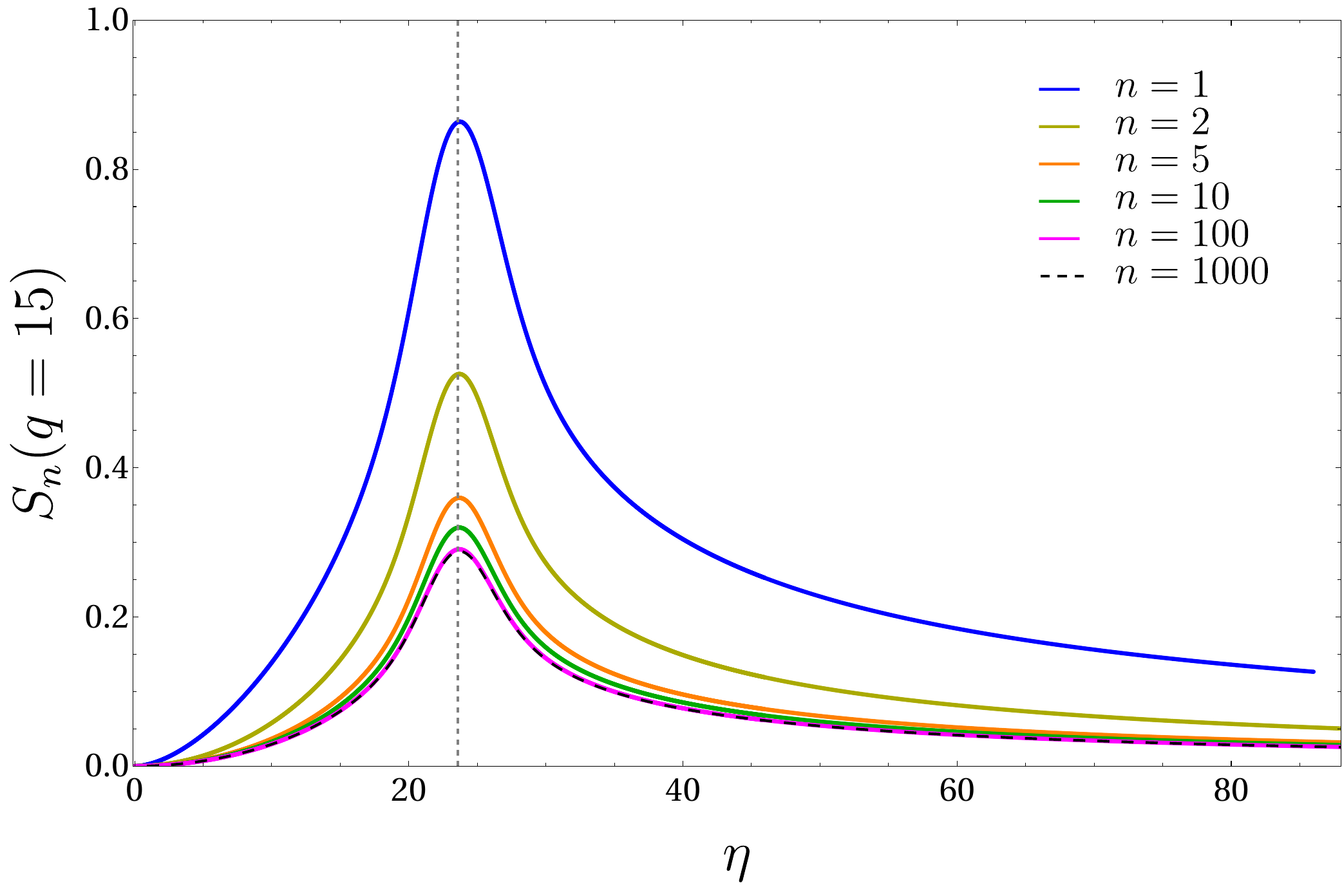}
  \end{subfigure}
  \caption{
  Symmetry resolved Rényi entropies
  \eqref{sym-res-renyi-def} as functions of $\eta$, 
  for $q \in \{2,5,10,15\}$ (top left, top right, 
  bottom left and bottom right, respectively)
  and various values of $n$.
  \\
  \phantom{xxx}
  }
\label{fig:Sn-various-q}
\end{figure}

\begin{figure}[t!]
\hspace{-.62cm}
\vspace{-.1cm}
  \begin{subfigure}{.52\textwidth}
  \centering
    \includegraphics[width=\linewidth]{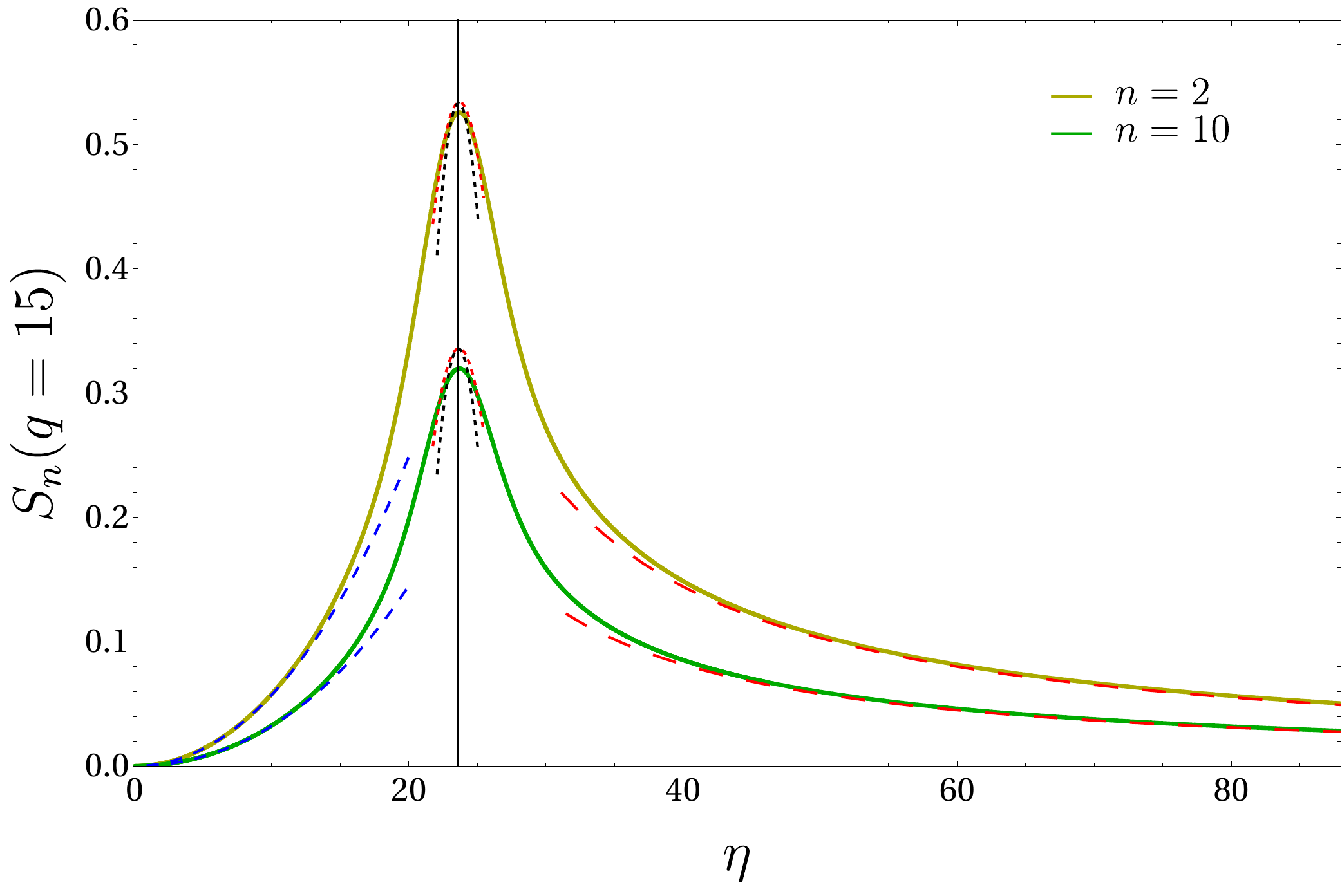}
  \end{subfigure}%
  \hspace{1.5mm}
  \begin{subfigure}{.52\textwidth}
  \centering
    \includegraphics[width=\linewidth]{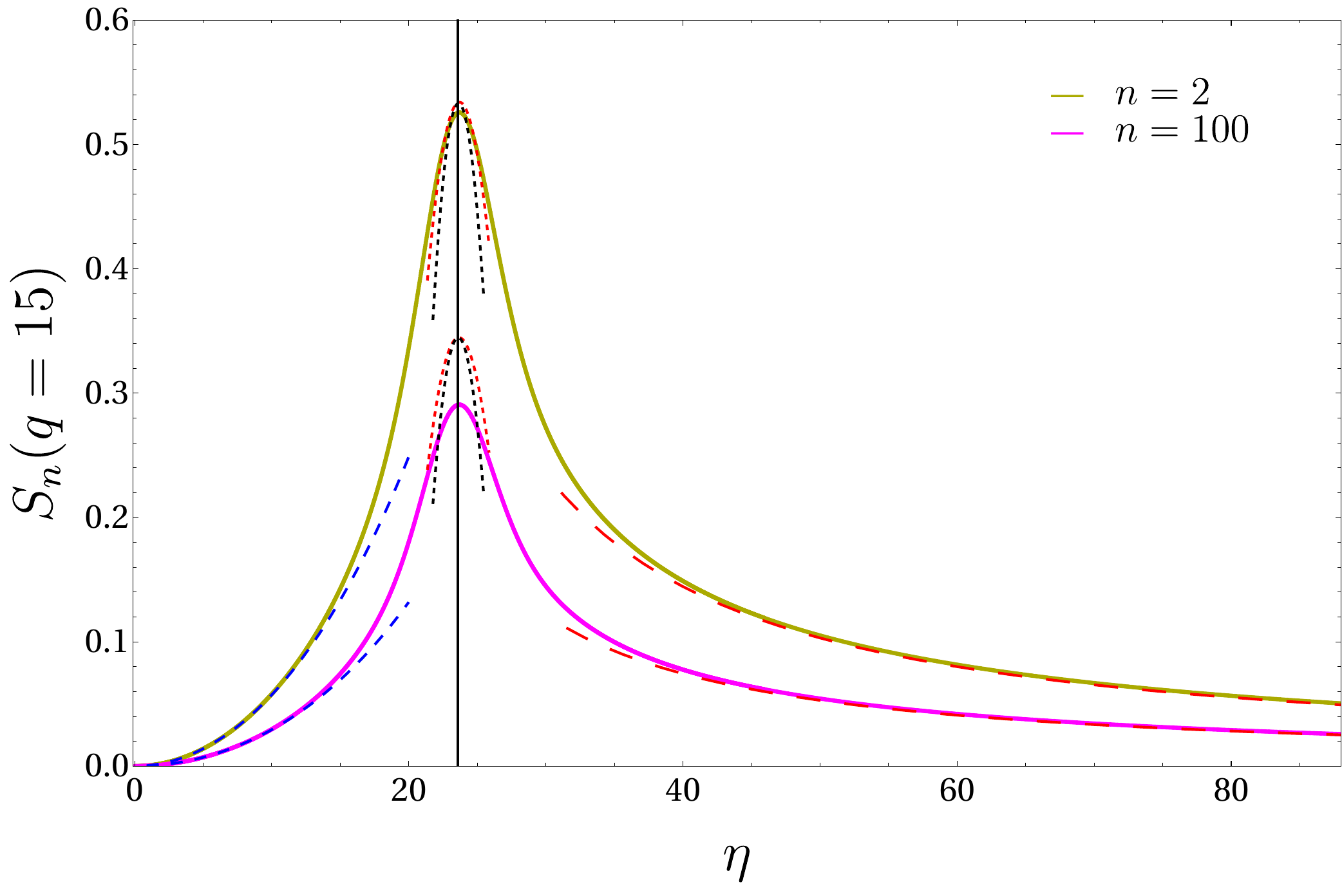}
  \end{subfigure}
  \caption{
Symmetry resolved Rényi entropies for $q=15$ 
and some values of $n$,
with the corresponding analytic approximations 
in some limiting regimes, found in 
Sec.\,\ref{sec_small_eta}.
and Sec.\,\ref{sec-large-eta-expansions}.
  }
\label{fig:Sn-q-fixed}
\end{figure}

In Fig.\,\ref{fig:Sn-various-q} and Fig.\,\ref{fig:Sn-q-fixed}
we show some results for 
the symmetry resolved Rényi entropies $S_n(q)$, 
defined in \eqref{sym-res-renyi-def}, 
as functions of $\eta$.
The four panels of Fig.\,\ref{fig:Sn-various-q} correspond to
the different values of $q$ given by $q \in \{2,5,10,15\}$, 
while the same values of the R\'enyi index $n$ have been considered in all the panels.
The limit $n \to +\infty$ provides 
the negative logarithm of the largest eigenvalue 
in the entanglement spectrum for a sector at fixed charge,
as discussed in Sec.\,\ref{sec_spectra}
(see (\ref{log-Lambda-max})).
The vertical dashed black line indicates the value $\eta = \pi q/2$,
that nicely approximates the position of the maximum of the curve associated with  a certain $q$.
In Fig.\,\ref{fig:Sn-q-fixed}, 
we show $S_n(q)$ for $q=15$ and $n \in \{2,10,100\}$. 
In the two panels of this figure,
the dashed blue and red curves 
correspond to the analytic expressions in 
\eqref{eq:PSWFSrenyiq-main-full} and \eqref{eq:Largeq-mainAll}
respectively and they nicely describe 
the asymptotic behavior at small and large values of $\eta$
respectively, for all the values of $n$ that we have explored. 
As for the peak of the curve, 
whose position is well captured by the approximate expression 
$\eta = \pi q/2$
(solid black vertical line), 
the analytic expression \eqref{eq:srre1}
gives the black dashed curves in Fig.\,\ref{fig:Sn-q-fixed};
hence this analytic expression
captures the exact curve around the peak 
only for small values of the R\'enyi index.
The dashed red curves correspond to \eqref{eq:srre0-fin},
which does not provide a significant improvement with respect to \eqref{eq:srre1}.

\clearpage
%%%%%%%%%%%%%%%%%%%%%%%%%%%%%%%%%%%%%%%%%%%%%%%%%%%%%%
\section{Symmetry resolved entanglement spectrum}
\label{sec_spectra}
%%%%%%%%%%%%%%%%%%%%%%%%%%%%%%%%%%%%%%%%%%%%%%%%%%%%%%

In this section we study 
the symmetry resolved entanglement spectrum and its gaps.

In the setup that we are exploring, 
the entanglement spectrum
(i.e. the spectrum of the reduced density matrix $\rho_A$)
can be found from the spectrum of the sine kernel,
whose generic element is given by (\ref{gamma-from-PSWF}).
By adapting to this free fermionic field theory model
the corresponding analysis performed in \cite{Peschel:2003rdm}
for the free fermionic lattice models, 
the generic eigenvalue $\Lambda_{\mathsf{N}}$ of $\rho_A$ 
can be written through the eigenvalues of the spectral problem (\ref{spectral-problem-sine}) as 
\bea 
    \label{R_def}
    \Lambda_{\mathsf{N}}
\,=\,
\Bigg(\,
\prod_{j\in\mathsf{N}}\gamma_{j}
\Bigg)
\Bigg(\,
\prod_{m\in\mathsf{N}^{c}}\big(1-\gamma_{m} \big) \,
\Bigg) 
\,=
\prod_{j\in \mathbb{N}_{0}} \!
\gamma_{j}^{n_j}
\big(1 - \gamma_{j} \big)^{1-n_j}
\;\;\qquad\;\;
\mathsf{N}\in\mathscr{P}
\eea
where $\mathsf{N}$ is the generic finite subset 
$\mathsf{N} \subset \mathbb{N}_{0}$
(we recall that $\mathbb{N}_{0} = \mathbb{N} \cup \{0\}$),
$\mathscr{P}$ is the set of all such subsets, including the empty set $\emptyset$
and $\mathsf{N}^{c}\equiv\mathbb{N}_{0} \setminus \mathsf{N}$.
The second equivalent form for $\Lambda_{\mathsf{N}}$ 
in (\ref{R_def}) is characterised by the vector $\boldsymbol{n}$,
whose elements $n_j \in \{0,1\}$
are defined by $n_j =1$ when $j \in \mathsf{N}$;
hence $\boldsymbol{n}$ is 
uniquely  determined  by $\mathsf{N}$.
Since $\gamma_j \in (0,1)$, from (\ref{R_def}) 
it is straightforward to observe that $\Lambda_{\mathsf{N}} \in (0,1)$.

The ratio of two different eigenvalues in the entanglement spectrum, 
corresponding to a generic pair of elements $\mathsf{N}_1$ and $\mathsf{N}_2$ of $\mathscr{P}$ in (\ref{R_def}), reads
\be
\label{ratio-lambda-1-2}
\frac{ \Lambda_{\mathsf{N}_1} }{ \Lambda_{\mathsf{N}_2} }
\,=\,
\frac{ 
\prod_{j\in\mathsf{N}_1 \setminus \mathsf{N}_2}\gamma_{j} 
}{ 
\prod_{j\in\mathsf{N}_2 \setminus \mathsf{N}_1}\gamma_{j}  
}
\;\,
\frac{ 
\prod_{j\in\mathsf{N}_1^{c} \setminus \mathsf{N}_2^{c} }(1- \gamma_{j})
}{ 
\prod_{j\in\mathsf{N}_2^{c} \setminus \mathsf{N}_1^{c} } (1 - \gamma_{j}) 
}
\,=\,
\frac{ 
\prod_{j\in\mathsf{N}_2 \setminus \mathsf{N}_1 }(1 / \gamma_{j} - 1)
}{ 
\prod_{j\in\mathsf{N}_1 \setminus \mathsf{N}_2 } (1 / \gamma_{j} -1) 
}
\;\;\qquad\;\;
\mathsf{N}_1 , \mathsf{N}_2 \in\mathscr{P}
\ee
where the last expression has been obtained by applying 
the identity $M_1^{c} \setminus M_2^{c} = M_2 \setminus M_1$ 
for two generic sets $M_1$ and $M_2$.
Following \cite{Lauchli:2013jga,Cardy:2016fqc,Tonni:2017jom,
DiGiulio:2019lpb,DiGiulio:2019cxv,Surace:2019mft}
(see also 
\cite{Chung:2001zz,Eisler:2009vye,Calabrese:2008iby, Alba:2017bgn} for related results on the entanglement spectrum),
we find it worth introducing 
the entanglement gaps obtained by taking the logarithm of (\ref{ratio-lambda-1-2}), namely
\be
\mathsf{g}_{\mathsf{N}_1, \mathsf{N}_2}
\equiv 
\log(\Lambda_{\mathsf{N}_1})
-
\log(\Lambda_{\mathsf{N}_2})
\ee
and also the generic ratio between two of these gaps, namely
\be
\label{ratio-R-global}
\mathsf{R}_{\mathsf{N}_1, \mathsf{N}_2 ; \mathsf{N}_3, \mathsf{N}_4}
\,\equiv \,
\frac{ \mathsf{g}_{\mathsf{N}_1, \mathsf{N}_2}
}{
\mathsf{g}_{\mathsf{N}_3, \mathsf{N}_4}
} \,.
\ee

It is convenient to reorder the eigenvalues 
\eqref{R_def} in non increasing order;
hence the entanglement spectrum is
$\big\{ \Lambda_{\mathsf{N}}\, ; \mathsf{N}\in\mathscr{P} \big\} = 
\big\{ \lambda_k \, ; k \in \mathbb{N}_0 \big\}
$,
where $\lambda_0 \geqslant \lambda_1 \geqslant\lambda_2 \geqslant \dots$
and therefore we can denote the largest eigenvalue, that determines the  
single-copy entanglement \cite{Peschel2005SingleCopy,Eisert:2005mih,Orus:2005dpa},
as 
$\lambda_{\textrm{\tiny max}} \equiv \lambda_0 $.
We refer the gaps to $\lambda_{\textrm{\tiny max}} $
and the ratios to the first gap whenever 
$\lambda_0 > \lambda_1$ by considering  
\be
\label{ratio-k-global}
\mathsf{R}_k \equiv 
\frac{
\log(\lambda_{\textrm{\tiny max}}) - \log(\lambda_k)
}
{\log(\lambda_{\textrm{\tiny max}}) - \log(\lambda_1)}
\,.
\ee

\begin{figure}[t!]
    \vspace{-.5cm}
    \hspace{-1.2cm}
        \includegraphics[width=1.08\textwidth]{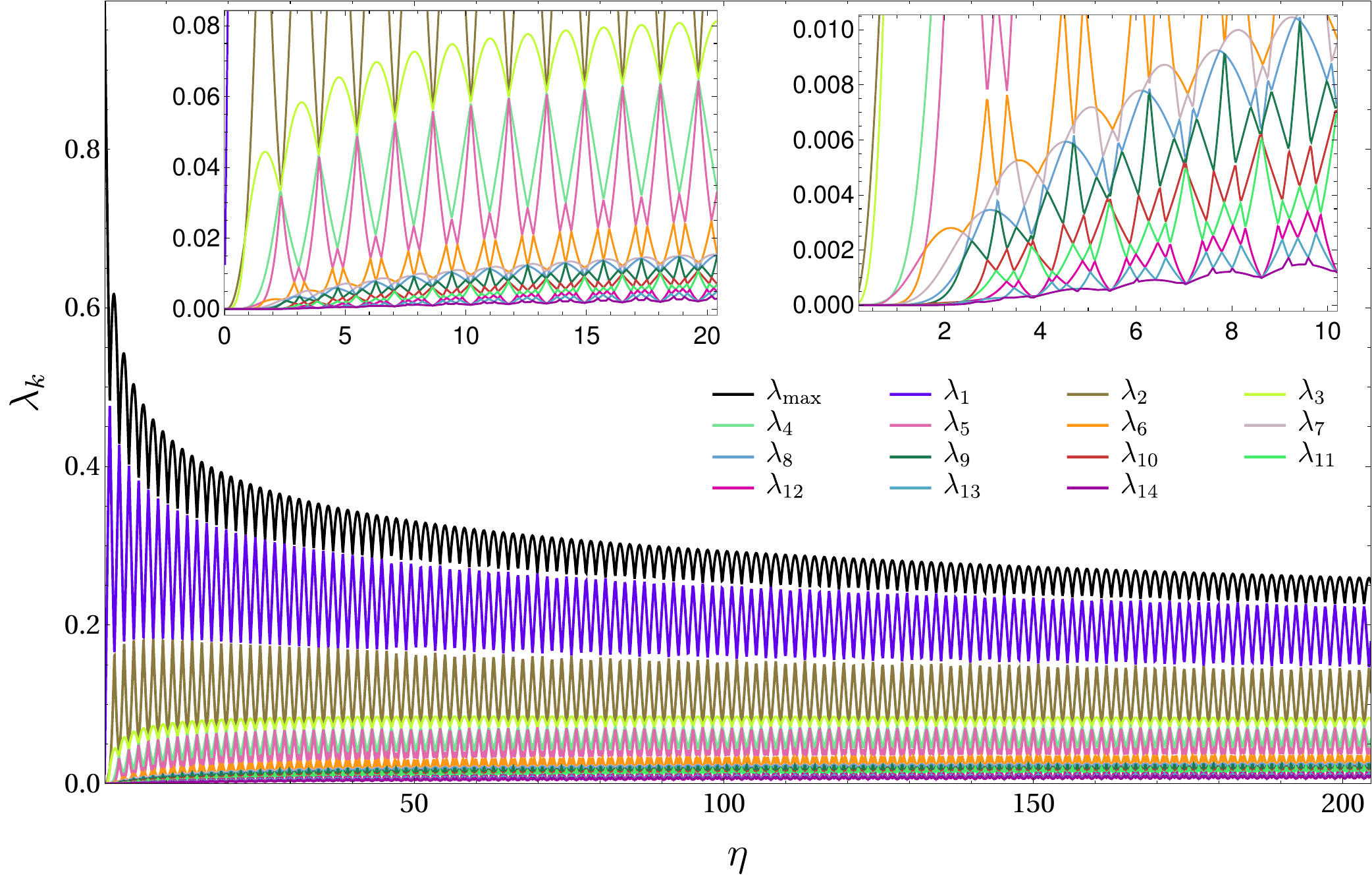}
        \vspace{-.6cm}
        \caption{ 
        The $15$ largest eigenvalues of the entanglement spectrum, as functions of $\eta$.
        The two insets highlight the small $\eta$ regime.
      }
        \label{fig:TotalSpectrum}
\end{figure}

In Fig.\,\ref{fig:TotalSpectrum} 
we report
the sequence made by the 
$15$ largest eigenvalues of the entanglement spectrum, as functions of $\eta$.
We remark that $\lambda_{\textrm{\tiny max}}$ 
has already been studied in \cite{Mintchev:2022xqh}, 
by considering the limit of entanglement entropies 
where the R\'enyi index tends to infinity.

The entanglement spectrum (see (\ref{R_def}))
can be employed to study the spectrum of $\rho_A(q)$,
as already discussed in \cite{Goldstein:2017bua,Kusuki:2023bsp}.
First, it is worth writing 
the probability $p(q)$ in (\ref{p(q)-as-Z1})
and the symmetry resolved entanglement entropies 
in (\ref{sym-res-renyi-Zn})
through the eigenvalues $\Lambda_{\mathsf{N}}$ of $\rho_A$
in (\ref{R_def}).
By expanding the product in (\ref{Zn-alpha-fermions}),
we find
\begin{equation}
    	\label{Z-alpha-as-sum}
	Z_n(\alpha) 
    \,=
\sum_{k=0}^{+\infty} 
b_{n,k}(\boldsymbol{\gamma})\, \textrm{e}^{\textrm{i} \alpha k}
\end{equation}
where the coefficients are expressed 
through the eigenvalues $\Lambda_{\mathsf{N}}$ in (\ref{R_def}) 
as follows
\begin{equation}
    	\label{b-n-k-def}
	b_{n,k}(\boldsymbol{\gamma})
    \,\equiv \! 
\sum_{\mathsf{N}\in\mathscr{P}_{k}}
\!\! \Lambda_\mathsf{N}^n
\end{equation}
with $\boldsymbol{\gamma}$ denoting the vector of eigenvalues 
(\ref{gamma-from-PSWF}) occurring in (\ref{b-n-k-def}),
through (\ref{R_def}), 
and, for a given $q\in\mathbb{N}_{0}$,
we have introduced
(the cardinality of $\mathsf{N}$ is denoted by $|\mathsf{N}|$)
	\be
	\label{eq:Pq_definitions}
	\mathscr{P}_{q}
    \,\equiv\,
    \Big\{
    \mathsf{N}\in \mathscr{P}
    \;\big|\;
    |\mathsf{N} |=q
    \Big\}
    \,=\,
    \Big\{ \big\{i_{1},\cdots,i_{q} \big\}
    \;\big|\;
    0\leqslant i_{1}<\cdots<i_{q} \,  ;
    \, i_j \in \mathbb{N}_{0}
    \Big\} 
    \qquad\;\;
    \mathscr{P}=\bigcup_{q\geqslant 0} \mathscr{P}_{q}\,.
	\ee
    For $q=0$ we have 
    $\mathscr{P}_{0} = \{\emptyset\}$,
    which is a finite set, 
while the cardinality of $ \mathscr{P}_{q} $ is infinite
for $q \geqslant 1$.
Since $\tfrac{1}{2\pi} \int_{-\pi}^{\pi} \textrm{e}^{\textrm{i}(k-p) \alpha} \,\textrm{d}\alpha = \delta_{k,p}$
gives the Kronecker delta,
plugging (\ref{Z-alpha-as-sum}) into  (\ref{charged-moments-fouries-transf}) we obtain
\begin{equation}
    	\label{Z-n-q-from-b}
	\mathcal{Z}_n(q) = b_{n,q}(\boldsymbol{\gamma})\,.
\end{equation}
Using (\ref{b-n-k-def}) and (\ref{Z-n-q-from-b}) in
(\ref{p(q)-as-Z1}), one finds
\begin{equation}
\label{p_free_fermion}
p(q) =
b_{1,q}(\boldsymbol{\gamma})
= \! 
\sum_{\mathsf{N}\in\mathscr{P}_{q}}
\!\! \Lambda_\mathsf{N} \,.
\end{equation}
Considering $n_j \in \{0,1\}$ as independent Bernoulli random variables,  with probabilities 
$\textrm{Pr}(n_j =1) = \gamma_j$ and $\textrm{Pr}(n_j =0) = 1-\gamma_j$,
the expression in (\ref{p_free_fermion}) tells us that $p(q)$
can be interpreted as the probability mass function 
of the Poisson binomial distribution of their sum
(see Appendix\;E of \cite{Li:2026kgm} for a more detailed discussion).
This observation is employed in Appendix\;\ref{app-monotonicity} to gain insight into the monotonic behaviour of $S_{\textrm{\tiny num}}$,
shown in the top panel of Fig.\,\ref{fig:NumAndConfEntropiesvsEta}.

By exploiting (\ref{b-n-k-def}) and (\ref{Z-n-q-from-b}),
the symmetry resolved entanglement entropies in (\ref{sym-res-renyi-Zn}) can be written respectively as 
\begin{equation}
	\label{Sn_free_fermion} 
     S_n(q) 
     \,=\,
     \frac{n}{n-1} \,\log\!\big( p(q) \big)
     + \frac{1}{1-n} \,
     \log\!
     \Bigg(
     \sum_{\mathsf{N}\in\mathscr{P}_q} 
     \!\! \Lambda_\mathsf{N}^n 
     \,\Bigg)
     =\,
     \frac{1}{1-n} \,
     \log\!
     \Bigg(\,
     \sum_{\mathsf{N}\in\mathscr{P}_q} \!\!
     \big[\Lambda_\mathsf{N}/p(q) \big]^n\;
     \Bigg)
\end{equation}
and 
\begin{equation}
	\label{S_free_fermion} 
	S(q) 
	=\,
	\log\!\big( p(q) \big)
    -
\frac{1}{p(q)}
\sum_{\mathsf{N}\in\mathscr{P}_{q}}
\!\!\Lambda_\mathsf{N}
\log\!\big(\Lambda_\mathsf{N}\big)
    = \,
    - \!\! \sum_{\mathsf{N}\in\mathscr{P}_{q}} \frac{\Lambda_\mathsf{N}}{p(q)} \,
    \log \!\big[\Lambda_\mathsf{N}/p(q) \big] \,.
\end{equation}

Since 
$\mathscr{P}_{0} = \{\emptyset\}$,
the sums in (\ref{b-n-k-def}), (\ref{p_free_fermion}), 
(\ref{Sn_free_fermion}) and (\ref{S_free_fermion}) 
contain only the term associated with
$\mathsf{N} =\emptyset$.
In this case we need only 
$\Lambda_\emptyset = \prod_{j\in\mathbb{N}_0}(1-\gamma_j)$
and (\ref{p_free_fermion}) gives $p(0) = \Lambda_\emptyset$;
hence $\Lambda_{\emptyset}/p(0)  =1$.
By using these observations in (\ref{Sn_free_fermion}) and (\ref{S_free_fermion}),
one realises that $S_n(q=0)=S(q=0)=0$ 
identically for any $\eta >0$.

The last expressions in (\ref{Sn_free_fermion}) and in (\ref{S_free_fermion}) tell us 
that the eigenvalues of $\rho_A(q)$ can be obtained from the entanglement spectrum (\ref{R_def}) 
as follows
\be
\label{SR-eigenvalues}
\Lambda_\mathsf{N}(q)
\equiv 
\frac{ \Lambda_\mathsf{N} }{p(q) }
\;\;\qquad\;\;
\textrm{with}
\;\;\qquad\;\;
\mathsf{N} \in \mathscr{P}_{q}
\quad \Longleftrightarrow \quad
\sum_j n_j = q
\ee
satisfying $\Lambda_\mathsf{N}(q) \in (0,1]$
because (\ref{p_free_fermion}) holds,
and we recall that $\mathscr{P}_q$
is finite only for $q=0$
(see the text below (\ref{eq:Pq_definitions})).
The normalization factor $1/ p(q)$ in 
(\ref{SR-eigenvalues}) is provided by (\ref{RDM-block-structure}).
At fixed $q\geqslant 1$, 
let us order the eigenvalues 
in a decreasing way, 
as done for the entanglement spectrum, 
and introduce $\lambda_k(q)$ by requiring that
$\big\{ \Lambda_{\mathsf{N}}(q)\, ; \mathsf{N}\in\mathscr{P}_q \big\} = 
\big\{ \lambda_k(q) \, ; k \in \mathbb{N}_0 \big\}
$,
where $\lambda_0(q) >\lambda_1(q) \geqslant\lambda_2(q) \geqslant \dots$;
hence it is natural to denote the maximum eigenvalue in a given sector \cite{Goldstein:2017bua} as 
$\lambda_{\textrm{\tiny max}}(q) \equiv \lambda_0(q)$.
The sector corresponding to $q=0$
contains only one eigenvalue
(see below (\ref{S_free_fermion})),
hence $q=0$ is not considered in the following. 
From (\ref{p_free_fermion}), 
the normalization condition for the eigenvalues 
(\ref{SR-eigenvalues}) becomes
\be
\sum_{\mathsf{N}\in\mathscr{P}_{q}}
\!\! \Lambda_{\mathsf{N}}(q)
\,=
\sum_{k \geqslant 0} \lambda_k(q)
\,=\,
1 \,.
\ee

In the sector labeled by $q$, 
we also introduce the ratios 
analogous to (\ref{ratio-k-global}), namely
\be
\label{ratio-k-charge-fixed}
\mathsf{R}_k (q)
\equiv 
\frac{
\log\!\big(\lambda_{\textrm{\tiny max}}(q) \big) 
- \log\!\big(\lambda_k(q)\big)
}
{
\log\!\big(\lambda_{\textrm{\tiny max}}(q) \big) 
- \log\!\big(\lambda_1(q)\big)
}
\ee
which satisfy $\mathsf{R}_k (q) \geqslant 1$ for $k \geqslant 1$
and $\mathsf{R}_1 (q) = 1$ identically, by construction.

\begin{figure}[H]
    \vspace{-0.5cm}
    \begin{subfigure}{\textwidth}
    \hspace{-1.36cm}
    \vspace{0.5cm}
    \includegraphics[width=1.11\textwidth]{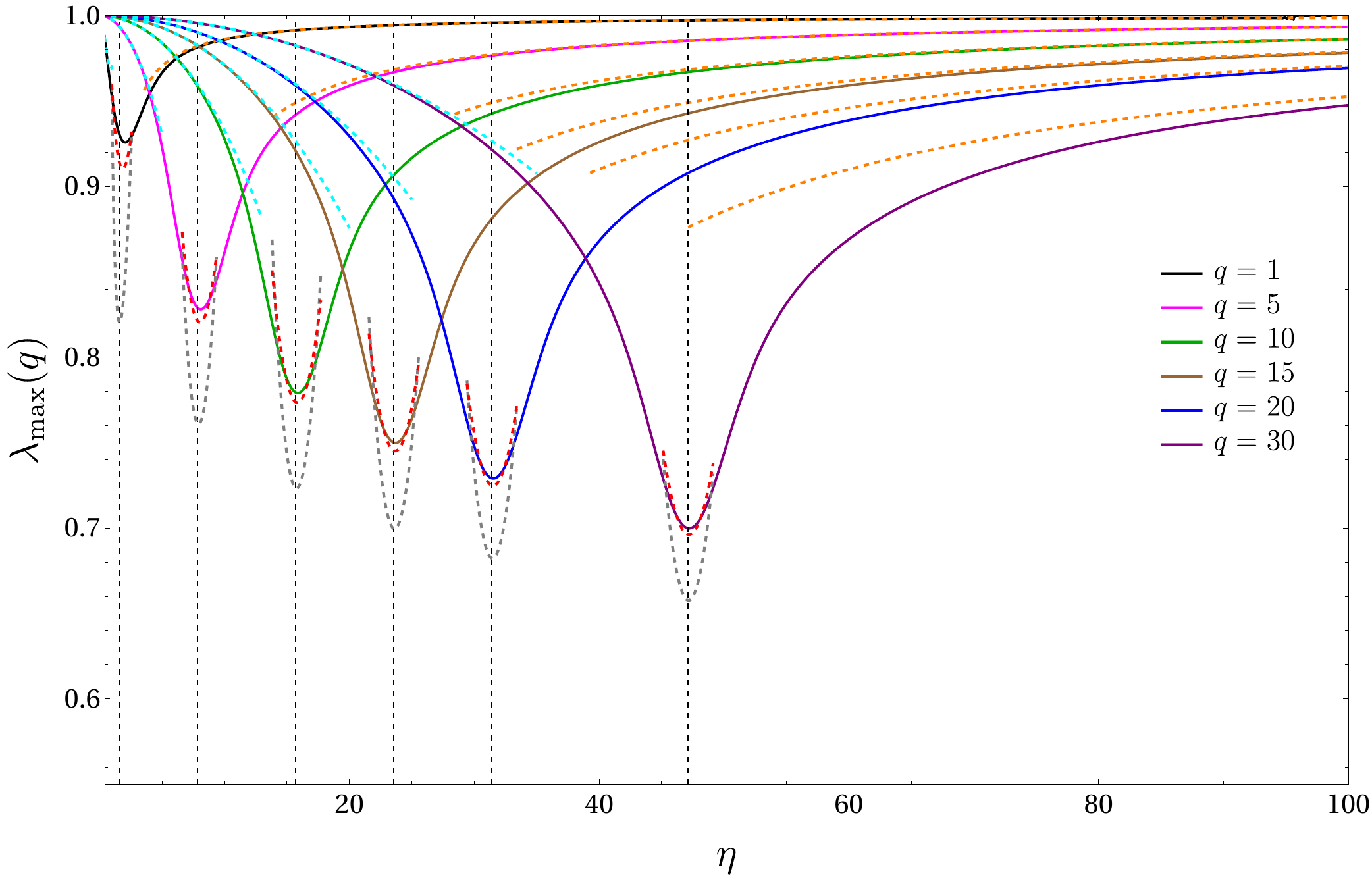}
    \end{subfigure}
  \begin{subfigure}{.52\textwidth}
    \hspace{-1.05cm}  
    \includegraphics[width=\linewidth,clip]{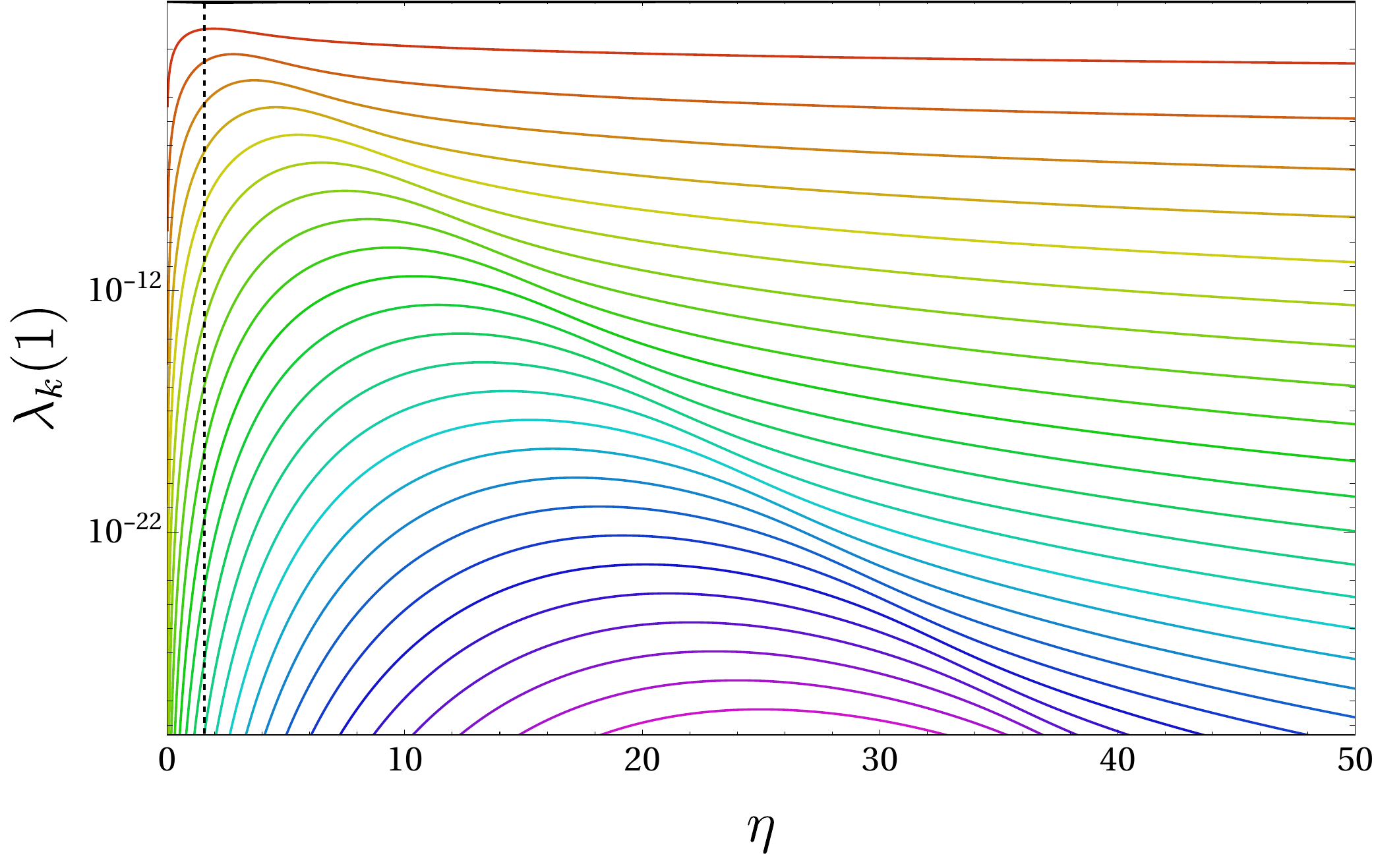}
  \end{subfigure}
  \hspace{.3cm}
  \begin{subfigure}{.52\textwidth}
  \hspace{-1.cm} 
    \includegraphics[width=\linewidth]{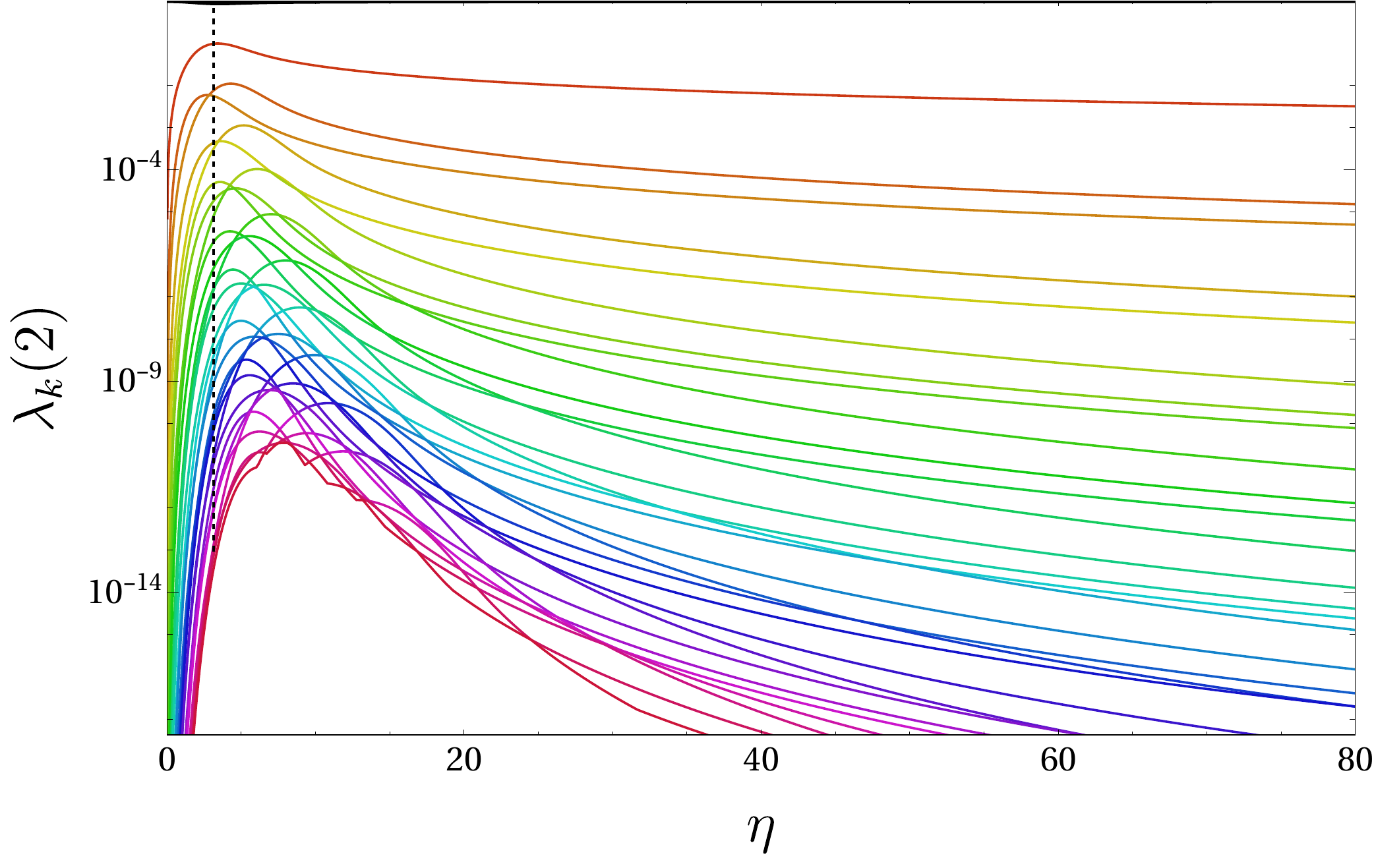}
  \end{subfigure}
  \\
\vspace{0.1cm}
\hspace{-.18cm}
  \begin{subfigure}{.52\textwidth}
  \hspace{-1.05cm}
    \includegraphics[width=1.008\linewidth]{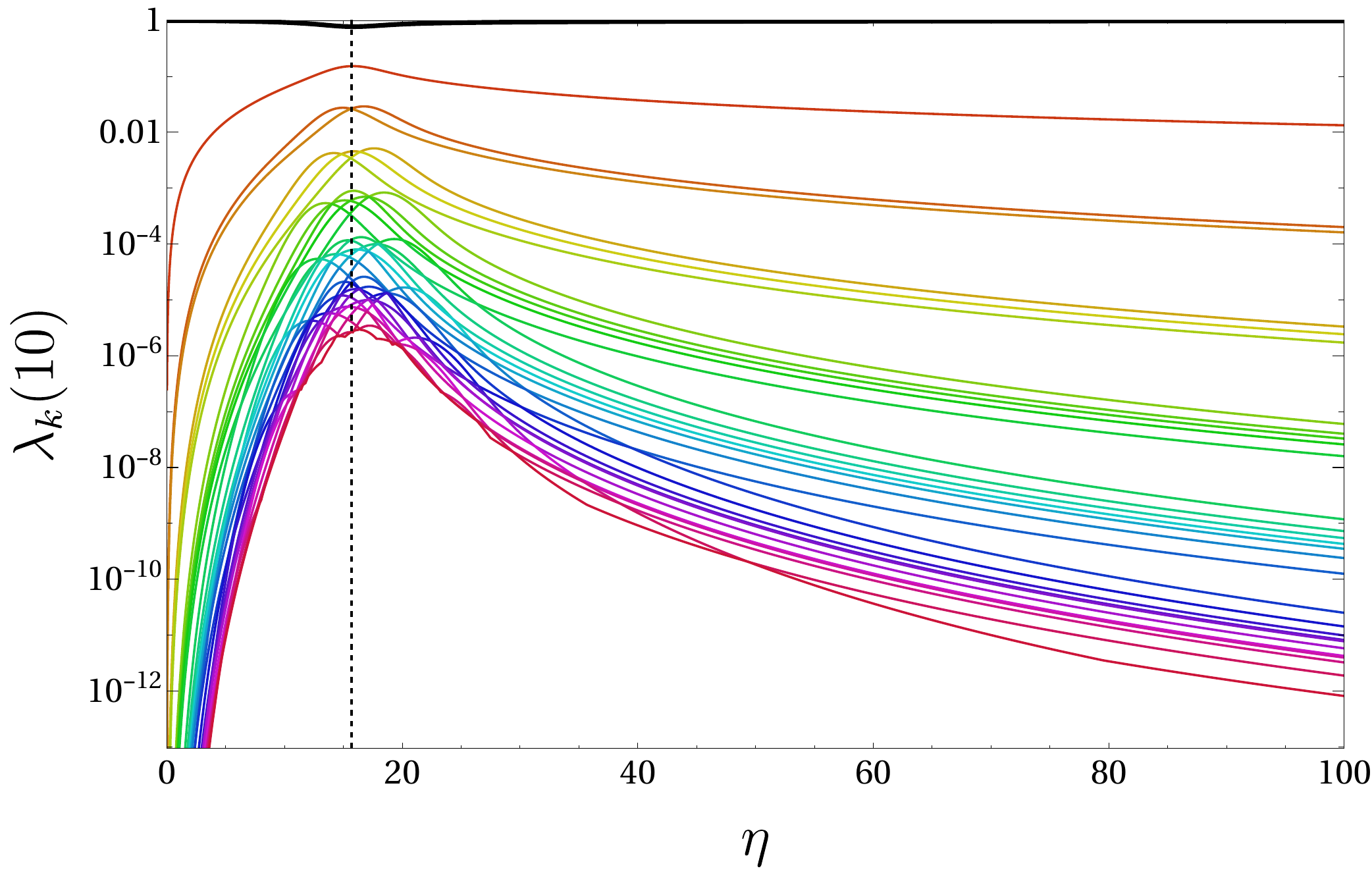}
  \end{subfigure}
  \hspace{0.3cm}
  \begin{subfigure}{.52\textwidth}
  \hspace{-1.015cm}
    \includegraphics[width=1.011\linewidth]{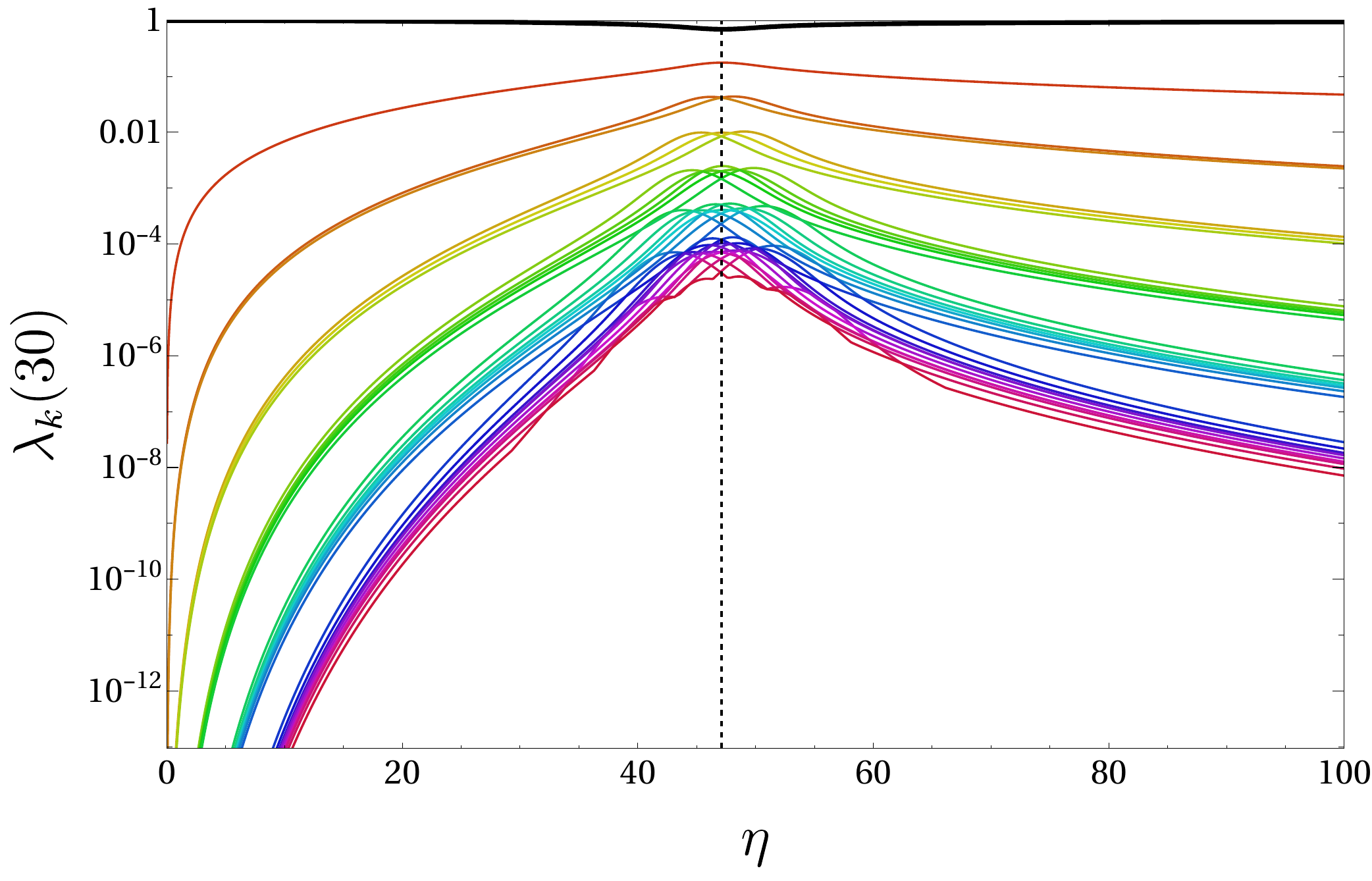}
  \end{subfigure}
  \caption{Eigenvalues of the 
  symmetry resolved entanglement spectrum
  as functions of $\eta$.
  In the bottom part, the sectors corresponding to 
  $q\in \{1,2,10,30\}$ have been considered. 
  } 
\label{fig:Sym-res-specrta}
\end{figure}

\newpage

\begin{figure}[t!]
\hspace{-.8cm}
  \begin{subfigure}{.52\textwidth}
  \centering
    \includegraphics[width=1.015\linewidth]{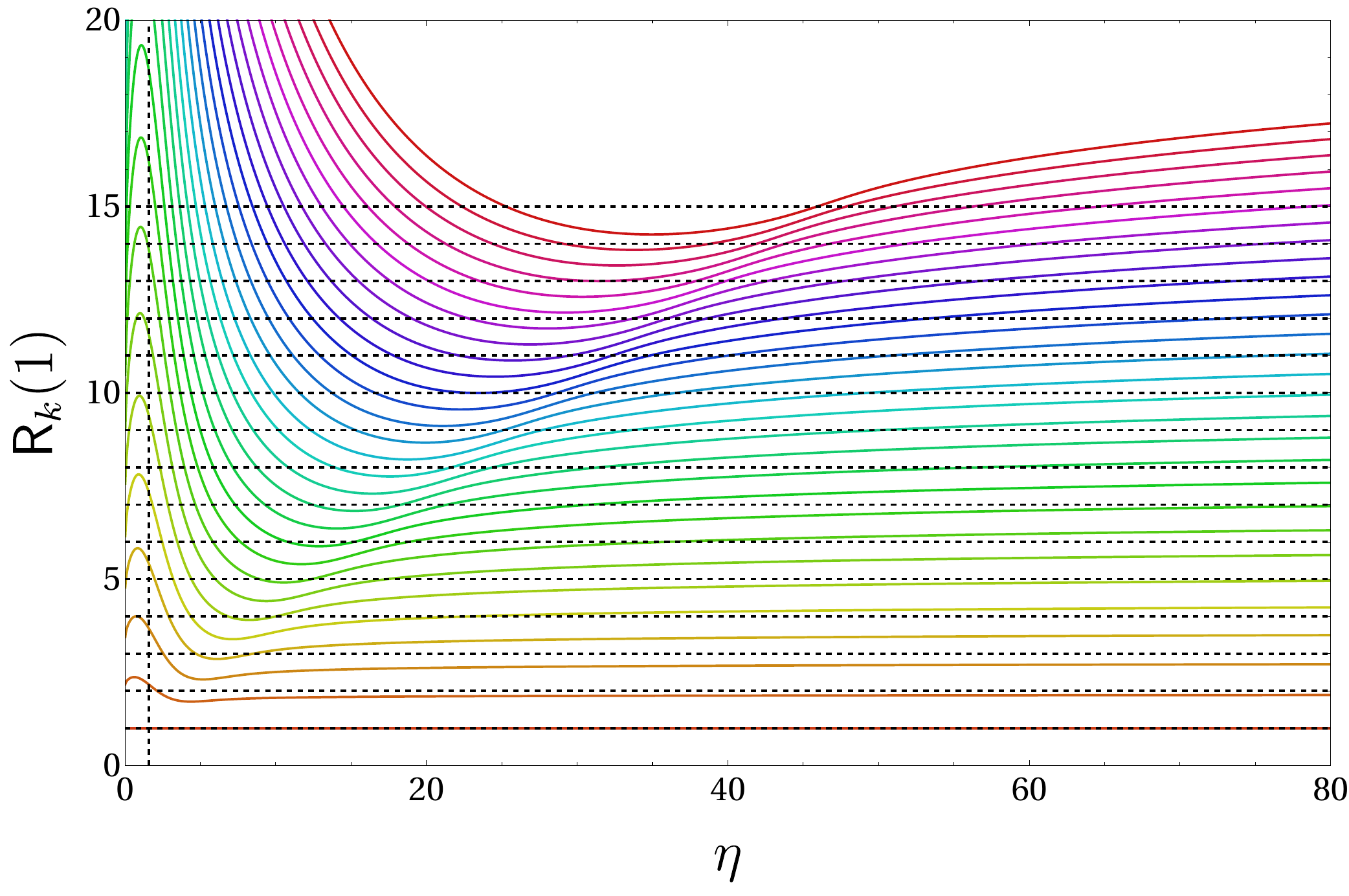}
  \end{subfigure}%
  \hspace{0.095cm}
  \begin{subfigure}{.52\textwidth}
  \centering
    \includegraphics[width=1.015\linewidth]{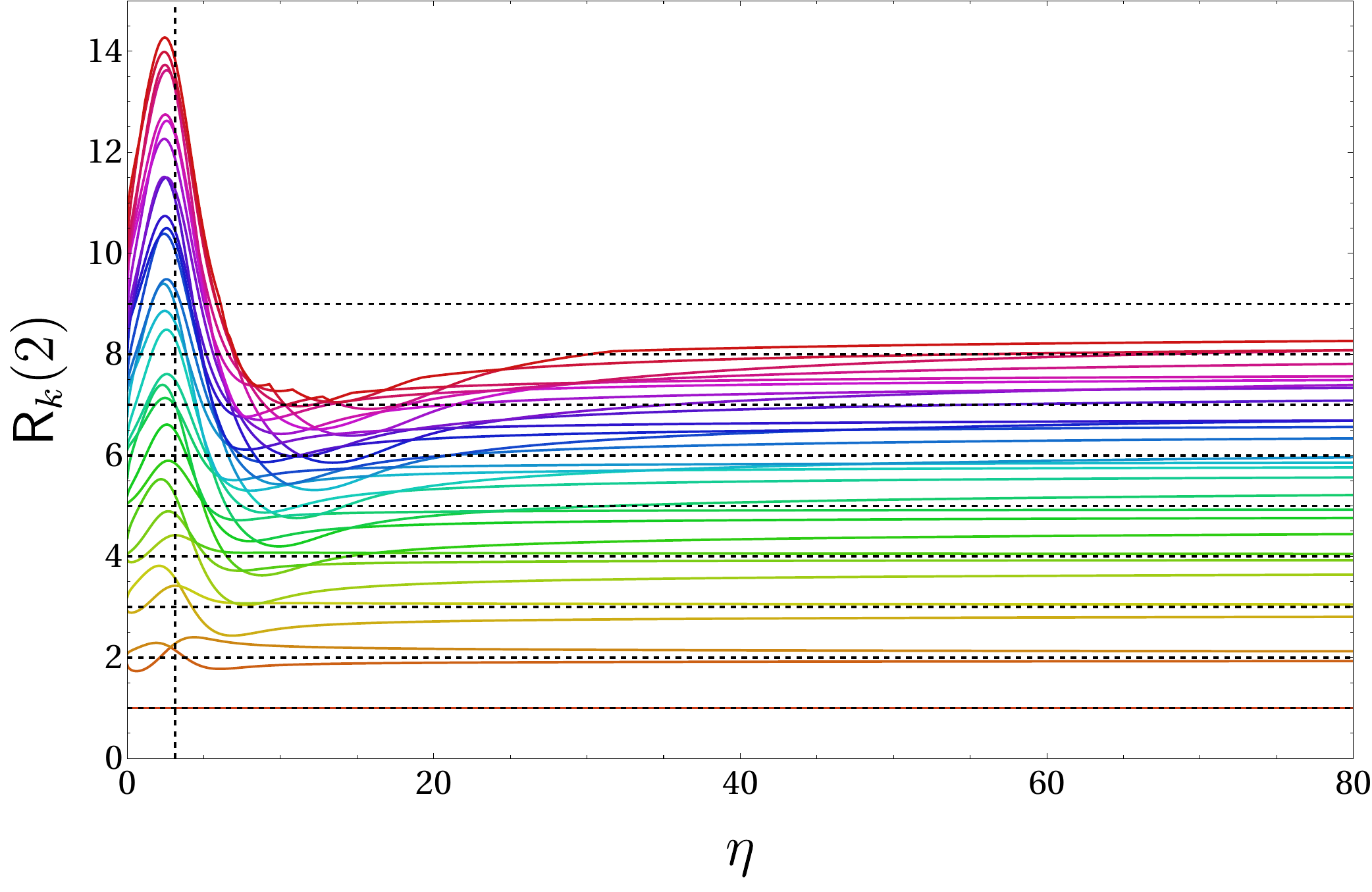}
  \end{subfigure}
  \\
\vspace{.1cm}
\hspace{-.77cm}
  \begin{subfigure}{.52\textwidth}
  \centering
    \includegraphics[width=1.002\linewidth]{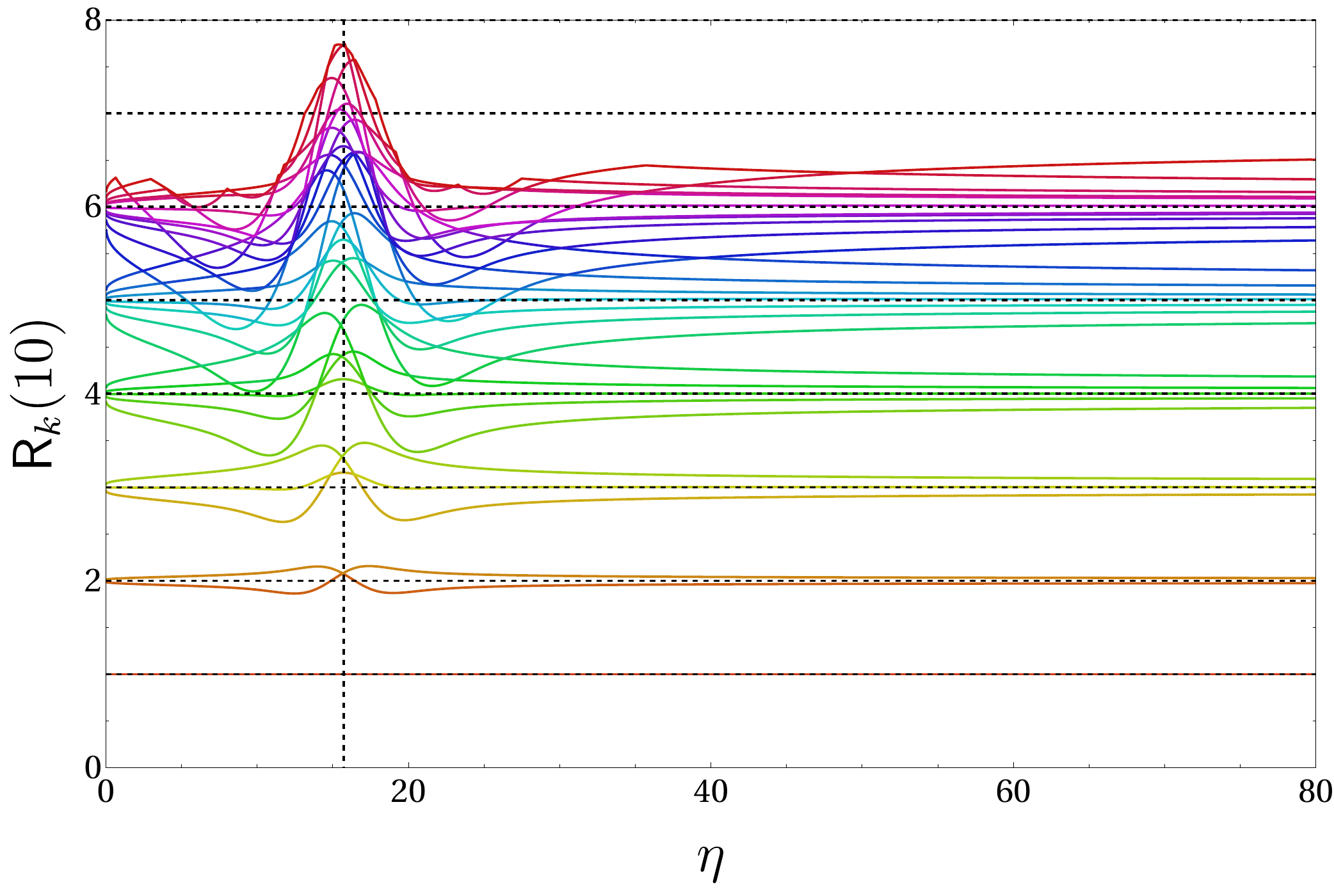}
  \end{subfigure}
  \hspace{0.02cm}
  \begin{subfigure}{.52\textwidth}
  \centering
    \includegraphics[width=1.\linewidth]{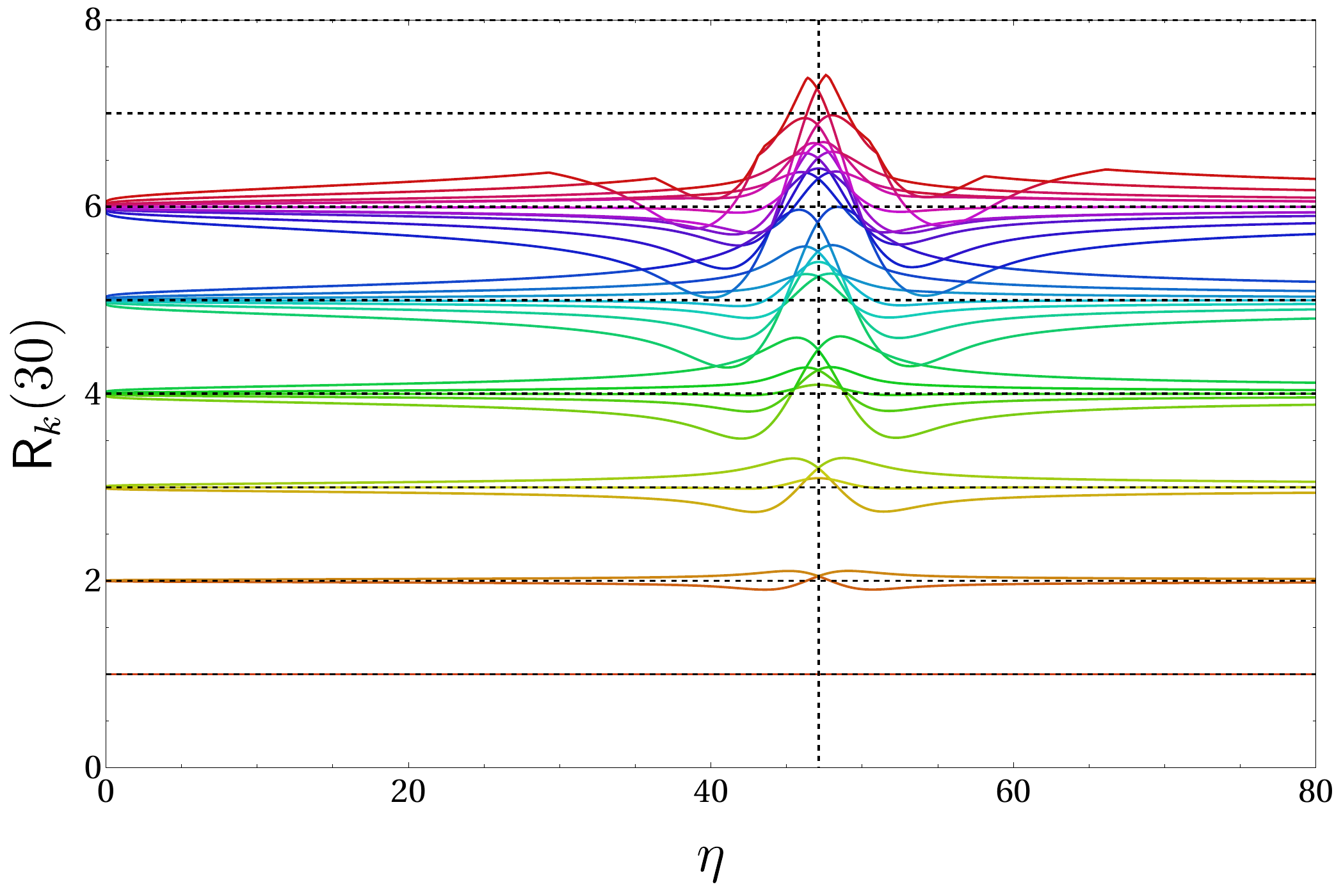}
  \end{subfigure}
  \caption{
  Ratios of the symmetry resolved entanglement gaps
  (defined in (\ref{ratio-k-charge-fixed})), 
  for the sectors corresponding to 
  $q\in \{1,2,10,30\}$
  (see also the bottom part of Fig.\,\ref{fig:Sym-res-specrta}).
  } 
\label{fig:Sym-res-gapratios}
\end{figure}

Since $\Lambda_\mathsf{N}(q) \in (0,1)$ in 
(\ref{SR-eigenvalues}), 
the largest eigenvalue of $\rho_A(q)$ 
is obtained from (\ref{Sn_free_fermion}) as 
\be
\label{log-Lambda-max}
- \log \! \big( \lambda_{\textrm{\tiny max}}(q) \big)
=
\lim_{n \to \infty} S_n(q) 
\,=\,
\log\!\big( p(q) \big)
- \!
\lim_{n \to \infty} \! \frac{\log \mathcal{Z}_n(q)}{n}
\ee
where the last expression has been found by using 
(\ref{sym-res-renyi-Zn}) first and then (\ref{p(q)-as-Z1}).
In Sec.\,\ref{sec_small_eta} 
and Sec.\,\ref{sec-large-eta-expansions},
where we explore the asymptotic regimes 
of small and large values of $\eta$ respectively, 
the expansions of $\lambda_{\textrm{\tiny max}}(q)$ 
in these limits are obtained
(see \eqref{lambda-max-small-eta},
\eqref{lambda-max-large-eta} and (\ref{LambdaMaxQ})).

In the top panel of Fig.\,\ref{fig:Sym-res-specrta}, 
we show $\lambda_{\text{max}}(q)$ as a function of $\eta$,
for $q\in \{1,5,10,15,20,30\}$.
The dashed black vertical lines correspond to the 
approximate expression $\eta = \pi q/2$ 
for the position of the minimum, obtained in the regime of large $q$
(see Sec.\,\ref{sec_large_eta_large_q}).
The dashed grey and dashed red curves 
around the minimum of the different curves
correspond to the analytic approximations 
given by \eqref{LambdaMaxQ}
(obtained by applying (\ref{log-Lambda-max}) to
(\ref{eq:srre1}), i.e. through its limit $n \to \infty$)
and \eqref{LambdaMaxQ-ivanov} respectively.
The former one is formal 
because (\ref{eq:srre1}) is valid only at finite $n$
and the latter one,
whose derivation is not based on the limit of large replica index, 
provides a clear improvement.
The discrepancy between the grey curves and the exact results
decreases as $q$ increases and 
is consistent with the discrepancy seen in 
the right panel of Fig.\,\ref{fig:Sn-q-fixed} 
at the largest value of $n$ considered there. 
The dashed cyan and dashed orange curves correspond to the analytic expressions obtained in the regime of small and large $\eta$ 
respectively, which are given in 
(\ref{lambda-max-small-eta}) 
and (\ref{lambda-max-large-eta}) respectively.

The small panels in the bottom part of 
Fig.\,\ref{fig:Sym-res-specrta}
show the eigenvalues $\lambda_k(q)$ 
as functions of $\eta$,
for the four sectors labeled by  $q\in \{1,2,10,30\}$
and $0 \leqslant k \leqslant 29$.
The black curve in each of these panels, 
that is barely visible, 
corresponds to $\lambda_0(q)$ and 
it also appears in the top panel of the figure. 
The vertical dashed black line indicates $\eta = \pi q/2$,
like in the top panel.
While $\lambda_k(q=1)$ are smooth curves, 
for $q \geqslant 2$ 
the curves $\lambda_k(q)$ display 
cusps arising from level crossings
around $\eta = \pi q/2$. 
Moreover, for $q \geqslant 2$ we also observe that groups of curves coalesce in the limiting regimes of large and small values of $\eta$.

    The coalescence of the eigenvalues observed above is more evident in Fig.\,\ref{fig:Sym-res-gapratios},
    where the ratios \eqref{ratio-k-charge-fixed} are considered, 
    for the same sectors explored in the bottom part of 
    Fig.\,\ref{fig:Sym-res-specrta}.
    Let us highlight that the curves for $\mathsf{R}_k (q=1)$, 
    in the top left panel of Fig.\,\ref{fig:Sym-res-gapratios},
    behave qualitatively like the ones for 
    $\mathsf{R}_k (q=2)$, in the top right panel
    of the same figure, 
    and they reach a maximum value of about $75$
    (around the value of $\eta$ corresponding 
    to the vertical dashed line),
    which is considerably higher than 
    the maximum value of about $14$,
    reached by the curves for $\mathsf{R}_k (q=2)$.
    We remark that, in each sector with $q \geqslant 2$, 
    the gap ratios in a coalescing group of eigenvalues 
    approach the same integer value $\tilde{n}$
    in both the small and large $\eta$ limits. 
    Comparing the different panels 
    of Fig.\,\ref{fig:Sym-res-gapratios}, we observe that
    this feature becomes visible for high values of $q$.
We observe empirically that, at fixed $q$, the number of gap ratios that converge to the same positive integer $\tilde{n}$ in both the 
small and large $\eta$ limits is given by the restricted partition number 
of $\tilde{n}$, i.e. the number of partitions of $\tilde{n}$ 
into at most $q$ positive parts. 
An analytical derivation obtained 
with assistance from ChatGPT (version 6.1 Sol Ultra) 
confirms this observation. We omit the derivation here.
%This observation has been confirmed also through 
%an analytic derivation provided by 
%chatGPT (version 6.1 Sol Ultra), that we do not find worth reporting here. 

%%%%%%%%%%%%%%%%%%%%%%%%%%%%%%%%%%%%%%%%%%%%%%%%%%%%%%
%\newpage
\section{Small $\eta$ expansions}
\label{sec_small_eta}
%%%%%%%%%%%%%%%%%%%%%%%%%%%%%%%%%%%%%%%%%%%%%%%%%%%%%%

This section focuses on the asymptotic regime where $\eta \to 0$.
We obtain analytic expressions 
approximating the exact results in this regime through 
two different approaches, based on the expansion of
either the PSWF or the sine kernel tau function.

The expansions of the quantities of Sec.\,\ref{sec_schro_theory}
can be found through the corresponding expansion 
of the eigenvalues \eqref{gamma-from-PSWF}.
We exploit the expansion in 
Eq.\,(1.35) of \cite{Slepian-expansions}, namely
\begin{equation}
  	\label{eigen_small}
\gamma_{j} \,=\,
    \tilde{c}_{j}\,\eta^{2j+1}
    \exp\!
       \big[ 
    \tilde{a}_{j}\,\eta^{2}+O(\eta^{4}) 
    \big] 
    \,=\,
    \tilde{c}_{j}\,\eta^{2j+1}
    \big[ 
    \,1+\tilde{a}_{j}\,\eta^{2}+O(\eta^{4}) 
    \big] 
\end{equation}
where the coefficients $\tilde{c}_{j}$ 
and $\tilde{a}_{j}$ are defined respectively as
\begin{equation}
    	\label{eigen_small_g_a}
	\tilde{c}_{j} \equiv
    \frac{2}{\pi}\left(\frac{2^{2j}(j!)^{3}}{(2j)!\,(2j+1)!}\right)^{2}
    \;\;\;\;\;\qquad\;\;\;\;\;
    	\tilde{a}_{j} 
        \equiv -\frac{2j+1}{(2j-1)^{2}(2j+3)^{2}}\,.
\end{equation}

    The expansion of the probability $p(q)$ as $\eta \to 0$
    is obtained by plugging \eqref{eigen_small} 
    into \eqref{p_free_fermion}. 
    The details of this computation are given 
    in Appendix\;\ref{app-diego-PSWF}
    and we report only the main results. 
    From \eqref{eq:p0-coeff} and \eqref{eq:pq-coeff},
    we find 
	\bea
    \label{eq:PSWFprobs1}
	p(0) & = & 1-\frac{2}{\pi}\,\eta
    +\frac{4}{9\pi^{2}}\,\eta^{4}+O(\eta^{5})
    \\
    \rule{0pt}{.6cm}
    \label{eq:PSWFprobs2}
	p(1) & = & \frac{2}{\pi}\,\eta
    -\frac{8}{9\pi^{2}}\,\eta^{4}+O(\eta^{5})
    \eea
    \bea
    %\rule{0pt}{.6cm}
    \label{eq:PSWFprobs3}
	p(2) & = & \frac{4}{9\pi^{2}}\, \eta^4
    -\frac{64}{675\pi^{2}} \, \eta^6
    +
    O(\eta^{8})
    \\
    \rule{0pt}{.6cm}
    \label{eq:PSWFprobs4}
	p(q) & = & O(\eta^{9})
    \hspace{5cm} q\geqslant3
	\eea
where  only the terms that can be obtained from (\ref{eigen_small}) have been reported. 
Indeed, higher orders terms in the expansion (\ref{eigen_small}) 
are needed to write higher orders terms
in (\ref{eq:PSWFprobs1})-(\ref{eq:PSWFprobs4}).
    As a consistency check of 
    the expansions 
    (\ref{eq:PSWFprobs1})-(\ref{eq:PSWFprobs3}), 
    notice that
    $\sum_{q=0}^{2} p(q) = 1+O(\eta^{5})$ for $\eta \to 0$.
    The explicit terms reported in the expansions 
(\ref{eq:PSWFprobs1})-(\ref{eq:PSWFprobs3})
provide the dashed blue curves 
in the bottom panel of Fig.\,\ref{fig:SqAndPqMerged}.

\begin{figure}[t!]
\vspace{-.5cm}
    \begin{minipage}{0.99\textwidth}
		\vspace{-.5cm}
        \hspace{-1.5cm}
		\includegraphics[width=1.13\textwidth]{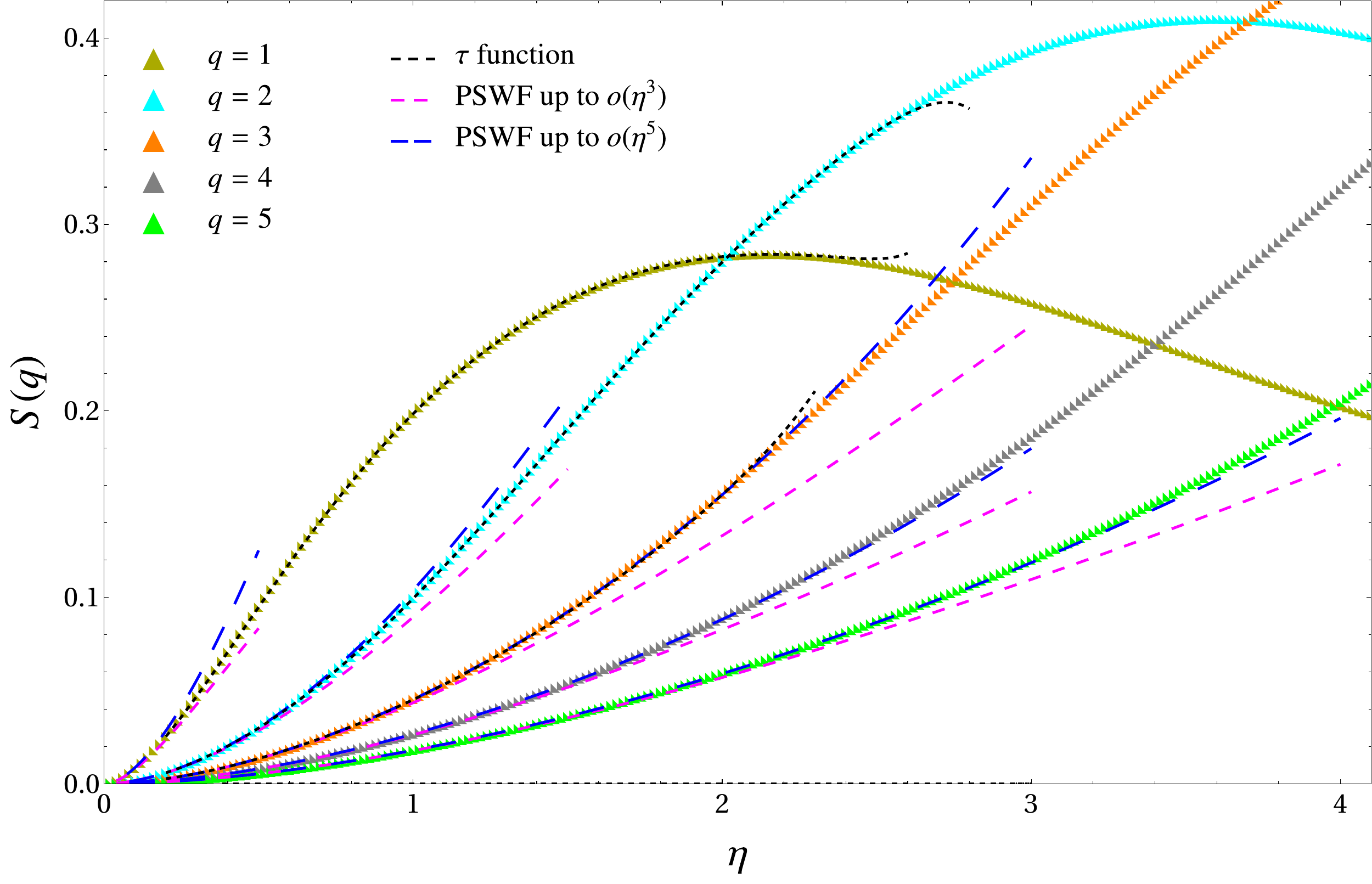}
	\end{minipage}
	\vspace{.8cm}\\ 
	\begin{minipage}{0.99\textwidth}
		\vspace{-.5cm}
        \hspace{-1.5cm}
		\includegraphics[width=1.13\linewidth]{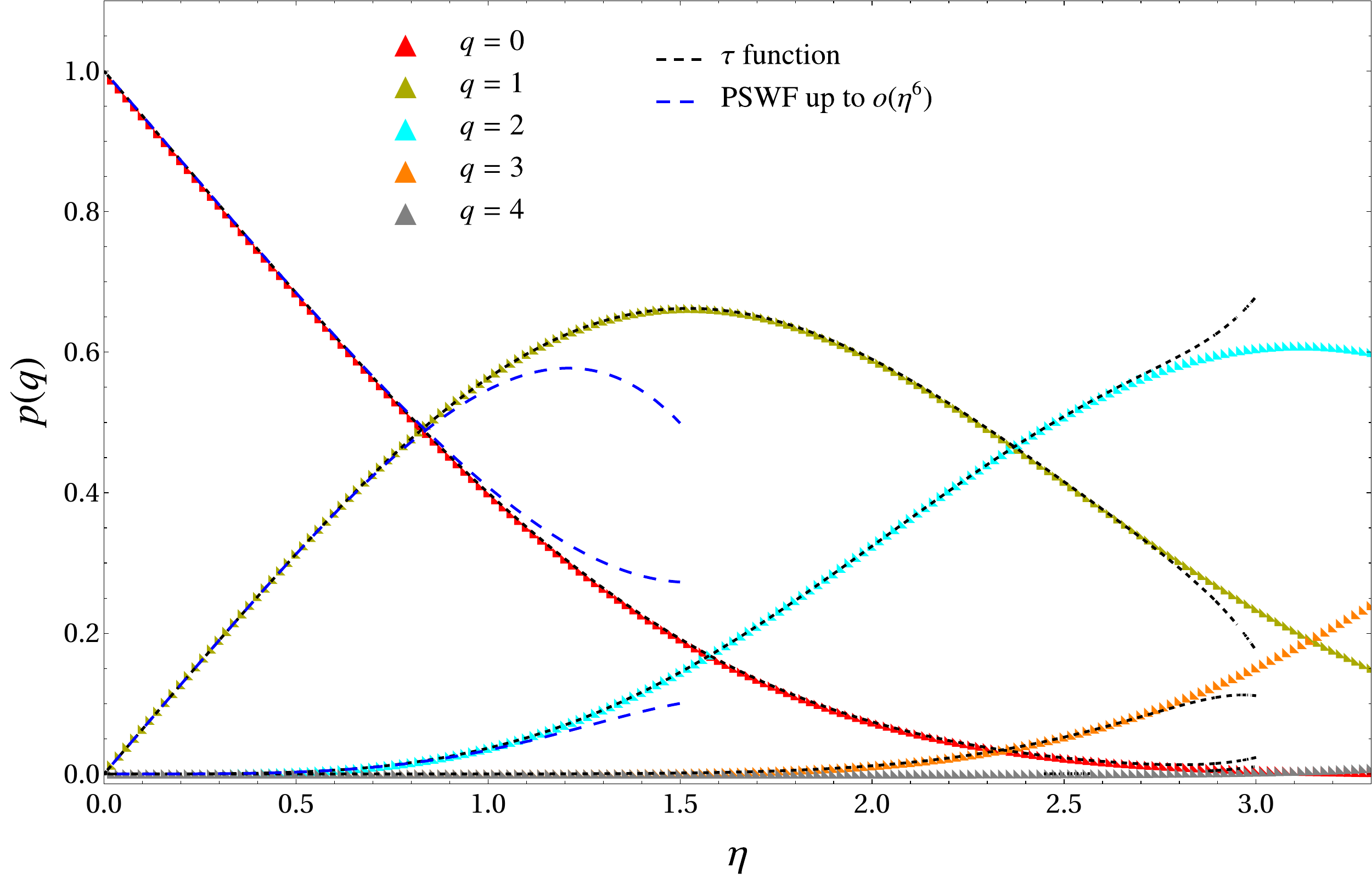}
	\end{minipage}
    \caption{
    Symmetry resolved entanglement entropy $S(q)$ 
    and probability $p(q)$ for small $\eta$. 
    The dashed curves are their approximations through analytic expressions.
    }
    \label{fig:SmallEtaSqAndPqMerged}
\end{figure}

The expansion of the symmetry resolved entanglement entropy
$S(q)$ for $q\geqslant 1$ as $\eta \to 0$ can be found 
by using \eqref{eigen_small} in \eqref{S_free_fermion}.
The details of this computation are discussed
in Appendix\;\ref{app-diego-PSWF} and the result is 
(see (\ref{eq:PSWFSq}))
	\bea
	\label{eq:PSWFSq-main}
	S(q) & = & 
    -\,\frac{q^2}{(4q^2-1)^2}
    \;\eta^{2}
    \left\{
    2 \log(\eta) -1
    +2 \log\!\left(\frac{q}{4q^2-1}\right)
    \right\}
     + 
     \delta_{1,q}\, 2\tilde{c}_{1} \, \eta^3 \log(\eta/3)
 \\
     \rule{0pt}{.7cm}
 &  & 
 +\;\eta^4 \,
 \Big\{ 
 2 \,R^{\textrm{\tiny log}}_{4}(q) \log(\eta)
+ R_{ 4}(q)
\Big\}
+
\eta^5 \,
 \Big\{ 
 2 \,R^{\textrm{\tiny log}}_{5}(q) \log(\eta)
+ R_{5}(q)
\Big\}
 + O\big(\eta^6 \log(\eta)\big) 
  \nn 
\eea
where $\tilde{c}_1$ is defined in (\ref{eigen_small_g_a})
and in the second line we have introduced 
\bea
\label{R-log-4-def-qvar}
R^{\textrm{\tiny log}}_{4}(q) 
&\equiv &
- \frac{q^2(48q^6+72q^4-157q^2+18)}{(4q^2-1)^4(4q^2-9)^2}
\\
\label{R-4-def-qvar}
\rule{0pt}{.9cm}
R_{4}(q) 
&\equiv &
\frac{q^{2}}{2\left(4q^{2}-1\right)^{4} \left(4q^{2}-9\right)^{2}}\Biggl[\,
48q^{6}-24q^{4}-77q^{2}+36 
\nn \\
 &  & 
 \hspace{.2cm}
 + \, 4q^{2}\left(16q^{4}+120q^{2}-159\right)
 \log\!\left(\frac{4q^{2}-1}{q}\right)+16q\left(16q^{4}-32q^{2}+15\right)\log\left(\frac{2q-1}{2q+1}\right) \nn \\
 &  & 
 \hspace{.2cm}
 + \, 4(q+1)^{2}(2q-1)^{2}(2q-3)^{2}
 \log\!\left(\frac{4q^{2}+4q-3}{q+1}\right) \nn \\
 &  & 
 \hspace{.2cm}
 \left.
 +\,4(q-1)^{2}(2q+1)^{2}(2q+3)^{2}
 \log\!\left(\frac{4q^{2}-4q-3}{q-1}\right)\right]
 -\frac{2\, \delta_{1,q}}{9\pi^{2}}
\eea   
and
\bea
\label{R-log-5-def-qvar}
R^{\textrm{\tiny log}}_{5}(q) 
&\equiv &
- \frac{4}{675\, \pi}
\left(\frac{47\, \delta_{1,q}}{3}
- 2\, \delta_{2,q}\right)
\\
\label{R-5-def-qvar}
\rule{0pt}{.9cm}
R_{5}(q) 
&\equiv &
\frac{4}{27\pi}
\left[\,
\left(\frac{94\log(3)+4\log(2/5)-1}{75}-\frac{1}{\pi^{2}}\right)
\delta_{1,q}
-
\frac{4\,\log(675/4)}{75} \, \delta_{2,q}
\,\right] .
\eea  
We remark that the coefficient of the leading term 
$O\big(\eta^2 \log(\eta) \big)$ depends on $q$;
hence the equipartition of entanglement discussed in \cite{Xavier:2018kqb} does not occur in this regime. 
In Fig.\,\ref{fig:SqAndPqMerged},
the dashed blue lines for $S(q)$ and $p(q)$ 
in the regime of small $\eta$
correspond to 
\eqref{eq:PSWFSq-main} and
\eqref{eq:PSWFprobs1}-\eqref{eq:PSWFprobs3}
respectively. 
The expression in (\ref{eq:PSWFSq-main})
provides also the dashed blue and magenta curves
in the top panel of Fig.\,\ref{fig:SmallEtaSqAndPqMerged},
as discussed in the final part of this section.

        The expansions reported in 
        \eqref{eq:PSWFprobs1}-\eqref{eq:PSWFprobs4} 
        and \eqref{eq:PSWFSq-main}
        allow us to obtain 
        the expansions of the number entropy 
        and of the configurational entropy in (\ref{Sconf-Snum-definition})
        as $\eta \to 0$.
        They read respectively 
\bea
        \label{eq:smallEta_Snum}
            S_{\text{\tiny num}} 
            &=&
            - \frac{2}{\pi}\, \eta \,
            \big[\log(2\eta/\pi) -1\,\big]
            -\frac{2}{\pi^2}\, \eta^2
            -\frac{4}{3\pi^3}\, \eta^3 
            \nonumber\\
            & & 
            \rule{0pt}{.7cm}
            - \,\frac{8}{9\pi^2}\; \eta^4\log(\eta)
            + 
            \frac{4}{3\pi^2}
            \left(\,
            \frac{2 \log (3)}{3} 
            + \frac{1}{3}-\frac{1}{\pi^2} \right)\eta^4 
            + O\big(\eta^5\log(\eta)\big)
\eea
and
\bea
        \label{eq:smallEta_Sconf}
            S_{\text{\tiny conf}} 
            &=&
            -\frac{4}{9\pi}\,\eta^3\log(\eta)
            + \frac{2[1+\log(9)]}{9\pi}\;\eta^3 
            +\frac{8}{9\pi^2}\,\eta^4\log(\eta) 
            -\frac{8 \log(3)}{9\pi^2}\,\eta^4
            \nn \\
            \rule{0pt}{.7cm}
& & 
+ \, \frac{4\, R_4^{\log}(1)}{\pi}\;\eta^5\log(\eta) 
+ \frac{2\, R_4(1)}{\pi}\,\eta^5 
+\frac{4}{\pi}
\left(R_5^{\log}(1) 
+ \frac{92}{2025\,\pi}\right)\eta^6\log(\eta)
\nn\\ 
            \rule{0pt}{.7cm}
& & 
+\, \frac{2}{\pi}
\left(R_5(1) 
- \frac{4 [1 + 2\log (3)]}{81\,\pi}  + \frac{8 [1 - 2\log(2/15)]}{2025\,\pi}\right)\eta^6 
+O\big(\eta^7\log(\eta)\big) 
\hspace{1cm}
\eea
        whose sum (see (\ref{EE-conf-num-decomposition}))
        is consistent with 
        the expansion of $S_A$ in \eqref{small_eta_vN}.
        The term $R_4(1)$, for instance, 
        comes from 
        the limit of $R_4(q)$ as $q\to 1$ 
        and the contribution from the Kronecker delta $\delta_{1,q}$.
The expansions in (\ref{eq:smallEta_Snum}) 
and (\ref{eq:smallEta_Sconf}) 
support the conjectures in 
(\ref{monotonicity-conj-S-num}) 
and (\ref{monotonicity-conj-S-conf})
respectively, for small values of $\eta$.
We remark that (\ref{eq:smallEta_Sconf})
tells us that $S''_{\text{\tiny conf}} > 0$ in a neighborhood of $\eta =0$.
        Comparing  
        (\ref{eq:smallEta_Snum}) and (\ref{eq:smallEta_Sconf}), 
        one finds that the leading terms in the expansion 
        of $S_A$ as $\eta \to 0$, up to $O(\eta^2)$ included,
        come from the number entropy.
        The approximations 
        obtained by discarding 
        $O\big(\eta^5\log(\eta)\big)$ in the r.h.s. of (\ref{eq:smallEta_Snum}) 
        and $O\big(\eta^7\log(\eta)\big)$ in the r.h.s. of (\ref{eq:smallEta_Sconf}) 
        correspond to the dashed blue lines 
        in the top and bottom panels of 
    Fig.\,\ref{fig:NumAndConfEntropiesvsEta}
    respectively.

The expansion of the symmetry resolved R\'enyi entropies 
(\ref{sym-res-renyi-def}) with $n>1$
as $\eta \to 0$ 
is discussed in Appendix\;\ref{app-diego-PSWF},
where  we find 
\bea 
\label{eq:PSWFSrenyiq-main-full}
S_n(q) &=& 
\frac{n}{n-1} \eta^2  \Big[\, 
V_{1;1}+ V_{1;1} W_{1;1} \, \eta + 
\big(V_{1;1}W_{1;2}+V_{1;2}\big) \eta^2 
\Big]
\\ 
\rule{0pt}{.6cm}
& &
+\;
\frac{1}{1-n} \Big[\,
V_{n;1} \, \eta^{2n} \, 
\big( 1 +  W_{n;1} \, \eta + W_{n;2} \, \eta^2 \big)  
+ V_{n;2} \,  \eta^{4n}   
\,\Big] 
%+ O(\eta^{2n+3}) 
+ O\big(\eta^{\min(5,2n+3)}\big)
%\hspace{1.2cm}
%1 < n < \frac{3}{2}
\nn
\eea
where we have introduced
\bea 
V_{n;1} 
&\equiv& 
\left(\frac{q^{2} }{\big(1-4 q^2\big)^{2}}\right)^n  
\\
\rule{0pt}{.7cm}
V_{n;2} 
&\equiv& 
  \left(
  \frac{q^2(q-1)^2  }{(1-2 q)^4 \, \big[3-4q(q-1) \big]^2}
  \right)^{n}
+ 
\left(\frac{q^2(q+1)^2  }{(1+2 q)^4\, \big[3-4q(q+1) \big]^2}\right)^{n}
- 
\frac{1}{2}\left(\frac{q^4}{(1-4 q^2)^4}\right)^{n} 
\nn
\\
& &
\eea
and
\begin{equation}
W_{n;1} 
\equiv
-\frac{2   n }{\pi }  \, \delta _{1,q}
\;\;\qquad \;\;
W_{n;2} \equiv 
\frac{2 n (n-1)}{\pi ^2}\, \delta _{1,q}
+\frac{2 n \left(48 q^4-40 q^2-9\right)}{\left(16 q^4-40 q^2+9\right)^2} \;.
\end{equation}
Taking the replica limit $n \to 1$ of the expansion 
(\ref{eq:PSWFSrenyiq-main-full}),
the corresponding expansion of $S(q)$
reported in \eqref{eq:PSWFSq-main} is recovered through order $O(\eta^4)$, as expected.

When $n \geqslant 2$, 
the expansion (\ref{eq:PSWFSrenyiq-main-full}) simplifies to
\be
\label{eq:PSWFSrenyiq-main}
S_n(q) 
=
\frac{n}{n-1}  \eta^2  
\Big[\,
V_{1;1}+ V_{1;1}W_{1;1} \, \eta 
+ 
\big( V_{1;1}W_{1;2}+V_{1;2}\big)\eta^2\,\Big] 
- \frac{V_{n;1}}{n-1} \,\eta^{2n} 
+ O( \eta^5 ) 
\ee
whose r.h.s. provides the 
dashed blue curves in Fig.\,\ref{fig:Sn-q-fixed}.

From (\ref{log-Lambda-max}) and the limit $n \to +\infty$ 
of (\ref{eq:PSWFSrenyiq-main}), 
one finds that the expansion of
the largest eigenvalue in this regime reads
\be
\label{lambda-max-small-eta}
    \lambda_{\textrm{\tiny max}}(q) 
    = 
    1 
    - V_{1;1}\; \eta^2
    - V_{1;1} W_{1;1}\,\eta^3 
    + \left( \frac{V_{1;1}^2}{2} - V_{1;1}W_{1;2}-V_{1;2} \right)\,\eta^4  + O(\eta^5)
\ee
which gives the dashed cyan curves in 
Fig.\,\ref{fig:Sym-res-specrta}.

The expansion of  $G_{n}(\alpha)$ (see (\ref{log-Zn-alpha})) 
as $\eta \to 0$ can be found also 
by combining (\ref{Gn-tau}) and 
the expansion of the sine kernel tau function in this regime.
This expansion,
which has been discussed 
e.g. in \cite{Mintchev:2022xqh} 
as a special case of the small distance expansion 
of the Painlev\'e V tau function 
found in \cite{Gamayun:2013auu,Lisovyy:2018mnj},
reads
        \begin{equation}
            \label{eq:SmallEtaTau}
            \tau = \sum_{k=0}^\infty(-1)^k \,
            \frac{G(1+k)^6}{G(1+2k)^2} \; 
            \frac{(4\eta)^{k^2}}{(2\pi \,z)^k} \;\mathcal{B}_k(\eta)
        \end{equation}
        where $G(x)$ is the Barnes $G$ function
        and the expansions of $\mathcal{B}_k(\eta)$ as $\eta \to 0$ 
        have been reported in Appendix\;B of \cite{Gamayun:2013auu} (see also \cite{Jimbo-82,McCoy:1985,forrester_book} for earlier results) and in Appendix\;E of \cite{Mintchev:2022xqh}.
    
        The procedure described in \cite{Mintchev:2022xqh} 
        for the entanglement entropies
        can be adapted to (\ref{Gn-tau})
        in a straightforward way. 
        Approximate analytic expressions 
        for (\ref{Gn-tau}) as $\eta \to 0$ are obtained 
        by truncating (\ref{eq:SmallEtaTau}) 
        to a finite sum. 
Given a positive integer $\mathcal{N}\geqslant 1$, 
we keep all the terms up to $O(\eta^\mathcal{N})$ included 
and this condition also requires truncating 
the series in $k$ to a sum of $N+1$ terms, 
where $\mathcal{N}\leqslant (N+1)^2-1$. 
Denoting by $\tilde{\tau}_{\mathcal{N},N}$ the resulting finite sum, where $N=N(\mathcal{N})$ and employing the fact that 
$o(1/z^{N})$ terms in (\ref{eq:SmallEtaTau}) have been neglected,
we can write $\tilde{\tau}_{\mathcal{N},N}= P_{N,\mathcal{N}}(z) /z^N$,
where  $P_{N,\mathcal{N}}(z)$ is a polynomial of order $N$ 
whose coefficients are polynomials in $\eta$ of degree at most $\mathcal{N}$.
Then, since $\mathcal{B}_k(0) = 1$ for all the values of $k$ that we consider, $P_{N,\mathcal{N}}(z)$ is a monic polynomial.
Thus, we have that 
        \begin{equation}
            \label{eq:LogTruncatedTau}
            \partial_z\log(\tilde{\tau}_{\mathcal{N},N}) = \sum_{i=1}^N\frac{1}{z-z_i}-\frac{N}{z}
        \end{equation}
where $z_i$ are the zeros of $P_{N,\mathcal N}(z)$,
           namely $P_{N,\mathcal N}(z_i)=0$,
           with $1\leqslant i \leqslant N$,
           which define $\mathcal{P}_{N,\mathcal{N}}$.
           Since the zeros of a general polynomial of degree $N\geqslant 5$ cannot be expressed in radicals (by the Abel-Ruffini theorem), 
           we restrict to $N\leqslant 4$, for which explicit expressions in radicals are available. 
           This allows us to consider truncations with $\mathcal N\leqslant 24$, as shown in \cite{Mintchev:2022xqh}.

        Plugging the finite sum \eqref{eq:LogTruncatedTau} into \eqref{Gn-tau} and using that $g_{n}(\alpha;0) = 0$,
        one obtains the following approximate expression for 
        the logarithm of the charged moments
        \begin{equation}
        \label{SmallEtaGn}
            \widetilde{G}_{n;\mathcal{N}}(\alpha) 
            \equiv 
            \sum_{r} g_{n}(\alpha;\tilde{z}_r)
            \;\;\;\qquad\;\;\;
            \tilde{z}_r \in \mathcal{P}_{N,\mathcal{N}} \cap \big[0\,,1\big]
        \end{equation}
        where only the zeros of $P_{N,\mathcal{N}}(z)$ that also belong to $\big[0\,,1\big]$ provide a non zero contribution to this finite sum. 
        We refer the reader to 
        Appendix\;E.2 of \cite{Mintchev:2022xqh}
        for the explicit expressions of the zeros of 
        $P_{N,\mathcal{N}}(z)$ 
        that have been employed in our analysis.
        From (\ref{log-Zn-alpha}) and (\ref{SmallEtaGn}), 
        we have that the approximation of the charged moments 
        constructed through the $\tau$ function is given by 
        $\textrm{exp}\big[\,\widetilde{G}_{n;\mathcal{N}}(\alpha) \big]$,
        whose Fourier transform gives the corresponding approximation of 
        (\ref{charged-moments-fouries-transf}).
        The latter quantities provide the corresponding approximations for 
         $p(q)$, $S_n(q)$ and $S(q)$
        through \eqref{p(q)-as-Z1} and (\ref{sym-res-renyi-Zn}) respectively.

\clearpage

\begin{figure}[t!]
    \vspace{-.5cm}
    \hspace{-1.2cm}
        \includegraphics[width=1.08\textwidth]{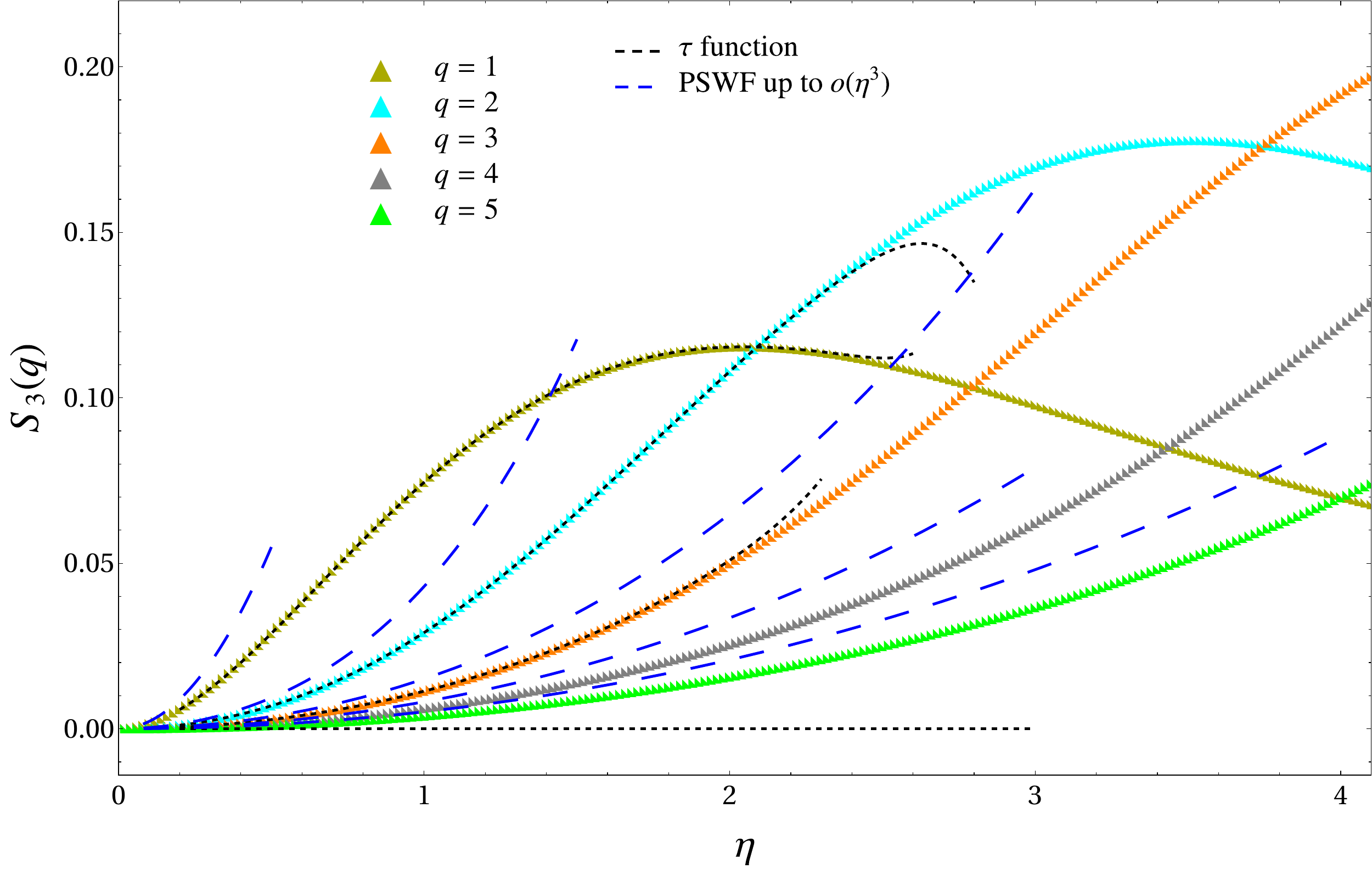}
            \vspace{-.4cm}
        \caption{Symmetry resolved R\'enyi entropy with $n=3$ 
        for small values of $\eta$
        and its approximations through analytic expressions (dashed curves).
        }
        \label{fig:S3qSmallEta}
\end{figure}

        In Fig.\,\ref{fig:SmallEtaSqAndPqMerged} 
        and Fig.\,\ref{fig:S3qSmallEta} 
        we report our results for $S(q)$, $p(q)$ and $S_3(q)$ 
        in the small $\eta$ regime, 
        comparing the exact results obtained numerically with the 
        analytic expressions (dashed curves)
        found
        through different approximations in this regime. 
        The dashed black curves have been found through 
        the approximation procedure based on the $\tau$ function
        as discussed above,
        while the dashed blue and magenta curves 
        have been obtained through the approximation based on the PSWF.
        In the top panel of Fig.\,\ref{fig:SmallEtaSqAndPqMerged},
        the dashed blue curves correspond to (\ref{eq:PSWFSq-main}),
        while the dashed magenta curves are obtained 
        from the expansion in (\ref{eq:PSWFSq-main})
        up to the $O(\eta^2)$ term included. 
        In Fig.\,\ref{fig:S3qSmallEta}, 
        the dashed blue curves are obtained 
        by specialising \eqref{eq:PSWFSrenyiq-main} to $n=3$.

	%%%%%%%%%%%%%%%%%%%%%%%%%%%%%%%%%%%%%%%%%%%
    %\newpage
	\section{Large $\eta$ expansions}
    \label{sec-large-eta-expansions}
	%%%%%%%%%%%%%%%%%%%%%%%%%%%%%%%%%%%%%%%%%%%

In this section we investigate the symmetry resolved entanglement entropies and their associated quantities 
(see Sec.\,\ref{sec_schro_theory}) 
in the limit where $\eta \to \infty$,
by using the expansions of both the PSWF
and the sine kernel tau function 
(see Sec.\,\ref{subsec-tau-large-eta}).
In Sec. \ref{sec_large_eta_fixed_q},
we study the regime 
in which $q$ is fixed as $\eta\to\infty$, 
using the large $\eta$ expansion of the PSWF.
In Sec.\,\ref{sec-large-eta-charged-moments},
the expansion of the sine kernel tau function is employed 
to find the large $\eta$ expansion of the charged moments.
Finally, in Sec.\,\ref{sec_large_eta_large_q}
we use these charged moments to study a regime 
in which $q$ becomes large together with $\eta$.
%

	%%%%%%%%%%%%%%%%%%%%%%%%%%%%%%%%%%%%%%%%%%%
	\subsection{Fixed $q$ regime}
	\label{sec_large_eta_fixed_q}
	%%%%%%%%%%%%%%%%%%%%%%%%%%%%%%%%%%%%%%%%%%%

\begin{figure}[t!]
\hspace{-1.1cm}
  \begin{subfigure}{.54\textwidth}
  \centering
    \includegraphics[width=1.015\linewidth]{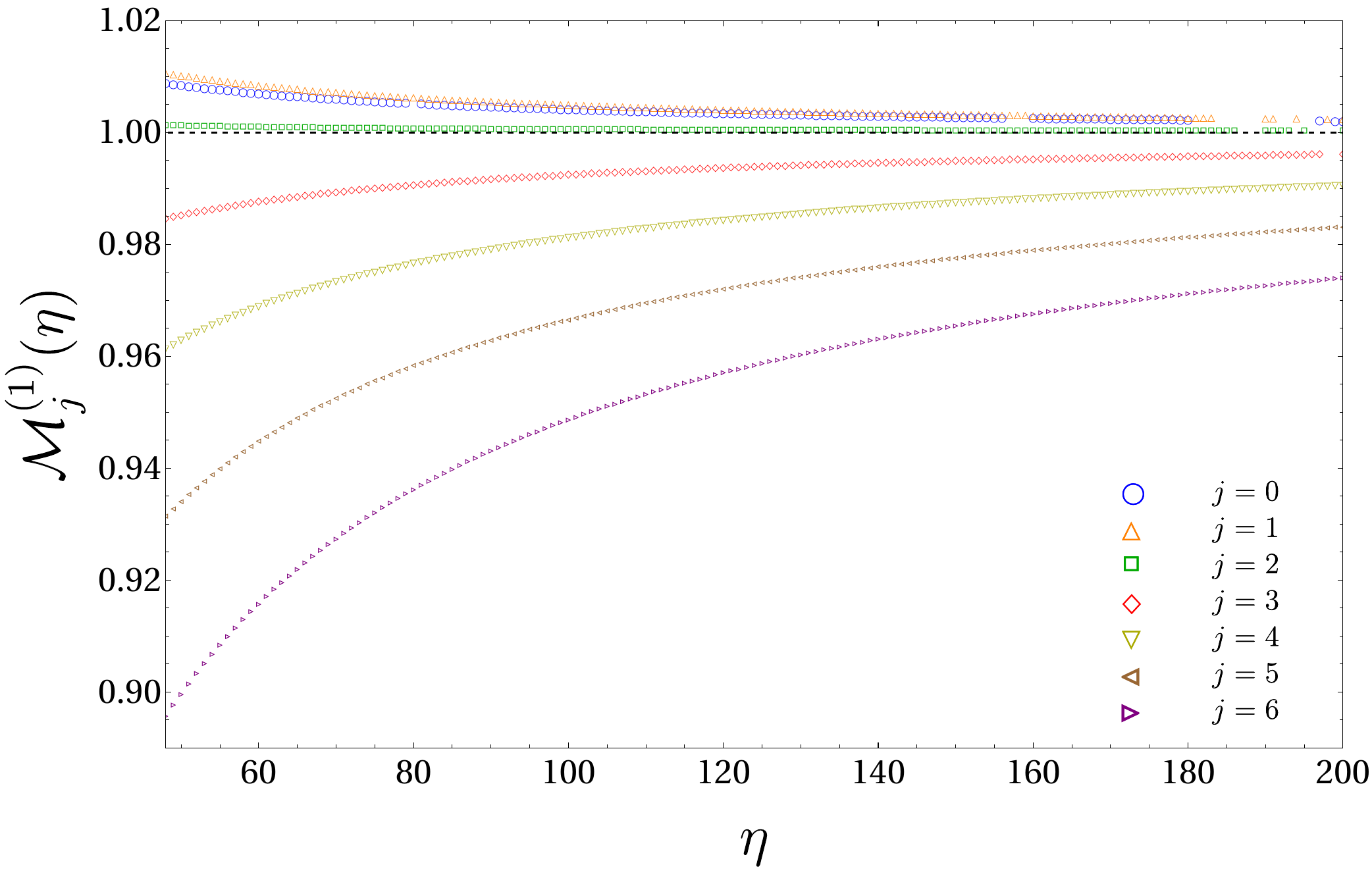}
  \end{subfigure}%
  \hspace{0.1cm}
  \begin{subfigure}{.54\textwidth}
  \centering
    \includegraphics[width=1.015\linewidth]{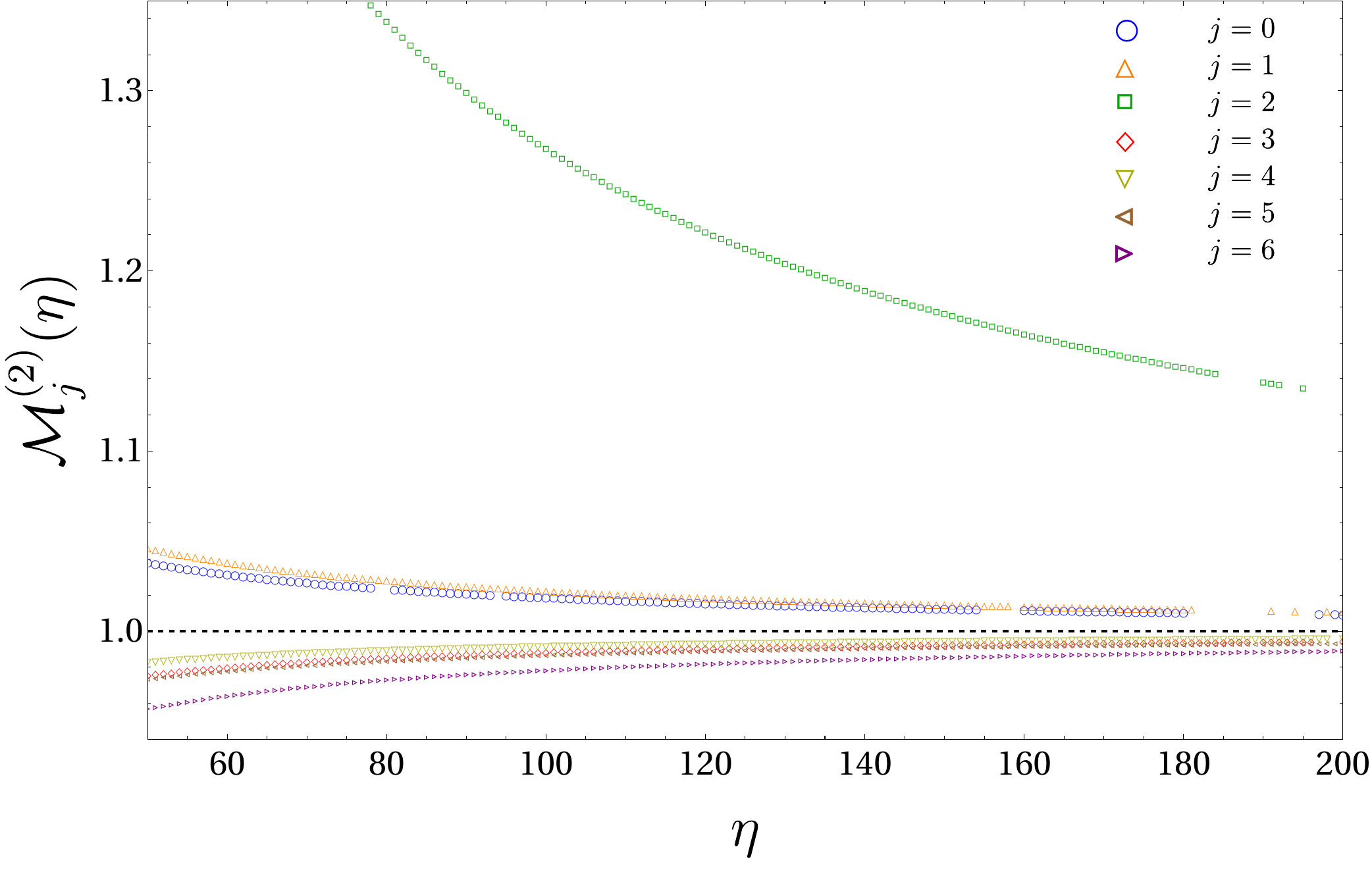}
  \end{subfigure}
  \caption{
  Numerical check of the coefficients 
  $B_j$ and $C_j$ in 
  (\ref{eq-large-eta-fixq-AB})-(\ref{eq-large-eta-fixq-C})
  through the quantities  
  (\ref{cal-M-1-def}) and (\ref{cal-M-2-def}) respectively.
  }
  \label{fig:coefs_check}
\end{figure}

The asymptotic behaviours of the quantities introduced in 
Sec.\,\ref{sec_schro_theory}
in the regime given by large $\eta$ and fixed $q$ can be found 
by employing the expansion of the eigenvalues $\gamma_j$ 
in \eqref{gamma-from-PSWF} as $\eta \to \infty$ at fixed $j$.
This expansion has been studied 
in \cite{Slepian-expansions},
but the coefficients reported in Eq.\,(4.4)
of this paper 
were recently corrected for $j=0$ 
in \cite{Berry:2025pswf}
(see Appendix\;E of the published version). 
For the large $\eta$ expansion of 
$\gamma_j$ in \eqref{gamma-from-PSWF}
at fixed $j$, we find 
\be 
	\label{eq-large-eta-fixq}
	\gamma_j(\eta) \,=\, 
    1 - A_j \, \textrm{e}^{- 2 \eta} \,\eta^{j+1/2} 
    \bigg[\,
	1 + \frac{B_j}{\eta} + \frac{C_j}{\eta^2} 
        + O\big(1/\eta^3\big)
	\bigg]
	\ee 
	where
	\begin{equation}
	\label{eq-large-eta-fixq-AB}
	A_j = \frac{\sqrt{\pi}\; 2^{3j+2} }{j! }
	\;\;\;\qquad\;\;\;
	B_j = - \frac{6 j^2 +6 j +7}{16}
	\end{equation}
        and
	\be 
	\label{eq-large-eta-fixq-C}
	C_j = \frac{36j^4-8j^3-236j-91}{
    512} \;.
	\ee
The expressions for $B_j$ and $C_j$ 
in (\ref{eq-large-eta-fixq-AB}) 
and (\ref{eq-large-eta-fixq-C})
were obtained with assistance from ChatGPT (version 6.1 Sol Ultra),
taking into account the $j=0$ correction of \cite{Berry:2025pswf}.
We omit their analytical derivation here. 
To check them numerically,
from (\ref{eq-large-eta-fixq})
we introduce respectively 
\bea
\label{cal-M-1-def}
\mathcal{M}^{(1)}_j(\eta)
& \equiv &
\frac{1}{B_j/\eta}
\left(\,
	\frac{ 1-\gamma_j(\eta) }{ A_j \, \textrm{e}^{- 2 \eta} \,\eta^{j+1/2} }
    -1
    \right)
\\
\label{cal-M-2-def}
\rule{0pt}{.8cm}
\mathcal{M}^{(2)}_j(\eta)
& \equiv &
\frac{1}{C_j/\eta^2}
\left(\,
	\frac{ 1-\gamma_j(\eta) }{ A_j \, \textrm{e}^{- 2 \eta} \,\eta^{j+1/2} }
    -1-\frac{B_j}{\eta}
    \right) .
\eea
The results for these quantities 
from our numerical data are shown in Fig.\,\ref{fig:coefs_check}.
They tend to $1$ as $\eta \to \infty$,
for the values of $j$ displayed in the figure. 
We have also explored higher values of $j$ 
and observed the same behaviour.
%hence the corresponding curves have not been reported here. 

	By using \eqref{eq-large-eta-fixq} in \eqref{S_free_fermion}
    and taking $\eta\to\infty$ at fixed $q$,
    in Appendix\;\ref{app_large_eta_fixed_q} we find
    the following expansion	  
    for the symmetry resolved entanglement entropy 
	\be
    \label{eq:Sq_largeEta}
	S(q) \,=\,
    \frac{P_{1,1}  \log(\eta) + P_{1,2}}{\eta} 
    +
    \frac{P_{2,1}  \log(\eta) + P_{2,2}}{\eta^2}
    + 
    \frac{P_{3,1}  \log(\eta) + P_{3,2}}{\eta^3}
    +
    O \bigg( \frac{ \log(\eta) }{\eta^4} \bigg) 
	\ee
	where we have introduced
\bea
\label{eq:P11_P12_P21}
P_{1,1} &=& \frac{q}{8} 
\;\;\;\qquad\;\;\;
P_{1,2} \,=\,  \frac{q}{8} \, \big[\, 1 - \log(q/8) \big]  
\;\;\;\qquad\;\;\;
P_{2,1} \,=\, \frac{9q^2}{64}
\\
\rule{0pt}{.8cm}
\label{eq:P22}
P_{2,2} 
&=& 
\frac{3q^2}{128} - \frac{5q^2}{64}\, \log\!\left(\frac{q}{8}\right)-
\frac{q(q-1)}{64}\, \log\!\left( \frac{q(q-1)}{64} \right)
-\frac{q(q+1)}{64}\,\log\!\left( \frac{q(q+1)}{64} \right) 
   \\
   \rule{0pt}{.8cm}
   \label{eq:P31}
   P_{3,1} 
   &=& \frac{q(17+22q^2)}{128} \,.
\eea
The expression for $P_{3,2}$,
which also involves $C_j$ in (\ref{eq-large-eta-fixq-C}), 
is lengthy and not very illuminating, 
hence it is not reported here.
The expansion (\ref{eq:Sq_largeEta}) provides the 
red, darker green and magenta dashed curves in Fig.\,\ref{fig:SqAndPqMerged},
as described in the corresponding discussion in the main text of Sec.\,\ref{sec_schro_theory}.
It is worth remarking that, 
since  $P_{1,1}$ depends on $q$ in (\ref{eq:Sq_largeEta}),
the equipartition of the entanglement entropy \cite{Xavier:2018kqb}
is broken in this regime at leading order.

A similar analysis 
can be performed for the symmetry resolved R\'enyi entropies,
by using  \eqref{eq-large-eta-fixq} in (\ref{Sn_free_fermion}).
The relevant steps are reported in Appendix\;\ref{app_large_eta_fixed_q}.
For $n > 1$ we find 
\bea
\label{eq:Largeq-mainAll}
S_n(q) &=&  
\frac{n}{n-1} \left(
\frac{Q_{1}}{\eta}+ \frac{Q_{2}}{\eta^2} + \frac{Q_{3}}{\eta^3}
\right)
\\
\rule{0pt}{.8cm}
& & -\,
\frac{1}{n-1}
\Bigg[
\frac{R_{n;1}}{\eta^n} 
\Bigg(
1 + \frac{U_{n; 1}}{\eta} + \frac{U_{n;2}}{\eta^2}
\Bigg)
+
\frac{R_{n;2}}{\eta^{2n}} 
\Bigg(
1 + \frac{T_{n; 1}}{\eta} 
\Bigg)
+ 
\frac{R_{n;3}}{\eta^{3n}} 
\Bigg]
+ O\big(1/\eta^4\big) 
\nn 
\eea
where
\be
\label{eq:Qn123}
Q_{1} =  \frac{q}{8} 
\;\qquad \;
Q_{2} = \frac{15q^2}{128}
\;\qquad\;
Q_{3} = \frac{q(75+101q^2)}{768}
\ee
and
\bea 
\label{eq:Rn12}
R_{n;1} &=& \bigg( \frac{q}{8}\bigg)^n  
\hspace{1.5cm}
R_{n;2} = 
-\frac{q^n}{2^{6 n}}  
\left[ \,\frac{q^{n}}{2} - (q-1)^n - (q+1)^n \right]
\\ 
\rule{0pt}{.8cm}
\label{eq:Rn3}
R_{n;3} & = & 
\frac{q^{n}}{2^{9n}}\,
\bigg\{\,
 \frac{ q^{2n} }{3} 
 - q^n \big[ (q-1)^n  + (q+1)^{n} \big]
 \\
 & & \hspace{1.8cm}
+ \,
 (q^2-1)^n 
+
\big[(q-2)(q-1)\big]^n  
+ 
\big[(q+2) (q+1)\big]^n
\bigg\} 
\nn
\eea
and
\bea 
\label{eq:Un1-Un2}
U_{n;1} &=& \frac{3nq}{4}
  \hspace{2.5cm}
U_{n;2} =
\frac{n (35+30q^2+18nq^2)}{64}
  \\
\label{eq:Tn1}
  \rule{0pt}{.8cm}
T_{n;1} &=& 
\frac{3n}{4}
\left[\, 1+2q +\frac{4(q-1)^n-q^{n}}{q^{n}-2(q-1)^n-2(q+1)^n} \, \right] .
\eea

For integer $n \geqslant 2$, the expansion  \eqref{eq:Largeq-mainAll}
significantly simplifies to 
\be 
\label{eq:Sqrenyi_largeEta}
S_n(q) = \frac{n}{n-1} 
\left[\,
\frac{Q_1}{\eta}
+ 
\frac{Q_2 - \delta_{n,2} R_{2;1}/2 }{\eta^2}
+ 
O\big(1/\eta^3\big) 
\,\right]
\ee 
whose r.h.s.
with $O\big(1/\eta^3\big) $ discarded
provides the 
dashed red lines in  Fig.\,\ref{fig:Sn-q-fixed}.

 \begin{figure}[t!]
    \vspace{-.5cm}
    \hspace{-1.2cm}
    \includegraphics[width=1.08\linewidth]{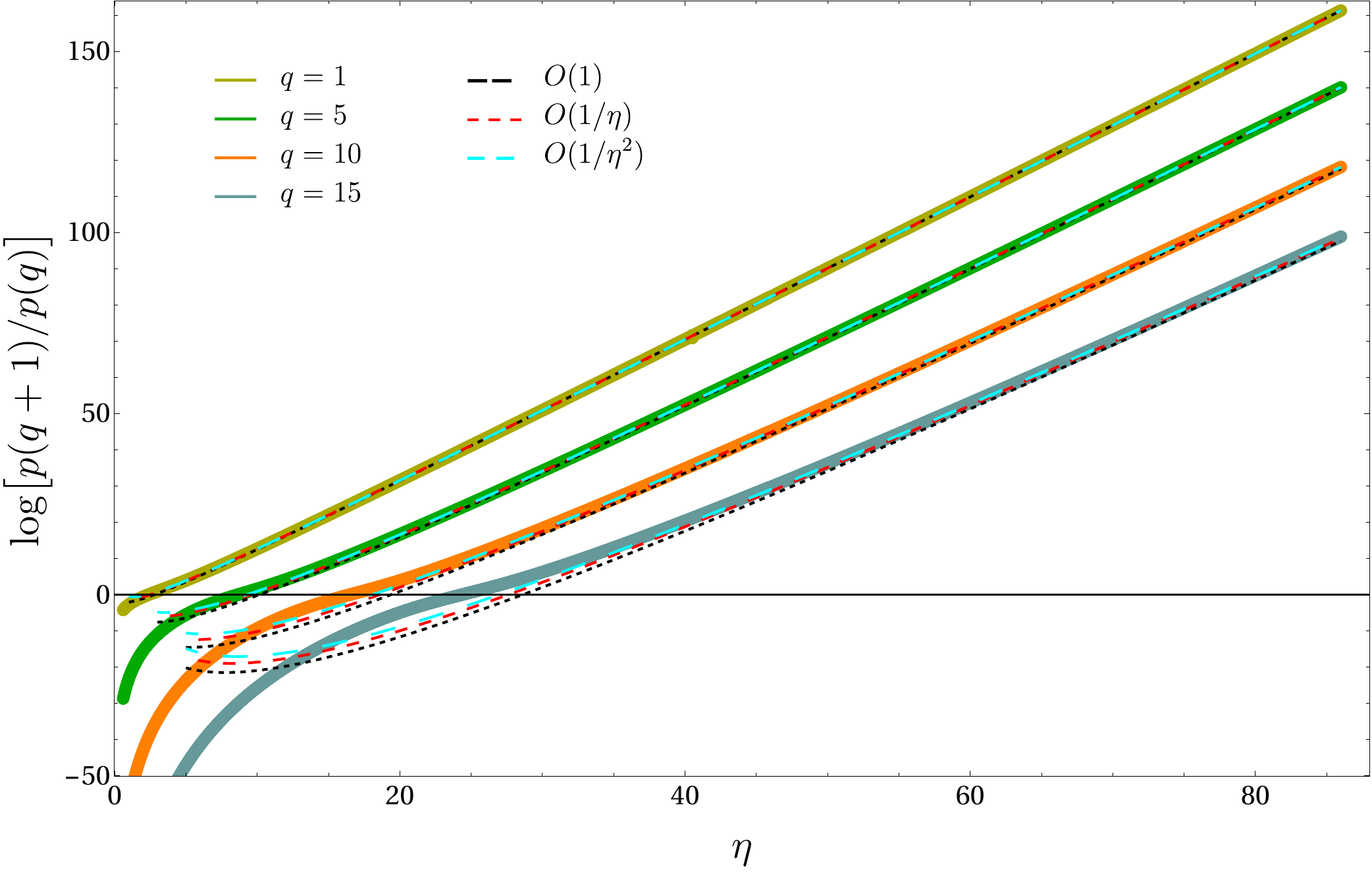}
    \vspace{-.4cm}
	\caption{
    The logarithm $\log\!\big[p(q+1)/p(q)\big]$ and its asymptotic behavior 
    for large values of $\eta$, obtained from (\ref{eq:pqratioExp}).
    }
    \label{fig:pqRatio}
\end{figure}

   The replica limit $n \to 1$ of (\ref{eq:Largeq-mainAll}) gives
   the expansion of $S(q)$ in \eqref{eq:Sq_largeEta}, as expected,
   and this result employs the fact that the expressions between 
   (\ref{eq:Qn123}) and (\ref{eq:Tn1}) satisfy 
\be
\label{Q123-consistency}
Q_1 = R_{1;1}
\;\;\qquad\;\;
Q_2 = R_{1;1} U_{1;1} + R_{1;2}
\;\;\qquad\;\;
Q_3 = R_{1;1} U_{1;2} + R_{1;2} T_{1;1} + R_{1;3}\,.
\ee

Combining (\ref{log-Lambda-max}) with the limit $n \to +\infty$ 
of (\ref{eq:Sqrenyi_largeEta}), 
for the largest eigenvalue 
in this regime we obtain
\be
\label{lambda-max-large-eta}
    \lambda_{\textrm{\tiny max}}(q) 
    = 1 - \frac{Q_1}{\eta} + \frac{Q_1^2 - 2Q_2}{2\eta^2}+ O(1/\eta^3)
\ee
where we remark that $Q_1>0$, from (\ref{eq:Qn123}).
The approximation provided by (\ref{lambda-max-large-eta}) 
gives the dashed orange curves in Fig.\,\ref{fig:Sym-res-specrta}.

The expansion \eqref{eq-large-eta-fixq} allows us to study also the 
asymptotic behaviour of $p(q)$ 
in \eqref{p_free_fermion}
and this analysis has been reported in Appendix\;\ref{app_large_eta_fixed_q}.
When $\eta \gg q$,
for the ratio $p(q+1)/p(q)$ we find the following expansion 
(see (\ref{eq:pqratio}) and \eqref{eq:pqratioExp-App})
	\bea
	\label{eq:pqratioExp}
        \frac{p(q+1)}{p(q)}
        &=& 
		\frac{\textrm{e}^{2 \eta }}{A_q \;\eta^{q+\frac{1}{2}}} 
		\bigg[ \,
        1 
        + 
        \frac{1}{\eta} 
        \bigg( \frac{6q^2+6q + 9}{16} \bigg)
		\\
        \rule{0pt}{.7cm}
		& & \hspace{2.5cm}
        +\,\frac{1}{\eta^2} \bigg( 
		\frac{281 + 548 q + 264 q^2 + 152 q^3 + 36 q^4}{512} \bigg) 
        + O \big(1/\eta^3\big)\bigg]
        \nn
	\eea
    where $A_j$ is defined in (\ref{eq-large-eta-fixq-AB}).
    The corresponding expansion for $p(q)$ cannot be obtained by inserting the fixed $j$ expansion into the infinite product, as discussed above \eqref{eq:pqratio}.
    
In Fig.\,\ref{fig:pqRatio},
we show $\log[p(q+1)/p(q)]$ as a function of $\eta$, for some values of $q$.
The dashed lines are obtained from the expansion (\ref{eq:pqratioExp})
and $O(1/\eta^k)$ for $k \in  \{0, 1, 2\}$ in the legend indicates 
the last order of the expression within the square brackets in the r.h.s. of 
(\ref{eq:pqratioExp}) that has been included 
to plot  the corresponding dashed curve. 
The leading order approximation is already very good 
and adding subleading corrections does not lead to a significant improvement.
%

	%%%%%%%%%%%%%%%%%%%%%%%%%%%%%%%%%%%%%%%%%%%
 %   \newpage
	\subsection{Large $\eta$ expansion of the 
    sine kernel tau function }
    \label{subsec-tau-large-eta}
	%%%%%%%%%%%%%%%%%%%%%%%%%%%%%%%%%%%%%%%%%%%

In our analysis of the asymptotic behaviours of the quantities introduced in Sec.\,\ref{sec_schro_theory} for large $\eta$,
crucial tools are \eqref{Gn-tau}
and the expansion of the sine kernel tau function  in this regime,
which has been found in \cite{Lisovyy:2018mnj, Bonelli:2016qwg} and reads
\bea
\label{tau-expansion-large-eta}
\tau 
&=&
\frac{\textrm{e}^{4 \textrm{i} \nu_\star \eta} }{(4 \eta)^{2\nu_\star^2}}\,
\big[ G(1-\nu_\star)\, G(1+ \nu_\star) \big]^2\,
\\
& &
\times 
\sum_{n \in \mathbb{Z}}
\frac{1}{(2\pi z)^{2n}}
\left[ \frac{G(1+\nu_\star + n)}{G(1+\nu_\star)} \right]^4
\frac{\textrm{e}^{4\textrm{i}  n \eta}}{(4\textrm{i} \eta)^{2n(n+2\nu_\star)}}
\sum_{k = 0}^{\infty} \frac{\mathcal{D}_k(\nu_\star + n)}{(4\textrm{i} \eta)^k}
\nonumber
\eea
where 
\be
\label{nu-star-main}
\nu_\star = \frac{1}{2\pi \textrm{i}}  \log (1-1/z) 
\ee
the Barnes $G$ function is denoted by $G(x)$
and $\mathcal{D}_k(\nu_\star)$ are polynomials 
that can be obtained through a known procedure. 
The first four polynomials in this sequence are
\be
\label{D-012-def}
\mathcal{D}_0(\nu_\star) = 1
\;\;\;\;\qquad\;\;\;\;
\mathcal{D}_1(\nu_\star) = 4\, \nu_\star^3
\;\;\;\;\qquad\;\;\;\;
\mathcal{D}_2(\nu_\star) = 8\, \nu_\star^6 +10 \, \nu_\star^4 
\ee
and 
\be
\label{D-3-def}
\mathcal{D}_3(\nu_\star) 
\,=\,
\frac{4}{3} \, 
\big(  8\,\nu_\star^9 + 30\,\nu_\star^7 + 33\,\nu_\star^5 + \nu_\star^3    \,\big) \,.
\ee

It is  convenient to write the expansion 
(\ref{tau-expansion-large-eta}) in the following form 
\be
\label{tau-infty-dec}
\tau \,=\, \tilde{\tau}_\infty \, \mathcal{T}_\infty
\ee
where $\tilde{\tau}_\infty$ is defined as \cite{Budylin1996} 
(see also \cite{Abanov-2011,Cheianov-04,Susstrunk_2012,bothner2015asymptotic-OLD})
\be
\label{tau-tilde-infty-def}
\tilde{\tau}_\infty 
\equiv 
\frac{\textrm{e}^{4 \textrm{i} \nu_\star \eta} }{(4 \eta)^{2\nu_\star^2}}\,
\big[ G(1-\nu_\star)\, G(1+ \nu_\star) \big]^2\;
\ee
while  $\mathcal{T}_\infty $ is the following double series
\bea
\label{cal-T-infty-def}
\mathcal{T}_\infty 
& \equiv &
\sum_{n \in \mathbb{Z}}
\frac{1}{(2\pi z)^{2n}}
\left[ \frac{G(1+\nu_\star + n)}{G(1+\nu_\star)} \right]^4
\frac{\textrm{e}^{4\textrm{i}  n \eta}}{(4\textrm{i} \eta)^{2n(n+2\nu_\star)}}
\,\sum_{k = 0}^{\infty} \frac{\mathcal{D}_k(\nu_\star + n)}{(4\textrm{i} \eta)^k} 
\\
\label{cal-T-infty-def-b}
\rule{0pt}{.9cm}
&=&
\sum_{k = 0}^{\infty} \frac{\mathcal{D}_k(\nu_\star)}{(4\textrm{i} \eta)^k} 
+
\sum_{n \geqslant 1}
\frac{\textrm{e}^{4\textrm{i}  n \eta} \, \prod_{j=0}^{n-1} \Gamma(1+\nu_\star +j)^4}{(2\pi z)^{2n} \,(4\textrm{i} \eta)^{2n(n+2\nu_\star)}}
\,\sum_{k = 0}^{\infty} \frac{\mathcal{D}_k(\nu_\star + n)}{(4\textrm{i} \eta)^k} 
\\
& & \hspace{2cm}
+ 
\sum_{n \leqslant -1}
\frac{\textrm{e}^{4\textrm{i}  n \eta} }{(2\pi z)^{2n} \,(4\textrm{i} \eta)^{2n(n+2\nu_\star)} \, \prod_{j=n}^{-1} \Gamma(1+\nu_\star +j)^4}
\,\sum_{k = 0}^{\infty} \frac{\mathcal{D}_k(\nu_\star + n)}{(4\textrm{i} \eta)^k} 
\nonumber
\eea
where the last expression is obtained by using 
the identity $G(z+1) = \Gamma(z) \, G(z)$.

A useful approximate expression for (\ref{cal-T-infty-def-b}) 
can be written by keeping only the summands corresponding to $n=1$ and $n=-1$  in the second and third terms respectively. 
This gives
\be
\label{cal-T-infty-split-101}
\mathcal{T}_\infty 
\simeq
\sum_{k = 0}^{\infty} \frac{\mathcal{D}_k(\nu_\star)}{(4\textrm{i} \eta)^k} 
+
\frac{\textrm{e}^{4\textrm{i}  \eta} \, \Gamma(1+\nu_\star)^4}{(2\pi z)^{2} \,(4\textrm{i} \eta)^{2(2\nu_\star+1)}}
\sum_{k = 0}^{\infty} \frac{\mathcal{D}_k(\nu_\star + 1)}{(4\textrm{i} \eta)^k} 
+ 
\frac{ (2\pi z)^2\, (4\textrm{i} \eta)^{2(2\nu_\star-1)} }{\textrm{e}^{4\textrm{i}  \eta} \, \Gamma(\nu_\star )^4}
\sum_{k = 0}^{\infty} \frac{\mathcal{D}_k(\nu_\star -1)}{(4\textrm{i} \eta)^k} 
\ee
which can be rewritten as follows 
(see e.g. Sec.\,8.1 of \cite{Mintchev:2022xqh} for some technical details)
\bea
\label{cal-T-infty-split-101-bis}
\mathcal{T}_\infty 
&\simeq&
\sum_{k = 0}^{\infty} \frac{\mathcal{D}_k(\nu_\star)}{(4\textrm{i} \eta)^k} 
+
\frac{\textrm{e}^{4\textrm{i}  \eta} \, \Gamma(1+\nu_\star)^2}{ (4 \eta)^{2(2\nu_\star+1)} \, 
	\Gamma(-\nu_\star)^2}
\sum_{k = 0}^{\infty} \frac{\mathcal{D}_k(\nu_\star + 1)}{(4\textrm{i} \eta)^k} 
\nonumber
\\
\label{cal-T-infty-split-101-bis-1}
\rule{0pt}{.8cm}
& & \hspace{1.95cm}
+ \;
\frac{(4\eta)^{2(2\nu_\star-1)} \, \Gamma(1-\nu_\star)^2}{ \textrm{e}^{4\textrm{i}  \eta} \, \Gamma(\nu_\star )^2}
\sum_{k = 0}^{\infty} \frac{\mathcal{D}_k(\nu_\star -1)}{(4\textrm{i} \eta)^k} 
\,\equiv\,
1 + \widetilde{\mathcal{T}}_\infty
\eea
where the constant term $1$ in the last step
corresponds to the $k=0$ term  in the first series.

%%%%%%%%%%%%%%%%%%%%%%%%%%%%%%%%%%%%%%%%%%%
%\newpage
\subsection{Large $\eta$ expansion of the charged moments
}
\label{sec-large-eta-charged-moments}
%%%%%%%%%%%%%%%%%%%%%%%%%%%%%%%%%%%%%%%%%%%

The expansion of the sine kernel tau function as  $\eta \to \infty$ 
discussed in Sec.\,\ref{subsec-tau-large-eta}
allows us to study the logarithm of the charged moments $G_n(\alpha)$ in \eqref{log-Zn-alpha} in the same regime.
By using (\ref{tau-infty-dec}), (\ref{tau-tilde-infty-def}) 
and (\ref{cal-T-infty-split-101-bis-1})
in \eqref{Gn-tau},
the expansion of  $G_n(\alpha)$ for large $\eta$
can be written as 
\be
\label{entropies-tau-dec-large-eta} 
G_n(\alpha)
= 
G_{n,\infty} (\alpha) 
+
\widetilde{G}_{n,\infty} (\alpha) 
\ee
where we have introduced 
\bea
\label{G_n_infty_def1}
G_{n,\infty} (\alpha) 
&\equiv&
\lim_{\epsilon, \delta \to 0}\,
\frac{1}{2\pi \textrm{i}} \oint_{\mathfrak{C}}
g_{n}(\alpha, z) \,
\partial_z \log( \tilde{\tau}_\infty )
\, \textrm{d}z
\\ 
\rule{0pt}{.8cm}
\label{G_n_infty_def2}
\widetilde{G}_{n,\infty} (\alpha) 
&\equiv&
\lim_{\epsilon, \delta \to 0}\,
\frac{1}{2\pi \textrm{i}} \oint_{\mathfrak{C}}
g_{n}(\alpha, z) \,
\partial_z \log \! \big( 1 + \widetilde{\mathcal{T}}_\infty \big)
\, \textrm{d}z 
\eea
in terms of (\ref{gn-alpha-gamma-def}) 
and of the contour integral described in the text below (\ref{complex-integral-sum}).

The computation in (\ref{G_n_infty_def1}) 
is described in Appendix\;\ref{Gninfty}
and the result reads
\be 
\label{eq:Gnalphainf1}
G_{n,\infty}( \alpha) 
\,=\,
\textrm{i} \,\frac{2 \alpha}{ \pi } \, \eta
- 
\left[\,
\frac{1}{6} \left( n - \frac{1}{n} \right) + 
\frac{2}{n} 
\left( \frac{\alpha}{2 \pi} \right)^2 
\,\right]
\log (4 \eta)
+ Y_n(\alpha)  
\ee
where the constant $Y_n(\alpha)$ is defined as 
\be 
\label{UpsilonIntegral}
%I_3(\alpha) = 
Y_n(\alpha)  
\,\equiv\; 
\textrm{i}\, n
\int_{- \infty}^\infty 
\big[ 
\tanh(\pi w) 
- \tanh( \pi n w + \textrm{i}\alpha/2 ) 
\,\big] \,
\log \!\left(
\frac{\Gamma( 1/2 +\textrm{i}w )}{ \Gamma( 1/2 - \textrm{i}w )}
\right)
\textrm{d}w
\ee 
which satisfies $Y_1(0)=0$.
The expression (\ref{UpsilonIntegral}) at $\alpha=0$
is related to \eqref{En-def} as follows
\be
\label{relation-En-and-Yn-at-0}
E_n = \frac{Y_n(0)}{1-n} \;.
\ee

The expression (\ref{eq:Gnalphainf1}) for the logarithm of the charged moments has been found in \cite{Bonsignori:2019naz,Fraenkel:2019ykl} 
also for the lattice model given by 
the free fermionic chain in one dimension on the infinite line
when the subsystem is a block of  $L$ consecutive sites (see \cite{Eisler:2009vye} for a review on the bipartite entanglement 
in this lattice model and also \cite{Estienne:2020txv} for related results).
The analysis performed in \cite{Bonsignori:2019naz} is based on the 
application of the (generalised) Fisher-Hartwig conjecture  \cite{Fisher-69,Basor-91,Basor-94}
in the context of entanglement, 
as done in 
\cite{Jin:2004zzi,Keating2004:erm,Calabrese-Essler-10} for the entanglement entropies. 
Specifically, the expression 
(\ref{eq:Gnalphainf1}) coincides with  Eq.\,(3.18) of \cite{Bonsignori:2019naz} after the identification $\kappa_{\textrm{\tiny F}} L \equiv 2 \eta$ in the limit given by $L \to \infty $ and $\kappa_{\textrm{\tiny F}} \to 0$ with $\kappa_{\textrm{\tiny F}} L$ fixed 
\cite{EislerPeschelProlate,Abanov-2011,Krasovsky-11}, 
where $\kappa_{\textrm{\tiny F}} = \textrm{arccos}(h) \in (0,\pi)$ is the Fermi momentum, which is determined by the chemical potential $h$.
The relation with lattice results in the chain of free fermions on the line is further discussed in Appendix\;\ref{app_xxchain}.

We remark that 
the R\'enyi entropies $S_A^{(n)}$
are proportional to $G_n(0)$ 
(see (\ref{SA-n-from-G(0)}));
hence, the oscillations of $S_A^{(n)}$ in $\eta$
observed for $n \neq 1$
(that have been studied in \cite{Mintchev:2022xqh}
following \cite{Calabrese:2009us,Calabrese-Essler-10})
occur in $G_n(0)$ for $n \neq 1$ as well.

The expression \eqref{G_n_infty_def2} can be expanded for large $\eta$
by adapting the procedure employed in \cite{Mintchev:2022xqh}
to study the entanglement entropies in this asymptotic regime.
The details of this analysis are reported 
in Appendix\;\ref{GnTildeInfty}. 
A convenient form for 
the expansion of \eqref{G_n_infty_def2} is
\begin{equation}
\label{expansionGtilde}
    \widetilde{G}_{n,\infty}(\alpha) = \widetilde{G}_{n,\infty,0}(\alpha)+\frac{\widetilde{G}_{n,\infty,1}(\alpha)}{\eta}+\frac{\widetilde{G}_{n,\infty,2}(\alpha)}{\eta^2}
    +O\big(1/\eta^3\big)
\end{equation}
where $\widetilde{G}_{n,\infty,N}(\alpha)$ with $N\in\{0,1,2\}$ 
are functions of $\eta$. 
These functions are derived in Appendix\;\ref{GnTildeInfty}
(see \eqref{Gnalpha-infty-integral-0},
\eqref{Gnalpha-infty-integral-1} 
and \eqref{Gnalpha-infty-integral-2})
and can be written as 
\begin{equation}
\label{tilde-G-splitting}
    \widetilde{G}_{n,\infty,N}(\alpha) 
    = 
    \widetilde{G}_{n,\infty,N,a}(\alpha)+\widetilde{G}_{n,\infty,N,b}(\alpha)
    \;\;\;\qquad\;\;\;
    N\in\big\{0,1,2 \big\}
\end{equation}
where $\widetilde{G}_{n,\infty,N,a}(\alpha)$ are independent of $\eta$ 
and their explicit expressions read
\bea
\label{Gnalpha-infty-0-a}
    \widetilde{G}_{n,\infty,0,a} 
    &=& 0
    \\
    \label{Gnalpha-infty-1-a}
    \widetilde{G}_{n,\infty,1,a} 
    &=&
    \textrm{i}\, \frac{\alpha}{8 \pi } 
    \left[ \,
    \frac{1}{n^2} \left( 1 - \frac{\alpha^2}{\pi^2}  \right) 
    - 1  
    \,\right]
    \\
    \rule{0pt}{.8cm}
    \label{Gnalpha-infty-2-a}
    \widetilde{G}_{n,\infty,2,a} 
    &=&
    - \frac{15 \alpha ^4+30 \pi ^2 \alpha ^2 (n^2-1)
    +\pi ^4 (3 n^4-10 n^2+7)}{384 \,\pi ^4 \, n^3} \;.
\eea
The terms depending on $\eta$ in (\ref{tilde-G-splitting}) 
are given by
\bea
\label{Gnalpha-infty-0-b}
\widetilde{G}_{n,\infty,0,b} (\alpha) 
&=&
\sum_{j =1}^\infty \frac{(-1)^{j+1}}{j} 
\sum_{k=0}^{\infty}
\Big[\,
\mathcal{R}_{k}(-\alpha)^j \,
\textrm{e}^{- 4 \textrm{i} \eta j }
+
\mathcal{R}_{k}(\alpha)^j \,
\textrm{e}^{4 \textrm{i} \eta j}
\,\Big]
\\
\rule{0pt}{.8cm}
\label{Gnalpha-infty-1-b}
    \widetilde{G}_{n,\infty,1,b}(\alpha) 
    &=&
    \frac{\ri}{4}
    \sum_{j=1}^\infty(-1)^{j}\sum_{k=0}^\infty
    \Big[\,
    \mathcal{R}_{k}(-\alpha)^{j} \textrm{e}^{-4\textrm{i}\eta j} \,
    \mathcal{P}_1\big|_{\tilde{y}_{-k-1}}
    -
    \mathcal{R}_{k}(\alpha)^{j} \textrm{e}^{4\textrm{i}\eta j}\,
    \mathcal{P}_1\big|_{\tilde{y}_{k}}
    \,\Big]
    \hspace{1cm}
\\
\rule{0pt}{.8cm}
\label{Gnalpha-infty-2-b}
    \widetilde{G}_{n,\infty,2,b}(\alpha)
    &=&
    \sum_{j=1}^\infty \frac{(-1)^{j}}{16}
    \sum_{k=0}^{\infty}
\Big[\,
\mathcal{R}_{k}(-\alpha)^j \,
\textrm{e}^{- 4 \textrm{i} \eta j }
\widetilde{\mathcal{D}}_{2,j-1}^+\big|_{\tilde{y}_{-k-1}}
+
\mathcal{R}_{k}(\alpha)^j \,
\textrm{e}^{4 \textrm{i} \eta j}
\widetilde{\mathcal{D}}_{2,j-1}^-\big|_{\tilde{y}_{k}}
\,\Big]\,
\phantom{xxxxx}
 %\widetilde{\mathcal{D}}_{2,j-1}^-\big|_{\tilde{y}_{k}}
\eea
that are expressed in terms of
\be
\label{R-ratio-Omega-def}
\mathcal{R}_{k}(\alpha)
\equiv
\frac{\Omega\big( [k+1/2 + \alpha/( 2 \pi)]/n  -1/2\big)}{
(4\eta)^{4[k+1/2 + \alpha/(2\pi) ]/n }}
\;\;\;\qquad\;\;\;
\Omega(z) \equiv \frac{ \Gamma(1+z)^2 }{ \Gamma(-z)^2 }
\ee
and of the polynomials 
\be
    \mathcal{P}_1 \equiv 
    12\, y^2 - 1  
    \;\;\;\qquad\;\;\; 
    \widetilde{\mathcal{D}}_{2,j-1}^\pm 
    \equiv
    \frac{j}{2}\,\big(12y^2-1\big)^2 \mp 10 \,\textrm{i}\, y \,(4y^2-1)
\ee
that are evaluated at $y = \tilde{y}_k $, defined as follows
\be
\label{tilde-y-k-def}
    \tilde{y}_k  \equiv  
    \frac{\textrm{i}}{n} 
    \left(  k + \frac{\alpha}{2\pi} + \frac{1}{2} 
 \,\right)  .
\ee
The sums \eqref{Gnalpha-infty-0-b}--\eqref{Gnalpha-infty-2-b} are understood as formal large $\eta$ expansions. For fixed $n>0$ and $|\alpha|<\pi$, an approximation to a given order is obtained by retaining only the terms whose powers of $1/\eta$ lie within the desired order.

In order to find the terms between $O(1)$ and $O(1/\eta)$
we must select the summation indices $j$ and $k$ 
such that the exponent of $1/\eta$ in the corresponding term 
of \eqref{Gnalpha-infty-0-b}, 
which depends on both $j$ and $k$ 
because it comes from $\mathcal{R}_{k}(\pm\alpha)^j$,  
is at most one.
For instance, considering the $n=1$ case with $\alpha \in (0,\pi)$, 
the relevant terms spanning the window between 
$O(1)$ and $O(1/\eta)$ 
are determined by $k=0$ and 
\be
 j \in \left\{ 1, \dots \, ,\left\lfloor \frac{1}{2 ( 1 \pm \alpha/ \pi)} \right\rfloor \right\} .
\ee
The leading oscillatory contribution 
in (\ref{Gnalpha-infty-0-b})
corresponds to the pair $(k,j)=(0,1)$ 
and reads
\be 
\label{Gnalpha-infty-first-term}
\widetilde{G}_{n,\infty,0}^{\,(1,0)} (\alpha) 
\,\equiv \,
\mathcal{R}_0(-\alpha) 
\,\textrm{e}^{- 4 \textrm{i} \eta   }
\\
+ 
\mathcal{R}_0(\alpha) 
\,\textrm{e}^{4 \textrm{i} \eta  } \,.
\ee

Considering the double scaling limit discussed in 
Appendix\;\ref{app-double-scaling-limit}, 
the expression in (\ref{Gnalpha-infty-first-term})
corresponds to 
Eq.\,(3.31) of \cite{Bonsignori:2019naz}.
Let us remark that, 
within the correspondence described 
in Appendix\;\ref{app-double-scaling-limit}, 
our analysis provides 
higher order corrections than those 
considered in \cite{Bonsignori:2019naz}, 
as for the entanglement entropies in this setup, 
for which the results of \cite{Mintchev:2022xqh} 
include higher order corrections with respect to 
the double scaling limit of the results 
for the fermionic chain reported in 
\cite{Calabrese-Essler-10}.

\begin{figure}[t!]
	\begin{minipage}{0.99\textwidth}
		\vspace{-.5cm}
        \hspace{-1.2cm}
		\includegraphics[width=1.11\textwidth]{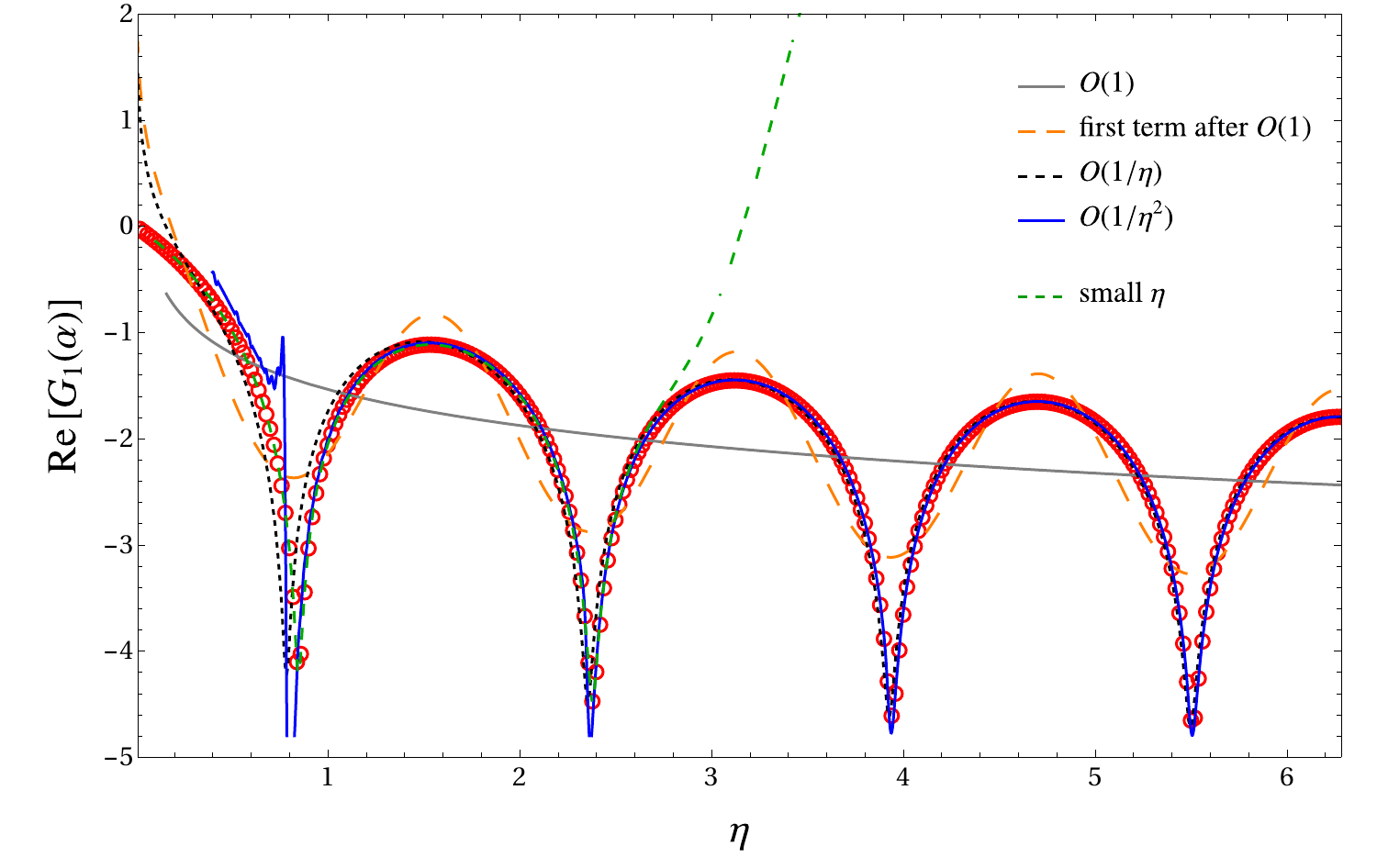}
	\end{minipage}
	\vspace{1cm}\\ 
	\begin{minipage}{0.99\textwidth}
		\vspace{-.5cm}
        \hspace{-1.2cm}
		\includegraphics[width=1.11\linewidth]{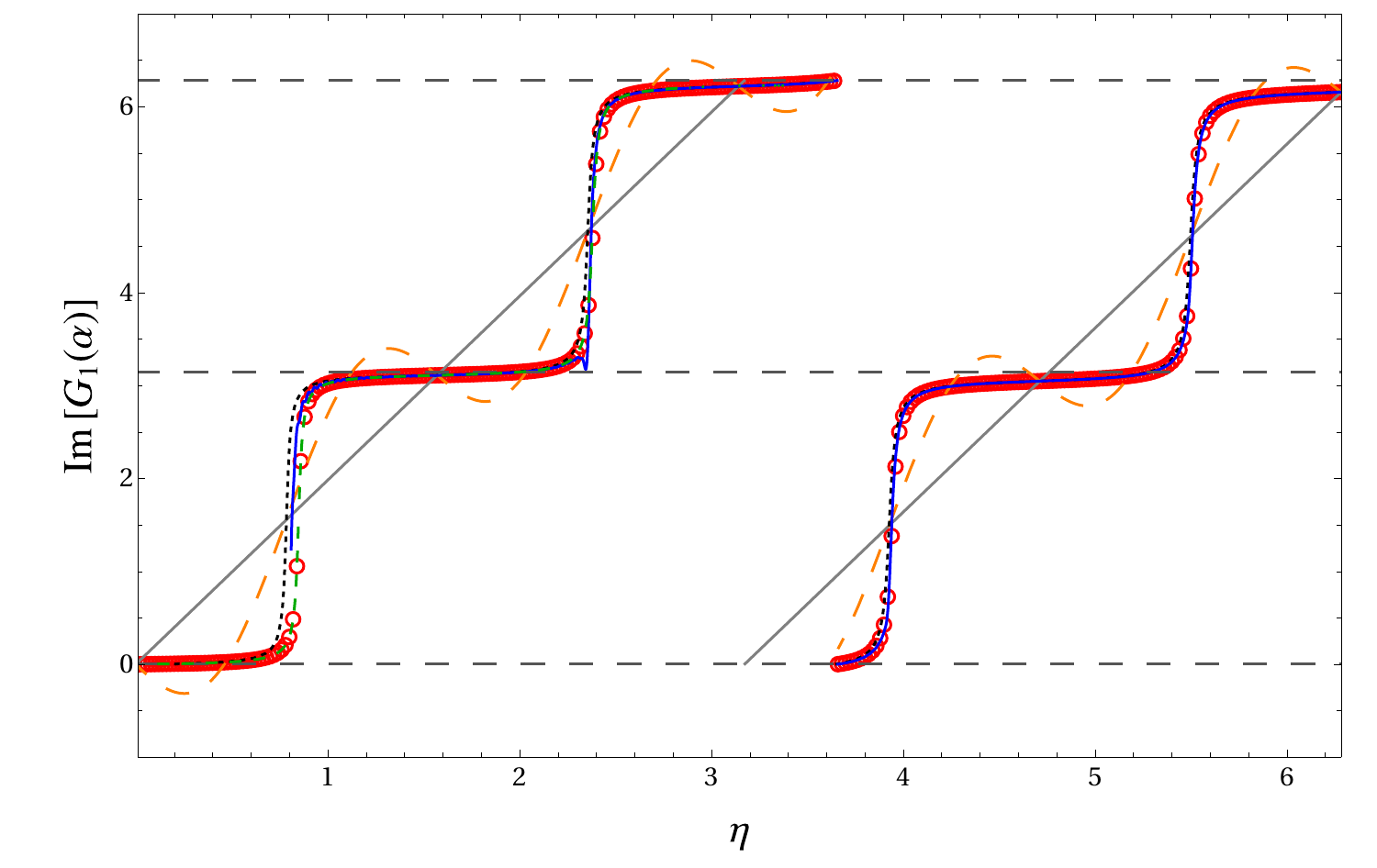}
	\end{minipage}
	\caption{Real part (top) and imaginary part (bottom) of 
    $G_1(\alpha)\big|_{\alpha = 0.99 \pi}$ as functions of $\eta$.
    }
    \label{fig:ReImG1vsEta}
\end{figure}

\begin{figure}[t!]
	\begin{minipage}{0.99\textwidth}
		\vspace{-.5cm}
        \hspace{-1cm}
		\includegraphics[width=1.11\linewidth]{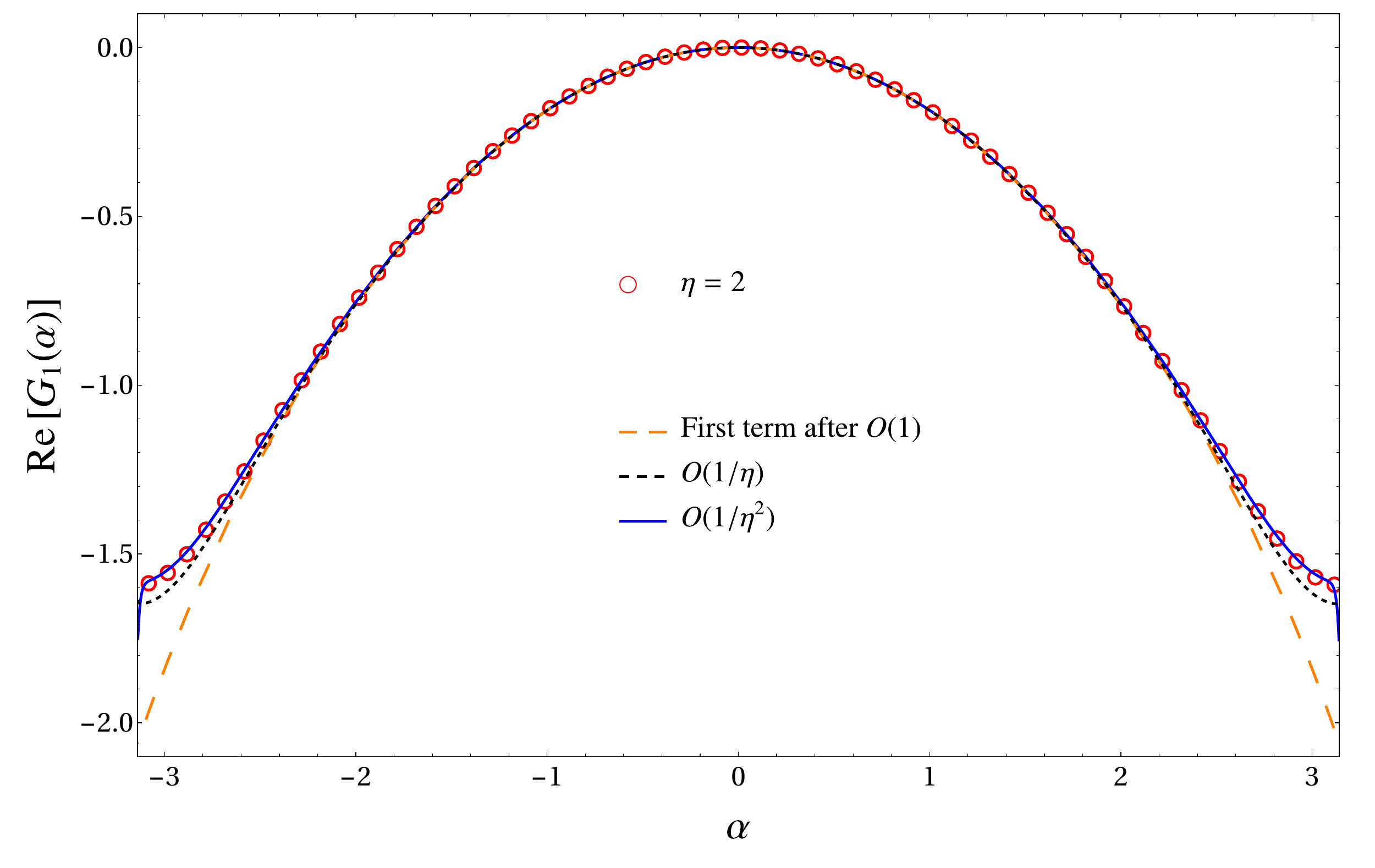}
	\end{minipage}
	\vspace{1cm}\\
	\begin{minipage}{0.99\textwidth}
		\vspace{-.5cm}
        \hspace{-1cm}
		\includegraphics[width=1.11\linewidth]{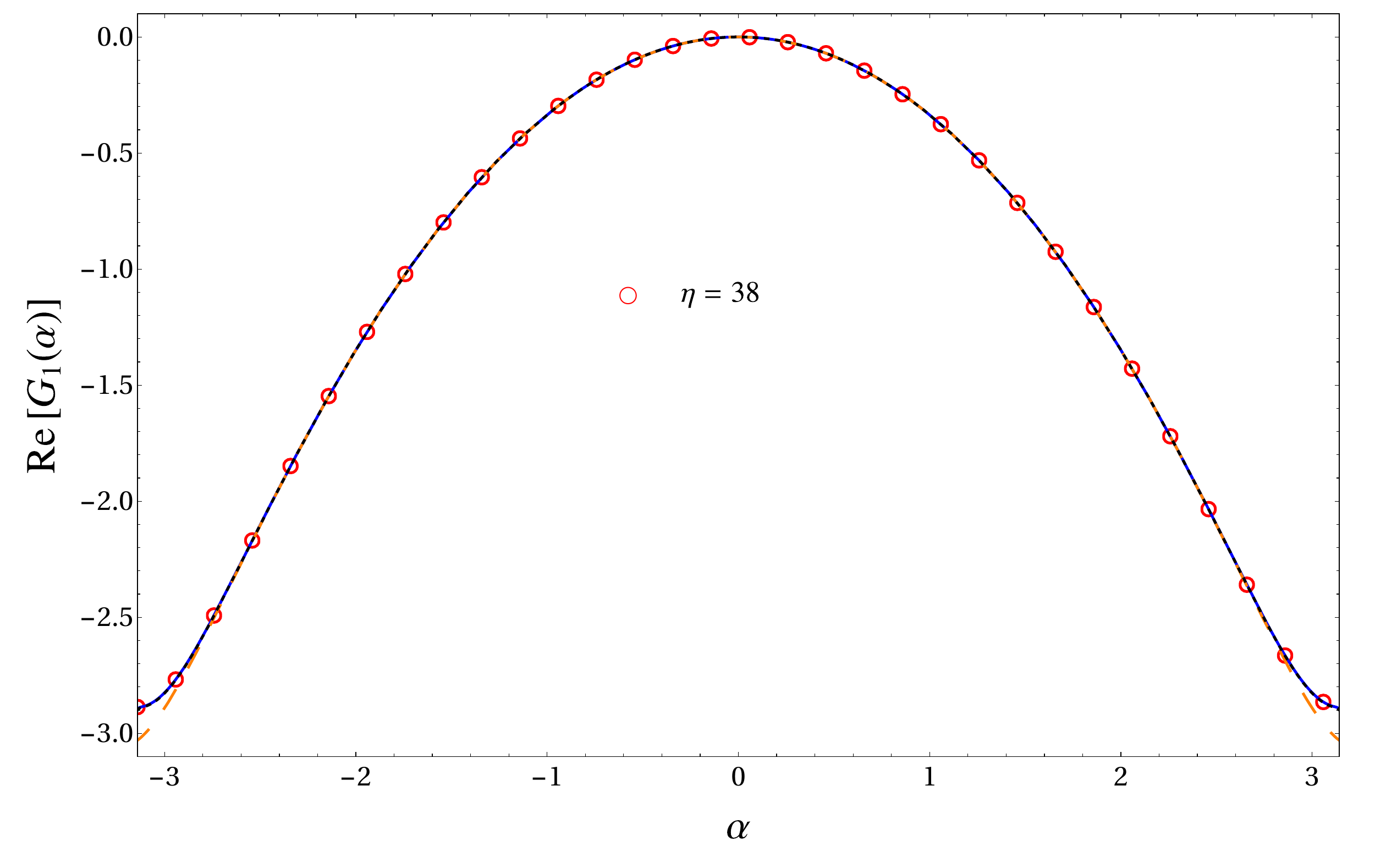}
	\end{minipage}
	\caption{
    Real part of $G_1(\alpha)$ as a function of $\alpha$, 
    for $\eta = 2$ (top) and $\eta = 38$ (bottom).
    }
    \label{fig:ReImG1vsAlpha}
\end{figure}

    In Fig.\,\ref{fig:ReImG1vsEta} and Fig.\,\ref{fig:ReImG1vsAlpha} we benchmark the analytical expansions against the exact numerical results for $G_1(\alpha)$ (red circles), computed via the procedure outlined in Sec.\,\ref{sec_schro_theory} (see \eqref{Z-alpha-num}--\eqref{Fourier-numerical}). Specifically, 
    in the top and bottom panels of Fig.\,\ref{fig:ReImG1vsEta} 
    we show respectively the real and imaginary parts of $G_1(\alpha)$ as functions of $\eta$ at fixed $\alpha = 0.99\pi$, 
    comparing the data with the asymptotic predictions
    (in the bottom panel, the horizontal dashed gray lines correspond to $0$, $\pi$ and $2\pi$).
    While neither the leading contribution $G_{1,\infty}(\alpha)$ in \eqref{eq:Gnalphainf1} (gray line) nor the subleading correction from \eqref{Gnalpha-infty-first-term} (orange dashed line) captures the data at this value of $\alpha$, systematically including the terms in \eqref{expansionGtilde} for $\widetilde{G}_{1,\infty}(\alpha)$ up to order $O(1/\eta)$ (black dashed line) and $O(1/\eta^2)$ (blue solid line) successfully accounts for the large $\eta$ regime, whereas the small $\eta$ behavior is well described by the tau function expansion of Sec.\,\ref{sec_small_eta} (see  \eqref{SmallEtaGn}) and is depicted as a green dashed line. 
        Complementarily, Fig.\,\ref{fig:ReImG1vsAlpha} shows 
        $\text{Re}[G_1(\alpha)]$ as a function of $\alpha$ 
        for $\eta = 2$ (top panel) and $\eta = 38$ (bottom panel) using the same color scheme. 
    Around $\alpha = 0$, the first subleading correction 
    (orange dashed line, which corresponds to the approximation of \cite{Bonsignori:2019naz} in the double scaling limit discussed in Appendix\;\ref{app-double-scaling-limit}) already matches the numerical data over an interval that broadens as $\eta$ increases, 
    whereas higher order corrections are needed as 
    $|\alpha|$ approaches $\pi$, 
    with the $O(1/\eta^2)$ curve required at $\eta = 2$ 
    and the $O(1/\eta)$ approximation 
    already proving sufficient at $\eta = 38$.

\clearpage

We performed the same comparison for $n=2$,
but omit the results because they are qualitatively similar to those 
for $n=1$ in 
Fig.\,\ref{fig:ReImG1vsEta} and Fig.\,\ref{fig:ReImG1vsAlpha}.
 The similarity between the results for $G_1(\alpha)$ and $G_2(\alpha)$ near $\alpha=\pi$ is consistent with the relation $Z_2(\pi)=Z_1(\pi)$, 
 which follows 
 from \eqref{Zn-alpha-fermions} and the identity 
 $(1-\gamma_j)^2+\gamma_j^2\mathrm e^{\mathrm i\alpha} 
 = (1-\gamma_j)+\gamma_j\mathrm e^{\mathrm i\alpha}-\gamma_j(1-\gamma_j)(1+\mathrm e^{\mathrm i\alpha})$
 specialised to $\alpha =\pi$.

%%%%%%%%%%%%%%%%%%%%%%%%%%%%%%%%%%%%%%%%%%%
%\newpage
\subsection{Large $q$ regime}
\label{sec_large_eta_large_q}
%%%%%%%%%%%%%%%%%%%%%%%%%%%%%%%%%%%%%%%%%%%

            In order to approximate $\mathcal{Z}_n(q)$ 
            in \eqref{charged-moments-fouries-transf},
			we consider the charged moments
            $Z_n(\alpha) = \textrm{e}^{G_n(\alpha)} $ 
            (see (\ref{charged-moments-def}) and (\ref{log-Zn-alpha}))
            and the decomposition of $G_n(\alpha)$ introduced in 
            \eqref{entropies-tau-dec-large-eta}.
            Following \cite{Bonsignori:2019naz, Murciano:2020vgh},
            where this analysis has been performed in different models,
            we use an approximation procedure in which  
            $G_n(\alpha)$ is first replaced by $G_{n,\infty}(\alpha)$ 
            (defined in \eqref{eq:Gnalphainf1}) 
            and then the exponent of the 
            resulting integrand is expanded around $\alpha =0$, 
            retaining the terms up to $O(\alpha^2)$ included. 
In this computation we need 
			\begin{equation}
            \label{Gn-inf-derivatives}
				G_{n,\infty}(0) = -\frac{1}{6}\Bigl(n-\frac{1}{n}\Bigr)\log(4\eta)+\chi_n 
				\;\qquad\;
				G_{n,\infty}'(0) = \textrm{i}\, \frac{2\eta}{\pi}
				\;\qquad\;
				G_{n,\infty}''(0) = - \frac{\log(4\eta)}{\pi^2 \,n} + \chi_{n,2}
			\end{equation}
which follow from \eqref{eq:Gnalphainf1},
with $\chi_n$ and $\chi_{n,2}$ defined 
by the expansion of $Y_n(\alpha)$ 
(see (\ref{UpsilonIntegral}))
for $\alpha \to 0$ as follows
			\begin{equation}
            \label{Yn-derivatives}
				Y_n(\alpha) = \chi_n + \frac{\chi_{n,2}}{2} \, \alpha^2 + O(\alpha^4)
				\;\;\;\qquad\;\;\;
				\chi_n \equiv Y_n(0)
				\;\qquad\;
				\chi_{n,2} \equiv \partial_\alpha^2 Y_n(\alpha) \big|_{\alpha=0}
			\end{equation}
            where $Y'_n(0) = 0 $ has been used.
            From the definition of $Y_n(\alpha)$ in (\ref{UpsilonIntegral}), 
            we have that $\chi_1 = 0$.
            Moreover, from \eqref{En-def},
            the relation (\ref{relation-En-and-Yn-at-0})
            is equivalent to $\chi_n = (1-n) E_n$.

The expression \eqref{eq:Gnalphainf1},
where 
$\partial_\alpha 
\big[ \textrm{Re} \,  G_{n,\infty}(\alpha)\big]\big|_{\alpha=0} =0 $,
satisfies 
			\be 
			\label{eq:DerivativeAlfaGn}
			\partial_\alpha
            \Big[\,
            \textrm{Re} \,  G_{n,\infty}(\alpha)
            +\textrm{i}\, \textrm{Im} \, G_{n,\infty}(\alpha)
            - \textrm{i}\,q\,\alpha
            \,\Big]\Big|_{\alpha=0} 
            = \,
            \textrm{i}\,\bigg(\frac{2\eta}{\pi} - q\bigg) 
			\ee  
which vanishes when $q = 2 \eta/\pi $.
Hence, we consider the approximation of $\mathcal{Z}_n(q)$
close to the stationary point of the integrand, i.e. for 
$q \simeq 2 \eta/\pi $, given by 
			\bea
				\label{eq:Fourier-chargedZ-approximate}
				\widehat{\mathcal{Z}}_n(q) \,
                &=&
                \frac{1}{2\pi}
                \int_{-\pi}^{\pi}
                \exp\!
                \left(
                G_{n,\infty}(0)
                +G_{n,\infty}'(0)\,\alpha
                +\frac{G_{n,\infty}''(0)}{2}\;\alpha^2
                \right)
                \textrm{e}^{-\textrm{i}\alpha q}\;
                \mathrm{d}\alpha 
                \\
                \label{eq:Fourier-chargedZ-approximate-bis}
                \rule{0pt}{1cm}
                &=&
                \frac{1}{\sqrt{ -\, 2\pi \,G_{n,\infty}''(0)} }\;
                \exp\!\left[ 
                G_{n,\infty}(0)
                -
                \frac{(G_{n,\infty}'(0) -\textrm{i} q)^2}{2 G_{n,\infty}''(0)}
                \,\right]
                \\
                \rule{0pt}{.9cm}
                & & \times \, \frac{1}{2}
                \left[\,
                \textrm{erf}
                \left( 
                \frac{G_{n,\infty}'(0) -\textrm{i} q-\pi G_{n,\infty}''(0) }{\sqrt{-\,2G_{n,\infty}''(0)}} 
                \right)
                -
                \textrm{erf}
                \left( 
                \frac{G_{n,\infty}'(0) -\textrm{i} q+\pi G_{n,\infty}''(0) }{\sqrt{-\,2G_{n,\infty}''(0)}} 
                \right)
                \right]
                \nn
			\eea
            where
			$\textrm{erf(x)} \equiv \frac{2}{\sqrt{\pi}} \int_0^x  
            \textrm{e}^{- t^2} \rd t $ is the Gaussian error function.
            Substituting (\ref{Gn-inf-derivatives}) into
            (\ref{eq:Fourier-chargedZ-approximate-bis}), 
            one finds 
			\be
			\label{eq:chargedmoments1}
			\widehat{\mathcal{Z}}_n(q) 
            \,=\,
			\frac{
				\exp\!\Big[
                \chi_n 
                -
                \frac{n \pi^2 (q - 2 \eta/\pi  )^2 }{
                2 \log(4 \eta )-2 n \pi^2 \chi_{n,2} }\Big]
			}{(4 \eta)^{\frac{n^2-1}{6n}}
            \sqrt{ 2 \log(4\eta) / (n \pi )  - 2 \pi \chi_{n,2}   }}\;
			\frac{\textrm{erf} (W_+)  -\textrm{erf} (W_-)}{2}
			\ee
            where we have introduced
			\be 
			\label{eq:Wpm}
			W_\pm \equiv 
			\frac{   \pm \big[ 
				\log(4 \eta) /(n \pi)-\pi \chi_{n,2}  \big] 
				- \ri \, (  q- 2 \eta/\pi  ) }{
				\sqrt{2 \log(4 \eta)/(n \pi^2) - 2  \chi_{n,2}   }
			}  \;.
			\ee 

            A further approximation of (\ref{eq:Fourier-chargedZ-approximate}) 
            consists of extending the integration domain in 
            (\ref{eq:Fourier-chargedZ-approximate})
            from $(-\pi, \pi)$ to $\mathbb{R}$, 
            and this gives the expression in 
            (\ref{eq:Fourier-chargedZ-approximate-bis}) 
            with the factor in the last line 
            (i.e. the term enclosed by the square brackets multiplied by $1/2$)
            replaced by $1$.

            The exponential factor in (\ref{eq:chargedmoments1}) 
            suggests 
            to introduce the substitution $q =  2 \eta/ \pi + \delta$ 
            for fixed $n>0$ first,
            and then to take the limits $\delta \to 0$ 
            and $\eta \to \infty$.
            From (\ref{eq:Wpm}), 
            it is straightforward to observe that 
			this limiting procedure leads to  
            $W_\pm  \simeq \pm\sqrt{\frac{\log(\eta)}{2n}}$ 
            as $\eta \to \infty $, 
            where the subleading terms have been neglected. 
            Moreover, we get\footnote{
            In (\ref{eq:Wpm-limit}), we used the leading term of the expansion of the Gaussian error function (where $\alpha >0$)
            \be
                \textrm{erf}(\pm \alpha x)
                =
                \pm 1 
                \mp \frac{
                \textrm{e}^{-\alpha^2 x^2}}{\alpha\,\sqrt{\pi}\, x}
                \left( 
                1 - \frac{1}{2\alpha^2 x^2}
                + \frac{3}{\big(2\alpha^2x^2\big)^2}
                -\frac{15}{\big(2\alpha^2x^2\big)^3}+\dots 
                \right)
                \;\;\;\qquad\;\;\;
                x \to + \infty
            \ee
            }
			\begin{equation}
			\label{eq:Wpm-limit}
					\lim_{\eta \to \infty} \, \lim_{\delta \to 0}
					\frac{\textrm{erf} (W_+)  -\textrm{erf} (W_-)}{2}
					=
					1 \,.
			\end{equation}
            This leads us to approximate \eqref{eq:chargedmoments1} further 
            by considering 
            \begin{equation}
            \label{eq:chargedmoments1-app}
\widehat{\mathcal{Z}}_n(q)  \simeq \wideparen{\mathcal{Z}}_n(q)
\;\;\;\;\;\;\qquad\;\;\;\;\;\;
\wideparen{\mathcal{Z}}_n(q) 
\equiv 
			\frac{
				\exp\!\Big(
                \chi_n 
                -
                \frac{n \pi^2 (q - 2 \eta/\pi  )^2 }{
                2 \log(4 \eta )-2 n \pi^2 \chi_{n,2} }\Big)
			}{(4 \eta)^{\frac{n^2-1}{6n}}
            \sqrt{ 2 \log(4\eta) / (n \pi )  - 2 \pi \chi_{n,2}   }} \;.
			\end{equation}
This result is obtained also by replacing the integration domain 
$(-\pi, \pi)$ with $\mathbb{R}$ in (\ref{eq:Fourier-chargedZ-approximate}),
as  mentioned below (\ref{eq:Wpm}).
The approximate expression for the probability (\ref{p(q)-as-Z1})
corresponding to (\ref{eq:chargedmoments1-app}) reads 
            \be
            \label{prob-parent-app}
\wideparen{p}(q) \equiv \wideparen{\mathcal{Z}}_1(q)
=
			\frac{
				\exp\!\Big(\!
                -
                \frac{\pi^2 (q - 2 \eta/\pi  )^2 }{
                2 \log(4 \eta )-2 \pi^2 \chi_{1,2} }\Big)
			}{
            \sqrt{ 2 \log(4\eta) / \pi   - 2 \pi \chi_{1,2}   }}
            \ee
            where we used that $\chi_1 =0$
            (see below (\ref{Yn-derivatives})).
            We remark that the expression under the square root in (\ref{prob-parent-app}),
            that occurs also in the denominator of the exponent, is positive 
            for $\eta >  \textrm{e}^{\pi^2 \chi_{1,2}} / 4$,
            where $\textrm{e}^{\pi^2 \chi_{1,2}} / 4 \simeq 0.051637$.
            The expression \eqref{prob-parent-app} 
            provides the black dashed lines in the bottom panel
            of Fig.\,\ref{fig:SqAndPqMerged}.

It is  instructive to write  
(\ref{eq:chargedmoments1-app}) and (\ref{prob-parent-app}) 
respectively as 
\be
\label{Z-parent-Gaussian}
\wideparen{\mathcal{Z}}_n(q) 
\equiv 
			\frac{ \textrm{e}^{\chi_n}
            }{
            (4 \eta)^{\frac{n^2-1}{6n}}
            }\, \mathfrak{p}_\textrm{\tiny G}^{(n)}
            \;\;\;\;\;\;\qquad\;\;\;\;\;
\wideparen{p}(q) 
            = \mathfrak{p}_\textrm{\tiny G}^{(1)}
\ee
where we have introduced
\be
\label{prob-gaussian-def-n}
\mathfrak{p}_\textrm{\tiny G}^{(n)} 
\equiv \frac{ \textrm{e}^{- \pi(q-q_0)^2/\mathsf{a}_n} }{\sqrt{\mathsf{a}_n}}
\;\;\;\qquad\;\;\;
q_0 \equiv \frac{2\eta}{\pi}
\;\;\;\qquad\;\;\;
\mathsf{a}_n \equiv 
\frac{2}{n \pi} \log(4\eta) - 2\pi \, \chi_{n,2} \;.
\ee

            Within the approximation scheme 
            based on (\ref{eq:chargedmoments1-app}), 
            we find it convenient to introduce
        \be 
		\label{sym-res-renyi-Zn-paren}
		\wideparen{S}_n(q) \equiv
		\frac{1}{1-n} \, \log\!
		\Bigg(
		\frac{\wideparen{\mathcal{Z}}_n(q)}{
        \big[\,\wideparen{\mathcal{Z}}_1(q)\,\big]^n}
		\Bigg) \,.
	\ee 
By employing (\ref{Z-parent-Gaussian}) and (\ref{prob-gaussian-def-n}), 
an equivalent form for (\ref{sym-res-renyi-Zn-paren}) reads
\bea
\label{S-parent-n-from-an}
		\wideparen{S}_n(q) 
        & = &
		\frac{1}{1-n} \, \log\!
		\Bigg(
		\frac{ \textrm{e}^{\chi_n}}{
            (4 \eta)^{\frac{n^2-1}{6n}}}
		\Bigg)
        +
        \frac{1}{1-n} \, \log\!
		\Bigg(
		\frac{\mathfrak{p}_\textrm{\tiny G}^{(n)}}{
            \big[ \,\mathfrak{p}_\textrm{\tiny G}^{(1)} \,\big]^n}
		\Bigg)
        \\
        \label{S-parent-n-from-an-bis}
        \rule{0pt}{.9cm}
           & = &
		\frac{1}{n-1} \, \log\!
		\Bigg(
		\frac{(4 \eta)^{\frac{n^2-1}{6n}}}{ \textrm{e}^{\chi_n}}
		\Bigg)
        +
        \frac{1}{2(1-n)} \, \log\!
		\left(
		\frac{\mathsf{a}_1^n}{\mathsf{a}_n}
		\right)
        -
        \frac{\pi}{1-n}
        \left(\frac{1}{\mathsf{a}_n} - \frac{n}{\mathsf{a}_1}\right) (q-q_0)^2 \,.
        \hspace{1cm}
\eea

Substituting the explicit expressions of $\mathsf{a}_n$ and $q_0$ 
from (\ref{prob-gaussian-def-n}) into (\ref{S-parent-n-from-an})
and using (\ref{relation-En-and-Yn-at-0}),
one finds that (\ref{sym-res-renyi-Zn-paren}) 
can be written 
in terms of \eqref{En-def} and (\ref{Yn-derivatives})
as follows
		\bea
	\label{eq:srre_erf}
\wideparen{S}_n(q) 
    &=& 
        \frac{1}{6}\left(1+\frac{1}{n}\right)\log(4\eta)  + E_n
		\\
        \rule{0pt}{.7cm}
	& & 
	-\,    
	 \frac{1}{2}\log\! 
     \left(\frac{2}{\pi}\log (4\eta) \right) 
     + 
     \frac{\log n}{2(1-n)} 
	+ 
    \frac{1 }{2(1-n)} 
    \log \! \left( 
	\frac{\big[\,1 - \pi^2 \chi_{1,2} /\log (4\eta) \,\big]^n }{
    1 - \pi^2 n  \chi_{n,2} /\log (4\eta)}
	\right)
	\nonumber
	\\
    \rule{0pt}{.7cm}
		& & 
		+ \,\frac{\pi ^4  n}{2(n-1)}\;
		\frac{  (n \chi_{n,2}-\chi_{1,2})
        }{
        \big(\log (4 \eta )- \pi ^2 \chi_{1,2}\big) 
        \big(\log (4 \eta )- \pi ^2 n \chi_{n,2}\big)}
		\big( q- 2 \eta/\pi \big)^2.
		\nonumber
		\eea
Taking $n \to 1$ in (\ref{eq:srre_erf}) gives
		\bea
	\label{eq:svn-v0}
\wideparen{S}(q) 
    &=& 
        \frac{1}{3}\,\log(4\eta)  + E_1
    -  \frac{1}{2}\log\! 
     \left(\frac{2}{\pi}\log (4\eta) \right) 
     -\frac{1}{2}
		\\
        \rule{0pt}{.7cm}
	& & 
    \hspace{-.35cm}
	- \,
    \frac{1 }{2} 
    \log\! \bigg( 1 - \frac{ \pi^2 \chi_{1,2} }{ \log (4\eta)} \bigg)
    -
    \frac{\pi^2 
    \big( \chi_{1,2} +\partial_n \chi_{n,2} \big|_{n=1}\, \big)
    }{
    2 \big( \log(4\eta) - \pi^2 \chi_{1,2} \big)
    }
    + 
    \frac{  
        \pi ^4\big( \chi_{1,2} +\partial_n \chi_{n,2} \big|_{n=1}\, \big)
    }{
        2\big(\log (4 \eta )- \pi ^2 \chi_{1,2}\big)^2
    }
	\,\big( q- 2 \eta/\pi \big)^2 .
	\nonumber
		\eea

    In the following we expand (\ref{eq:srre_erf}) 
    for large values of $\eta$.
We first expand the last term in the second line of \eqref{eq:srre_erf},
    as $\eta \to \infty$ and find
	\bea
	\label{p1}
	& & 
    \frac{1 }{2(1-n)} 
    \log \! \left( 
	\frac{\big[\,1 - \pi^2 \chi_{1,2} /\log (4\eta) \,\big]^n }{
    1 - \pi^2 n  \chi_{n,2} /\log (4\eta)}
	\right)
    =
	\\
    \rule{0pt}{.7cm}
	& & 
    = \,
	 - \frac{ \pi^2 n  ( \chi_{n,2}  - \chi_{1,2} ) }{2(n-1) \log (4\eta)  }
	- \frac{\pi^4 n  \big(n \chi_{n,2}^2- \chi_{1,2}^2\big)
    }{ 
    4(n-1) \big[\log (4\eta)\big]^2
    } 
	+ 
    O\big( 1/[\log (4\eta)]^{3} \big)
	\nonumber
	\eea 
    which can be used in \eqref{eq:srre_erf}.
    Then, we use 
	the following expansion as $\eta \to \infty$ 
	\begin{equation}
		\label{eq:identity-Bonsignori-fin}
		- \frac{1}{2} \log \! \big(\log (4\eta) \big) 
		- \frac{m}{2 \log (4\eta)}
		=
		- \frac{1}{2} \log(\log(\textrm{e}^{m} \, 4\eta)) 		
		- \left(\frac{m}{  2\log (4\eta) } \right)^2
		+
        O\big( 1/[\log (4\eta)]^{3} \big)
	\end{equation}
        (obtained by expanding 
    $-\tfrac{1}{2}\log(m+\lambda)$ as $\lambda \to +\infty$, 
    with $\lambda = \log (4\eta)$),
where  
		\begin{equation}
        \label{deltan}
		m \equiv 
		\frac{\pi^2 n  ( \chi_{n,2}  - \chi_{1,2} ) }{n-1}
        \equiv \log \delta_n
			\end{equation}
which is obtained by matching with the coefficient 
    of $1/\log(4\eta)$ in the r.h.s. of (\ref{p1}),
and the definition of $\delta_n$ 
given in \cite{Bonsignori:2019naz} is employed. 
    From (\ref{p1}), 
    (\ref{eq:identity-Bonsignori-fin})
    and the identity 
    \be
    \frac{\pi^4 n  \big(n \chi_{n,2}^2- \chi_{1,2}^2\big)}{n-1} +  m^2
=
 \frac{\pi^4 n ( n \chi_{n,2} - \chi_{1,2} )^2}{(n-1)^2}
    \ee
    which simplifies the coefficient of 
    the term $O\big(1/[\log(4\eta)]^2 \big)$,
    the expansion of the second line in the r.h.s. of \eqref{eq:srre_erf} 
    as $\eta \to \infty$ becomes
    %\cite{Murciano:2020vgh}
	\bea
	\label{exp9-fin}
	& &
	-\,    
	 \frac{1}{2}\log\! 
     \left(\frac{2}{\pi}\log (4\eta) \right) 
     + 
     \frac{\log n}{2(1-n)} 
	+ 
    \frac{1 }{2(1-n)} 
    \log \! \left( 
	\frac{\big[\,1 - \pi^2 \chi_{1,2} /\log (4\eta) \,\big]^n }{
    1 - \pi^2 n  \chi_{n,2} /\log (4\eta)}
	\right)
	\\
    \rule{0pt}{.75cm}
%	\label{exp9bis-fin}
	& &
	= 
    -\frac{1}{2}
    \log\!\left(
    \frac{2}{\pi}\log\!\big(\delta_n \, 4\eta \big)
    \right)
	+ 
    \frac{\log n}{2(1-n)} 
	- \frac{\pi^4 n ( n \chi_{n,2} - \chi_{1,2} )^2}{ 
    4(n-1)^2\big[ \log(4\eta) \big]^2}
	+ 
    O\big( 1/[\log (4\eta)]^{3} \big)\,.
    \nn
	\eea

    \noindent
    In the third line of \eqref{eq:srre_erf},
    the denominator can be written by completing the square, finding
	\be 
	\label{square-completed-fin}
\big(\log (4\eta) - \pi ^2 \chi_{1,2} \big) 
\big(\log (4\eta) - \pi ^2 n  \chi_{n,2} \big) 
	=
	\big( \log( \kappa_n \, 4\eta ) \big)^2 + C_n
	\ee 
	where 
	\be 
	\label{log-kappa-n-def}
	\log \kappa_n \equiv  
    - \frac{\pi^2}{2} \big(n \chi_{n,2} + \chi_{1,2}  \big)
	\;\;\;\qquad\;\;\;
		C_n \equiv 
	\pi ^4 n \, \chi_{1,2} \,  \chi_{n,2}
	- \big( \log \kappa_n \big)^2 .
	\ee

    \noindent
	Thus, 
    within the approximation based on (\ref{eq:chargedmoments1-app}), 
    by combining (\ref{exp9-fin}) and (\ref{square-completed-fin})
	we find that \eqref{eq:srre_erf} becomes
	\begin{eqnarray}
		\label{eq:srre0-fin}
		\wideparen{S}_n(q) 
        &=& 
		\frac{1}{6}\left(1+\frac{1}{n}\right)\log (4\eta)
		+
		E_n 
		-   
	 \frac{1}{2}\log\! 
     \left(\frac{2}{\pi}\log (\delta_n \,4\eta) \right)  
        + 
        \frac{\log n}{2(1-n)}  
		\\ 
        \rule{0pt}{.7cm}
		& &
	- \,\frac{\pi^4 n ( n \chi_{n,2} - \chi_{1,2} )^2}{ 
    4(n-1)^2\big[ \log(4\eta) \big]^2}
	+ 
	\frac{  
    \pi ^4   n \big(n \chi_{n,2}- \chi_{1,2} \big) \,
    \big( q- 2\eta/\pi \big)^2}{ 
    2(n-1) \big[ \big( \log( \kappa_n \, 4\eta) \big)^2 + C_n \big] }
	+ 
    O\big( 1/[\log (4\eta)]^{3} \big)
		\nonumber
	\end{eqnarray}
	where the terms that have been neglected come only from (\ref{exp9-fin}).
    By expanding consistently 
    also the second term of the second line in (\ref{eq:srre0-fin}),
    for (\ref{eq:srre_erf})
    we obtain the following expansion 
		\begin{eqnarray}
		\label{eq:srre1}
		\wideparen{S}_n(q)  
		&=& 
		\frac{1}{6}\left(1+\frac{1}{n}\right)\log (4\eta)
		+
		E_n 
		-   
	 \frac{1}{2}\log\! 
     \left(\frac{2}{\pi}\log (\delta_n \,4\eta) \right)  
        + 
        \frac{\log n}{2(1-n)}
		\\ 
        \rule{0pt}{.75cm}
		& &
		+ \,\frac{  \pi ^4   n \big( n \chi_{n,2} -\chi_{1,2} \big) 
        }{ 
        2(n-1) \, \big[\log (4\eta) \big]^2 }
		\left[\,
        \big( q- 2\eta/\pi \big)^2
        -
		\frac{n \chi_{n,2} - \chi_{1,2} }{2(n-1)} 
		\,\right]
		+ 
    O\big( 1/[\log (4\eta)]^{3} \big)
		\nonumber
	\end{eqnarray}
where the constants introduced in (\ref{log-kappa-n-def}) do not occur. 
The limit $n \to 1$ of (\ref{eq:srre1}) gives
		\bea
	\label{eq:svn-v1}
\wideparen{S}(q) 
    &=& 
        \frac{1}{3}\log(4\eta)  + E_1
	-\,    
	 \frac{1}{2}\log\! 
     \left(\frac{2}{\pi}\log (\delta_1 4\eta) \right) 
     - 
     \frac{1}{2} 
     \\
    \rule{0pt}{.75cm}
	& & 
    	+ \,
        \frac{  \pi ^4    \big( \chi_{1,2}+ \partial_n \chi_{n,2}|_{n=1}\big) 
        }{ 
        2 \, \big[\log (4\eta) \big]^2 }
		\left[\,
        \big( q- 2\eta/\pi \big)^2
        -
		\frac{ \chi_{1,2}+ \partial_n \chi_{n,2}|_{n=1}}{2} 
		\,\right]
		+ 
    O\big( 1/[\log (4\eta)]^{3} \big) \,.
    \nonumber 
    \eea

The analytic expressions \eqref{eq:srre0-fin} and \eqref{eq:srre1} 
give the dashed curves in Fig.\,\ref{fig:Sn-q-fixed},
as explained in the corresponding discussion. 
The analytic expression \eqref{eq:svn-v1} 
provides the dashed black curves in Fig.\,\ref{fig:SqAndPqMerged}, 
that approximate the peaks for large enough values of $q$;
indeed, the failure of this approximation for small values of $q$
is highlighted in the inset of the same figure.

A formal extrapolation of the expansion (\ref{eq:srre1})
to the limiting regime given by $n \to +\infty$ 
gives the following estimate for the largest
eigenvalue (see \eqref{log-Lambda-max})
\be
\label{LambdaMaxQ}
    -\log \!\big(\lambda_{\textrm{\tiny max}}(q) \big)
    \,\simeq\,
    \frac{1}{6}\log(4\eta)
    -\chi_\infty 
    - \frac{1}{2}\log\left( \frac{2}{\pi}\log (\delta_\infty 4\eta)\right) +\frac{\pi^4(\chi_{\infty,2}-\chi_{1,2})}{2\log (4\eta)^2}\,
    (q-2\eta/\pi)^2
    \phantom{xxx}
\ee
where we have introduced 
$\delta_\infty \equiv \exp(-\pi^2 \chi_{1,2})$,
from (\ref{deltan}) and by using that $\chi_{n,2} \to 0$ for large $n$,
and the constants defined through the limits 
$\chi_\infty \equiv \lim_{n\to\infty}\chi_n/n$ 
and $\chi_{\infty,2} \equiv \lim_{n\to\infty} n\chi_{n,2}$, 
from (\ref{Yn-derivatives}),
whose explicit forms are, respectively,
\be
\label{chi-infty-and-chi-infty2}
    \chi_\infty = 
    2\textrm{i}\int_0^\infty \!\!
    \big[ \tanh(\pi w)-1 \big]
    \log\left( \frac{\Gamma(1/2+\textrm{i}w)}{\Gamma(1/2-\textrm{i}w)} \right) 
    \textrm{d}w\,
    \approx -\, 0.2797
    \;\;\qquad\;\;
    \chi_{\infty,2} = \frac{\psi(1/2)}{\pi^2}\;.
    \;\;\;
\ee
The expression in \eqref{LambdaMaxQ} provides the dashed gray curves 
in the top panel of Fig.\,\ref{fig:Sym-res-specrta}.
Using the $n \to +\infty$ limit of \eqref{eq:srre_erf} 
does not significantly improve the agreement.
An improved approximation is obtained 
by combining the asymptotic spectral results of \cite{Susstrunk_2012} 
with the Gaussian approximation for $p(q)$. 
A derivation obtained with assistance 
from ChatGPT is presented in 
Appendix\;\ref{app:central-sector-maximum}.
The result is 
\bea
\label{LambdaMaxQ-ivanov}
    -\log \!\big(\lambda_{\textrm{\tiny max}}(q) \big)
    &\simeq &
    \frac{1}{6}\log(4\eta)
    -\chi_\infty
    - \frac{1}{2}\log\left( 
    \frac{2}{\pi} \big[ \log (\delta_\infty  4\eta)\big]
    \right) 
    - \frac{\pi^2}{24 \big[ \log (4\eta) -\pi^2 \chi_{\infty,2} \big]}
    \nn
    \\
    & &
    +\, 
    \frac{\pi^4(\chi_{\infty,2}-\chi_{1,2})}{
    2  \log (\delta_{\infty}4\eta) 
    \big[ \log (4\eta) -\pi^2 \chi_{\infty,2} \big]}\,
    (q-2\eta/\pi)^2
\eea
whose derivation 
avoids the formal $n\to\infty$ extrapolation employed in
\eqref{LambdaMaxQ}, while retaining the Gaussian
approximation for $p(q)$.
The expression (\ref{LambdaMaxQ-ivanov})
gives the dashed red curves 
in the top panel of Fig.\,\ref{fig:Sym-res-specrta}.

As for $ S_{\text{\tiny num}}$ 
and $ S_{\text{\tiny conf}}$ in \eqref{Sconf-Snum-definition},
that are written through 
$p(q)$ in (\ref{p(q)-as-Z1}) and $S(q)$,
their large $\eta$ expansions follow from 
(\ref{eq:chargedmoments1-app}) at  $n=1$,
together with (\ref{eq:svn-v0}). 
This gives
		\bea
		\label{large_eta_large_q_Snum}
		\wideparen{S}_{\text{\tiny num}} &\equiv & 
        -\int_{0}^\infty  
        \wideparen{\mathcal{Z}}_1(q)\log \wideparen{\mathcal{Z}}_1(q) 
        \,\mathrm{d}q
        \,=\,  
        \frac{1}{2} \log\!\bigg(\frac{2}{\pi}\log(4\eta\,\delta_\infty)\bigg) 
        + \frac{1}{2} + o(1)
		\\
        \rule{0pt}{.8cm}
		\label{large_era_large_q_Sconf}
		\wideparen{S}_{\text{\tiny conf}} &\equiv & 
        \int_{0}^{\infty}
        \wideparen{S}(q) \;\wideparen{\mathcal{Z}}_1(q) 
        \,\mathrm{d}q
        \,=\,
        \frac{1}{3} \log(4\eta)
		+
		E_1 
        -
        \frac{1}{2}\log\!\left( \frac{2}{\pi}\log(4\eta\,\delta_\infty)\right)
        -\frac{1}{2}+ o(1)
        \hspace{1.5cm}
		\eea
		where $E_1$ is obtained by setting $n=1$ in \eqref{En-def}. 
		From (\ref{large_eta_large_q_Snum}) and (\ref{large_era_large_q_Sconf}),
        for the entanglement entropy \eqref{EE-conf-num-decomposition}
        a remarkable simplification occurs and its expansion becomes
		\be 
        \label{eq:SnumConf}
		\wideparen{S}_{\text{\tiny num}}  + \wideparen{S}_{\text{\tiny conf}} 
        = \frac{1}{3} \log(4\eta)
		+
		E_1 + o(1) 
		\ee 
        in agreement with (\ref{large_eta_entropy}) specialised to $n=1$,
        where we recall \cite{Mintchev:2022xqh}
        that $\widetilde{S}_{A,\infty,0}^{(1)}=0$.

        The analytic expressions obtained by dropping $o(1)$ in the last step of \eqref{large_eta_large_q_Snum} and \eqref{large_era_large_q_Sconf} provide the dashed black curves in the top and bottom panels of 
        Fig.\,\ref{fig:NumAndConfEntropiesvsEta} respectively. 
        It is straightforward to check that these analytic expressions, that hold for large $\eta$, 
        satisfy (\ref{monotonicity-conj-S-num}) 
        and (\ref{monotonicity-conj-S-conf}).
        Furthermore, in the regime of large $\eta > 1$,
        the curves provided by these analytic expressions
        intersect only once at $\eta = \eta_c$, 
        which can be obtained analytically and reads
        \be
\label{eta-critical-symm}
    \eta_c = 
    \frac{1}{4\delta_\infty}\,
    \exp\!\left[ 
    -\, 3\, 
    W_{-1}
    \Big(\! 
    - \! \pi\,\textrm{e}^{E_1-1} / \big(6\delta_\infty^{1/3}\big)
    \Big) 
    \right] 
    \approx 148
\ee
where $W_{-1}(x)$ is the lower real branch of the Lambert $W$ function.

It is instructive to compare the symmetry resolved 
R\'enyi entropies \eqref{eq:srre1} obtained in our setup 
with the corresponding result for the massless Dirac field, 
found in \cite{Murciano:2020vgh}.
In Appendix \ref{appendix-massless-dirac}, 
we discuss this comparison 
together with the corresponding expression for 
an infinite chain of free fermions at half filling, 
obtained from \cite{Bonsignori:2019naz}.

By using (\ref{prob-parent-app}) 
and (\ref{eq:svn-v1}),
we find analytic expressions that approximate 
(\ref{p(q)-as-Z1}) and (\ref{sym-res-EE-def}) respectively 
in the regime that we are considering 
and that can be employed to construct 
$-\,\wideparen{p}(q) \log \! \big(\wideparen{p}(q) \big)$ and 
$ \wideparen{p}(q) \, \wideparen{S}(q)$,
which provide the corresponding approximation 
of (\ref{tilde-Sq-def}).
        These analytic expressions
        provide the black dashed curves in Fig.\,\ref{fig:SqpqAndpqLogpqvsEta} 
        and Fig.\,\ref{fig:StildevsEta}, that nicely capture
        the exact curves 
        (obtained through the numerical procedure described in Sec.\,\ref{sec_schro_theory}).    

In order to describe some features of 
$-\,\wideparen{p}(q) \log \wideparen{p}(q)$,
let $\mathfrak{p} >0$ be a positive function 
of some independent variable 
and define 
\be
\label{S-probe-frak-p}
S_{\mathfrak{p}} \equiv - \,\mathfrak{p}  \log(\mathfrak{p})
\qquad \Longrightarrow \qquad
S_{\mathfrak{p}}' = -  \big(\log \mathfrak{p} + 1\big) \mathfrak{p}'
\;\qquad\;
S_{\mathfrak{p}}'' = 
-\frac{(\mathfrak{p}')^2}{\mathfrak{p}} 
-  \big(\log \mathfrak{p} + 1\big) \mathfrak{p}'' \,.
\ee
At the stationary points of $S_{\mathfrak{p}}$ w.r.t. the independent variable,
we have 
$\mathfrak{p}'=0$ or $\mathfrak{p}=1/\textrm{e}$.
%
%At a local maximum (minimum) of $\mathfrak{p}$, 
%the function $S_{\mathfrak{p}}$ has a local minimum (maximum).
At a nondegenerate local maximum (minimum) of $\mathfrak p$, the function $S_{\mathfrak p}$ has a local minimum (maximum) if $\mathfrak p>1/e$, while the type of extremum is preserved if $\mathfrak p<1/e$.
%indeed $\mathfrak{p}'=0$ and $\mathfrak{p}''<0$ ($\mathfrak{p}''>0$) 
%imply that  $S_{\mathfrak{p}}'' > 0$ ($S_{\mathfrak{p}}'' < 0$).
%
At the stationary points of $S_{\mathfrak{p}}$
where $\mathfrak{p}=1/\textrm{e}$, we have local maxima
and $S_{\mathfrak{p}}\big|_{\mathfrak{p}=1/\textrm{e}} = 1/\textrm{e}$.

Consider the normalized Gaussian
\be
\label{prob-gaussian-def}
\mathfrak{p}_\textrm{\tiny G} \equiv \frac{ \textrm{e}^{- \pi(q-q_0)^2/\mathsf{a}} }{\sqrt{\mathsf{a}}}
\ee
where $q\in \RR$ is the independent variable and $\mathsf{a} >0$, 
that satisfies $\int_{-\infty}^{\infty} \mathfrak{p}_\textrm{\tiny G}\, \textrm{d} q = 1$.
The conditions $\mathfrak{p}_\textrm{\tiny G}' = 0$ 
and  $\mathfrak{p}_\textrm{\tiny G} = 1/\textrm{e}$ 
give respectively for $\sqrt{\mathsf{a}}<\textrm{e}$
\be
\label{q-max-pm-def-pG}
q_{\textrm{\tiny min}} \equiv  q_0 
\;\;\; \qquad \;\;\;
q_{\textrm{\tiny max}, \pm} \equiv  q_0 \pm \sqrt{
\frac{\mathsf{a}}{\pi} \, \log\!\big(\textrm{e}/\sqrt{\mathsf{a}}\, \big)
} 
\ee
that are respectively the minimum and the two maxima of $S_{\mathfrak{p}_\textrm{\tiny G}}$.
From (\ref{S-probe-frak-p})-(\ref{q-max-pm-def-pG}), one easily finds that $S_{\mathfrak{p}_\textrm{\tiny G}}$ at its stationary points 
(\ref{q-max-pm-def-pG}) takes the values given respectively by
\be
\label{S-pG-at-stationary-points}
S_{\mathfrak{p}_\textrm{\tiny G}}\big|_{q=q_{\textrm{\tiny min}}}
=
\frac{\log(\mathsf{a})}{2\,\sqrt{\mathsf{a}}} 
\;\;\;\;\qquad\;\;\;\;
S_{\mathfrak{p}_\textrm{\tiny G}}\big|_{q=q_{\textrm{\tiny max}, \pm}}
=
1/\textrm{e} \,.
\ee
While (\ref{prob-gaussian-def}) always has a maximum at $q=q_0$, 
independently of the values of $\mathsf{a}$, the condition 
$\mathfrak{p}_\textrm{\tiny G} = 1/\textrm{e}$ is non trivial only when 
the maximum value of $\mathfrak{p}_\textrm{\tiny G}$ is above $1/\textrm{e}$;
i.e. when $\sqrt{\mathsf{a}} \leqslant \textrm{e}$.
Since $\mathsf{a} >0$, from (\ref{q-max-pm-def-pG}) 
we have that $q_{\textrm{\tiny max}, +}= q_{\textrm{\tiny max}, -}$
when $\sqrt{\mathsf{a}} = \textrm{e}$. 
The condition $\sqrt{\mathsf{a}} = \textrm{e}$ defines the critical case where
$S_{\mathfrak{p}_\textrm{\tiny G}}$ displays a single stationary point at $q=q_0$, 
that is the global maximum where $S_{\mathfrak{p}_\textrm{\tiny G}} \big|_{q=q_0} =1/\textrm{e}$.
When $\sqrt{\mathsf{a}} > \textrm{e}$, we have that $S_{\mathfrak{p}_\textrm{\tiny G}} < 1/\textrm{e}$ for any $q$.

In the case under investigation, 
by comparing $\wideparen{p}(q)$ in (\ref{prob-parent-app}) 
with $\mathfrak{p}_\textrm{\tiny G}$ in (\ref{prob-gaussian-def}), 
we have that the parameters $q_0$ and $\mathsf{a}$ 
correspond to $2 \eta/\pi$ and $2 \log(4\eta) / \pi   - 2 \pi \chi_{1,2} $ respectively, 
which are functions of $\eta$ that are also positive in the regime of large $\eta$ that we are exploring. 
Thus, from (\ref{prob-parent-app}) , 
(\ref{prob-gaussian-def-n}) and (\ref{prob-gaussian-def}), 
we have that 
$\wideparen p(q)
= \mathfrak p_{\mathrm G}^{(1)}(q) 
=\left.\mathfrak p_{\mathrm G}(q)\right|_{\mathsf a=\mathsf a_1, q_0 = 2\eta/\pi}$.
The relation $\eta \simeq \pi q/2$ allows us to easily relate 
the derivative w.r.t. $q$ 
to the derivative w.r.t. $\eta$ in (\ref{S-probe-frak-p}).
By combining these observations with the above discussion and with 
(\ref{q-max-pm-def-pG}), 
we conclude that $-\wideparen{p}(q) \log \wideparen{p}(q)$ 
has stationary points when $\eta$ takes the following approximate values
        \be
		\label{eq:peaks_localmaxima_plogp}
        \eta_{\textrm{\tiny min}} = \frac{\pi q }{2} 
        \qquad
		\eta_{\textrm{\tiny max},\pm}
        \equiv \,
		\frac{\pi}{2} 
        \left\{\, q
        \pm   
        \sqrt{
        \frac{2 \log (2 \pi  q)/\pi- 2\pi\, \chi_{1,2} }{\pi}\;
        \log\!\left(
        \frac{ \textrm{e} }{
        \sqrt{2 \log (2 \pi  q)/\pi- 2\pi\, \chi_{1,2}}
        }
        \right)
		}\;
        \right\} .
		\ee

Each of the curves shown 
in the bottom panel of Fig.\,\ref{fig:SqpqAndpqLogpqvsEta},
which are associated with a specific value of $q \geqslant 1$,
displays a local minimum and two global maxima.
For $q \geqslant 1$, the expressions of $\eta_{\textrm{\tiny min}}$ and $\eta_{\textrm{\tiny max},\pm}$ in (\ref{eq:peaks_localmaxima_plogp}) 
nicely capture the positions 
of the minimum and of the two maxima of each curve
(see the black and red dashed vertical lines respectively).  
From (\ref{S-pG-at-stationary-points}) and (\ref{eq:peaks_localmaxima_plogp}), 
for (\ref{prob-parent-app}) we find respectively that
\be
\label{p-log-p-values-stationary}
-\,\wideparen{p}(q) \log \wideparen{p}(q) \big|_{\eta = \eta_{\textrm{\tiny min}}} 
\! =
\frac{\log\!\big( 2 \log (2 \pi  q)/\pi- 2\pi\, \chi_{1,2}\big)}{
2\, \sqrt{2 \log (2 \pi  q)/\pi- 2\pi\, \chi_{1,2}}}
%\leqslant \frac{1}{\textrm{e} }
\;\;\qquad\;\;
-\wideparen{p}(q) \log \wideparen{p}(q) \big|_{\eta = \eta_{\textrm{\tiny max},\pm}} = \frac{1}{\textrm{e} }
\;.
\ee

In our case, the condition $\sqrt{\mathsf{a}} = \textrm{e}$ 
(introduced in the text below (\ref{S-pG-at-stationary-points}))
amounts to requiring $-\,\wideparen{p}(q) \log \wideparen{p}(q) 
\big|_{\eta \! = \eta_{\textrm{\tiny min}}} =1/\textrm{e}$,
whose solution defines the critical value of $q$ 
given by 
$q_{\textrm{\tiny cr}} = 
\textrm{e}^{\pi ( \textrm{e}^2 + 2\pi \chi_{1,2} )/2} /(2\pi) \simeq 3610.53$;
hence the critical value of charge 
within the Gaussian approximation
is $\lfloor q_{\textrm{\tiny cr}} \rfloor 
= 3610$.
For $q < q_{\textrm{\tiny cr}}$, the quantity $-\,p(q) \log \!\big( p(q) \big)$ as a function of $\eta$ is described by the tooth-shaped curves 
in the bottom panel of Fig.\,\ref{fig:SqpqAndpqLogpqvsEta},
% at $q = q_{\textrm{\tiny cr}}$ it has only one stationary point 
% at $\eta = \pi q/2$ %where it takes its maximal value $1/\textrm{e}$
{while for $q \geqslant q_{\textrm{\tiny cr}}$ 
only one extremum occurs, strictly below $1/\textrm{e}$}.

In the top panel of Fig.\,\ref{fig:SqpqAndpqLogpqvsEta},
where $ p(q) \,S(q)$ is displayed, the dashed black curves
correspond to $ \wideparen{p}(q) \, \wideparen{S}(q)$,
obtained by combining
(\ref{prob-parent-app}) and (\ref{eq:svn-v1}).
The position of their global maximum is nicely captured by 
$\eta = \eta_{\textrm{\tiny min}}$ 
in (\ref{eq:peaks_localmaxima_plogp}).
Finally, as for the quantity (\ref{tilde-Sq-def}) 
shown in Fig.\,\ref{fig:StildevsEta},
the dashed black curves represent $\wideparen{p}(q) \, \wideparen{S}(q)
- \wideparen{p}(q) \, \log \! \big( \wideparen{p}(q) \big)$,
obtained from (\ref{prob-parent-app}) and (\ref{eq:svn-v1}).

%%%%%%%%%%%%%%%%%%%%%%%%%%%%%%%%%%%%%%%%%%%%%%%%%%%%%%%%%%%%%%
 %\newpage
 \section{Conclusions}
 \label{sec-conclusions}
%%%%%%%%%%%%%%%%%%%%%%%%%%%%%%%%%%%%%%%%%%%%%%%%%%%%%%%%%%%%%%

We have studied the symmetry resolved entanglement 
associated with the internal global $U(1)$ symmetry 
of the fermionic free Schr\"odinger field theory on the line 
at zero temperature and finite density,
for a  bipartition of the line 
into an interval and its complement, 
as in \cite{Mintchev:2022xqh}.
We have focused on 
the symmetry resolved entanglement entropies
and on the entanglement spectrum
(see Sec.\,\ref{sec_schro_theory} 
and Sec.\,\ref{sec_spectra} respectively).

The symmetry resolved entanglement entropies
(see (\ref{sym-res-EE-def}) and (\ref{sym-res-renyi-def})
for their definition)
are finite functions of the dimensionless parameter $\eta$,
defined in (\ref{eta-def}), 
and are plotted in Fig.\,\ref{fig:SqAndPqMerged},
Fig.\,\ref{fig:Sn-various-q} and 
Fig.\,\ref{fig:Sn-q-fixed}.
The bottom panel of Fig.\,\ref{fig:SqAndPqMerged}
also shows the probability of some sectors.
The solid curves in these figures, 
that have been obtained through a numerical procedure
based on the PSWF in (\ref{gamma-from-PSWF}),
correspond to exact results because they are stable under a change 
of the approximation parameter occurring in the procedure 
(see (\ref{Z-alpha-num})).
While the symmetry resolved entanglement entropies
and the probability for a given charge sector do not display a monotonic behaviour as functions of $\eta$,
our numerical results indicate that the configurational and number entropies (defined in (\ref{Sconf-Snum-definition})) increase along the flow parameterised by $\eta$,
%we find that the configurational entropy 
%and the number entropy 
%are strictly increasing functions along the flow parameterised by $\eta$,
as shown in Fig.\,\ref{fig:NumAndConfEntropiesvsEta}.
This flow for the entanglement entropies has been extensively 
discussed in \cite{Mintchev:2022xqh}.

As for the symmetry resolved entanglement spectrum,
our main results are reported in 
Fig.\,\ref{fig:Sym-res-specrta} and Fig.\,\ref{fig:Sym-res-gapratios},
where we have displayed 
the eigenvalues obtained from (\ref{SR-eigenvalues})
(see (\ref{log-Lambda-max}) for the largest eigenvalue 
in a given charge sector)
and the ratios $\mathsf{R}_k (q)$ defined in (\ref{ratio-k-charge-fixed}),
where $k \geqslant 1$ takes integer values.
We observe that, 
at fixed charge, subsets of eigenvalues occur 
which have the same asymptotic behavior at small and large values of $\eta$. 
This becomes evident in the ratios $\mathsf{R}_k (q)$ 
(see Fig.\,\ref{fig:Sym-res-gapratios}),
where $k \in \mathbb{N}$ 
and this set of strictly positive integers 
can be partitioned into subsets 
of consecutive integers such that the ratios in each subset
asymptote to the same integer value, 
in both regimes of small and large $\eta$.

We have obtained analytic expressions, 
mainly for the symmetry resolved entanglement entropies
and the corresponding probabilities, 
that approximate the exact results in some specific 
asymptotic regimes. 
We found analytic results for the expansions in the regimes where the Gaussian approximation is not valid
(see Sec.\,\ref{sec_small_eta} 
and Sec.\,\ref{sec_large_eta_fixed_q}).
In the small $\eta$ regime, discussed in Sec.\,\ref{sec_small_eta}, 
analytic approximations have been obtained by employing both 
the expansions of the PSWF 
(see (\ref{eq:PSWFprobs1})-(\ref{eq:PSWFprobs4}), 
(\ref{eq:PSWFSq-main}) and (\ref{eq:PSWFSrenyiq-main-full}))
and the expansion of the sine kernel tau function. 
Some comparisons between these analytic expressions 
and the exact curves are shown 
in Fig.\,\ref{fig:SmallEtaSqAndPqMerged} 
and Fig.\,\ref{fig:S3qSmallEta}.
The asymptotic limit of large $\eta$ has been investigated 
in Sec.\,\ref{sec-large-eta-expansions}.
The large $\eta$ expansion of the sine kernel tau function
has been exploited to obtain the corresponding 
expansion of the charged moments reported in
Sec.\,\ref{sec-large-eta-charged-moments}
(see (\ref{entropies-tau-dec-large-eta}),
(\ref{eq:Gnalphainf1})
and (\ref{expansionGtilde})).
As for the symmetry resolved entanglement entropies
and the corresponding probability,
two regimes have been considered:
either fixed $q$ or large $q \simeq 2\eta / \pi$,
in Sec.\,\ref{sec_large_eta_fixed_q}
and Sec.\,\ref{sec_large_eta_large_q} respectively. 
For fixed $q$, the asymptotics of PSWF give the expansions in 
(\ref{eq:Sq_largeEta}), (\ref{eq:Largeq-mainAll})
and (\ref{eq:pqratioExp}).
Instead, the regime where $q \simeq 2\eta / \pi$ is large
has been explored by using the aforementioned 
expansion of the charged moments,
obtaining the expansions 
(\ref{prob-parent-app}),
(\ref{eq:srre1}) and (\ref{eq:svn-v1}).
We compared these analytic expressions 
with the exact results in the figures of 
Sec.\,\ref{sec_schro_theory} and Sec.\,\ref{sec-large-eta-expansions}.

We have also obtained small $\eta$ expansions for the number entropy and configurational entropy given in (\ref{eq:smallEta_Snum})-(\ref{eq:smallEta_Sconf}). 
In the large $\eta$ regime, the Gaussian approximation for the charged moments leads to the corresponding estimates \eqref{large_eta_large_q_Snum} and \eqref{large_era_large_q_Sconf}. 
These expressions are compared with the numerical results in Fig.\,\ref{fig:NumAndConfEntropiesvsEta}. 

For the symmetry resolved entanglement spectrum, we have found analytic approximations for the largest eigenvalue in a charge sector. The expressions \eqref{lambda-max-small-eta} and \eqref{lambda-max-large-eta} concern the small and large $\eta$ regimes at fixed charge $q$, while \eqref{LambdaMaxQ-ivanov}
follows from the Gaussian approximation for large $q$, near $2\eta/\pi$. These results are compared with the exact results in 
%the top panel of 
Fig.\,\ref{fig:Sym-res-specrta}.

These results can be extended in various directions. 
It would be interesting to investigate whether the monotonic behaviour of the number and configurational entropies suggested by our numerical results also occurs in other non-relativistic quantum field theories where these quantities are UV finite.
In the free fermionic spinless Schr\"odinger field theory at finite density, it is natural to extend our analysis to cases where 
a boundary occurs \cite{Bonsignori:2020laa,Mintchev:2022yuo} 
or at non zero temperature 
\cite{Leschke:2016mzq,Leschke_2017,Spitzer-22}.
Finally,
besides the settings where the symmetry resolved entanglement 
has been studied 
(see the review \cite{Castro-Alvaredo:2024azg} 
for an exhaustive list),
interesting generalizations of our analysis 
include non-relativistic models involving 
bosonic fields, 
higher dimensions,
and general Lifshitz exponents 
\cite{Fradkin:2006mb,Hsu:2008af,Fradkin:2009dus,Mintchev:2022xqh,MohammadiMozaffar:2026osc}.

%\newpage

\vskip 20pt 
\centerline{\bf Acknowledgments } 
\vskip 5pt

We thank
Pasquale Calabrese, Giuseppe Di Giulio, 
Viktor Eisler,
Reza Mohammadi Mozaffar, Ali Mollabashi, 
Juan Pedraza, German Sierra
and especially Mihail Mintchev
for useful discussions or correspondence.
E.T. thanks the Isaac Newton Institute,
within the program 
{\it Quantum field theory with boundaries, impurities, and defects}
(supported by EPSRC grant EP/Z000580/1)
for hospitality and financial support during part of this work.
I.D. and E.T. thank
the Yukawa Institute for Theoretical Physics,
within the workshops {\it Extreme Universe 2025} (YITP-T-25-01)
and  {\it Progress of Theoretical Bootstrap},
for hospitality and financial support during part of this work.
D.P. was supported by ERC under Consolidator grant number 771536 (NEMO) 
during his final year in SISSA.
This work was funded by the European Union -- NextGenerationEU, Mission 4, Component 2, Inv.1.3, in the framework of the PNRR Project National Quantum Science and Technology Institute PE00023; CUP: G93C22001090006.

%%%%%%%%%%%%%%%%%%%%%%%%%%%%%%%%%%%%%%%%%%%%
%\newpage
\appendix
%%%%%%%%%%%%%%%%%%%%%%%%%%%%%%%%%%%%%%%%%%%%

%%%%%%%%%%%%%%%%%%%%%%%%%%%%%%%%%%%%%%%%%%%%%%%%%%%
%\newpage
    \section{Finiteness of $G_n (\alpha)$}
    \label{app_finiteness}
%%%%%%%%%%%%%%%%%%%%%%%%%%%%%%%%%%%%%%%%%%%%%%%%%%%

In this appendix we show that the series \eqref{log-Zn-alpha} is convergent for any 
value of $\eta > 0$; hence $G_n (\alpha)$ is a well defined function of $\eta$.
The crucial feature is the super-exponential decay of
the eigenvalue $\gamma_j$ in \eqref{gamma-from-PSWF} 
in the limit $j\to\infty$.
In particular, this asymptotic behaviour reads
(see \cite{Bonami2021,Widom1994} and Eq.(3.76) of \cite{Rokhlin-book})
\be
\label{gamma-tilde-infty}
\gamma_j =  
\tilde{\gamma}_{\infty ,j} 
%\frac{\eta^{2n+1} \,\textrm{e}^{2n}}{(4n)^{2n+1}} 
\big[ 1 + O(1/j)\big]
\;\;\;\qquad\;\;\;
\tilde{\gamma}_{\infty ,j}  \equiv \frac{\textrm{e}^{2j} \, \eta^{2j+1}}{(4j)^{2j+1}} \;.
\ee

Since the expression for $g_n(\alpha; \gamma_j)$  in \eqref{gn-alpha-gamma-def} 
can be rewritten as follows 
\be
		g_n(\alpha; \gamma_j) = 
        n\log(1-\gamma_j)
        +
        \log\!\left(1+C_j^{(n)}\textrm{e}^{\textrm{i}\alpha} \right)
        \;\;\;\qquad\;\;\;
        C_j^{(n)} \equiv  \left( \frac{ \gamma_j }{ 1-\gamma_j }  \right)^n
\ee
an upper bound for its absolute value is 
\be\,
		\big|g_n(\alpha; \gamma_j) \big| 
        \leqslant 
        n \big|\log(1-\gamma_j)\big|
        +
        \Big|
        \log\!\left(1+C_j^{(n)}\textrm{e}^{\textrm{i}\alpha} \right)
        \Big|\,.
\ee
For high enough values of $j$, 
we have $\gamma_j < 1/2$;
implying that $|\log(1-\gamma_j)\,| < 2\gamma_j$ and
$C_j^{(n)} < 1$. 
%because $\tfrac{1}{1-\gamma_j } <2$.
%
Moreover, for any given value of $\eta$,
it is always possible to find an integer $j_0$ such that
%$\tfrac{\gamma_j}{1-\gamma_j}< \tfrac{1}{2}$
$\gamma_j< 1/2$ for any $j>j_0$,
and $C_j^{(n)}<1/2$ for these values of $j$.
By employing also the bound
\be 
\label{eq:bound-yalfa}
\big|\log \!\big(1+ y \,  \textrm{e}^{\ri \alpha}\big) \big| 
\leqslant 
2 y
\;\;\;\qquad\;\;\; 
y \in (0, 1/2) \qquad  
-\pi < \alpha < \pi
\ee
that is discussed below,  we have 
$|\log (1+C_j^{(n)} \textrm{e}^{\textrm{i}\alpha})| < 2 C_j^{(n)}$
for large enough values of $j > j_0$.
Then, by using also that $C_j^{(n)} \leqslant 2^n\gamma_j^n$, 
we get
\be
		|g_n(\alpha; \gamma_j)| \leqslant 
        2n\gamma_j+2C_j^{(n)} \leqslant
        m_j^{(n)}
        \;\;\;\qquad\;\;\;
        m_j^{(n)} \equiv  2n\gamma_j + 2^{n+1}\gamma_j^n\,.
\ee
Thus, if $\sum_j m_j^{(n)}$ converges uniformly, 
then the same property holds for the series 
\eqref{log-Zn-alpha}.
The uniform convergence of $\sum_j m_j^{(n)}$ for $n>0$ follows 
from the super-exponential decay of $\gamma_j$ (see (\ref{gamma-tilde-infty})) ensuring the convergence of $\sum_j\gamma_j^n$ for any given $n>0$.
Finally, by employing the Weierstrass M-test,
we conclude that the series \eqref{log-Zn-alpha} 
defining $G_n(\alpha)$ converges uniformly in $\alpha\in(-\pi,\pi)$,
and this implies that the Fourier transform of 
$Z_n (\alpha) = \exp(G_n(\alpha))$ 
(see (\ref{charged-moments-fouries-transf})) is finite.

The bound \eqref{eq:bound-yalfa} can be easily proved as follows. 
First, one observes that 
\be 
\bigl| \log(1 + y \,  \textrm{e}^{\ri \alpha}) \bigr|
\leqslant 
\sum_{n=1}^\infty \frac{|y \,  \textrm{e}^{\ri \alpha}|^n}{n}
%\;\;\;\qquad\;\;\;
%\sum_{n=1}^\infty \frac{|y \,  \textrm{e}^{\ri \alpha}|^n}{n}
%= \sum_{n=1}^\infty \frac{y^n}{n}
= -\ln(1 - y)\,.
\ee
Then, for $y <1$ and $n \geqslant 1$,
we have that 
$-\ln(1 - y) \leqslant y/(1 - y)$,
which is easily obtained 
by using the expansions given by 
$-\ln(1 - y) = \sum_{n=1}^\infty y^n/n$ 
and $\sum_{n=1}^\infty y^n = y/(1 - y)$.
The last step to prove the bound \eqref{eq:bound-yalfa}
consists in observing that $1/(1-y) < 2$ for $y \in (0,1/2)$,
which implies that $y/(1 - y) \leqslant 2y$.

%%%%%%%%%%%%%%%%%%%%%%%%%%%%%%%%%%%%%%%%%%%
%\newpage
\section{On the monotonic behaviour of $S_{\textrm{\tiny num}}$}
\label{app-monotonicity}
%%%%%%%%%%%%%%%%%%%%%%%%%%%%%%%%%%%%%%%%%%%

In this appendix, we investigate the monotonic increase 
of the number entropy $S_{\textrm{\tiny num}}$, 
defined in (\ref{Sconf-Snum-definition}),
with the dimensionless parameter $\eta$.

The total entanglement entropy $S_A$, 
which decomposes as the sum 
(\ref{EE-conf-num-decomposition}) 
of the two non negative quantities
$S_{\textrm{\tiny num}}$ and $S_{\textrm{\tiny conf}}$
defined in (\ref{Sconf-Snum-definition}),
is a monotonically increasing function of $\eta$,
as shown in \cite{Mintchev:2022xqh}.
It is a non trivial observation that 
this monotonicity property holds also for 
$S_{\textrm{\tiny num}}$ and $S_{\textrm{\tiny conf}}$
separately
(see Fig.\,\ref{fig:NumAndConfEntropiesvsEta}).

The probability $p(q)$ is the probability mass function of a Poisson binomial distribution 
(see below (\ref{p_free_fermion}));
hence the number entropy in (\ref{Sconf-Snum-definition}) 
is its Shannon entropy.
Since $S_{\textrm{\tiny num}}$ is a function of 
the spectrum $\boldsymbol{\gamma}$ of the sine kernel,
introduced in the text below (\ref{sine-kernel def}),
the result of \cite{10.3150/16-BEJ860} can be applied
to claim that $S_{\textrm{\tiny num}}$ is a concave function 
with respect to $\boldsymbol{\gamma}$.

Taking the derivative of $S_{\textrm{\tiny num}}$ w.r.t. $\eta$
in (\ref{Sconf-Snum-definition}), 
it is straightforward to obtain 
\bea
    \label{der-S-num}
    \frac{\mathrm{d}S_{\textrm{\tiny num}}}{\mathrm{d}\eta} 
    &=&
    \sum_{j=0}^{\infty} 
    \gamma_j'(\eta)\;
    \frac{\partial S_{\textrm{\tiny num}}}{\partial \gamma_j} 
    \\
    \label{der-S-num-v1}
    &=&
    - \sum_q \big( \log p(q) + 1 \big) 
    \frac{\mathrm{d}p(q)}{\mathrm{d}\eta}  
    \,=\,
      - \sum_q 
    \frac{\mathrm{d}p(q)}{\mathrm{d}\eta}  \, \log p(q)   
\eea
where in the last step of (\ref{der-S-num-v1}) 
we employed that $\sum_q p(q) = 1$
implies $\sum_q \tfrac{\mathrm{d}p(q)}{\mathrm{d}\eta}  = 0$.
The term $\tfrac{\mathrm{d}p(q)}{\mathrm{d}\eta}$ does not have a definite sign. Indeed, the identity $\sum_q \tfrac{\mathrm{d}p(q)}{\mathrm{d}\eta}  = 0$ implies that $\tfrac{\mathrm{d}p(q)}{\mathrm{d}\eta}$ cannot be always nonnegative for all $q$, otherwise $\tfrac{\mathrm{d}p(q)}{\mathrm{d}\eta}=0$ for all $q$, which is not true. 

Importantly, in (\ref{der-S-num}), we can employ that
(see Eq.\,(3.51) of \cite{Rokhlin-book})
\be
\label{gamma-prime-from-PSWF}
\gamma_j'(\eta) = \frac{2}{\eta}\, \gamma_j\, f_j(\eta;1)^2
\ee
where $f_j(\eta;x)$ is the eigenfunction corresponding to $\gamma_j(\eta)$ in the 
sine kernel spectral problem (see (\ref{spectral-problem-sine})). 
The relation (\ref{gamma-prime-from-PSWF}) 
guarantees that $\gamma_j'(\eta) \geqslant 0$, for any value of $j$.

Combining (\ref{gamma-prime-from-PSWF})
with the monotonicity theorem proved in \cite{HillionJohnsonMonotonicity}
in (\ref{der-S-num}),
one finds that
$\tfrac{\mathrm{d}S_{\textrm{\tiny num}}}{\mathrm{d}\eta} \geqslant 0$
under the assumption that 
$\gamma_j(\eta) \leqslant \tfrac{1}{2}$ for all $j \in \mathbb{N}_0$. 
However, this assumption is not satisfied in our case for generic $\eta$.
Indeed, while $0< \gamma_j(\eta) < 1 $ for all $j$, 
we have that $\gamma_j(\eta) \leqslant \tfrac{1}{2}$ 
only for $j \geqslant j_0 > 0$, where the value of $j_0$ depends on $\eta$.
In particular, 
the spectrum of the sine kernel ordered in a decreasing way
is naturally partitioned into the following 
three subsequent regions \cite{Bonami2021,Landau-65}
(see e.g. Fig.\;1 in \cite{Mintchev:2022xqh})
\\
(I) 
a finite slow evolution region where $\gamma_j \approx 1$,
corresponding to $2\eta/\pi - j \gtrsim \log(\eta)$;
\\
(II)
a finite plunge region where the eigenvalues rapidly change, 
for $|j-2\eta/\pi| \lesssim \log(\eta)$;
\\
(III)
an infinite fast decay region where $\gamma_j \approx 0$ and 
$\gamma_j \to 0$ as $j \to +\infty$ at a super-exponential rate, 
corresponding to $j - 2\eta/\pi \gtrsim \log(\eta) $.

We can apply the monotonicity theorem when $\gamma_j<1/2$ holds for all the eigenvalues. This can happen for sufficiently small values of $\eta$. 
Indeed, by imposing $2\eta/\pi\leqslant 1/2$ and then using that $\gamma_j>0$, 
we obtain $\gamma_j\leqslant\sum_j\gamma_j = 2\eta/\pi \leqslant 1/2$. 
Thus, $0<\eta\leqslant \pi/4$ is a sufficient condition 
to have $\gamma_j<1/2$ for all $j$; 
and, in this regime, 
by combining the monotonicity theorem and $\gamma_j'\geqslant 0$,
we can prove that $S_{\textrm{\tiny num}}'>0$.

We conclude by observing that the crucial term to explore 
in (\ref{der-S-num-v1}) is
\be
\frac{\mathrm{d}p(q)}{\mathrm{d}\eta}  
=
\sum_{j \geqslant 0} 
\gamma_j'(\eta)\; \frac{\partial p(q)}{\partial \gamma_j}
\ee
where (\ref{gamma-prime-from-PSWF}) can be employed and
$\frac{\partial p(q)}{\partial \gamma_j} 
= p_{\setminus j}(q-1) - p_{\setminus j}(q) $
can be written as a discrete derivative
(i.e. a finite difference) in the integer variable $q$ of 
$p_{\setminus j}(q) \equiv \textrm{Pr}\big(\sum_{i \neq j}n_i = q\big)$. When $q=0$ we have that $p_{\setminus j}(-1)=0$, 
which implies that $\frac{\partial p(0)}{\partial \gamma_j}  = -p_{\setminus j}(0)<0 $.
Instead, for $q\geqslant1$
this discrete derivative does not have a definite sign.
Hence, the monotonicity of
$S_{\textrm{\tiny num}}$ must be investigated through 
the full weighted sum in \eqref{der-S-num-v1}, 
rather than through the signs of its individual terms.

%%%%%%%%%%%%%%%%%%%%%%%%%%%%%%%%%%%%%%%%%%%
%\newpage
\section{Small $\eta$ expansions through the PSWF asymptotics}
\label{app-diego-PSWF}
%%%%%%%%%%%%%%%%%%%%%%%%%%%%%%%%%%%%%%%%%%%

In this appendix we derive analytic expressions for the expansion as $\eta \to 0$ of the symmetry resolved probabilities $p(q)$, entanglement entropy $S(q)$ and R\'enyi entropies $S_n(q)$, whose expressions are reported respectively in \eqref{eq:PSWFprobs1}-\eqref{eq:PSWFprobs4}, in \eqref{eq:PSWFSq-main} and in \eqref{eq:PSWFSrenyiq-main-full}.
For this purpose, we rewrite \eqref{p_free_fermion}-\eqref{S_free_fermion}
as follows. 
Let us first define $\mathsf{N}_{*,q} \in \mathscr{P}_{q} $ as 
\be
\label{eq:Nstarq}
\mathsf{N}_{*,q} 
\equiv 
\begin{cases}
\; \emptyset & q=0\\
\rule{0pt}{.55cm}
\{0,1,\cdots,q-1\} \hspace{1cm} & q\geqslant1
\end{cases}
\ee 
which can be combined with \eqref{R_def} 
and \eqref{gamma-from-PSWF} to introduce
\be
\label{eq:LambdaQuantities}
\bar{\Lambda }_{\mathsf{N}}\equiv\frac{\Lambda _{\mathsf{N}}}{\Lambda _{\mathsf{N}_{*,q}}}
\;\;\;\qquad\;\;\;
\Lambda _{\mathsf{N}_{*,q}} 
\equiv 
\begin{cases}
\;\;\,\prod_{j=0}^{\infty}(1-\gamma_{j}) 
\hspace{3.15cm}
q=0  \\ 
\rule{0pt}{.7cm}
\left(\,\prod_{j=0}^{q-1}\gamma_{j}\right)
\left(\,\prod_{j=q}^{\infty}(1-\gamma_{j})\right) 
\hspace{1cm} 
q \geqslant 1
\end{cases}
\ee
satisfying $\bar{\Lambda }_{\mathsf{N}_{*,q}}=1$, by construction. 
The definitions \eqref{eq:Nstarq} and \eqref{eq:LambdaQuantities}
are suggested by the minimization of the leading power of $\eta$ in the product $\prod_{j\in\mathsf{N}}\gamma_j$. 
% $\prod_{j\in\mathsf{N}}\gamma_j$.
Indeed, 
since $\gamma_j=O(\eta^{2j+1})$ as $\eta\to 0$
(see (\ref{eigen_small}))
and $\mathsf{N}\in\mathscr{P}_q$
has cardinality equal to $q$
(see (\ref{eq:Pq_definitions})), 
the product $\prod_{j\in\mathsf{N}}\gamma_j$ 
is proportional to 
$\eta^{\sum_{j\in\mathsf{N}}(2j+1)} = \eta^{q+2\sum_{j\in\mathsf{N}}j}$, 
whose power is minimized for $\mathsf{N} = N_{*,q}$, 
where it becomes $q^2$,
since $\sum_{j=0}^{q-1} j = \frac{q(q-1)}{2}$.
Thus, $\Lambda_{\mathsf{N}_{*,q}}\sim \eta^{q^2}$ is the dominant term in the sum over all $\mathsf{N}\in\mathscr{P}_q$.
From \eqref{SR-eigenvalues} and \eqref{eq:LambdaQuantities}, 
the largest eigenvalue in the sector labelled by $q$ reads
\be
\label{lambda-max-app-C}
\lambda_{\textrm{\tiny max}}(q)
=\frac{\Lambda_{\mathsf{N}_{*,q}}}{p(q)}\,.
\ee

The expression (\ref{eq:LambdaQuantities}) leads us to rewrite 
$p(q)$, $S_n(q)$ and $S(q)$,
given in
\eqref{p_free_fermion}, 
\eqref{Sn_free_fermion} and \eqref{S_free_fermion},
respectively as 
\be
\label{p_sec_bar}
p(q) \,=\, \Lambda _{\mathsf{N}_{*},q}\sum_{\mathsf{N}\in\mathscr{P}_{q}}\bar{\Lambda }_{\mathsf{N}}
\ee
and (for a generic $n>0$)
\bea
\label{S_ren_sec_bar-V0}
S_n(q) & = & 
\frac{1}{1-n}
\Bigg[
\log \!\Bigg( 
\sum_{\mathsf{N}\in\mathscr{P}_{q}}
\bar{\Lambda }_{\mathsf{N}}^n
\Bigg) 
- n
\log \!\Bigg( 
\sum_{\mathsf{N}\in\mathscr{P}_{q}}\bar{\Lambda }_{\mathsf{N}}  \Bigg) 
\Bigg] 
\label{S_ren_sec_bar}
\\
\rule{0pt}{1cm}
\label{S_sec_bar}
S(q) & = & 
\log\!
\Bigg(
\sum_{\mathsf{N}\in\mathscr{P}_{q}}\bar{\Lambda }_{\mathsf{N}}
\Bigg)
-
\frac{\sum_{\mathsf{N}\in\mathscr{P}_{q}}\bar{\Lambda }_{\mathsf{N}}\log\left(\bar{\Lambda }_{\mathsf{N}}\right)}{\sum_{\mathsf{N}\in\mathscr{P}_{q}}\bar{\Lambda }_{\mathsf{N}}}\,.
\eea

The expansion of  $\bar{\Lambda }_{\mathsf{N}}$ 
and of $\Lambda _{\mathsf{N}_{*,q}}$ 
in \eqref{eq:LambdaQuantities} as $\eta \to 0$ 
can be obtained by employing 
the expansion of the eigenvalues $\gamma_j$ in this regime, 
given in  \eqref{eigen_small}.
The expansion of $\Lambda _{\mathsf{N}_{*,q}}$ reads
\bea
\label{eq:LambdaAst0}
\Lambda _{\mathsf{N}_{*,0}} 
& = & 
1-\tilde{c}_{0}\eta-\big(\tilde{c}_{0}\tilde{a}_{0}+\tilde{c}_{1}\big)\eta^{3}
+\tilde{c}_{0}\tilde{c}_{1}\eta^{4}+O(\eta^{5})
\\
\rule{0pt}{1cm}
\label{eq:LambdaAstq}
\Lambda _{\mathsf{N}_{*,q}} 
& = & 
\eta^{q^{2}}
\Bigg(\prod_{j=0}^{q-1}\tilde{c}_{j}\Bigg)
\Bigg[\,
1+\Bigg(\sum_{j=0}^{q-1}\tilde{a}_{j}\Bigg)\eta^{2}
-
\delta_{q,1}\,\tilde{c}_{1}\eta^{3}+O(\eta^{4})
\,\Bigg]
\hspace{1.5cm}
q \geqslant 1
\eea
where $\tilde{a}_j $ and $\tilde{c}_j$ have been introduced 
in \eqref{eigen_small_g_a}. 
In order to get the expansion of $\bar{\Lambda }_{\mathsf{N}}$, 
it is useful to rewrite its definition \eqref{eq:LambdaQuantities} 
as follows
\bea
\label{eq:LambdaNbar_rewriting}
\bar{\Lambda }_{\mathsf{N}} 
& = &  
\frac{\big(\prod_{j\in\mathsf{N}}\gamma_{j}\big)\big(\prod_{j\in\mathsf{N}^{c}}(1-\gamma_{j})\big)}{\big(\prod_{j\in\mathsf{N}_{*,q}}\gamma_{j}\big) \big(\prod_{j\in\mathsf{N}_{*,q}^{c}}(1-\gamma_{j})\big)} 
= 
\frac{\big(\prod_{j\in\mathsf{N} \setminus \mathsf{N}_{*,q}}\gamma_{j}\big)}{\big(\prod_{j\in\mathsf{N}_{*,q} \setminus \mathsf{N}}\gamma_{j}\big)}
\;
\frac{\big( \prod_{j\in\mathsf{N}^{c} \setminus \mathsf{N}_{*,q}^{c}}(1-\gamma_{j})\big)}{\big(\prod_{j\in\mathsf{N}_{*,q}^{c} \setminus \mathsf{N}^{c}}(1-\gamma_{j})\big)} 
\\ 
\rule{0pt}{.9cm}
& = &  
\frac{\big(\prod_{j\in\mathsf{N} \setminus \mathsf{N}_{*,q}}\gamma_{j}\big)}{\big(\prod_{j\in\mathsf{N}_{*,q} \setminus \mathsf{N}}\gamma_{j}\big)}
\;
\frac{\big(\prod_{j\in\mathsf{N}_{*,q} \setminus \mathsf{N}}(1-\gamma_{j})\big)}{\big(\prod_{j\in\mathsf{N} \setminus \mathsf{N}_{*,q}}(1-\gamma_{j})\big)} 
= 
\Bigg(
\prod_{j\in\mathsf{N}_{*,q} \setminus \mathsf{N}}\frac{1-\gamma_{j}}{\gamma_{j}}
\Bigg)
\Bigg(\prod_{j\in\mathsf{N} \setminus \mathsf{N}_{*,q}}\frac{\gamma_{j}}{1-\gamma_{j}}
\Bigg)
\nn
\eea 
where we used the property $A^c \setminus B^c = B \setminus A$
for two generic sets $A$ and $B$.
Every configuration $\mathsf{N} \in \mathscr{P}_q$ is uniquely characterized by a pair of subsets $(I, J)$ of the same cardinality $k \in \{0, \dots, q\}$, where $I = \mathsf{N}_{\ast,q} \setminus \mathsf{N} \subseteq \{0, \dots, q-1\}$ and $J = \mathsf{N} \setminus \mathsf{N}_{*,q} \subseteq \{q, q+1, \dots\}$.
We can identify the sets $\mathsf{N}_{*,q} \setminus \mathsf{N}$ and $\mathsf{N} \setminus \mathsf{N}_{*,q}$ with the sets 
$I=\{i_{1},\cdots,i_{k}\}$
and $J=\{j_{1},\cdots,j_{k}\}$ such that $0\leqslant k\leqslant q$, $0\leqslant i_{1}<\cdots<i_{k}\leqslant q-1$ and $q\leqslant j_{1}<\cdots<j_{k}$.
Thus, \eqref{eq:LambdaQuantities} becomes
\be
\label{eps_def}
\bar{ \Lambda }_{\mathsf{N}}=\bar{ \Lambda }_{I,J}
\equiv
\Bigg(\prod_{i\in I}\frac{1-\gamma_{i}}{\gamma_{i}}\Bigg)
\Bigg(\prod_{j\in J}\frac{\gamma_{j}}{1-\gamma_{j}}\Bigg)\,.
\ee
By employing \eqref{eigen_small},
we obtain the following expansion 
\bea
& & 
\bar{ \Lambda  }_{I,J}  =
\\
\rule{0pt}{.9cm}
& & 
= \,
\frac{\eta^{2\sum_{j\in J}j+k}\big(\prod_{j\in J}\tilde{c}_{j}\big)\big[\prod_{j\in J}\big(1+\tilde{a}_{j}\eta^{2}+O(\eta^{4})\big)\big]\;
\big[ \prod_{i\in I}\big( 1-\eta^{2i+1}\tilde{c}_{i}\big(1+\tilde{a}_{i}\eta^{2}+O(\eta^{4})\big)\big) \big]
}{\eta^{2\sum_{i\in I}i+k}\big(\prod_{i\in I}\tilde{c}_{i}\big)\big[ \prod_{i\in I}\big(1+\tilde{a}_{i}\eta^{2}+O(\eta^{4})\big)\big] \;\big[\prod_{j\in J}\big(1-\eta^{2j+1}\tilde{c}_{j}\big(1+\tilde{a}_{j}\eta^{2}+O(\eta^{4})\big)\big) \big]} 
\nn 
\\ 
\rule{0pt}{1cm}
 & & =\;
 \eta^{2\big(\sum_{j\in J}j-\sum_{i\in I}i\big)}
 \bigg( \frac{\prod_{j\in J}\tilde{c}_{j}}{\prod_{i\in I}\tilde{c}_{i}} \bigg) 
\bigg\{
 1-\delta_{0,i_{1}}\tilde{c}_{0}\eta
 +\bigg(\sum_{j\in J}\tilde{a}_{j}-\sum_{i\in I}\tilde{a}_{i}\bigg)\eta^{2}  \nn \\
 &  & 
 \hspace{.6cm}
 -\, \bigg[
   \left(\delta_{1,i_{1}}+\delta_{1,i_{2}}-\delta_{1,j_{1}}\right)\tilde{c}_{1}
   +\delta_{0,i_{1}}\tilde{c}_{0}\bigg(\tilde{a}_{0}+\sum_{j\in J}\tilde{a}_{j}-\sum_{i\in I}\tilde{a}_{i}\bigg)
 \bigg]\eta^{3}
 +O(\eta^{4})
\bigg\} \,.
\nn 
\eea
From the definitions of $I$ and $J$, 
one observes that $\bar{ \Lambda  }_{I,J}$ is at most $O(\eta^{2 k^2})$ 
where $|I|=|J|=k$.
Hence, 
$\bar{ \Lambda  }_{I,J}$ that are at least order $O(\eta^5)$ are
only the following ones
\bea
\label{Eee}
\bar{\Lambda }_{\emptyset,\emptyset} 
& = & 1
\\
\rule{0pt}{.5cm}
 \label{Eq1q}
\bar{\Lambda }_{\{q-1\},\{q\}} 
& = & 
\eta^{2}\frac{\tilde{c}_{q}}{\tilde{c}_{q-1}} \, \left\{ 1-\delta_{q,1}\tilde{c}_{0}\eta+(\tilde{a}_{q}-\tilde{a}_{q-1})\eta^{2} 
 +\left[\delta_{q,1}(\tilde{c}_{1}-\tilde{c}_{0}\tilde{a}_{1})-\delta_{q,2}\tilde{c}_{1}\right]\eta^{3}\right\} +O(\eta^{6})
 \nn
 \\
 \eea
 \bea
\bar{\Lambda }_{\{q-1\},\{q+1\}} 
& = & 
\eta^{4}\frac{\tilde{c}_{q+1}}{\tilde{c}_{q-1}}(1-\delta_{q,1}\tilde{c}_{0}\eta)+O(\eta^{6})\,\label{Eq1q1}
\\
\rule{0pt}{.8cm}
\label{Eq2q}
\bar{\Lambda }_{\{q-2\},\{q\}} 
& = & 
\eta^{4}\frac{\tilde{c}_{q}}{\tilde{c}_{q-2}}(1-\delta_{q,2}\tilde{c}_{0}\eta)(1- \delta_{q,1}) 
+O(\eta^{6}) \,.
\eea
Thus, we find that 
\bea
\hspace{-7mm}
\label{eq:SumLambdaNbar}
\sum_{\mathsf{N}\in\mathscr{P}_{q}}\bar{\Lambda }_{\mathsf{N}}  
& = & 
1+\frac{\tilde{c}_{q}}{\tilde{c}_{q-1}}\eta^{2}-\delta_{q,1}\tilde{c}_{1}\eta^{3} 
 +
 \left[\,
 (\tilde{a}_{q}-\tilde{a}_{q-1})\frac{\tilde{c}_{q}}{\tilde{c}_{q-1}}+\frac{\tilde{c}_{q+1}}{\tilde{c}_{q-1}}+(1-\delta_{q,1})\frac{\tilde{c}_{q}}{\tilde{c}_{q-2}}
 \,\right]\eta^{4} 
 \\
 &  & 
 +\left[\,
 \delta_{q,1}\left(\frac{\tilde{c}_{1}^{2}}{\tilde{c}_{0}}-\tilde{a}_{1}\tilde{c}_{1}-\tilde{c}_{2}\right)-2\delta_{q,2}\tilde{c}_{2}
 \,\right]\eta^{5}+O(\eta^{6})\,.
 \nn
\eea

Plugging \eqref{eq:LambdaAst0}-\eqref{eq:LambdaAstq} and \eqref{eq:SumLambdaNbar} into \eqref{p_sec_bar}, 
for the probabilities $p(q)$ we find the expansions 
\bea 
\label{eq:p0-coeff}
p(0)
&=&
1-\tilde{c}_{0}\eta-(\tilde{c}_{0}\tilde{a}_{0}+\tilde{c}_{1})\eta^{3}+\tilde{c}_{0}\tilde{c}_{1}\eta^{4}+O(\eta^{5})
\\ 
\rule{0pt}{.9cm}
\label{eq:pq-coeff}
p(q) &=& 
\eta^{q^{2}}
\Bigg(\,\prod_{j=0}^{q-1}\tilde{c}_{j}\Bigg)
\Bigg[\,
1+
\Bigg(\frac{\tilde{c}_{q}}{\tilde{c}_{q-1}}+\sum_{j=0}^{q-1}\tilde{a}_{j}\Bigg)\eta^{2}
-2\delta_{q,1}\,\tilde{c}_{1}\eta^{3}+O(\eta^{4})
\Bigg]
\hspace{1cm}
q \geqslant 1 \,.
\hspace{1cm}
\eea 
The expansions \eqref{eq:PSWFprobs1}-\eqref{eq:PSWFprobs4}
for $p(q)$ as $\eta \to 0$ are obtained
by substituting the expressions for $\tilde{a}_j $ and $\tilde{c}_j$ in \eqref{eigen_small_g_a} into
(\ref{eq:p0-coeff}) and (\ref{eq:pq-coeff}).
As for the symmetry resolved entanglement entropy,
by plugging \eqref{Eee}-\eqref{Eq2q} and \eqref{eq:SumLambdaNbar} into \eqref{S_sec_bar}, we obtain the following expansion 
	\bea
	\label{eq:PSWFSq}
	S(q) & = & 
    -\,\frac{\tilde{c}_{q}}{
    \tilde{c}_{q-1}} \,\eta^{2}\,
    \Big\{
    2 \log(\eta)
    -
    1+\log\!\big(\tilde{c}_{q}/\tilde{c}_{q-1}\big)
    \Big\}
 +
 \delta_{1,q}\, \tilde{c}_{1} \, \eta^3\,
 \Big\{
 2 \log(\eta)
 +\log\!\big(\tilde{c}_{1}/\tilde{c}_{0}\big)
 \Big\}
\phantom{xxxxxx}
 \\
     \rule{0pt}{.6cm}
 &  & 
 +\;\eta^4 \,
 \Big\{ 
 2 \,R^{\textrm{\tiny log}}_{4}(q) \log(\eta)
+ R_{ 4}(q)
\Big\}
+
\eta^5 \,
 \Big\{ 
 2 \,R^{\textrm{\tiny log}}_{5}(q) \log(\eta)
+ R_{5}(q)
\Big\}
 + O\big(\eta^6 \log(\eta)\big) 
  \nn 
\eea
where we have introduced
\bea
\label{R-log-4-def}
R^{\textrm{\tiny log}}_{4}(q) 
&\equiv &
 \frac{2(\delta_{1,q}-1)\,\tilde{c}_{q}}{\tilde{c}_{q-2}}
 +
 \frac{\tilde{c}_{q} (\tilde{a}_{q-1}- \tilde{a}_{q})}{\tilde{c}_{q-1}}
 +
 \frac{\tilde{c}_{q}^{2}}{\tilde{c}_{q-1}^{2}}
 -\frac{2\,\tilde{c}_{q+1}}{\tilde{c}_{q-1}} 
\\
\label{R-4-def}
\rule{0pt}{.9cm}
R_{4}(q) 
&\equiv &
\frac{(1-\delta_{1,q})\, \tilde{c}_{q}\,
\big[1-\log(\tilde{c}_{q}/\tilde{c}_{q-2})\big]}{\tilde{c}_{q-2}}
-
\frac{\delta_{1,q}\,\tilde{c}_{0}\,\tilde{c}_{1}}{2}
+
\frac{\tilde{c}_{q}\,(\tilde{a}_{q-1}-\tilde{a}_{q}) \,\log(\tilde{c}_{q}/\tilde{c}_{q-1})}{\tilde{c}_{q-1}}
\nn \\
\rule{0pt}{.7cm}
 &  & 
 +\,
 \frac{\tilde{c}_{q}^{2} \,\big[2\log(\tilde{c}_{q}/\tilde{c}_{q-1})-1\big]}{2\,\tilde{c}_{q-1}^{2}}
 -
 \frac{\tilde{c}_{q+1} \,\big[\log(\tilde{c}_{q+1}/\tilde{c}_{q-1})-1\big]}{\tilde{c}_{q-1}}
\eea   
and
\bea
\label{R-log-5-def}
R^{\textrm{\tiny log}}_{5}(q) 
&\equiv &
 \delta_{1,q}\,
 \frac{
 \tilde{c}_{0} \,\tilde{c}_{1} \,\tilde{a}_{1}
 -3\,\tilde{c}_{1}^{2}
 +2\,\tilde{c}_{0} \,\tilde{c}_{2} 
 }{\tilde{c}_{0}}
 +
 \delta_{2,q}\,
 3\,\tilde{c}_{2}
\\
\label{R-5-def}
\rule{0pt}{.9cm}
R_{5}(q) 
&\equiv &
 \delta_{1,q}
 \left[
 \tilde{c}_{1}\,(\tilde{a}_{1}-\tilde{a}_{0})
 +
 \frac{\tilde{c}_{0}\, \tilde{c}_{1}\, \tilde{a}_{1} 
 -3 \,\tilde{c}_{1}^{2}}{\tilde{c}_{0}}\,
 \log(\tilde{c}_{1}/\tilde{c}_{0})
 -\frac{\tilde{c}_{0}^{2}\,\tilde{c}_{1}}{6}
 +
 \tilde{c}_{2}\log(\tilde{c}_{2}/\tilde{c}_{0})\right]
 \nn
 \\
 \rule{0pt}{.5cm}
 & &
  +\,  \delta_{2,q}\,\tilde{c}_{2}
  \log\!\big(\tilde{c}_{2}^{2}/(\tilde{c}_{0}\tilde{c}_{1})
  \big)\,.
\eea 
The expansion reported in 
\eqref{eq:PSWFSq-main}-\eqref{R-5-def-qvar}
is obtained by using the expressions for $\tilde{a}_j $ and $\tilde{c}_j$ in \eqref{eigen_small_g_a}
into \eqref{eq:PSWFSq}-\eqref{R-5-def}.

In order to study the expansion of the symmetry resolved 
R\'enyi entropies $S_n(q)$ as $\eta \to 0 $,
we consider separately the two terms in \eqref{S_ren_sec_bar}. 
The first term can be addressed
by employing \eqref{Eee}-\eqref{Eq2q},
and for $1< n< 3/2$, we find
\bea
\label{eq:Sn_freefermions_smalla1}
& & \hspace{-1.4cm}
\log \!\Bigg( 
\sum_{\mathsf{N}\in\mathscr{P}_{q}}(\bar{\Lambda }_{\mathsf{N}})^n
\Bigg)  
\,=\,
\bigg(\frac{\tilde{c}_q}{\tilde{c}_{q-1}} \bigg)^n 
\eta^{2 n}
\Bigg[\,
1-\frac{2 n\,\delta _{1,q}}{\pi}\eta    
+  \left(  
n ( \tilde{a}_q - \tilde{a}_{q-1})+ \frac{2 n (n-1) \,\delta _{1,q}}{\pi^2}  
\right) \eta ^2  
\nn
\\
& & \hspace{-0cm}
+ \,
\bigg(\frac{\tilde{c}_{q-1}}{\tilde{c}_{q}} \bigg)^n 
\Bigg(
(1-\delta_{1,q})\bigg(\frac{ \tilde{c}_q}{\tilde{c}_{q-2}}\bigg)^n
+
\bigg(\frac{\tilde{c}_{q+1}}{\tilde{c}_{q-1}}\bigg)^n
-
\frac{1}{2} \bigg(\frac{\tilde{c}_q}{\tilde{c}_{q-1}}\bigg)^{2 n} 
\Bigg)  \, \eta ^{2 n}
\Bigg]
+O(\eta^{2n+3})
\eea
while  the second term in \eqref{S_ren_sec_bar} 
can be studied by using \eqref{eq:SumLambdaNbar},
and for $n>1$ we obtain 
\bea
\label{eq:Sn_freefermions_smalla2}
\log \! \Bigg(
\sum_{\mathsf{N}\in\mathscr{P}_{q}}\bar{\Lambda }_{\mathsf{N}}  \Bigg) 
  &=&
  \frac{ \tilde{c}_{q}}{\tilde{c}_{q-1}}\; \eta^2\,
\Bigg[\,
1
-  
\frac{2\,\delta _{1,q}}{\pi}\; \eta
\\
& & 
\hspace{0.3cm}
+\,
\frac{\tilde{c}_{q-1}}{ \tilde{c}_{q}}
\left( 
(1-\delta_{1,q})\frac{\tilde{c}_{q}}{\tilde{c}_{q-2}} +
\frac{\tilde{c}_{q+1}}{\tilde{c}_{q-1}} 
-\frac{\tilde{c}_{q}^2 }{2 \tilde{c}_{q-1}^2}+
\frac{\tilde{c}_{q} (\tilde{a}_{q}-\tilde{a}_{q-1}) }{\tilde{c}_{q-1}}
\right)
\eta ^2 
\,\Bigg]
+ 
O( \eta^5 )\,.
\nonumber
\eea 
For $n\geqslant 3/2$, 
we find the expansion given by the first line in the r.h.s. of
\eqref{eq:Sn_freefermions_smalla1}; 
indeed, the whole second line becomes $O(\eta^{2n+3})$ in this regime.

Summing up \eqref{eq:Sn_freefermions_smalla1} and \eqref{eq:Sn_freefermions_smalla2}
in the combination  \eqref{S_ren_sec_bar},
we obtain 
the expansion for $S_n (q)$,
that provides the expansion \eqref{eq:PSWFSq}
for the symmetry resolved entanglement entropy $S(q)$. 
The expansion \eqref{eq:PSWFSrenyiq-main-full} is found 
by using the expressions for $\tilde{a}_j $ and $\tilde{c}_j$ 
in \eqref{eigen_small_g_a} into 
the expansion for $S_n(q)$ obtained from \eqref{eq:Sn_freefermions_smalla1} and \eqref{eq:Sn_freefermions_smalla2}.

For $3/2 \leqslant n < 2$,
a simplification in \eqref{eq:PSWFSrenyiq-main-full} occurs, and one finds
\bea
S_n(q)
&=&
\frac{n}{n-1}
\Bigg[
\frac{\tilde c_q}{\tilde c_{q-1}}\,\eta^2
-\delta_{1,q}\,\tilde c_1\,\eta^3
\nn
\\
& & \hspace{2.6cm}
+
\left(
\frac{\tilde c_q}{\tilde c_{q-1}}
(\tilde a_q-\tilde a_{q-1})
+\frac{\tilde c_{q+1}}{\tilde c_{q-1}}
+(1-\delta_{1,q})\frac{\tilde c_q}{\tilde c_{q-2}}
-\frac12\left(\frac{\tilde c_q}{\tilde c_{q-1}}\right)^2
\right)\eta^4
\Bigg]
\nn
\\
\rule{0pt}{.7cm}
& &
-\,
\frac{1}{n-1}\,
\bigg(\frac{\tilde c_q}{\tilde c_{q-1}}\bigg)^n
\eta^{2n}
\left(1-\frac{2n\,\delta_{1,q}}{\pi}\eta\right)
+O(\eta^5)\,.
\eea

For $n \geqslant 2$, the expansion \eqref{S_ren_sec_bar} 
takes the following simpler form 
\bea
\label{eq:PSWFSrenyiq}
S_n(q) 
&=&
\frac{n}{n-1}\;\frac{ \tilde{c}_{q}}{\tilde{c}_{q-1}}\; \eta^2
\Bigg[\,
1
-  
\frac{2\,\delta _{1,q}}{\pi}\; \eta
\nn
\\
& & \hspace{3.2cm}
+\,
\frac{\tilde{c}_{q-1}}{ \tilde{c}_{q}}\,
\left( 
(1-\delta_{q,1})\frac{\tilde{c}_{q}}{\tilde{c}_{q-2}} +
\frac{\tilde{c}_{q+1}}{\tilde{c}_{q-1}} 
-\frac{\tilde{c}_{q}^2}{2 \tilde{c}_{q-1}^2}+
\frac{\tilde{c}_{q} (\tilde{a}_{q}-\tilde{a}_{q-1}) }{\tilde{c}_{q-1}}
\right)
\eta ^2 
\,\Bigg] 
\nn
\\
& &
- \,\frac{1}{n-1}\left( \frac{\tilde{c}_q}{\tilde{c}_{q-1}} \right)^n \eta^{2n}
+ O( \eta^5 ) 
\eea
which becomes \eqref{eq:PSWFSrenyiq-main} once
the expressions for $\tilde{a}_j $ and $\tilde{c}_j$
in \eqref{eigen_small_g_a} are employed.

%%%%%%%%%%%%%%%%%%%%%%%%%%%%%%%%%%%%%%%%%%%
%\newpage
\section{Details on the expansion at large $\eta$ 
and large $q$}
\label{app_large_eta_large_q}
%%%%%%%%%%%%%%%%%%%%%%%%%%%%%%%%%%%%%%%%%%%

In this appendix, we discuss the computation of $G_n (\alpha)$ in \eqref{entropies-tau-dec-large-eta}, obtained as the sum of two terms $G_{n,\infty} (\alpha) $ and $\widetilde{G}_{n,\infty} (\alpha)$, 
whose integral expressions are reported 
in \eqref{G_n_infty_def1} and in \eqref{G_n_infty_def2}. 
These two terms are considered in 
Sec.\,\ref{Gninfty} and Sec.\,\ref{GnTildeInfty} respectively. 

%%%%%%%%%%%%%%%%%%%%%%%%%%%%%%%%%%%%%%%%%%%%%%%%%%%%%
\subsection{The term $G_{n,\infty} (\alpha) $ }
\label{Gninfty}

In order to compute the integral in \eqref{G_n_infty_def1} for $G_{n,\infty} (\alpha) $, we need $g_{n}(\alpha; z)$ and $ \tilde{\tau}_\infty $, 
reported in \eqref{gn-alpha-gamma-def} 
and \eqref{tau-tilde-infty-def} respectively.
From \eqref{tau-tilde-infty-def}, one obtains
the following quantity, that appears in \eqref{G_n_infty_def1}
\be
\label{dlog_taut}
\partial_z \log\tilde{\tau}_{\infty} 
\,=\,
  4\eta\, \textrm{i}
\frac{\partial\nu_{\star}}{\partial z}
-4\nu_{\star} \frac{\partial\nu_{\star}}{\partial z} \log(4\eta)
+ 
2 \partial_z  
\log\!
 \big[ 
G( 1- \nu_{\star} ) G( 1 + \nu_{\star} )
\big]
\ee
where $\nu_\star$ is reported in \eqref{nu-star-main} and $G(x)$ is a Barnes $G$ function.
The integral in \eqref{G_n_infty_def1} can be written as the sum of three terms:
\be 
G_{n,\infty}( \alpha) = 
I_1(\alpha) \,  \eta  + 
I_2(\alpha) \, \log (4 \eta)   + 
I_3(\alpha) 
\label{Gn_infty_expansion}
\ee 
where
\bea
I_1(\alpha)  &=&  
\frac{1}{2 \pi \textrm{i} }   
\int_{\mathfrak{C}}  
4 \, \textrm{i}
\frac{\partial\nu_{\star}}{\partial z} 
\, g_{n} (\alpha;z)  
\, \textrm{d}z \,
= 
\frac{1}{2 \pi \textrm{i} }  
 \int_{\mathfrak{C}}  
 \frac{2 \, g_{n} (\alpha;z)}{\pi z(z-1)}
 \, \textrm{d}z \,
\label{I1(alpha)}
 \\
 \rule{0pt}{.8cm}
I_2(\alpha)	&=& 
- \frac{1}{2 \pi \textrm{i}}   
\int_{\mathfrak{C}}   
4\nu_{\star} \frac{\partial\nu_{\star}}{\partial z}
\, g_{n} (\alpha;z)  
\, \textrm{d}z \,
= 
\frac{1}{2 \pi \textrm{i}}  
\int_{\mathfrak{C}}  
\frac{ g_{n}(\alpha;z)  }{\pi^2 z(z-1)}
\log \left( 1 - 1/z \right) 
\, \textrm{d}z \,
\label{I2(alpha)}
\\
 \rule{0pt}{.8cm}
I_3(\alpha) 
&=& 
\frac{1}{2 \pi \textrm{i} }  
 \int_{\mathfrak{C}}   
 2 \, \partial_z  
\log
\left[ 
G( 1- \nu_{\star} ) G( 1 + \nu_{\star} )
\right]
\, g_{n} (\alpha;z)  
\, \textrm{d}z \,
\label{I3(alpha)}
\eea
in terms of the integration contour $\mathfrak{C}$
described below \eqref{tau-function-sine}.
The integral $I_1(\alpha)$ in \eqref{I1(alpha)} can be computed by evaluating the residues of its integrand at the poles at $z=0$ and at $z=1$, finding 
\be 
\label{eq:I1_result}
I_1(\alpha) = 
\textrm{i} \,\frac{2 \alpha  }{ \pi }\;.
\ee 
The integrand of $I_2(\alpha)$ in \eqref{I2(alpha)} 
has two poles at $z=0$ and $z=1$ and a branch cut connecting them along the real axis, hence the residue theorem can be employed. 
Taking into account the decomposition
$\mathfrak{C} = \mathfrak{C}_0 \cup \mathfrak{C}_- \cup \mathfrak{C}_1 \cup \mathfrak{C}_+ $ introduced below \eqref{tau-function-sine} 
and adding a subtraction term $-\textrm{i}\alpha z$, 
which does not contribute to the contour integral and ensures 
that the contributions from $ \mathfrak{C}_0 $ 
and $ \mathfrak{C}_1 $ vanish,
for $I_2(\alpha)$ we get 
\be 
I_2(\alpha) = 
\frac{1}{2 \pi \textrm{i} }  
\left( 
\int_{\mathfrak{C}_+}   + 
\int_{\mathfrak{C}_-}
\right) 
\frac{ g_{n}(\alpha;z) -\textrm{i} \alpha z }{\pi^2 z(z-1)}
\log \left( 1 - 1/z \right) 
\, \textrm{d}z \,.
\ee 
By using that 
\be
	\label{nu_star_pm_def}
	\lim_{\delta\rightarrow0^{+}}
    \left[\,
	\frac{1}{2\pi \textrm{i}}
	\log \bigg( 1 - \frac{1}{z} \bigg)
	\right]  \bigg|_{z = x\pm \textrm{i}\delta}
	=\, 
	\frac{1}{2\pi \textrm{i}}\log\bigg( \frac{1}{x}-1 \bigg)\pm\frac{1}{2}
	\;\;\;\qquad\;\;\;
	x\in (0,1) 
\ee
and the change of variable $x \to (1+w)/2$, we find 
\be
I_2(\alpha) = \int_{-1}^1   
\frac{2 }{\pi ^2  (1-w^2)}  \,
\left\{\log \!
	\left[ \bigg( \frac{1+w}{2} \bigg) ^{n}\,\mathrm{e}^{\mathrm{i}\alpha}+\bigg( \frac{1-w}{2} \bigg)^{n}\right] -\textrm{i}\alpha \frac{1+w}{2} \right\}
    \textrm{d}w 
\ee
which can be computed by a procedure similar to the one presented in Appendix A of \cite{Bonsignori:2019naz} and gives
\be 
\label{eq:I2_result}
I_2(\alpha) = 
- \frac{1}{6} \bigg( n - \frac{1}{n} \bigg) - \frac{2}{n} \bigg( \frac{\alpha}{2 \pi} \bigg)^2 .
\ee 
As for $I_3(\alpha)$ in \eqref{I3(alpha)},
the change of variable $z \to (1 + w)/2$ leads to 
\be 
\label{eq:I3_partial_result}
I_3(\alpha) = 
\frac{1}{ \pi \textrm{i} } 
\int_{\tilde{\mathfrak{C}}} 
\log \bigg[ \bigg(\frac{1 + w}{2} \bigg)^n 	\textrm{e}^{\textrm{i} \alpha  } 
+ \bigg(\frac{1 - w}{2} \bigg)^n
 \bigg]
\partial_w \big( \log \big[ 
G( 1 - \tilde{\nu}_\star) \,
G(1  + \tilde{\nu}_\star)  \big]  
\big) 
\,\rd w
\ee 
where 
\be 
\tilde{\nu}_\star = 
\frac{1}{2 \pi \textrm{i}}\,
\log \! \bigg( \frac{w +1 }{ w -1 }\bigg)
\ee
being $\widetilde{\mathfrak{C}}$ defined as the integration contour obtained by applying the shift $z \to (1 + w)/2$ to $\mathfrak{C}$.
Comparing \eqref{eq:I3_partial_result} with Eq.(A.13) of \cite{Bonsignori:2019naz}, 
we conclude that $I_3(\alpha)$ coincides with the 
expression given in \eqref{UpsilonIntegral}, namely
\be 
\label{eq:I3_result}
I_3(\alpha) = Y_n(\alpha) \,.
\ee 
The expression \eqref{eq:Gnalphainf1} for $G_{n,\infty} (\alpha) $ is obtained 
by plugging \eqref{eq:I1_result}, \eqref{eq:I2_result} and \eqref{eq:I3_result} into \eqref{Gn_infty_expansion}.

%%%%%%%%%%%%%%%%%%%%%%%%%%%%%%%%%%%%%%%%%%%%%%%%%%%%%
\subsection{The term $\widetilde{G}_{n,\infty} (\alpha) $ }
\label{GnTildeInfty}
%%%%%%%%%%%%%%%%%%%%%%%%%%%%%%%%%%%%%%%%%%%%%%%%%%%%%

			As for $\widetilde{G}_{n,\infty} (\alpha) $ in \eqref{G_n_infty_def2},
			let us consider again the integration contour $\mathfrak{C} = \mathfrak{C}_0 \cup \mathfrak{C}_- \cup \mathfrak{C}_1 \cup \mathfrak{C}_+ $ introduced below \eqref{tau-function-sine}. 
            We also assume that the non-vanishing contributions correspond to $\mathfrak{C}_-$ and $\mathfrak{C}_+$ only.
From \eqref{trace-sin-kernel}, 
\eqref{tau-function-sine} and
\eqref{tau-tilde-infty-def}, 
we have that 
$\tau = 1-\frac{2\eta}{\pi z}+O(1/z^2)$ 
and 
$\widetilde{\tau}_\infty = 1-\frac{2\eta}{\pi z}+O(1/z^2)$
as $z\to\infty$;
hence $\log\mathcal{T}_\infty=O(1/z^2)$.
Considering the logarithm that vanishes at infinity,
we have that 
            \begin{equation}
                \label{eq:contour-T-infty-identities}
                \oint_{\mathfrak C}
                \log\! \big( \mathcal{T}_{\infty} \big)\,\rd z=0
                \;\;\;\qquad\;\;\;
                \oint_{\mathfrak C}
                z\,\partial_z
                \log \! \big( \mathcal{T}_{\infty} \big)\,\rd z
                =0 \,.
            \end{equation}
By employing these identities, we obtain 
			\be 
			\label{eq:Gtilde_ninfty1}
			\widetilde{G}_{n,\infty} (\alpha) 
			=
			\frac{1}{2\pi \textrm{i}} \left( 
			\int_{\mathfrak{C}_+}   + 
			\int_{\mathfrak{C}_-}
			\right) 
			[g_{n}(\alpha;z) 
            -
            \textrm{i} \alpha z] \,
			\partial_z 
            \log \! \big( 1 + \widetilde{\mathcal{T}}_\infty \big)
			\, \textrm{d}z \,.
			\ee
            By introducing the change of variable 
            $y= \frac{1}{2 \pi } \log ( 1/x-1) $,
            in the evaluation of $\nu_\star$ in \eqref{nu-star-main} along the contours $\mathfrak{C}_\pm $ we get
			\be 
			\label{eq:nustarpm}
			\nu_{\star}^{\pm} = 
			\lim_{\delta \to 0} \nu_\star \big|_{z = x \pm\ri \delta } = - \ri y \pm \frac{1}{2}\;.
			\ee
			Then, evaluating $g_{n}(\alpha;z)$, 
            defined in \eqref{gn-alpha-gamma-def},
            along $\mathfrak{C}_\pm $,
            this change of variable leads to 
			\be 
			\label{eq:gy}
			\hat g_{n}(\alpha;y) \equiv  \lim_{\delta \to 0}  g_{n}(\alpha;z=x \pm \ri \delta ) =
			\log \! \big( \textrm{e}^{\textrm{i} \alpha } +  \textrm{e}^{2 \pi n y } \big)
			- \, 
			n \log \! \big( 1 +  \textrm{e}^{2 \pi  y } \big) 
			\ee 
			whose derivative reads
			\be 
			\label{eq:dergy}
			\partial_y \hat g_{n}(\alpha;y)
			=
			n \pi  
            \big[ 
            \tanh(n \pi y - \textrm{i}\, \alpha/2) - \tanh( \pi  y) \big]\,.
			\ee

            By employing the variable $y$ in the evaluation of
            the quantity $\widetilde{\mathcal{T}}_\infty $ in \eqref{cal-T-infty-split-101-bis-1} along the paths $\mathfrak{C}_\pm $, we get
			\be 
			\label{eq:TtildePM}
			\widetilde{\mathcal{T}}_\infty^\pm = \lim_{\delta \to 0} \widetilde{\mathcal{T}}_\infty \big|_{z=x\pm\ri \delta }\,.
			\ee 
            Using \eqref{eq:gy} and \eqref{eq:TtildePM},
            the expression for $\widetilde{G}_{n,\infty} (\alpha) $ in \eqref{eq:Gtilde_ninfty1} can be rewritten 
            as follows
			\bea
			\label{Gtilde-alpha-app-nustar}
			\widetilde{G}_{n,\infty} (\alpha) 
			&=&
			\frac{1}{2\pi \textrm{i}}
			\int_{\mathbb{R}}
			\bigg[\,\hat g_{n}(\alpha;y)
            -
            \frac{\ri\alpha}{1+\textrm{e}^{2\pi y}} \,\bigg]\, 
			\Big[
			% s_\alpha(z(\nu_\star^{+})) \,
			\partial_{y}\! 
			\log \! \big( 1 + \widetilde{\mathcal{T}}_\infty^{+} \big)
			-
			%   s_\alpha(z(\nu_\star^{-})) \,
			\partial_{y}
			\log \! \big( 1 + \widetilde{\mathcal{T}}_\infty^{-} \big)
			\Big]
			\, \textrm{d}y
			\phantom{xxxx}
			\\
			\label{Gtilde-alpha-app-nustar-step2-prev}
			\rule{0pt}{.7cm}
			&=&
			\frac{1}{2\pi \textrm{i}}
			\int_{\mathbb{R}}
			\partial_y\bigg[\,\hat g_{n}(\alpha;y)-
            \frac{\ri\alpha}{1+\textrm{e}^{2\pi y}}\,\bigg]\,
			\Big[
			% s_\alpha(z(\nu_\star^{+})) \,
			% \partial_{y}\! 
			\log \! \big( 1 + \widetilde{\mathcal{T}}_\infty^{-} \big)
			-
			%   s_\alpha(z(\nu_\star^{-})) \,^ \partial_{y}
			\log \! \big( 1 + \widetilde{\mathcal{T}}_\infty^{+} \big)
			\Big]
			\, \textrm{d}y \,.
			\eea
            where the last expression has been obtained 
            through an integration by parts.
            The associated boundary term vanishes because the expression within the first square brackets in \eqref{Gtilde-alpha-app-nustar} 
            tends to zero as $y\to\pm\infty$.
Moreover, the first identity in
\eqref{eq:contour-T-infty-identities} gives
\be
\int_{\mathbb R}
\partial_y\!\left(
\frac{1}{1+\textrm{e}^{2\pi y}}
\right)
\Big[
\log\!\big(1+\widetilde{\mathcal T}_\infty^-\big)
-
\log\!\big(1+\widetilde{\mathcal T}_\infty^+\big)
\Big]\rd y
=0 \,.
\ee
Thus, (\ref{eq:Gtilde_ninfty1}) can be written as
\be
\label{Gtilde-alpha-app-nustar-step2}
\widetilde{G}_{n,\infty}(\alpha)
=
\frac{1}{2\pi\ri}
\int_{\mathbb R}
\big(
\partial_y\hat g_n(\alpha;y)
\big)
\Big[
\log\!\big(1+\widetilde{\mathcal T}_\infty^-\big)
-
\log\!\big(1+\widetilde{\mathcal T}_\infty^+\big)
\Big]\rd y \,.
\ee

			From Eq.\,(F.27) of \cite{Mintchev:2022xqh}, 
            we get the following expansion
			\be 
			\label{eq:TtildePM_expansion}
			\log \! \big( 1 + \widetilde{\mathcal{T}}_\infty^\pm \big) 
            \,=\,
			% \sum_{j=1}^{\infty} \frac{(-1)^{j+1}}{j} \big( \mathcal{R}_0^\pm \big)^{j}
			\log \! \big( 1 +  \mathcal{R}_0^\pm \big) 
			+
			\frac{\mathcal{B}_1^\pm}{\eta}
			+
			\frac{\mathcal{B}_2^\pm - \tfrac{1}{2} \big(\mathcal{B}_1^\pm\big)^2}{\eta^2}
			%+
			%\frac{\mathcal{B}_3^\pm - \mathcal{B}_2^\pm \, \mathcal{B}_1^\pm
				%+ \tfrac{1}{3}\big(\mathcal{B}_1^\pm\big)^3}{\eta^3}
			+ O(1/\eta^3)
			\ee
			with
			\be
			\label{Bk-decomposition-DP}
			\mathcal{R}_0^\pm 
			=
			\frac{ \Omega( \pm \textrm{i} y - 1/2)}{ \textrm{e}^{\pm 4\textrm{i}  \eta} \, 
				(4\eta)^{\pm 4\textrm{i}y}} 
			\qquad 
			\mathcal{B}_k^\pm 
			=
			\frac{1}{(4\textrm{i})^k}
			\Big(
			\mathcal{D}_k^{\pm} + \widetilde{\mathcal{R}}_0^\pm \, \mathcal{P}_k^\pm 
			\Big)
			\qquad
			k \in \big\{1,2,3\big\}
			\ee
			where 
\be
\label{Omega-def}
\Omega(z) \equiv  
\frac{\Gamma(1+z)^2}{\Gamma(-z)^2} 
\ee
            and 
			\be
			\label{R0tilde-D-P-def}
			\widetilde{\mathcal{R}}_0^\pm \equiv \frac{\mathcal{R}_0^\pm}{1+\mathcal{R}_0^\pm}
			\;\;\;   \qquad \;\;\;
			\mathcal{D}_k^\pm \equiv \mathcal{D}_k(\nu_\star^{\pm})
			\;\;\;   \qquad \;\;\;
			\mathcal{P}_k^\pm \equiv \mathcal{D}_k( \nu_\star^{\pm} \mp 1) - \mathcal{D}_k(\nu_\star^{\pm}) 
			\ee
            in terms of 
			the expressions for $\mathcal{D}_k(\nu_\star^{\pm})$ given in \eqref{D-012-def} and \eqref{D-3-def},
            and of $\nu_\star^{\pm}$ in \eqref{eq:nustarpm}.

            The expansion for $\widetilde{G}_{n,\infty} (\alpha) $ 
            reported in \eqref{expansionGtilde}
            is obtained by plugging 
            the expansion \eqref{eq:TtildePM_expansion} in \eqref{Gtilde-alpha-app-nustar-step2}.
			In particular, the term $\widetilde{G}_{n,\infty,0}(\alpha)$ in \eqref{expansionGtilde} 
            can be found 
            by substituting the first term in the r.h.s. of \eqref{eq:TtildePM_expansion}
            into \eqref{Gtilde-alpha-app-nustar-step2}. This gives
			\be
			\label{Gnalpha-infty-integral-0}
			\widetilde{G}_{n,\infty,0} (\alpha) 
			\,=\,
			\frac{1}{2\pi \textrm{i}}\,
			\sum_{j =1}^\infty \frac{(-1)^{j+1}}{j}
			\int_{\mathbb{R}}
			\Big[
			\big(\mathcal{R}_0^{-}\big)^j - \big(\mathcal{R}_0^{+}\big)^j
			\,  \Big]
            \, \partial_y \hat g_{n}(\alpha;y) \,
			\, \textrm{d}y
			\ee
			where we used that 
			\be 
			\log \big( 1 +  \mathcal{R}_0^\pm \big) = 
			 \sum_{j=1}^{\infty} \frac{(-1)^{j+1}}{j} \big( \mathcal{R}_0^\pm \big)^{j} .
			\ee
			The integral in \eqref{Gnalpha-infty-integral-0} can be performed by applying the residue theorem and using that the function $ \partial_y \hat g_{n}(\alpha;y) $ in \eqref{eq:dergy} 
            has the two series of simple poles
            given by 
			\begin{align}
				\label{polesPartial_gny1}
				y_k  = \textrm{i} \left( k + \frac{1}{2} \right) 
                \hspace{3.45cm}
                &
				\mathop{\mathrm{Res}}_{y = y_k} 
				\partial_y \hat g_{n}(\alpha;y) 
				= 
				-n  
                \\
				\label{polesPartial_gny2}
				\tilde{y}_k  = 
                \frac{\textrm{i}}{n} \left( k + \frac{1}{2} \right) 
				+ \frac{\textrm{i}\, \alpha }{2 n \pi }
                \hspace{2cm}
                &  
				\mathop{\mathrm{Res}}_{y = \tilde{y}_k} 
				\partial_y \hat g_{n}(\alpha;y) 
				= 
				1
			\end{align}
            with $k \in \mathbb{Z}$.
            Instead,
			$\mathcal{R}_0^{\pm}$ in \eqref{Bk-decomposition-DP} has a series of poles of order two given by $\hat{y}_k = \mp \,\textrm{i}\, (1/2 - k)$, 
            with integer $k \geqslant 1$, because of the factor  $\Omega(z)$ defined in (\ref{Omega-def}). 
			Since $\mathcal{R}_0^{\pm}$ is proportional to 
            $(4\eta)^{\mp 4 \textrm{i} y } $,
            Jordan's lemma tells us that 
			the piece of the integral in \eqref{Gnalpha-infty-integral-0} proportional to $\mathcal{R}_0^{\pm}$ 
            can be replaced with a contour integral on an infinite semicircle located in the lower
            and upper half plane respectively; hence we get
			\be
			\label{Gnalpha-infty-integral-UHPandLHP}
			\widetilde{G}_{n,\infty,0} (\alpha) 
			=
			\frac{1}{2\pi \textrm{i}}\,
			\sum_{j =1}^\infty \frac{(-1)^{j+1}}{j}\,
			\Bigg[\, 
			\int_{\textrm{\tiny UHP}}\!
			\big(\mathcal{R}_0^{-}\big)^j 
            \partial_y \hat g_{n}(\alpha;y) \,
            \textrm{d}y
            -
			\int_{\textrm{\tiny LHP}}\!
			\big(\mathcal{R}_0^{+}\big)^j
            \partial_y \hat g_{n}(\alpha;y) \,
            \textrm{d}y
			\,  \Bigg] .
			\ee
	        Only the poles in \eqref{polesPartial_gny1} and \eqref{polesPartial_gny2}
            contribute to the integrals in \eqref{Gnalpha-infty-integral-UHPandLHP}.
            Thus, by applying the residue theorem to the integral in \eqref{Gnalpha-infty-integral-0}, we obtain 
            for $\widetilde{G}_{n,\infty,0}(\alpha)$ 
            the expression given by the sum of 
            \eqref{Gnalpha-infty-0-a}  and \eqref{Gnalpha-infty-0-b}.

			The term $\widetilde{G}_{n,\infty,1}(\alpha)$ in \eqref{expansionGtilde} can be found 
            by plugging the second addendum in the r.h.s. of \eqref{eq:TtildePM_expansion} 
            into \eqref{Gtilde-alpha-app-nustar-step2}.
            By using also that
            $
			\widetilde{\mathcal{R}}_0^\pm = 
			\sum_{j=0}^\infty (-1)^j ( \mathcal{R}_0^\pm )^{j+1}
			$,
            we find 
			\bea
			\label{Gnalpha-infty-integral-1}
			\widetilde{G}_{n,\infty,1} (\alpha) 
			&=&
			\frac{1}{2\pi \textrm{i}}
			\int_{\mathbb{R}}
			\big(\,
			\mathcal{B}_1^{-}  - \mathcal{B}_1^{+}
			\,\big)
            \partial_y \hat g_{n}(\alpha;y) \,
			\, \textrm{d}y
			\,=\, 
			\widetilde{G}_{n,\infty,1,a} (\alpha) + \widetilde{G}_{n,\infty,1,b} (\alpha)
			\eea 
			where
			\bea 
			\label{Gnalpha-infty-integral-1aa}
			\widetilde{G}_{n,\infty,1,a} (\alpha) &=&
			\frac{1}{8\pi }
			\int_{\mathbb{R}}
			\big(\,
			\mathcal{D}_1^{+}  - \mathcal{D}_1^{-}
			\,\big)
            \partial_y \hat g_{n}(\alpha;y)
			\, \textrm{d}y
			\\
            \rule{0pt}{.8cm}
			\label{Gnalpha-infty-integral-1bb}
			\widetilde{G}_{n,\infty,1,b} (\alpha) &=&
					\frac{1}{8\pi }
			\sum_{j =0}^\infty (-1)^{j}
			\int_{\mathbb{R}}
			\Big[\,
			\mathcal{P}_1^{+} \, \big(\mathcal{R}_0^{+}\big)^{j+1} - \mathcal{P}_1^{-} \, \big(\mathcal{R}_0^{-}\big)^{j+1}
			\,\Big]
            \partial_y \hat g_{n}(\alpha;y)\,
			\, \textrm{d}y  
			\eea
			in terms of 
            \eqref{eq:dergy}, \eqref{Bk-decomposition-DP} and \eqref{R0tilde-D-P-def}.
			The relation between the integral 
            in \eqref{Gnalpha-infty-integral-1} 
            and its rewriting as the sum of the integrals in \eqref{Gnalpha-infty-integral-1aa} 
            and \eqref{Gnalpha-infty-integral-1bb} 
            can be understood through 
            Eq.\,(F.39) of \cite{Mintchev:2022xqh}. 
            An explicit expression for  
 			$\widetilde{G}_{n,\infty,1,a} (\alpha)$ 
            in \eqref{Gnalpha-infty-integral-1aa} is
			\be 
			\widetilde{G}_{n,\infty,1,a} (\alpha)
			= 
			\frac{n}{8 }
			\int_{\mathbb{R}}
			\big(1 - 12 y^2 \big) 
            \big[ \tanh ( n \pi y- \textrm{i}\,  \alpha/2 ) - \tanh ( \pi y ) \big]
			\, \rd y
			\ee 
			which can be evaluated by differentiating twice 
            w.r.t. $\alpha$ under the integral sign, 
            finding the result in \eqref{Gnalpha-infty-1-a}.
			The quantity $\widetilde{G}_{n,\infty,1,b} (\alpha)$ 
            in \eqref{Gnalpha-infty-integral-1bb} 
            can be evaluated through the residue theorem. 
            The poles of the integrand are the same ones 
            found for the integral in \eqref{Gnalpha-infty-integral-0} and discussed around 
            \eqref{polesPartial_gny1}-\eqref{polesPartial_gny2}.
            By applying Jordan's lemma as done in the evaluation of the integral in \eqref{Gnalpha-infty-integral-0},
            we arrive to the expression for 
            $\widetilde{G}_{n,\infty,1,b}$ in 
            \eqref{Gnalpha-infty-1-b}.

			The term $\widetilde{G}_{n,\infty,2}(\alpha)$ in \eqref{expansionGtilde} 
            is evaluated through similar steps. 
            First, we plug the third addendum in the r.h.s. of \eqref{eq:TtildePM_expansion} 
            into \eqref{Gtilde-alpha-app-nustar-step2}, finding 
			\be
			\label{Gnalpha-infty-integral-2}
			\widetilde{G}_{n,\infty,2} (\alpha) 
			=
			\frac{1}{2\pi \textrm{i}}
			\int_{\mathbb{R}}
			\left[\,
			\mathcal{B}_2^- - \mathcal{B}_2^+
            -
            \frac{ \big(\mathcal{B}_1^-\big)^2 - \big(\mathcal{B}_1^+ \big)^2}{2} 
			\,\right]
            \partial_y \hat g_{n}(\alpha;y) 
			\, \textrm{d}y
			=
			\widetilde{G}_{n,\infty,2,a} (\alpha) + \widetilde{G}_{n,\infty,2,b} (\alpha)
			\ee
			where
			\bea 
			\label{Gnalpha-infty-integral-2aa}
			\widetilde{G}_{n,\infty,2,a} (\alpha) 
            &=&
		    \frac{1}{32\pi \textrm{i}} 
            \int_{\mathbb{R}}
            \left[ \,
            \mathcal{D}_2^+ - \mathcal{D}_2^- 
            -\frac{(\mathcal{D}_1^+)^2 - (\mathcal{D}_1^-)^2 }{2} 
            \right]
            \partial_y\hat g_{n}(\alpha;y) 
			\, \textrm{d}y
			\\
            \rule{0pt}{.9cm}
			\label{Gnalpha-infty-integral-2bb}
			\widetilde{G}_{n,\infty,2,b} (\alpha) 
            &=&
			\frac{1}{32\pi \textrm{i}}
            \sum_{j=0}^\infty(-1)^{j}
            \int_\mathbb{R} 
            \left[\,
            \widetilde{\mathcal{D}}_{2,j}^+\,(\mathcal{R}_0^+)^{j+1} 
            - \widetilde{\mathcal{D}}_{2,j}^-\,(\mathcal{R}_0^-)^{j+1}
            \,\right]
			  \partial_y\hat g_{n}(\alpha;y) \,
            \textrm{d}y  
			\phantom{xx}
			\eea
			in terms of the expressions in 
            \eqref{eq:dergy}, \eqref{Bk-decomposition-DP} 
            and \eqref{R0tilde-D-P-def}, combined with 
			\begin{equation}
			\widetilde{\mathcal{D}}_{2,j}^\pm \equiv \mathcal{P}_2^\pm -\mathcal{D}_1^\pm\,\mathcal{P}_1^\pm+\frac{j}{2}\,(\mathcal{P}_1^\pm)^2 \,.
			\end{equation}
			The integral in \eqref{Gnalpha-infty-integral-2} 
            and its rewriting 
            as the sum of the integrals in \eqref{Gnalpha-infty-integral-2aa} and \eqref{Gnalpha-infty-integral-2bb} 
            are related through 
            Eqs.\,(F.40) and (F.41) of \cite{Mintchev:2022xqh}. 
			The quantity $\widetilde{G}_{n,\infty,2,a} (\alpha)$ in \eqref{Gnalpha-infty-integral-2aa} reads
			\be 
            \label{Gnalpha-infty-integral-2aa-cc}
			\widetilde{G}_{n,\infty,2,a} (\alpha)
			= 
		 	\frac{5n}{16}\int_\mathbb{R}\left[\tanh\left( n\pi y-\frac{\textrm{i}\,\alpha}{2} \right)-\tanh(\pi y)\right]
            (4y^2-1)\,y\, \textrm{d}y \,.
			\ee 
            The result in \eqref{Gnalpha-infty-2-a}
            is obtained 
            by differentiating (\ref{Gnalpha-infty-integral-2aa-cc}) 
            twice w.r.t. $\alpha$ under the integral.
            The integrand in \eqref{Gnalpha-infty-integral-2bb}
            has the same poles as the integrand 
            in \eqref{Gnalpha-infty-integral-0} 
            (see the discussion around \eqref{polesPartial_gny1}-\eqref{polesPartial_gny2}).
            Applying the residue theorem and the Jordan's lemma
            as above gives the expression \eqref{Gnalpha-infty-2-b} for $\widetilde{G}_{n,\infty,2,b}$.

%%%%%%%%%%%%%%%%%%%%%%%%%%%%%%%%%%%%%%%%%%%
%\newpage
\section{Details on the expansion at large $\eta$ at fixed $q$}
\label{app_large_eta_fixed_q}
%%%%%%%%%%%%%%%%%%%%%%%%%%%%%%%%%%%%%%%%%%%

In this appendix we derive the expansions 
of $S(q)$ and $S_n(q)$ as $\eta \to \infty$, 
reported in \eqref{eq:Sq_largeEta} and in \eqref{eq:Largeq-mainAll}
in the main text, respectively. 
Let us consider first the expressions for $S(q)$ and $S_n(q)$, 
given in \eqref{S_sec_bar} and \eqref{S_ren_sec_bar}  respectively, 
in terms of $\bar{ \Lambda }_{\mathsf{N}}$ 
(see \eqref{eq:LambdaQuantities}) or
of $\bar{ \Lambda }_{I,J} $
(see  \eqref{eps_def}).
The expansion of $\bar{ \Lambda }_{I,J} $ as $\eta \to \infty $ 
can be obtained by substituting the expansion of the eigenvalues $\gamma_j$
(given in \eqref{eq-large-eta-fixq}, 
where the index $j$ is kept fixed as $\eta\to\infty$)
into \eqref{eps_def}.
This gives 
\bea
\label{eq-RLambdaBarExpansion}
\bar{ \Lambda}_{I,J} 
&=& 
\eta^{\sum_{i \in I } i-  \sum_{j \in J} j  }  \;
 \frac{\prod_{i \in I }  A_i }{\prod_{j \in J }  A_j} \;
\frac{\prod_{i \in I } \big[ 1 + (B_i/\eta)+ (C_i/\eta^2) + O ( 1/\eta^3 ) \big] }{\prod_{j \in J } \big[ 1 +(B_j/\eta)+ (C_j/\eta^2) + O  (1/\eta^3 ) \big]} 
\\
& & \hspace{2.5cm}
\times \;
\frac{\Pi_{j \in J } \big[ 1 - A_j \eta^{j+ \frac{1}{2}} \textrm{e}^{- 2 \eta } \big( 1+ (B_j/\eta)+ (C_j/\eta^2) + O ( 1/\eta^3 ) \big)\big]}{\Pi_{i \in I} \big[ 1 - A_i \eta^{i+ \frac{1}{2}} \textrm{e}^{- 2 \eta } \big( 1+ (B_i/\eta)+ (C_i/\eta^2)  + O ( 1/\eta^3 ) \big)\big]}
\nn 
\\ 
\rule{0pt}{.9cm}
&=&
\eta^{\sum_{i \in I } i-  \sum_{j \in J} j  }  \;
 \frac{\prod_{i \in I }  A_i }{\prod_{j \in J }  A_j} 
\left[\,
1 
+ \frac{\mathcal{L}_1}{\eta} 
+ \frac{\mathcal{L}_2}{\eta^2}
+ O \big(1/\eta^3 \big)
\right]
+ O(\textrm{e}^{- 2 \eta })
\nn 
\eea
where 
\bea
\mathcal{L}_1
&\equiv& 
\sum_{i \in I} B_{i} - \sum_{j \in J} B_{j}
\\
\rule{0pt}{.6cm}
\mathcal{L}_2
&\equiv& 
\sum_{i \in I } C_{i} + 
\sum_{j \in J } \big(B_{j}^2-C_{j} \big) 
- \sum_{i \in I } \sum_{j \in J }  B_{i} B_{j} 
+ \sum_{\substack{i,i'\in I \\ i<i'}}B_iB_{i'}
+\sum_{\substack{j,j'\in J \\ j<j'}}B_jB_{j'}\,.
\eea

From the definitions of $I$ and $J$, 
which have  $|I|=|J|=k$
(see below \eqref{eq:LambdaNbar_rewriting}), 
we have that $\bar{ \Lambda}_{I,J}$ decays
at most as $O(1/\eta^{ k^2})$.
The eigenvalues $\bar{ \Lambda}_{I,J} $ 
that are at least order $O(1/\eta^3)$ are
\bea 
\label{eq-Rterm1}
\bar{ \Lambda}_{\emptyset,\emptyset} &=& 
1 
\\ 
\rule{0pt}{.65cm}
\label{eq-Rterm2}
\bar{ \Lambda}_{\{q-1\} ,\{q\}} &=&
\frac{A_{q-1}}{A_q} 
\left[ \,
\frac{1}{\eta} +
\frac{B_{q-1} - B_q }{\eta^2}  +
\frac{ C_{q-1}-C_q+B_q^2 -B_{q-1}B_q  }{\eta^3} 
+ O ( 1/\eta^4 )
\,\right] 
\\
\rule{0pt}{.65cm}
\label{eq-Rterm3}
\bar{ \Lambda}_{\{q-1\} ,\{q+1\}} &=&
\frac{A_{q-1}}{A_{q+1}} 
\left[\, 
\frac{1}{\eta^2} +
\frac{B_{q-1} - B_{q+1}}{\eta^3} 
+  O ( 1/\eta^4 )
\,\right]
\\
\rule{0pt}{.65cm}
\label{eq-Rterm4}
\bar{ \Lambda}_{\{q-2\} ,\{q\}} &=&
( 1 - \delta_{q,1}) \, 
\frac{A_{q-2}}{A_{q}} 
\left[\, 
\frac{1}{\eta^2} +
\frac{ B_{q-2} - B_{q} }{\eta^3}  
+  O ( 1/\eta^4 )
\,\right]
\\
\rule{0pt}{.65cm}
\label{eq-Rterm5}
\bar{ \Lambda}_{\{q-1\} ,\{q+2\}} &=&
\frac{A_{q-1}}{A_{q+2}} \frac{1}{\eta^3}
+  O ( 1/\eta^4 )
\\
\rule{0pt}{.65cm}
\label{eq-Rterm6}
\bar{ \Lambda}_{\{q-2\} ,\{q+1\}} &=&
( 1 - \delta_{q,1}) \,
\frac{A_{q-2}}{A_{q+1}} \;  \frac{1}{\eta^3}
+ O ( 1/\eta^4 )
\\
\rule{0pt}{.65cm}
\label{eq-Rterm7}
\bar{ \Lambda}_{\{q-3\} ,\{q\}} &=&
( 1 - \delta_{q,1})( 1 - \delta_{q,2})  \,
\frac{A_{q-3}}{A_{q}} \; \frac{1}{\eta^3}
+  O ( 1/\eta^4 )\,.
\eea 
Substituting \eqref{eq-Rterm1}-\eqref{eq-Rterm7} 
into \eqref{S_sec_bar}, 
we obtain the expansion for $S(q)$ 
in \eqref{eq:Sq_largeEta}, 
where 
    \bea
    \label{P11-P12-def-App}
	P_{1,1} 
    &=&  
    \frac{A_{q-1}}{A_{q}} 
	\;\;\;\;\qquad\;\;\;\;
	P_{1,2} 
    \,=\, 
    \frac{A_{q-1}}{A_{q}} 
    \bigg[\, 
    1 - \log \! \bigg( \frac{A_{q-1}}{A_{q}} \bigg)  
    \bigg] 
    \eea
    \bea
    %\rule{0pt}{.8cm}
    \label{P21-from-Aq-App}
	P_{2,1} 
    &=& 
	\frac{A_{q-1}}{A_{q}}  
	\bigg[ 
	B_{q-1} -B_q - \frac{A_{q-1}}{A_{q}} 
	\bigg]
	+  
	\frac{2\,A_{q-1}}{A_{q+1}}  
    + 
    2( 1 - \delta_{q,1}) \frac{A_{q-2}}{A_{q}}
	\\
        \rule{0pt}{1cm}
    \label{P22-from-Aq-App}
	P_{2,2} 
    &=&    
	\frac{A_{q-1}}{A_{q+1}}  
    +  
    ( 1 - \delta_{q,1})\frac{A_{q-2}}{A_{q}}  
    -	
    \frac{A_{q-1}^2}{2 A_{q}^2} + 
    \bigg( \frac{A_{q-1}}{ A_{q}}-B_{q-1}
    +
    B_q \bigg)\frac{A_{q-1}}{ A_{q}} 
    \log \!\bigg( \frac{A_{q-1}}{ A_{q}} \bigg)
    \nn
    \\
    & &
    - \, 
    ( 1 - \delta_{q,1})
    \frac{A_{q-2}}{ A_{q}} \,
    \log \! \bigg( \frac{A_{q-2}}{ A_{q}} \bigg)
    -
    \frac{A_{q-1}}{ A_{q+1}}\, 
    \log \! \bigg( 
    \frac{A_{q-1}}{ A_{q+1}} 
    \bigg)
    \,.
	\eea 
The expressions for $P_{3,1}$ and $P_{3,2}$ in \eqref{eq:Sq_largeEta} 
are not reported because they are too long and not very illuminating. 
    Plugging the coefficients $A_j$, $B_j$ and $C_j$, reported in \eqref{eq-large-eta-fixq-AB} 
and \eqref{eq-large-eta-fixq-C}, 
into \eqref{P11-P12-def-App}-\eqref{P22-from-Aq-App}, 
we obtain the expressions in 
\eqref{eq:P11_P12_P21}-\eqref{eq:P22}.

As for $S_n(q)$,
consider the two terms in \eqref{S_ren_sec_bar}
separately 
and substitute \eqref{eq-Rterm1}-\eqref{eq-Rterm7}
into each one of these terms.
Assuming $1 < n < 3/2$, for 
% the expansion of 
the first term in \eqref{S_ren_sec_bar} we find 
\be
\label{eq:Largeq-main1}
\log \! \Bigg( 
\sum_{\mathsf{N}\in\mathscr{P}_{q}} 
\big(\bar{\Lambda }_{\mathsf{N}}\big)^n
\Bigg) 
=
\frac{R_{n;1}}{\eta^n} 
\Bigg(
1 + \frac{U_{n; 1}}{\eta} + \frac{U_{n;2}}{\eta^2}
\Bigg)
+
\frac{R_{n;2}}{\eta^{2n}} 
\Bigg(
1 + \frac{T_{n; 1}}{\eta} 
\Bigg)
+ 
\frac{R_{n;3}}{\eta^{3n}} 
+ 
O\big(1/\eta^{n+3}\big) \;\;
\ee
where 
\bea
\label{eq:Rn12-App}
R_{n;1} &=& 
\bigg(\frac{A_{q-1}}{A_q}\bigg)^n 
\;\; \; \qquad \;\;\;
R_{n;2} =  \bigg( \frac{ A_{q-2} }{A_q} \bigg)^n+ \bigg(\frac{A_{q-1}}{A_{q+1}}\bigg)^n-\frac{1}{2} \left(\frac{A_{q-1}}{A_q}\right)^{2 n} 
\\
\rule{0pt}{.9cm}
\label{eq:Rn3-App}
R_{n;3} &=& 
\bigg(\frac{A_{q-3}}{A_q} \bigg)^n+\bigg(\frac{A_{q-2}}{A_{q+1}}\bigg)^n
+\bigg(\frac{A_{q-1} }{A_{q+2} }\bigg)^n+\frac{1}{3} \bigg(\frac{A_{q-1} }{A_q}\bigg)^{3 n} 
\nn
\\
& &
-\,
\bigg(
\frac{A_{q-1} }{A_q}\bigg)^n \,
\Bigg[\bigg(\frac{A_{q-2}}{A_q}\bigg)^n+\bigg( \frac{A_{q-1}}{A_{q+1}}\bigg)^n
\,\Bigg]
\eea
and
\bea
\label{eq:Un1-App}
U_{n;1} 
&=&
n \big( B_{q-1} -B_q \big) 
\\
\rule{0pt}{.7cm}
\label{eq:Un2-App}
 U_{n;2} 
 &=&
 \frac{n}{2}\,
 \Big[
 (n-1) B_{q-1}^2
 -2 n B_q B_{q-1}+(n+1) B_q^2+2 (C_{q-1}-C_q) 
 \Big]
\\
\rule{0pt}{.7cm}
\label{eq:Tn1-App}
 T_{n;1} &=& 
 \frac{n}{R_{n;2}}\,
 \Bigg[
 \bigg(\frac{A_{q-1}}{A_q} \bigg)^{2 n}  (B_q-B_{q-1} ) +
 \bigg(\frac{A_{q-2}}{A_q} \bigg)^n (B_{q-2} -B_q)   
 +
 \bigg(\frac{A_{q-1}}{A_{q+1} }\bigg)^n   (B_{q-1}-B_{q+1})
 \Bigg] \,.
 \nn
 \\
 & &
\eea 
For the second addendum in \eqref{S_ren_sec_bar}, 
we find the following expansion 
\be
\label{eq:Largeq-main2}
\log \! \Bigg( 
\sum_{\mathsf{N}\in\mathscr{P}_{q}} \bar{\Lambda }_{\mathsf{N}}
\Bigg)  
=
\frac{Q_{1}}{\eta}
+ \frac{Q_{2}}{\eta^2} 
+ \frac{Q_{3}}{\eta^3} 
+ O(1/\eta^4)
\ee
whose coefficients are
\be
\label{eq:Qn12-App}
Q_{1} =  \frac{A_{q-1}}{A_q} 
\;\;\;\qquad\;\;\;
Q_{2} =  \frac{A_{q-1}}{ A_{q+1} } 
\left[\,
\frac{ A_{q+1} }{A_q } (B_{q-1}-B_q)+ 1 
\,\right]
-
\frac{A_{q-2}  }{A_q  } (\delta _{1,q}-1)
-
\frac{1 }{2} \bigg(\frac{A_{q-1}}{  A_q}\bigg)^2 
\ee
and the lengthy expression for $Q_{3}$ has not been reported here because it is not very interesting.

The large $\eta$ expansion of 
the symmetry resolved R\'enyi entropies $S_n(q)$ 
for  $1< n <3/2$ in \eqref{eq:Largeq-mainAll} 
can be obtained by summing 
\eqref{eq:Largeq-main1} and \eqref{eq:Largeq-main2}
%with coefficients in \eqref{eq:Rn12-App}-\eqref{eq:Tn1-App} and in in \eqref{eq:Qn12-App}
and the limit $n \to 1$ of the resulting expression gives 
the large $\eta$ expansion of the symmetry resolved entanglement entropy $S(q)$ in \eqref{eq:Sq_largeEta}, with the coefficients \eqref{P11-P12-def-App}-\eqref{P22-from-Aq-App}. 
Plugging $A_j$, $B_j$ and $C_j$,
reported in \eqref{eq-large-eta-fixq-AB} and \eqref{eq-large-eta-fixq-C}, 
into \eqref{eq:Rn12-App}-\eqref{eq:Tn1-App} and \eqref{eq:Qn12-App}, 
the expressions in 
\eqref{eq:Qn123}-\eqref{eq:Tn1} are obtained. 
%Notice that in \eqref{eq:Qn3} we report also an expression for $Q_{3}$ as a function of $n$ and $q$ which has been derived from the expression for $Q_{3}$ as a function of $A_j$, $B_j$ and $C_j$ that we did not report in this appendix. 
The result for $S_n(q)$ with $n \geqslant 2 $ in \eqref{eq:Sqrenyi_largeEta} is found in the same way.

The large $\eta$ expansion for the probabilities $p(q)$ 
can be found by starting from \eqref{p_sec_bar},
which involves $\bar{\Lambda }_{\mathsf{N}}$
and $\Lambda _{\mathsf{N}_{*,q}}$,
defined in \eqref{eq:LambdaQuantities}.
Combining the definition of $\Lambda _{\mathsf{N}_{*,q}}$ 
with the large $\eta$ expansion in \eqref{eq-large-eta-fixq}, 
we get the following formal expansions 
\bea
\label{eq:Why}
\Lambda _{\mathsf{N}_{*,0}} 
&=& 
\prod_{j=0}^{\infty}
\big[ 
A_j \textrm{e}^{- 2 \eta} \, \eta^{j+\frac{1}{2}} 
\big( 1 +O(1/\eta )  \big) 
\big]
\\ 
\label{eq:Why-2}
\rule{0pt}{.8cm}
\Lambda _{\mathsf{N}_{*,q}} 
&=&
\Bigg(\, \prod_{j=0}^{q-1} 
\big[ 1 + O( \textrm{e}^{-2 \eta }) \big]
\Bigg) 
\Bigg(\, \prod_{j=q}^{\infty} 
\big[ 
A_j \textrm{e}^{- 2 \eta} \, \eta^{j+\frac{1}{2}} 
\big( 1 +O(1/\eta )  \big) 
\big] 
\Bigg)
\hspace{1cm}
q>1
\hspace{.7cm}
\eea
Notice that the expansion \eqref{eq-large-eta-fixq} 
is valid for each fixed $j$ and therefore it 
cannot be substituted term by term into the
infinite products in (\ref{eq:Why})-(\ref{eq:Why-2})
without a proper study of the convergence.
However, the common infinite product cancels exactly in the
ratio of the probabilities, giving
\be 
\label{eq:pqratio}
\frac{p(q+1)}{p(q)} 
\,=\,
\frac{\gamma_q}{1 - \gamma_q} 
\;
\frac{ \sum_{\mathsf{N}\in\mathscr{P}_{q+1}}\bar{\Lambda }_{\mathsf{N}}}{\sum_{\mathsf{N}\in\mathscr{P}_{q}}\bar{\Lambda }_{\mathsf{N}}}
\ee 
whose r.h.s. is obtained from \eqref{p_sec_bar}.
Plugging \eqref{eq-Rterm1}-\eqref{eq-Rterm7}
into \eqref{eq:pqratio}, we find the following expansion
\be
\label{eq:pqratioExp-App}
	\frac{p(q+1)}{p(q)} 
        =
        \frac{\textrm{e}^{2 \eta }}{A_q \;\eta^{q+\frac{1}{2}}} 
		\Bigg[ \,
        1 
        + \frac{\mathcal{I}_1}{\eta} 
        + 
        \frac{\mathcal{I}_2}{\eta^2}
+ O \big(1/\eta^3\big)
\Bigg]
\ee
where
\bea
\mathcal{I}_1
&=&
\frac{A_q}{A_{q+1}}- \frac{A_{q-1}}{A_q}- B_q
\\
\rule{0pt}{.8cm}
\mathcal{I}_2
&=&
\frac{A_q}{A_{q+2}}
-\frac{A_{q-1}}{A_{q+1}}
-(1-\delta_{1,q})\frac{A_{q-2}}{A_q}
-C_q
\nn
\\
& &
+ \, B_q^2
+\left(\frac{A_{q-1}}{A_q}\right)^2
-\frac{A_q}{A_{q+1}}\,B_{q+1}
+\frac{A_{q-1}}{A_q}\, (2B_q-B_{q-1}) 
\eea
Substituting the coefficients $A_j$, $B_j$ and $C_j$ from 
\eqref{eq-large-eta-fixq-AB} and \eqref{eq-large-eta-fixq-C}
into (\ref{eq:pqratioExp-App}),
we find the expansion \eqref{eq:pqratioExp}, 
that provides the dashed curves in Fig.\,\ref{fig:pqRatio}.

%%%%%%%%%%%%%%%%%%%%%%%%%%%%%%%%%%%%%%%%%%%
	\section{Charged moments in a chain of free fermions}
	\label{app_xxchain}
%%%%%%%%%%%%%%%%%%%%%%%%%%%%%%%%%%%%%%%%%%%

Consider the quadratic lattice Hamiltonian 
of spinless fermions on the line given by \cite{Eisler:2009vye}
\be
\label{hamiltonian-tight-binding}
H \,=\,
- \!\! \sum_{i=-\infty}^{+\infty}
\left[\,
\hat{c}_i^\dagger\, \hat{c}_{i+1}
+
 \hat{c}_{i+1}^\dagger\, \hat{c}_{i}
 -2h \left(\hat{c}_i^\dagger\, \hat{c}_{i} -\frac{1}{2}\right)
\,\right]
\ee
where $ \hat{c}_{i}$ describe spinless fermionic degrees of freedom
satisfying the anticommutation relation $\{\hat{c}_{i}, \hat{c}^\dagger_{j}\} = \delta_{i,j}$
and $h \in (-1\, ,1)$ is the chemical potential. 
The ground state of \eqref{hamiltonian-tight-binding} is a Fermi sea 
with Fermi momentum $\kappa_{\textrm{\tiny F}}  = \textrm{arccos}(h) \in(0,\pi)$,
and it is well known that 
a Jordan-Wigner transformation maps
\eqref{hamiltonian-tight-binding} 
into the Hamiltonian of the spin-$\tfrac{1}{2}$ Heisenberg XX chain in a magnetic field $h$.
The elements of the 
correlation matrix for the ground state 
are
\be
\label{correlator-fermionic-chain}
\mathcal{C}_{i,i} \equiv \frac{\kappa_{\textrm{\tiny F}}}{\pi}
\;\;\;\qquad\;\;\;
\mathcal{C}_{i,j} \equiv
\frac{\sin [\kappa_{\textrm{\tiny F}} (i-j)  ]}{\pi (i - j)}
\qquad
i \neq j
\;\;\;\qquad\;\;\;
i, j \,\in\, \mathbb{Z}  \,. 
\ee
We are interested in the case where the bipartition of the line is provided by a single block $A$ consisting of $L$ consecutive sites. 
The crucial matrix to investigate is the  
$L \times L$ reduced correlation matrix $\boldsymbol{\mathcal{C}}_A$,
whose entries are defined by 
\eqref{correlator-fermionic-chain} with $i,j \in A$,
and therefore it is an $L \times L$ Toeplitz matrix.

In this appendix, we consider the relation between 
some results of Sec.\,\ref{sec-large-eta-expansions} 
and the corresponding ones for the chain 
(\ref{hamiltonian-tight-binding}).
In particular, 
in Appendix\;\ref{app-double-scaling-limit}
we explore further a double scaling limit 
(see also Appendix\;G of \cite{Mintchev:2022xqh})
at the level of the corresponding Painlev\'e equations involved
in the lattice analysis and in our field theory setup. 
In Appendix\;\ref{appendix-massless-dirac},
we discuss the relation 
with the results 
of \cite{Bonsignori:2019naz, Murciano:2020vgh}
for the charged moments 
of the chain (\ref{hamiltonian-tight-binding})
at half filling.
%obtained in 

\subsection{A double scaling limit}
\label{app-double-scaling-limit}

In this subsection we discuss the relation between 
the lattice results of \cite{Calabrese-Essler-10} 
and the field theory results of \cite{Mintchev:2022xqh};
hence it does not involve 
the symmetry resolution of entanglement. 

The R\'enyi entropies of $A$ can be obtained from the reduced correlation matrix $\boldsymbol{\mathcal{C}}_A$ 
through the following contour integral in the complex plane parameterised by $z\in \mathbb{C}$
\cite{Jin:2004zzi}
\be 
\label{eq:freefermions_entropy}
S_A^{(n)} = 
\frac{1}{ 2 \pi \textrm{i} } 
\oint_{\mathfrak{C}}   
s_n(z) \,  \partial_z 
\log \! \big[ \mathcal{D}_A(z) \big] \, \rd z 
\ee 
where $\mathfrak{C}$ is the contour 
defined in the text below \eqref{tau-function-sine}, $s_n(z)$ is given in \eqref{entropies_func} 
and $  \mathcal{D}_A(z)$ is defined by 
the following determinant
\be 
\label{eq:DeterminantFH}
\mathcal{D}_A(z) 
\equiv \,
\det \! \big[ 2 (z \, \boldsymbol{1}_L - \boldsymbol{\mathcal{C}}_A)
\big] \,. 
\ee 
By adapting
to the logarithm of the charged moments 
(see \eqref{charged-moments-def} 
and \eqref{log-Zn-alpha}) the steps leading to (\ref{eq:freefermions_entropy}),
in the lattice setup that we are considering
one finds \cite{Bonsignori:2019naz} 
\be 
\label{eq:freefermions_chargedmoment}
G_n(\alpha) = 
\frac{1}{ 2 \pi \textrm{i} } 
\oint_{\mathfrak{C}}  
g_n (\alpha;z) \,  \partial_z 
\log \! \big[\mathcal{D}_A(z)\big]\, \rd z  
\ee 
in terms of \eqref{gn-alpha-gamma-def} and \eqref{eq:DeterminantFH}.

In the limit where 
$L \to +\infty$, the leading order of 
(\ref{eq:freefermions_chargedmoment}) 
is provided by the Fisher-Hartwig 
conjecture 
\cite{Fisher-69,Jin:2004zzi,Deift:2009fh},
finding that
$\mathcal{D}_A(z) \simeq \mathcal{D}_{A}^{\textrm{\tiny FH}}$, where
\be 
\label{JinKorepkin}
\mathcal{D}_{A}^{\textrm{\tiny FH}}  
=
(2 z)^L \, 
\bigg(
\frac{ z }{z -1}
\bigg)^{-\kappa_{\textrm{\tiny F}} L /\pi} \! 
\big( 2 | \sin ( \kappa_{\textrm{\tiny F}}) | L  \big)^{-2\nu_\star^2 } 
\big[
G(1+\nu_\star ) \, G(1-\nu_\star )
\big]^2
\ee  
in terms of the Barnes $G$ function 
and $\nu_\star$ defined in \eqref{nu-star-main}. 
In \cite{Bonsignori:2019naz}, 
the leading term \eqref{JinKorepkin} has been employed 
to study the logarithm of the charged moments in this setup.

A refined approximation of (\ref{eq:DeterminantFH}) 
is obtained by employing the 
generalized Fisher-Hartwig conjecture 
\cite{Basor-91,Basor-94, Deift:2009fh}, that leads to 
\be
\label{eq:gFH}
\mathcal{D}_{A}^{\textrm{\tiny gFH}} 
=
(2 z)^L \, 
\bigg(\frac{ z }{z -1}\bigg)^{-\kappa_{\textrm{\tiny F}} L /\pi}
\sum_{m \,\in \,\mathbb{Z}}
\textrm{e}^{-2 \ri \kappa_{\textrm{\tiny F}} L m} \,
\frac{ \big[ 
G(1+m-\nu_\star )\, G(1-m+\nu_\star )
\big]^2}{
\big( 
2 | \sin ( \kappa_{\textrm{\tiny F}}) | L  
\big)^{2(m-\nu_\star)^2 } 
}
\ee 
which becomes \eqref{JinKorepkin} if only the $m=0$ term 
of the sum over $m$ is considered. 
The expansion (\ref{eq:gFH}) has been employed in 
\cite{Calabrese-Essler-10} to study 
the subleading corrections of the R\'enyi entropies.

For (\ref{eq:DeterminantFH}), we have that 
\cite{Keating2004:erm}
\be 
\label{eq:DA_ECUE0}
\mathcal{D}_A(z)  = ( 2 z )^L  \, \textrm{E}^{\textrm{\tiny CUE}}_L 
\ee 
where $\textrm{E}^{\textrm{\tiny CUE}}_L  $ is the generating function of the gap probabilities in the Circular Unitary Ensemble (CUE), which reads
\be 
\label{eq:ECUE}
E_L^{\textrm{\tiny CUE}} 
 \equiv {1 \over  (2\pi)^L  \, L! }
\left( \int^{\pi}_{-\pi} - \;\frac{1}{z}\int^{\pi}_{\pi-2 \kappa_{\textrm{\tiny F}}} \right) d\theta_1 \ldots
\left( \int^{\pi}_{-\pi} - \;\frac{1}{z} \int^{\pi}_{\pi-2 \kappa_{\textrm{\tiny F}} } \right) d\theta_L
\prod_{1 \leqslant j < k \leqslant L } 
\big| \textrm{e}^{i\theta_j}-\textrm{e}^{i\theta_k} \big|^2
 \,. 
\ee  
This observation has been used in \cite{Calabrese-Essler-10}
to obtain the contribution with $m \in \{-1,0,1\}$ in  \eqref{eq:gFH} 
giving  (see Eq.\,(84) of \cite{Calabrese-Essler-10})
\bea
\label{eq:DA_ECUE1}
\frac{\mathcal{D}_A}{\mathcal{D}_{A}^{\textrm{\tiny FH}}} 
&=&
\left( 1 + \frac{c_1}{L}+ \frac{c_2}{L^2} + \dots \right)
+ 
a_0^2 \,\textrm{e}^{2 \ri \kappa_{\textrm{\tiny F}} L } 
L^{-2-4\nu_\star} 
\left(  1 + \frac{a_1}{L}+ \frac{a_2}{L^2} + \dots \right)
\\
& & \hspace{3.6cm}
+\,
 b_0^2 \,\textrm{e}^{-2 \ri \kappa_{\textrm{\tiny F}} L } 
L^{-2+4\nu_\star}
\left(  1 + \frac{b_1}{L}+ \frac{b_2}{L^2} + \dots \right)
+ \dots
\nn
\eea 
where
\be
\label{eq:DA_ECUE1a}
c_1 =  - 2 \ri \, \nu_\star^3 \cot{\kappa_{\textrm{\tiny F}}}
\;\;\;\qquad \;\;\;
c_2 = 
\frac{\nu_\star^2}{6} 
\left( 
-1 +7 \nu_\star^2 +12 \nu_\star^4 
- \frac{3 \nu_\star^2 (5 + 4 \nu_\star^2)}{
(\sin \kappa_{\textrm{\tiny F}} )^{2}} 
\,\right)
\ee
and 
\bea
\label{eq:DA_ECUE1b}
a_0 = (2 \sin \kappa_{\textrm{\tiny F}} )^{-1-2 \nu_\star} \frac{\Gamma (1+ \nu_\star )}{\Gamma (-\nu_\star) }
\;\;\qquad \;\;
a_1 = c_1 \big|_{\nu_\star \mapsto \nu_\star +1 }
\;\;\qquad \;\;
a_2 =c_2 \big|_{\nu_\star \mapsto \nu_\star +1 }\;\;
\\
\rule{0pt}{.8cm}
\label{eq:DA_ECUE1c}
b_0 = ( 2 \sin \kappa_{\textrm{\tiny F}} )^{-1+2 \nu_\star} \frac{\Gamma (1- \nu_\star ) }{\Gamma ( \nu_\star) }
\;\;\qquad \;\;
b_1 = c_1 \big|_{\nu_\star \mapsto \nu_\star -1 }
\;\;\qquad \;\;
b_2 =c_2 \big|_{\nu_\star \mapsto \nu_\star -1 }  \,. 
\;\;
\eea 
Setting $c_1=c_2=a_1=a_2 =b_1=b_2 =0$ in \eqref{eq:DA_ECUE1},
one obtains the approximation corresponding to 
\eqref{eq:gFH} restricted to the terms 
labeled by $m \in \{-1,0,1\} $.

The expression $\textrm{E}^{\textrm{\tiny CUE}}_L  $ 
in \eqref{eq:ECUE} is related to a solution of a Painlev\'e VI equation, as discussed in Sec.\,9 of \cite{Keating2004:erm}. 
The following redefinitions
\be
x= \tan ( \theta/2 )
\;\;\;\; \qquad \;\;\;\;
s = \cot \kappa_{\textrm{\tiny F}}
\ee 
lead to
\be 
\label{eq:ECUE_EChUE}
E_L^{\textrm{\tiny CUE}} 
=
E_L^{\textrm{\tiny ChUE}}
\ee 
where $E_L^{\textrm{\tiny ChUE}}$ is the generating function of the gap probabilities in the Cauchy Unitary Ensemble (ChUE), namely
\be
E_L^{\textrm{\tiny ChUE}} \equiv
\frac{2^{L^2}}{(2 \pi)^L L! }
\int_{-\infty}^{\infty} \cdots  \int_{-\infty}^{\infty} 
\prod_{j=1}^{L} 
\frac{[1 -  \chi_{(s, \infty) }(x_j) /z ]}{\big(1+x_j^2\big)^L} 
\prod_{1 \leqslant  j<k\leqslant  L}
\big| x_j-x_k \big|^2 \; \rd x_1 \cdots \rd x_L 
\ee
in terms of the characteristic function $\chi_{(s, \infty) }$
of the interval $(s, \infty)$. 
The quantity \cite{Keating2004:erm}
\be 
\label{eq-sigma-PV6}
\sigma_{\textrm{\tiny VI}} (s)  
\equiv 
\big( 1 +s^2 \big) \, 
\frac{\partial }{ \partial s } \log E_L^{\textrm{\tiny ChUE}}  
\;\;\;\qquad\;\;\;  
s = \cot \kappa_{\textrm{\tiny F}} 
\ee 
is known to satisfy the following Painlev\'e VI equation 
(see Eq.\,(9.8) of \cite{Keating2004:erm}) 
\be 
\label{eq-KM-sigma-PV6}
(1 + s^2)^2 \big( \sigma_{\textrm{\tiny VI}}^{''}\big)^2 
+ 4(1 + s^2 ) 
\big( \sigma_{\textrm{\tiny VI}}^{'} \big)^3
- 8 s\, 
\sigma_{\textrm{\tiny VI}} \,
\big( \sigma_{\textrm{\tiny VI}}^{'}\big)^2 
+ 
4 \,\sigma_{\textrm{\tiny VI}}^2 \,
\sigma_{\textrm{\tiny VI}}^{'} 
+ 4 L^2 \big( \sigma_{\textrm{\tiny VI}}^{'}\big)^2  
= \,0
 \,. 
\ee 
The most general Painlev\'e VI equation is 
\cite{Gamayun:2013auu}
\bea
\label{eq:PV-VI-general}
& &
	\tilde{\sigma}_{\textrm{\tiny VI}}'\Bigl(t(t-1)\tilde{\sigma}_{\textrm{\tiny VI}}''\Bigr)^2+\left[2\tilde{\sigma}_{\textrm{\tiny VI}}'(t\tilde{\sigma}_{\textrm{\tiny VI}}'-\tilde{\sigma}_{\textrm{\tiny VI}})-\left(\tilde{\sigma}_{\textrm{\tiny VI}}'\right)^2-
	(\theta_t^2-\theta_{\infty}^2)(\theta_0^2-\theta_1^2)\right]^2
\\ 
& & 
    =\,
    \Big[ \,
    \tilde{\sigma}_{\textrm{\tiny VI}}'+\left(\theta_t+\theta_{\infty}\right)^2
    \Big]
	\Big[\,
    \tilde{\sigma}_{\textrm{\tiny VI}}'+\left(\theta_t-\theta_{\infty}\right)^2
    \Big]
	\Big[\,
    \tilde{\sigma}_{\textrm{\tiny VI}}'+\left(\theta_0+\theta_{1}\right)^2
    \Big]
	\Big[\,
    \tilde{\sigma}_{\textrm{\tiny VI}}'+\left(\theta_0-\theta_{1}\right)^2
    \Big]
    \nonumber
\eea
This equation becomes (\ref{eq-KM-sigma-PV6}) 
in the special case defined by 
\be 
\theta_t = \theta_{\infty} =0 
\;\;\; \qquad \;\;\;
\theta_0 = \theta_1 = \frac{L}{2} 
\;\;\; \qquad \;\;\;
t =  \frac{\mathrm{i}s +1 }{2} 
\;\;\; \qquad \;\;\;
\tilde{\sigma}_{\textrm{\tiny VI}} 
= \frac{\mathrm{i}}{2} \sigma_{\textrm{\tiny VI}}  \,. 
\ee

Let us now consider the following double scaling limit 
\cite{EislerPeschelProlate,Abanov-2011,Krasovsky-11}
\be 
\label{change-variable-eta-Nkf}
L  \to \infty 
\;\;\;\qquad\;\;\;
\kappa_{\textrm{\tiny F}} \to 0 
\;\;\;\;\;\;\;\qquad\;\;\;\;\;\;\;
2 \eta = \kappa_{\textrm{\tiny F}} L  = \textrm{constant}
 \,. 
\ee
This limit is obtained by specialising to our case 
the general limit where a Painlev\'e VI equation
becomes the Painlev\'e V equation
(see e.g. Eqs.\,(2.30)-(2.33) of \cite{Gamayun:2013auu})
in the coalescence diagram of the Painlev\'e equations. 
In this regime, the variable $s$ introduced in 
\eqref{eq-sigma-PV6} diverges as follows
\be 
\label{change-variable-s-eta}
s = \cot \kappa_{\textrm{\tiny F}} \simeq \frac{L }{2 \eta}
 \;. 
\ee 
By considering the asymptotic regime 
defined by (\ref{change-variable-s-eta}) 
for the differential equation \eqref{eq-KM-sigma-PV6}
and employing $\eta$ as independent variable, 
we find that it gives
\bea
\label{eq-painleve6-intermediate}
& &
\frac{\eta^2}{L^4}
\Big\{\, 
L^4 
\left[
4 (4 \eta ^2+1)
\big(\sigma_{\textrm{\tiny VI}}^{'}\big)^2
+
\eta ^2 \big(\sigma_{\textrm{\tiny VI}}^{''}\big)^2
+
4 \eta \, \sigma_{\textrm{\tiny VI}}^{'} \, \sigma_{\textrm{\tiny VI}}^{''}
\, \right]
-
8 L^3\sigma_{\textrm{\tiny VI}}^{'} 
\big(\eta \, \sigma_{\textrm{\tiny VI}}^{'}
+\sigma_{\textrm{\tiny VI}} \big)^2
\\
& & \hspace{2cm}
+\,
8 \,\eta ^2 L^2 \, 
\big(\eta  \sigma_{\textrm{\tiny VI}}^{''}+2\sigma_{\textrm{\tiny VI}}^{'}\big)^2
-32 \eta ^4 L 
\big(\sigma_{\textrm{\tiny VI}}^{'}\big)^3 
+  16 \eta ^4 
\big(\eta  \sigma_{\textrm{\tiny VI}}^{''} +  2 \sigma_{\textrm{\tiny VI}}^{'}\big)^2
\,\Big\}
\,=\, 
0 
\nn
\eea
where 
\be
\sigma_{\textrm{\tiny VI}} 
\,\equiv\, 
\sigma_{\textrm{\tiny VI}} \bigg( \frac{L }{2 \eta}  \bigg)  
\;\;\; \qquad \;\;\;
\sigma_{\textrm{\tiny VI}}^{'} 
\,\equiv\,
\partial_\eta \,
\sigma_{\textrm{\tiny VI}} \bigg( \frac{L }{2 \eta}  \bigg) 
\;\;\; \qquad \;\;\;
\sigma_{\textrm{\tiny VI}}^{''} 
\,\equiv\,
\partial_\eta^2 \,
\sigma_{\textrm{\tiny VI}} \bigg( \frac{L }{2 \eta}  \bigg)  
\ee 
and the factor $\frac{\eta^2}{L^4}$ naturally arises 
in the process of changing the variable, from $s$ to $\eta$.
Then, by introducing 
\be 
\label{eq:Sigma5Sigma6}
\sigma_{\textrm{\tiny V}}( \eta) \equiv 
-\frac{2 \eta }{L} \;
 \sigma_{\textrm{\tiny VI}} \bigg( \frac{L }{2 \eta}  \bigg)  
\ee 
in \eqref{eq-painleve6-intermediate} and taking the limit 
$L \to \infty$ of the resulting equation, one obtains
\be
\label{eq-Painleve5}
L^2 \bigg[
\big( \eta \,\partial^2_{\eta} \sigma_{\textrm{\tiny V}} \big)^2
+
16 \,
\big( \, 
\eta \,\partial_{ \eta} \sigma_{\textrm{\tiny V}}  
-\sigma_{\textrm{\tiny V}} 
\,\big) \,
\bigg(\,  
\eta \,\partial_{ \eta} \sigma_{\textrm{\tiny V}}  -\sigma_{\textrm{\tiny V}} 
+ \frac{( \partial_{ \eta} \sigma_{\textrm{\tiny V}} )^2  }{4}\, 
\bigg) 
+ O\big(1/L^2 \big) 
\bigg] 
=0
\ee
whose leading order provides 
Eq.\,(5.15) of \cite{Mintchev:2022xqh};
hence the following relation holds
\be 
\label{eq-sigma-five}
\sigma_{\textrm{\tiny V}}  = 
\eta \,\partial_\eta \log \tau 
\ee 
where $\tau$ is the sine kernel tau function 
introduced in \eqref{tau-function-sine}.

From \eqref{eq:DA_ECUE0} and \eqref{eq:ECUE_EChUE},
we find that 
the double limit defined in \eqref{change-variable-eta-Nkf}
of \eqref{eq-sigma-PV6} gives
\be 
\label{eq-sigma-six-scaling}
\sigma_{\textrm{\tiny VI}} \bigg( \frac{L}{ 2 \eta} \bigg) 
\,\simeq\,  
-\frac{L}{2} \, \partial_\eta \,
\lim_{
\substack{ L \to \infty \\ 
\kappa_{\textrm{\tiny F}} \to 0 }
} 
\log  \frac{\mathcal{D}_A(z)}{(2z)^L} 
\ee 
where hereafter the double limit where $L \to \infty $ 
and $\kappa_{\textrm{\tiny F}} \to 0$ 
means (\ref{change-variable-eta-Nkf}),
unless specified otherwise. 
Then, by using \eqref{eq:Sigma5Sigma6} and \eqref{eq-sigma-five}
into \eqref{eq-sigma-six-scaling}, 
we get 
\be 
\label{eq-claim-tau-determinant1}
\log \tau 
\, =
\lim_{
\substack{ L \to \infty \\ 
\kappa_{\textrm{\tiny F}} \to 0 }
} 
\log  E_L^{\textrm{\tiny ChUE}}  
\, = 
\lim_{
\substack{ L \to \infty \\ 
\kappa_{\textrm{\tiny F}} \to 0 }
} 
 \log \frac{  \mathcal{D}_A(z)}{(2z)^L}  \;. 
\ee

Finally, we show that the first few terms of the expansions 
reported in Sec.\,\ref{subsec-tau-large-eta}
can be recovered from the lattice results described above
in the limiting regime defined by (\ref{change-variable-eta-Nkf}).
Considering the decomposition 
introduced in \eqref{tau-infty-dec},
the expression \eqref{tau-tilde-infty-def} 
for $\tilde{\tau}_\infty $ is obtained also  
from \eqref{JinKorepkin} as follows
\be
\tilde{\tau}_\infty 
= 
\lim_{
\substack{ L \to \infty \\ 
\kappa_{\textrm{\tiny F}} \to 0 }
} 
 \frac{  \mathcal{D}_{A}^{\textrm{\tiny FH}} (z)}{(2z)^L}
  \;. 
\ee 
By taking the limit \eqref{change-variable-eta-Nkf}  
of \eqref{eq:gFH}, one obtains 
\be 
\label{eq:DgFH_expansion}
\lim_{
\substack{ L \to \infty \\ 
\kappa_{\textrm{\tiny F}} \to 0 }
} 
\frac{\mathcal{D}_{A}^{\textrm{gFH}}}{\mathcal{D}_{A}^{\textrm{\tiny FH}}} = 
\sum_{n \in \mathbb{Z}}
\frac{1}{(2\pi z)^{2n}}
\left[ \frac{G(1+\nu_\star + n)}{G(1+\nu_\star)} \right]^4
\frac{\textrm{e}^{4\textrm{i}  n \eta}}{(4\textrm{i} \eta)^{2n(n+2\nu_\star)}}
\ee 
which coincides with the approximate
expansion defined by \eqref{cal-T-infty-def}
where only the term corresponding to $k=0$ 
is considered. 
Taking the limit \eqref{change-variable-eta-Nkf} 
in \eqref{eq:DA_ECUE1}, 
for the coefficients reported in 
\eqref{eq:DA_ECUE1a}-\eqref{eq:DA_ECUE1c} 
we have that 
\be
\label{eq:DA_ECUE1a_bis}
\lim_{
\substack{ L \to \infty \\ 
\kappa_{\textrm{\tiny F}} \to 0 }
} 
\frac{c_1}{L} =  -\frac{ \ri \,\nu_\star^3  }{\eta}
\;\;\;\qquad\;\;\;
\lim_{
\substack{ L \to \infty \\ 
\kappa_{\textrm{\tiny F}} \to 0 }
} 
\frac{c_2}{L^2} = 
-\frac{\nu_\star^4 (5 +4 \nu_\star^2) }{8 \eta^2} 
\ee
and
\be
\label{eq:DA_ECUE1bc_bis}
\lim_{
\substack{ L \to \infty \\ 
\kappa_{\textrm{\tiny F}} \to 0 }
} 
\frac{a_0}{L^{1+ 2 \nu_\star} } 
=
(4 \eta )^{-2 \nu_\star -1} \,
\frac{\Gamma (1+ \nu_\star )}{\Gamma (-\nu_\star) }
\;\;\qquad\;\;
\lim_{
\substack{ L \to \infty \\ 
\kappa_{\textrm{\tiny F}} \to 0 }
} 
\frac{b_0}{L^{-2 \nu_\star +1} } 
=
( 4 \eta )^{2 \nu_\star-1} \,
\frac{\Gamma (1- \nu_\star ) }{\Gamma ( \nu_\star) }
 \;. 
\ee
By using these results into \eqref{eq:DA_ECUE1}, 
which retains 
branches having $m\in \{0,\pm 1\}$, 
we obtain the following asymptotic expression
\bea 
\label{eq:DA_CalabreseEssler_Limit}
\lim_{
\substack{ L \to \infty \\ 
\kappa_{\textrm{\tiny F}} \to 0 }
} 
\frac{\mathcal{D}_A}{\mathcal{D}_{A}^{\textrm{\tiny FH}}} 
& \simeq &
\sum_{k = 0}^{2} \frac{\mathcal{D}_k(\nu_\star)}{(4\textrm{i} \eta)^k} 
+
\frac{\textrm{e}^{4\textrm{i}  \eta} \, \Gamma(1+\nu_\star)^2}{ (4 \eta)^{2(2\nu_\star+1)} \, 
	\Gamma(-\nu_\star)^2}
\sum_{k = 0}^{2} \frac{\mathcal{D}_k(\nu_\star + 1)}{(4\textrm{i} \eta)^k} 
\nonumber
\\
\rule{0pt}{.8cm}
& & \hspace{1.95cm}
+ \;
\frac{(4\eta)^{2(2\nu_\star-1)} \, \Gamma(1-\nu_\star)^2}{ \textrm{e}^{4\textrm{i}  \eta} \, \Gamma(\nu_\star )^2}
\sum_{k = 0}^{2} \frac{\mathcal{D}_k(\nu_\star -1)}{(4\textrm{i} \eta)^k} 
\eea
which coincides with the expansion 
\eqref{cal-T-infty-split-101-bis-1} 
where only the terms labelled by $k \in \{0,1,2 \}$ are considered.  
This provides a remarkable consistency check for 
\eqref{eq-claim-tau-determinant1}.

%\newpage
%%%%%%%%%%%%%%%%%%%%%%%%%%%%%%%%%%%%%%%%%%%%%%%%%%%%%%%%%%%%%%%%%%%%%
\subsection{Half filling regime and massless Dirac field}
\label{appendix-massless-dirac}
%%%%%%%%%%%%%%%%%%%%%%%%%%%%%%%%%%%%%%%%%%%%%%%%%%%%%%%%%%%%%%%%%%%%%

Consider the ground state of the massless Dirac field 
in two spacetime dimensions and on the line, 
when the bipartition of the line is defined by the interval $A$
of length $2R$, like in Sec.\,\ref{subsec-entropies-interval}.
Its entanglement entropies have been studied in \cite{Casini:2005rm}.
As for the charged moments, 
by employing the approach based on the modified twist fields
\cite{Goldstein:2017bua},
it has been found that \cite{Murciano:2020vgh}
\be
\label{log-Zn-alpha-Dirac-Y}
\log \! \big[ Z_n^{\textrm{\tiny (D)}} (\alpha) \big]
=
%\mathrm{i}\bar{q}\alpha 
-\left[ \,\frac{1}{6} \left(n - \frac{1}{n}\right) + \frac{\alpha^2}{2\pi^2\, n}\,\right] 
\log\!\left( \frac{2R}{\epsilon}\right)
\ee
where  $\epsilon$ is the UV cutoff
and the mean charge in $A$ vanishes identically. 

Now consider the fermionic chain defined by 
(\ref{hamiltonian-tight-binding}) 
with $h=0$, i.e. at half filling 
$\kappa_{\textrm{\tiny F}}=\pi/2$,
and its bipartition defined 
by a block $A$ made by $L$ consecutive sites. 
The centered lattice charge $N_A - L/2$ is employed, 
whose charged moments are denoted by $Z_n^{\textrm{\tiny (f)}}$.
The Fourier label $q$ indicates 
the deviation from the mean particle number.

In this setup,
the generalised Fisher-Hartwig conjecture 
has been employed to explore the asymptotic regime of large $L$
of the symmetry resolved entanglement entropies \cite{Bonsignori:2019naz,Murciano:2020vgh},
finding 
\be
\label{log-Zn-alpha-FF-Y}
\log \!\big[ Z_n^{\textrm{\tiny (f)}} (\alpha) \big]
=
-\left[ \,\frac{1}{6} \left(n - \frac{1}{n}\right) 
+ \frac{\alpha^2}{2\pi^2\, n}\,\right] \log(2L)
+
Y_n(\alpha)
\ee 
where $Y_n(\alpha)$ has been defined in (\ref{UpsilonIntegral}).
In order to compare this lattice result 
with the expression (\ref{log-Zn-alpha-Dirac-Y}) 
for the massless Dirac field, 
the following identification has been introduced 
(see Eq.\,(4.16) of \cite{Murciano:2020vgh})
\be
\left[ \,\frac{1}{6} \left(n - \frac{1}{n}\right) 
+ \frac{\alpha^2}{2\pi^2\, n}\,\right] \log(2\epsilon)
\,=\,
Y_n(\alpha)  
\ee
where the effective UV cutoff $\epsilon\equiv\epsilon_{n,\alpha}$ depends on $n$ and $\alpha$.

By expanding (\ref{log-Zn-alpha-FF-Y}) up to $O(\alpha^2)$ included
and using (\ref{Yn-derivatives}),
one finds the following approximation 
\be
\label{log-Z-FF}
\log \!\big[\, \wideparen{Z}_n^{\textrm{\tiny (f)}} (\alpha) \,\big]
\equiv 
-\frac{1}{6} \left(n - \frac{1}{n}\right)  \log(2L)
+
\chi_n
-
\frac{\mathsf{b}_n}{2} \, \alpha^2
\ee
where
\be
\label{bn-massless-Dirac}
\mathsf{b}_n \equiv \frac{1}{n \pi^2} \log(2L) - \chi_{n,2}
\ee
(see Eqs.\,(4.20) and (4.17) of \cite{Murciano:2020vgh},
with $2\gamma(n) = \chi_{n,2}$).
The expression (\ref{log-Z-FF}) is equivalent to 
\be
 \wideparen{Z}_n^{\textrm{\tiny (f)}} (\alpha)
=
\frac{\textrm{e}^{\chi_n} }{ (2L)^{ \frac{n^2-1}{6n} }}
\; \textrm{e}^{-\mathsf{b}_n \alpha^2/2}.
\ee
Fourier transforming this Gaussian
(see (\ref{charged-moments-fouries-transf})), 
with the extension of the integration domain described below 
(\ref{eq:Wpm}), gives
\be
\label{cal-Zn-parent-FF}
 \wideparen{\mathcal{Z}}_n^{\textrm{\tiny (f)}} (q)
\equiv
\frac{1}{2\pi}
\int_{-\infty}^{\infty}
 \wideparen{Z}_n^{\textrm{\tiny (f)}} (\alpha)\,
 \textrm{e}^{- \textrm{i} q \alpha } \, \textrm{d}\alpha
 =
 \frac{\textrm{e}^{\chi_n} }{ (2L)^{ \frac{n^2-1}{6n} }}
\; \frac{ \textrm{e}^{- q^2/(2 \mathsf{b}_n)} }{ \sqrt{ 2\pi\, \mathsf{b}_n  } }
\ee
which corresponds to the massless limit of the result
reported in  Eq.\,(4.22) of \cite{Murciano:2020vgh}.

The expression obtained from 
(\ref{cal-Zn-parent-FF}) and (\ref{bn-massless-Dirac})
becomes the one given by (\ref{Z-parent-Gaussian}) and (\ref{prob-gaussian-def-n})
under the following identifications between dimensionless quantities
\be
4\eta \longmapsto 2L
\;\;\;\qquad\;\;\;
q_0 \longmapsto 0
\;\;\;\qquad\;\;\;
\mathsf{a}_n \longmapsto 2\pi \,\mathsf{b}_n   \,. 
\ee
By employing these identifications in (\ref{S-parent-n-from-an-bis}),
we recover Eq.\,(4.23) of \cite{Murciano:2020vgh} in the massless limit.

%%%%%%%%%%%%%%%%%%%%%%%%%%%%%%%%%%%%%%%%%%%%%%%%%%%%%%%%%
\section{Largest eigenvalue in the regime of large $\eta$ and large $q$}
\label{app:central-sector-maximum}
%%%%%%%%%%%%%%%%%%%%%%%%%%%%%%%%%%%%%%%%%%%%%%%%%%%%%%%%5

In this appendix we report the derivation, provided by ChatGPT,
of the approximate expression for $\lambda_{\textrm{\tiny max}}(q)$ 
given by (\ref{LambdaMaxQ-ivanov}), 
which is valid in the regime considered in Sec.\,\ref{sec_large_eta_large_q}, 
namely for large $\eta$ and $q-q_0=O(1)$, 
where $q_0$ is defined in \eqref{prob-gaussian-def-n}.  
We employ the expression (\ref{lambda-max-app-C}) for 
the largest (normalized) eigenvalue in the sector labeled by $q$.
The numerator is estimated from the spectrum 
and the Gaussian approximation \eqref{prob-parent-app} 
is employed for the denominator.

Let us observe first that 
the product in \eqref{eq:LambdaQuantities} 
provides the following relation
\be
\label{eq:adjacent-sector-maxima-appendix}
\log\!\left(
\frac{\Lambda_{\mathsf{N}_{*,q}}}
{\Lambda_{\mathsf{N}_{*,q+1}}}\right)
=\log\!\left(\frac{1-\gamma_q}{\gamma_q}\right)
\ee
which yields the gap between arbitrary levels 
labeled by $m$ and $q$, with $q>m$, as 
\be
\label{eq:arbitrary-sector-gap-appendix}
\log\!\left(
\frac{\Lambda_{\mathsf{N}_{*,m}}}
{\Lambda_{\mathsf{N}_{*,q}}}\right) = \sum_{k=m}^{q-1} \log\!\left(\frac{1-\gamma_k}{\gamma_k}\right) .
\ee

Consider indices with $j-q_0=O(1)$,
for which $\gamma_j \to 1/2$ as $\eta \to \infty$.
In this regime, the large interval 
spectral quantization condition of
\cite{Susstrunk_2012},
where the interval parameter is identified with $2\eta$, gives
\be
\label{eq:central-levels-appendix}
\log\!\left(\frac{1-\gamma_j}{\gamma_j}\right)
\simeq
\frac{\pi^2\,(j+1/2-q_0)}
{\log(4\eta)-\pi^2\chi_{\infty,2}}
\ee
where $\chi_{\infty,2}$ is given in \eqref{chi-infty-and-chi-infty2}.
By using \eqref{eq:central-levels-appendix} 
into \eqref{eq:arbitrary-sector-gap-appendix} first,
and then performing the sum, one obtains
\be
\label{eq:arbitrary-sector-gap-approx}
\log\!\left(
\frac{\Lambda_{\mathsf{N}_{*,m}}}
{\Lambda_{\mathsf{N}_{*,q}}}\right)
\simeq
\frac{\pi^2 \big[(q-q_0)^2-(m-q_0)^2 \big]}{
2(\log (4\eta)-\pi^2\chi_{\infty,2})}
\ee
which holds also for $q<m$.

Now consider $\lambda_{\textrm{\tiny max}}$ 
introduced in the text below (\ref{ratio-R-global}).
From \eqref{R_def}, we have that
\be
\label{eq:central-global-exact}
-\log (\lambda_{\textrm{\tiny max}} )
=\sum_{j=0}^{\infty}
\log\!\left[
1 + \exp\!\Big(\! -
\big|
\log\!\big[(1-\gamma_j)/\gamma_j\big]
\big|\Big)
\right].
\ee
An approximation of the smooth contribution to this sum
is obtained from the smooth part of the spectral density in \cite{Susstrunk_2012}, and it reads
\be
\label{eq:central-global-smooth}
\frac{1}{\pi^2}\int_{-\infty}^{\infty}
\left[\log(4\eta)-\operatorname{Re}\psi\!\left(
\frac12+\frac{\textrm{i}w}{2\pi}\right)\right]
\log\!\left(1+\textrm{e}^{-|w|}\right)\,\textrm{d}w
\,=\,
\frac16\log(4\eta)-\chi_\infty 
\ee
where the second term within the square brackets leads to 
the definition of $\chi_\infty$ in \eqref{chi-infty-and-chi-infty2}, 
after an integration by parts
where the continuous logarithm of the Gamma function is employed.
The sum in \eqref{eq:central-global-exact} 
contains also a correction due to the discreteness of the spectrum,
which can be estimated as follows. 
The summand in \eqref{eq:central-global-exact}  
has a cusp when $\gamma_j=1/2$ and its Fourier transform reads
\be
\label{eq:central-cusp-transform}
\int_{-\infty}^{\infty}\!\log\!\left(1+\textrm{e}^{-|w|}\right)
\textrm{e}^{\textrm{i}tw}\,\textrm{d}w
=\frac{1}{t^2}-\frac{\pi}{t\sinh(\pi t)}
\;\;\;\qquad \;\;\;
t\ne0\,.
\ee
Applying Poisson summation with the central level spacing from
\eqref{eq:central-levels-appendix}, the term $1/t^2$ in
\eqref{eq:central-cusp-transform} gives the leading discrete correction
\be
\label{eq:central-poisson-correction}
\frac{1}{2\big[\log(4\eta)-\pi^2\chi_{\infty,2}\big]}
\sum_{k=1}^{\infty}\frac{(-1)^k}{k^2}\cos(2\pi kq_0)
\ee
being  $\chi_{\infty,2}$ defined in \eqref{chi-infty-and-chi-infty2}
and where we can use that 
\be
\label{eq:central-poisson-series}
\sum_{k=1}^{\infty}\frac{(-1)^k}{k^2}\cos(2\pi kq_0)
=\pi^2\left[
\big( \lfloor q_0+1/2\rfloor -q_0\big)^2
-\frac{1}{12}
\,\right] .
\ee
An approximation for $-\log(\lambda_{\textrm{\tiny max}})$ 
is obtained by adding \eqref{eq:central-global-smooth}
and \eqref{eq:central-poisson-correction}, 
namely
\be
\label{log-lambda-max-approx}
-\log(\lambda_{\textrm{\tiny max}})
\simeq
\frac16\log(4\eta)-\chi_\infty 
+
\frac{\pi^2}{2\big[\log(4\eta)-\pi^2\chi_{\infty,2}\big]}\,
\left[
\big( \lfloor q_0+1/2\rfloor -q_0\big)^2
-\frac{1}{12}
\,\right] .
\ee

In the approximation where $j-q_0=O(1)$, 
the charge of the global maximum
is given by the integer $\lfloor q_0+1/2\rfloor$.  
Specializing \eqref{eq:arbitrary-sector-gap-approx}
to  $m=\lfloor q_0+1/2\rfloor$, we obtain
\be
\log\!\left(\frac{\lambda_{\textrm{\tiny max}}}
{\Lambda_{\mathsf{N}_{*,q}}}\right)
\,\simeq\,
\frac{\pi^2}{2\big[\log(4\eta)-\pi^2\chi_{\infty,2}\big]}
\left[\,
\big(q-q_0\big)^2-
\big( \lfloor q_0+1/2\rfloor -q_0\big)^2
\,\right] 
\ee
which can be combined with \eqref{log-lambda-max-approx}, 
finding 
\be
\label{eq:lambda-max-unnormalised-gaussian-regime}
-\log \Lambda_{\mathsf{N}_{*,q}}
\simeq \frac16\log(4\eta)-\chi_\infty
+\frac{\pi^2}{2\big[\log(4\eta)-\pi^2\chi_{\infty,2}\big]}
\left[\,(q-q_0)^2-\frac{1}{12}\,\right].
\ee
By using this result
and the Gaussian approximation $\wideparen{p}(q)$ 
(see \eqref{prob-parent-app})
into (\ref{lambda-max-app-C}), we get
\be
\label{eq:lambda-max-spectrum-gaussian}
\lambda_{\textrm{\tiny max}}(q)
\simeq
\frac{\textrm{e}^{\chi_\infty}}
{(4\eta)^{1/6}\;\wideparen{p}(q)}\;
\exp\!\left\{
-\frac{\pi^2\big[(q-q_0)^2-1/12\big]}
{2\big[\log(4\eta)-\pi^2\chi_{\infty,2}\big]}
\right\} .
\ee
This expression is equivalent to (\ref{LambdaMaxQ-ivanov}), 
and the term $-1/12$ in the numerator comes from 
the discrete level correction \eqref{eq:central-poisson-series}.  
The result (\ref{eq:lambda-max-spectrum-gaussian}) 
is an approximation obtained by employing 
the asymptotic spectral input of \cite{Susstrunk_2012} 
and the Gaussian approximation for $p(q)$. 
Corrections beyond the quadratic
approximation to the charged moment 
(see (\ref{eq:Fourier-chargedZ-approximate}))
can contribute at subleading order.

%%%%%%%%%%%%%%%%%%%%%%%%%%%%%%%%%%%%%%%%%%%%%
    %\newpage
	\bibliographystyle{nb}
	\bibliography{refsSchrodSymRes}
%%%%%%%%%%%%%%%%%%%%%%%%%%%%%%%%%%%%%%%%%%%%%

	\end{document}